\documentclass{article}
\ifdefined\pdfminorversion\pdfminorversion=7\relax\fi

\usepackage{geometry}
\usepackage{graphicx}
\usepackage{cite}

\usepackage{authblk}
\usepackage{amsmath,xcolor}

\usepackage{booktabs,tabularx,array,placeins,multirow}
\usepackage{caption,longtable,pdflscape,threeparttable}
\usepackage[hidelinks]{hyperref}
\hypersetup{pdftitle={Quantifying and predicting independence in scientific careers},
  pdfauthor={Bili Zheng, Ana C. M. Brito, Filipi N. Silva, Satyaki Sikdar, Diego R. Amancio, Santo Fortunato}}
\date{}
\newcommand{\suppfigure}[3]{%
  \pdfbookmark[2]{Figure #2}{fig-#2}%
  \noindent\begin{minipage}{\linewidth}
  \centering
  #1\par
  \end{minipage}\par\medskip
  \noindent\textbf{Figure #2.} #3\par
  \clearpage
}
\title{Quantifying and predicting independence in scientific careers}

\author[a,b]{Bili Zheng}
\author[c]{Ana C. M. Brito}
\author[d]{Filipi N. Silva}
\author[e]{Satyaki Sikdar}
\author[c]{Diego R. Amancio}
\author[a]{Santo Fortunato}

\affil[a]{Luddy School of Informatics, Computing, and Engineering, Indiana University Bloomington, IN, USA}
\affil[b]{School of Information Management, Sun Yat-sen University, Guangzhou, China}
\affil[c]{Institute of Mathematics and Computer Sciences, University of S\~{a}o Paulo, S\~{a}o Carlos, SP, Brazil}
\affil[d]{Kellogg School of Management, Northwestern University, Evanston, IL, USA}
\affil[e]{Loyola University Chicago, Chicago IL, USA}

\begin{document}

\maketitle

\begin{abstract}
A pivotal moment in the career of a scientist is when they move from a ``muscle" role, where they mostly execute tasks that are defined by others, to a ``brain" role, where they contribute some of the key ideas underlying their projects or even conceive the whole project design and goals. Identifying the onset of such transition is critical for our understanding of career dynamics in science. We trace the emergence and persistence of scientific independence across 569,468 careers using a method that estimates the role of each author in a publication. %
 We find that more than 20\% of scientists never become independent, with life scientists being much more successful at achieving independence than social scientists. Remarkably, less than 10\% of scholars reach independence within 10 years from their first publication, while over 40\% take longer than 20 years. A longitudinal analysis reveals that achieving independence has become easier over time. No significant difference between male and female scientists is observed. Highly cited scholars  achieve independence substantially earlier than their peers. We find that most scholars who reach independence can sustain it over time, playing leadership roles in many of their papers from that moment on. Finally, we show that the moment when scientists achieve sustained independence is predictable from features of their scientific activity early on.
\end{abstract}

\section{Introduction}

Achieving independence is a natural goal in a scientific career.
Every scientist dreams of eventually having their own lab and being free to decide what research projects to do, when, and how.
Independence is one of the criteria used to evaluate candidates for academic positions and research grants~\cite{van2019measuring}. %
 For these reasons, there is growing attention to the issue of scientific independence. Over the past few years, exploiting a wealth of data about scientific careers, like productivity, co-authorship, citation, funding, mentor-mentee relationships, scholars have tackled the problem from different angles. Some works focus on the relationship between scientists and their PhD advisors. Mentorship is a strong predictor of the success of mentees~\cite{ma2020mentorship}. In particular, there is a strong correlation between the impact of mentors and that of their mentees, and it has been growing over time~\cite{sun2024academic}. Independence from PhD advisors is significantly associated with students’ and advisors’ characteristics~\cite{patsali2024research}. The strategies used by scholars to select research topics with respect to their mentors, as well as their impact, have recently come under scrutiny~\cite{xing2024exaptationacademicmenteescareer}.
In one interview-based study, the trajectory from PhD graduation to the first grant as principal investigator was uncovered~\cite{mcalpine2016becoming}. An important question is how to define independence. It has been suggested that it relates to two different kinds of freedom: negative, i.e., freedom from other actors or institutions, and positive, i.e., freedom to act~\cite{moller2022researcher}.
Indicators to measure different aspects of independence, assessing whether the scholar has developed their own collaboration network and the level of thematic independence, respectively, have been proposed~\cite{van2019measuring}. Interviews have traced the move from apprenticeship to independent research~\cite{laudel2008apprentice}, and author contribution data show how research roles vary across career stages~\cite{robinson2020task}. %

To the best of our knowledge, no study has so far addressed the actual dynamics of scientific independence at scale, i.e., how scholars transition from a phase in which they strongly depend on the input of their coauthors, to a phase in which they play leadership roles in their projects. This is the issue that we address in this paper. %
Using an algorithm that estimates the probability that a scientist
played a ``brain'' role (conceptualization, design, supervision, writing) rather than a ``muscle'' role (execution and technical contribution) in a paper they coauthored (\textit{brain probability})~\cite{Xu2022} (see Methods), we can derive its evolution over time and determine when it reaches high enough values that the scientist can be deemed to have achieved independence.

The analysis of the evolution of the brain probability allows us to address the following questions:
\begin{itemize}
    \item What are the paths to independence?
    \item What is the probability to achieve independence? \item How long does it take to become independent?
    \item Do scholars who achieve independence sustain it moving forward?
    \item Do the results depend on the time period in which the careers developed?
    \item Is there a field dependence?
    \item Do the patterns for male and female scientists differ?
    \item How do highly cited scientists fare compared to the others?
    \item Is independence predictable?
\end{itemize}

\section{Results}

\subsection{Paths to independence}

Scientific independence is rarely instantaneous: it emerges gradually, may arrive early or late, and in some cases may not persist. To capture these different behaviors, we begin our analysis by examining \emph{paths to independence}, i.e., the longitudinal trajectories describing how scientists leadership roles evolve across their careers.
For an author $a$ and an active publication year $y$, we compute the mean brain probability across all papers published by $a$ in that year.
This produces a time series that tracks the evolution of collaborative roles over $a$'s career. In this representation, higher values indicate stronger evidence of sustained intellectual leadership.

We treat independence as a dynamic process and check if there exist recurring, interpretable patterns in how scientists move toward (or away from) sustained leadership. We analyze the shape of brain probability trajectories over time and identify prototypical pathways shared among scientists. This trajectory-based approach makes it possible to distinguish qualitatively different careers that may share the same eventual outcome (e.g., reaching independence early versus late), and to detect patterns where independence is transient rather than durable.

\begin{figure}
    \centering
    \includegraphics[width=0.98\linewidth]{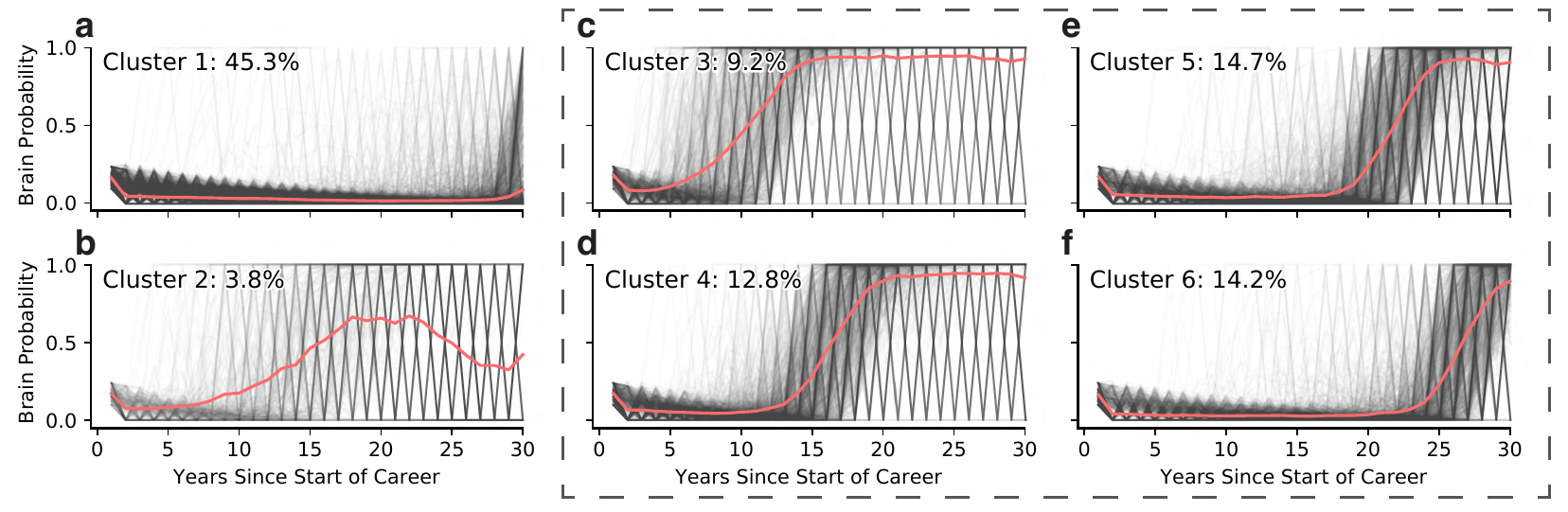}
    \caption{\textbf{Paths to independence.}
Time-series clustering of annual mean brain probabilities for authors with 30-year active careers beginning between 1988 and 1992 (considering $N=10,000$ samples). Each cluster shows a sample of individual trajectories (gray, semi-transparent) and its centroid (red). The number of clusters ($k=6$) is selected using the elbow method~\cite{jain1988algorithms} (see Methods). ({\bf a}) Cluster~1 (45.3\%) remains mostly low, consistent with limited or non-sustained independence, while Cluster~2 (3.8\%) shows a rise-and-decline pattern ({\bf b}). Clusters~3--6 ({\bf c}-{\bf f}, dashed box) represent sustained transitions to independence, differing primarily by transition timing: $\sim$10 years (Cluster~3, 9.2\%), $\sim$15 years (Cluster~4, 12.8\%), $\sim$20 years (Cluster~5, 14.7\%), and $\sim$25--30 years (Cluster~6, 14.2\%) after career onset.}
    \label{fig:Figure1}
\end{figure}

Figure~\ref{fig:Figure1} summarizes six detected pathways of academic independence derived from clustering 30-year career time series, where all careers started in the same year and time is measured in years since career start (i.e., active years from an author's first publication). Strikingly, nearly half of all authors (45.3\%) follow a pathway characterized by the absence of sustained independence (Cluster~1), exhibiting brain probabilities that remain predominantly low throughout their observed careers. In contrast, the remaining authors transition into sustained independence, with a rapid shift from low to high average brain probability, but they do so on markedly different timescales. Four clusters (3-6) capture monotonic trajectories that converge to stable independence, with transitions occurring early, mid-, or late career, spanning approximately 10 to 30 years since career onset. Together, these pathways reveal a pronounced bifurcation in long-term career dynamics: while sustained independence is common among long-career scientists, it is far from universal and emerges over highly heterogeneous career lengths. These distinct trajectories motivate the remainder of this study, in which we quantify how the prevalence, timing, and persistence of scientific independence vary across cohorts and disciplines.

\subsection{Prevalence of scientific independence}

We examine temporal trends in the prevalence of scientific independence across scientific cohorts from 1950 to 1993. We set the brain probability threshold for scientific independence to $0.5$, indicating that the scholar is more likely to be the brain than the muscle of the paper, on average. To limit fluctuations, the threshold must be exceeded for two consecutive active years, i.e. years in which the author has published at least one paper (in each year). In the Supplementary Information (SI, see the \hyperlink{appendix-start}{appendix}) we explore other values for the brain probability threshold and the number of consecutive active years in which it has to be exceeded.

The proportion of scientists who never reach academic independence declines substantially over this period. Among scientists beginning their careers in 1950, 52.58$\%$ never reach independence, compared to only 23.43$\%$ for the 1993 cohort, a relative decline of 55.48$\%$ (Figure 2a). This trend is remarkably consistent across robustness checks using alternative criteria for scientific independence (Figs.~\hyperlink{fig-S1.2}{S1}--\hyperlink{fig-S12.2}{S12}). Under a very relaxed criterion (brain probability $\geq$ 0.10 for one active year), the proportion of scholars never reaching independence declines from 2.11$\%$ (1950) to 0.28$\%$ (1993), while under a stringent criterion (brain probability $\geq$ 0.95 for three active years), it declines from 56.47$\%$ (1950) to 31.72$\%$ (1993) (Figs.~\hyperlink{fig-S1.2}{S1}--\hyperlink{fig-S12.2}{S12}). The trend toward a greater proportion of independent scientists is evident across all four major scientific domains, though with notable disciplinary variations (Figure 2a). Health Sciences show the most dramatic improvement, with the proportion of never independent scholars declining from 68.18$\%$ (1950) to 17.55$\%$ (1993). Next we have
Life Sciences, which go from 46.33$\%$ (1950) to 10.58$\%$ (1993) and Physical Sciences (40.29$\%$ to 23.60$\%$). The Social Sciences curve shows only a moderate decrease.

Gender disparities in achieving independence narrow substantially over the study period (Figure 2b). Female scientists show a steeper improvement than males: the never-independent proportion among women declines from 41.82$\%$ (1950 cohort) to 24.39$\%$ (1993 cohort), compared to a decline from 28.79$\%$ to 22.51$\%$ for men over the same period. Notably, the gender gap narrows from 45.25$\%$ in the 1950 cohort to 8.35$\%$ in the 1993 cohort. The larger fluctuations observed for female scientists in earlier cohorts likely reflect smaller sample sizes due to lower female representation in science during that era. It should be noted that the independence rates for male and female scientists differ from the overall rates reported in Fig. 2a, because gender could not be determined for 40.2$\%$ of scientists in our sample. Details of the gender inference procedure and its validation are provided in the Methods. Table~\hyperlink{tab-S2.1}{S2} further reports the levels of academic independence separately for male, female, and unknown-gender scientists, together with the overall sample. These findings remain robust across all alternative parameter settings (Figs.~\hyperlink{fig-S13.2}{S13}--\hyperlink{fig-S24.2}{S24}).

Highly-cited scientists show uniformly high rates of achieving independence across all cohorts and domains (Figure 2c). Among the top 10$\%$ of scientists by career citations within each domain-cohort combination, nearly all of them achieve academic independence within 30 career years. This general achievement of independence among highly-cited scientists holds consistently across all four domains and all 43 cohorts, suggesting that intellectual leadership is a prerequisite for sustained scientific impact. These patterns remain robust across alternative sample definitions (Figs.~\hyperlink{fig-S25.2}{S25}--\hyperlink{fig-S36.2}{S36}).

\begin{figure}
    \centering
    \includegraphics[width=0.98\linewidth]{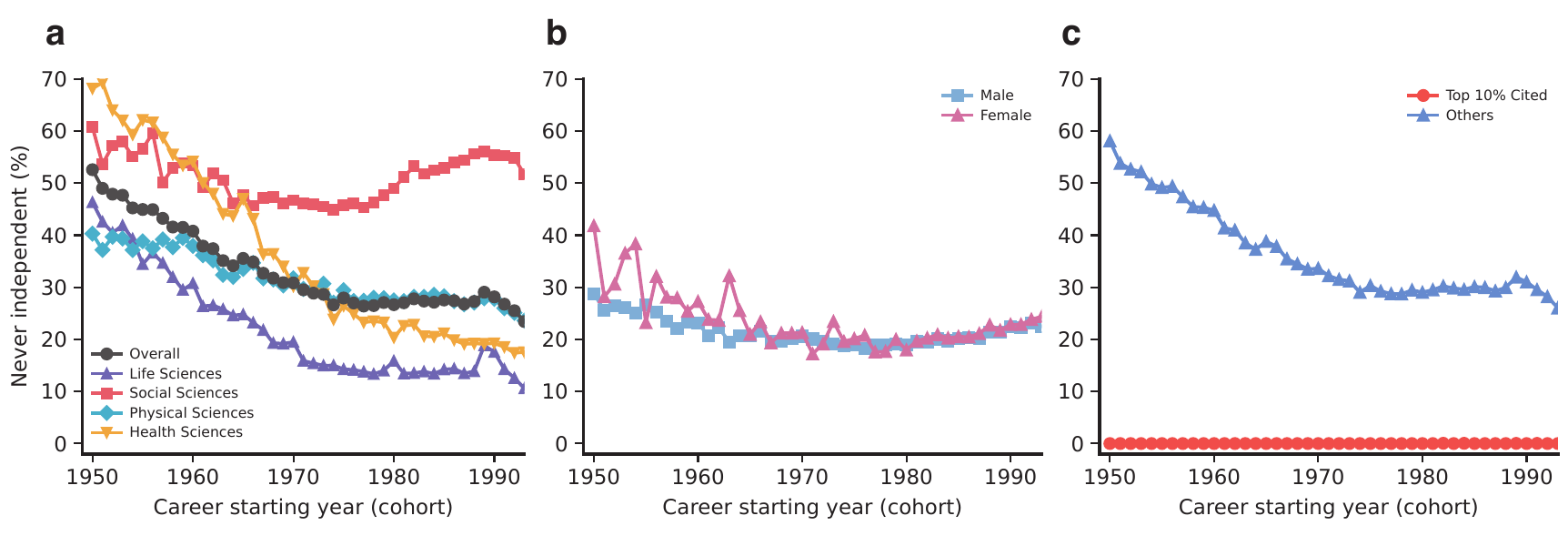}
    \caption{\textbf{Prevalence of academic independence across cohorts.}~ \textbf{a,} Proportion of scientists who never reach academic independence by career starting year (cohort) from 1950 to 1993, shown for the overall sample and disaggregated into four major scientific domains. \textbf{b,} Proportion of scientists who never reach academic independence by career starting year (cohort), comparing female (pink) and male (blue) scientists. \textbf{c,} Proportion of scientists who never reach academic independence by career starting year (cohort), comparing the top 10$\%$ most-cited scientists within each scientific domain with the remaining scientists. Academic independence is defined as achieving a mean annual brain probability $\geq$0.5 for two consecutive active years.
}
    \label{fig:Figure2}
\end{figure}

\subsection{Time to reach independence}

We also examine the time from career entry to independence among scientists who achieve it. Figure 3 presents the distribution of the time to independence for five cohorts spanning five decades between 1950 and 1990. Somewhat surprisingly, the distribution is broad, with a peak around year 20 since career start. Less than $10\%$ of scholars reach independence within the first 10 years since their first paper.
The mean time to reach academic independence steadily decreases from 19.1 years for the 1950 cohort to 17.7 years for the 1990 cohort, representing a 7.33$\%$ acceleration. The full temporal distribution shifts leftward, with more scientists reaching independence within their first 15-20 active years in recent cohorts (Figure 3). This acceleration is consistent across analyses using different thresholds for the number of gap years (see Methods): if the number of gap years is $\leq$2, the mean time decreases from 18.6 to 16.7 years; if it is $\leq$6, the mean time decreases from 19.4 to 18.3 years (Figs.~\hyperlink{fig-S37.2}{S37}--\hyperlink{fig-S42.2}{S42}). Also, it holds for alternative minimum career requirements (Figs.~\hyperlink{fig-S43.2}{S43}--\hyperlink{fig-S48.2}{S48}).

Domain-specific analyses reveal systematic differences in the time required to reach independence (Figure 4a). Life Sciences consistently show the shortest time to independence across all cohorts (ranging from 15.1 to 18.8 years), while Social Sciences need the longest time (ranging from 18.7 to 22.8 years). Physical Sciences (ranging from 18.3 to 20.3 years) and Health Sciences (ranging from 16.8 to 21.0 years) fall between these extremes and show highly similar histograms. Despite these differences, all four domains exhibit the same overall trend of declining time to independence over the study period. These patterns persist for different independence criteria (Figs.~\hyperlink{fig-S49.2}{S49}--\hyperlink{fig-S60.2}{S60}). Gender differences in the time to independence are minimal in recent cohorts but show greater variation in earlier periods (Figure 4b). Before 1970, female scientists exhibit substantial fluctuations in the time to independence, likely reflecting the small sample sizes and potentially selective entry of women into science during this era. From 1970 onward, however, female and male scientists show nearly identical times to independence, both ranging between 16.3 and 19.8 years with no systematic differences. Such gender parity in the time to independence holds across all alternative sample definitions and independence criteria (Supplementary Figs.~\hyperlink{fig-S61.2}{S61}--\hyperlink{fig-S72.2}{S72}). The most striking divergence appears between highly-cited scientists and others (Figure 4c). Highly-cited scientists (top 10$\%$ by career citations within each domain and cohort) show a pronounced decrease in the time to independence, from 18.5 years (1950 cohort) to 12.2 years (1993 cohort), with a 34.05$\%$ acceleration. In contrast, non-highly-cited scientists show minimal change over the same period (19.4 to 18.0 years, only 7.22$\%$ acceleration). Consequently, the gap between these groups widens from 0.9 years in 1950 to 5.8 years in 1993. This growing disparity suggests that while independence has become more accessible overall, the pathway to rapid independence has become increasingly associated with exceptional scientific impact. These patterns are robust across all alternative specifications (Figs.~\hyperlink{fig-S73.2}{S73}--\hyperlink{fig-S84.2}{S84}).

We next examine whether team size before achieving scientific independence is associated with the time required to achieve independence (Figure 5). Across the four scientific domains, the relationship between pre-independence team size and time to independence differs substantially. Across the four science domains we considered, we find no evidence of a strong dependence of the time to reach independence of the average team size of the authors before the transition.

\begin{figure}
    \centering
    \includegraphics[width=0.98\linewidth]{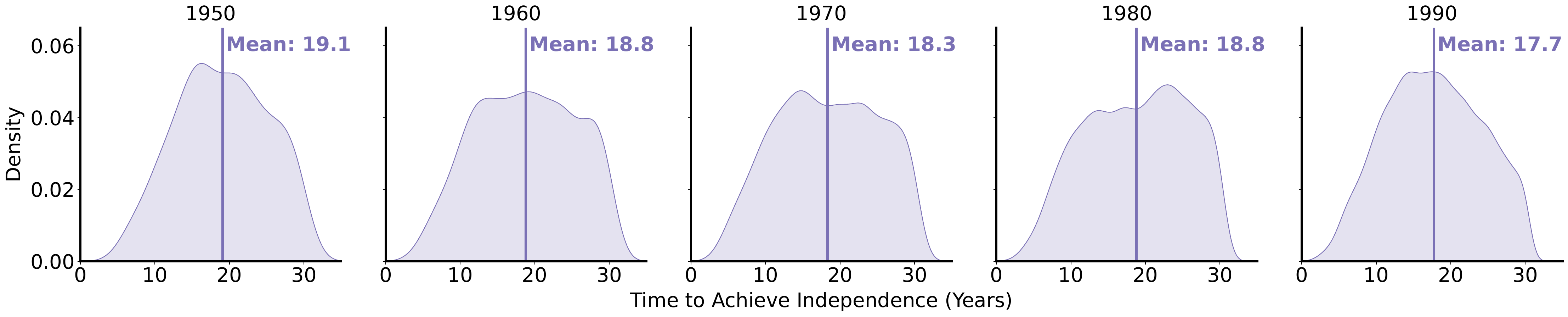}
    \caption{\textbf{Distribution of time to reach academic independence.} Distributions of the time to independence for scientists who achieve it within the first 30 active career years. Each panel represents a different career starting year (cohort): 1950, 1960, 1970, 1980, and 1990. The mean time to independence (in active years) for each cohort is annotated (vertical line), and shows a slow decrease over the decades.}
    \label{fig:Figure3}
\end{figure}

\subsection{Growing persistence of independence}
Having established that more scientists are achieving independence at a faster pace, we next examine whether this independence persists throughout their careers. The proportion of scientists achieving sustained independence (maintaining brain probability $\geq$0.5 for at least half of their post-independence active career) increases dramatically from 26.60$\%$ in the 1950 cohort to 76.66$\%$ in the 1993 cohort (Figure 4d). Domain-specific patterns reveal both convergence and persistent differences (Figure 4d). Scientists in the Life Sciences consistently maintain the highest rates of sustained independence throughout the study period, rising from 34.84$\%$ (1950) to 89.30$\%$ (1993). Social Sciences start with the lowest sustained independence rate (12.89$\%$ in 1950) and remain below the overall average throughout the period, though still reaching 48.48$\%$ by 1993. Health and Physical Sciences follow intermediate trajectories between these extremes. All four domains show the same strong upward trend, suggesting that the capacity to sustain academic independence has improved universally across scientific fields. Such domain patterns are robust to all alternative specifications (Fig.~\hyperlink{fig-S85.2}{S85}--\hyperlink{fig-S96.2}{S96}).

Gender differences in sustained independence are minimal from 1970 onward (Figure 4e). Both female and male scientists show nearly identical trajectories, rising from approximately 50$\%$ sustained independence in the 1970 cohort to about 80$\%$ by 1993. The gender parity in sustained independence mirrors the parity observed in achieving initial independence, suggesting that once women enter independent scholarly roles, they maintain them at rates equivalent to men. These patterns hold consistently across all parameter values (Fig.~\hyperlink{fig-S97.2}{S97}--\hyperlink{fig-S108.2}{S108}). The most pronounced difference appears between highly-cited scientists and the others (Figure 4f). Highly-cited scientists show earlier and more consistent sustained independence, reaching 98.33$\%$ by the 1980 cohort. In contrast, non-highly-cited scientists show a more gradual increase, reaching 72.69$\%$ by 1993. This suggests that highly-cited scientists not only achieve independence more quickly (Figure 4c) but also more reliably sustain it throughout their careers. However, the values reached by the 1990s indicate that sustained independence is frequent even among scientists who do not achieve exceptional citation impact. These patterns are consistent across all alternative sample definitions and independence thresholds (Figs.~\hyperlink{fig-S109.2}{S109}--\hyperlink{fig-S120.2}{S120}).

\begin{figure}
    \centering
    \includegraphics[width=0.98\linewidth]{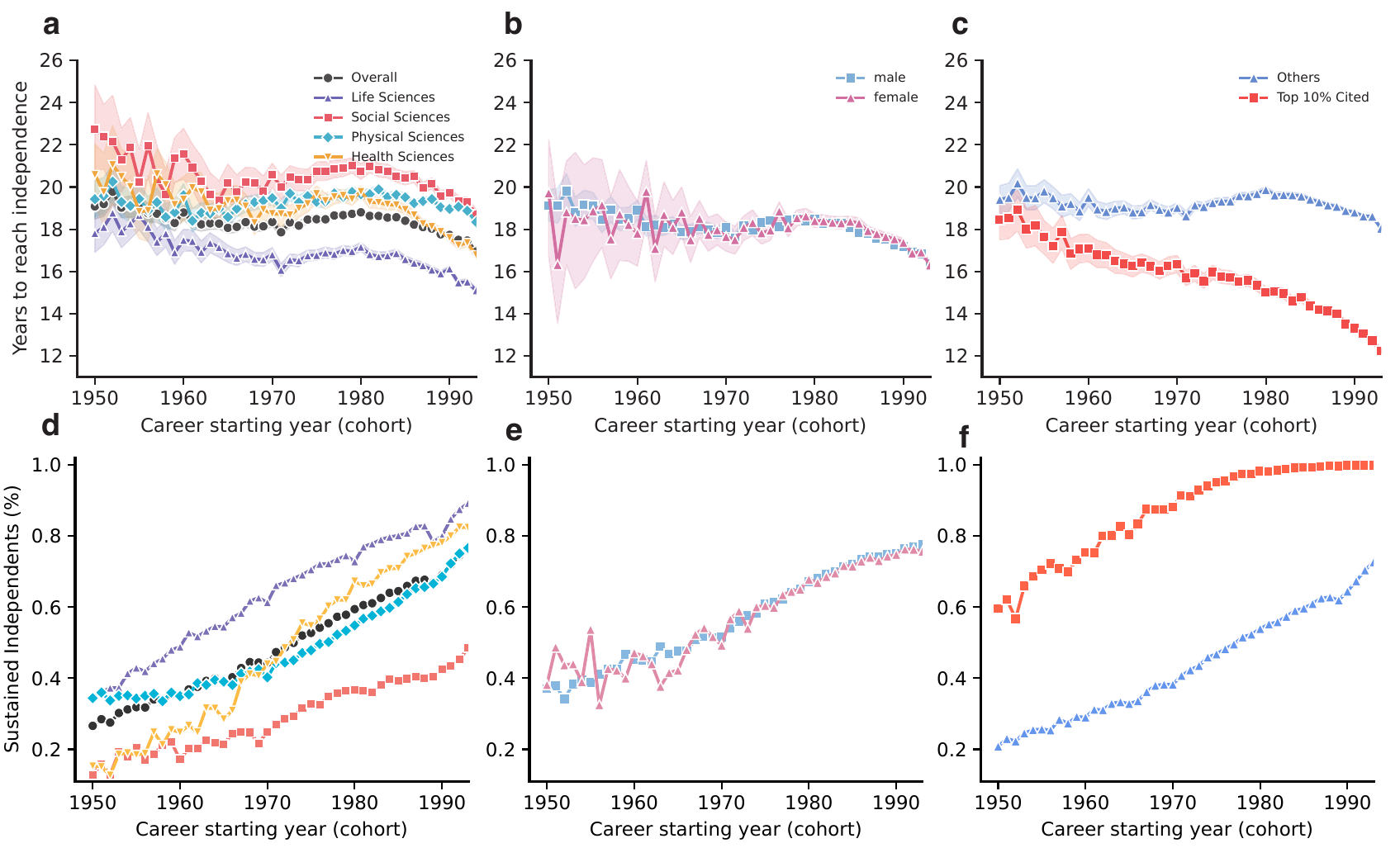}
    \caption{\textbf{Trends in time to reach independence and proportion of sustained independents across scientific groups.} Panels \textbf{a-c}: average time to reach independence (in active years) by career starting year (cohort), stratified by scientific domain (\textbf{a}), gender (\textbf{b}), and citation impact (\textbf{c}). Shaded areas represent 95$\%$ confidence intervals. Panels \textbf{d-f}: proportion of scientists achieving sustained independence by career starting year (cohort), stratified by scientific domain (\textbf{d}), gender (\textbf{e}), and citation impact (\textbf{f}). }
    \label{fig:Figure5}
\end{figure}
\begin{figure}
    \centering
    \includegraphics[width=0.98\linewidth]{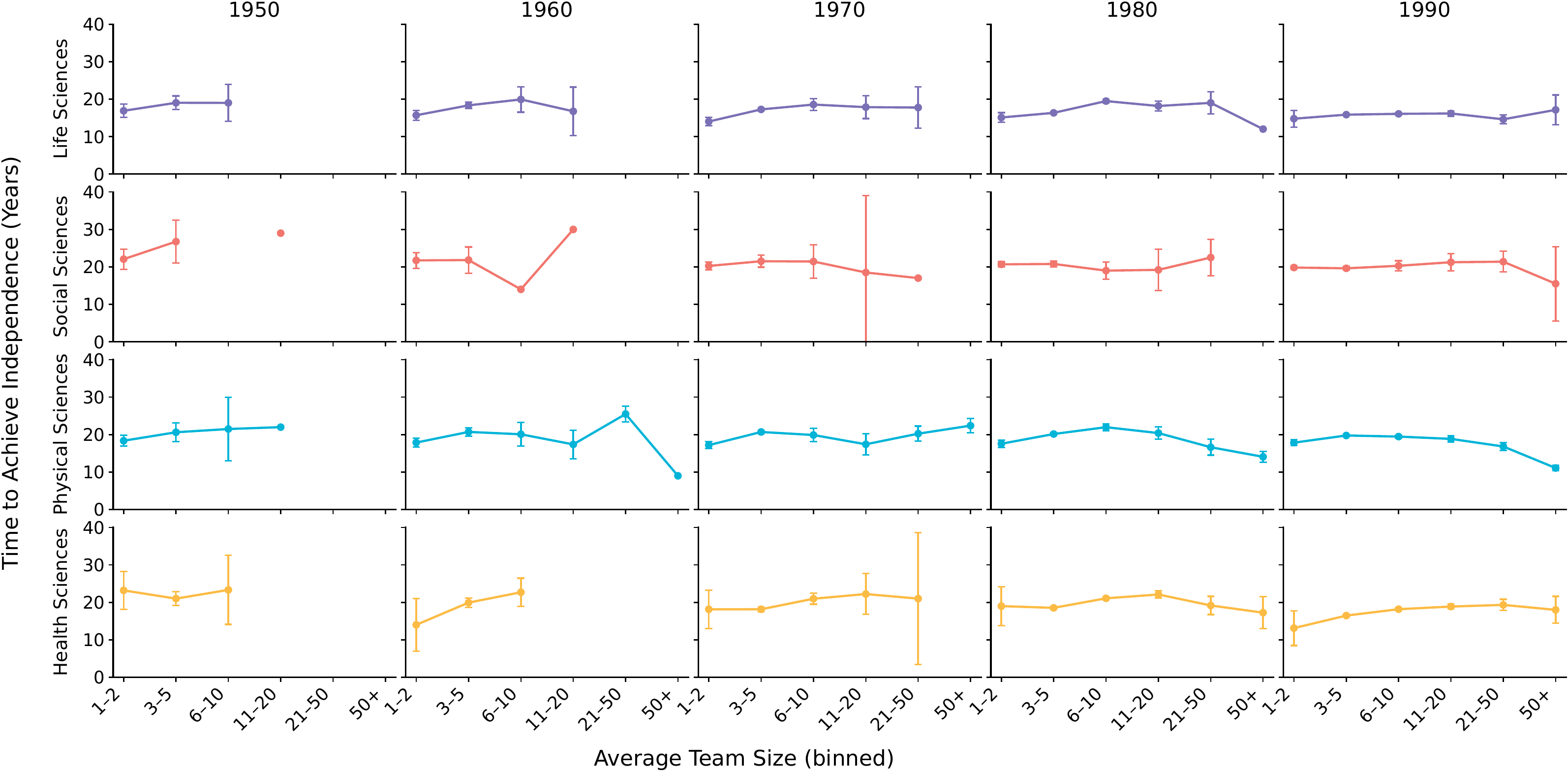}
    \caption{\textbf{Pre-independence team size and time to academic independence across career cohorts and domains.}}
    \label{fig:Figure4}
\end{figure}

\subsection{Predicting independence}

In this section we would like to assess whether it is possible to predict when scholars achieve sustained independence.
Alongside citations, the publication record captures changes in collaboration, affiliation, and research activity as careers develop. We use the information available at each cutoff as features for the prediction task.

We use the same sample selection criteria as in the preceding analyses and fit separate models for the 1950, 1960, 1970, 1980, and 1990 entry cohorts. In both tasks, we measure career age in publication-active years.

\begin{figure}[!htbp]
    \centering
    \includegraphics[width=0.98\linewidth]{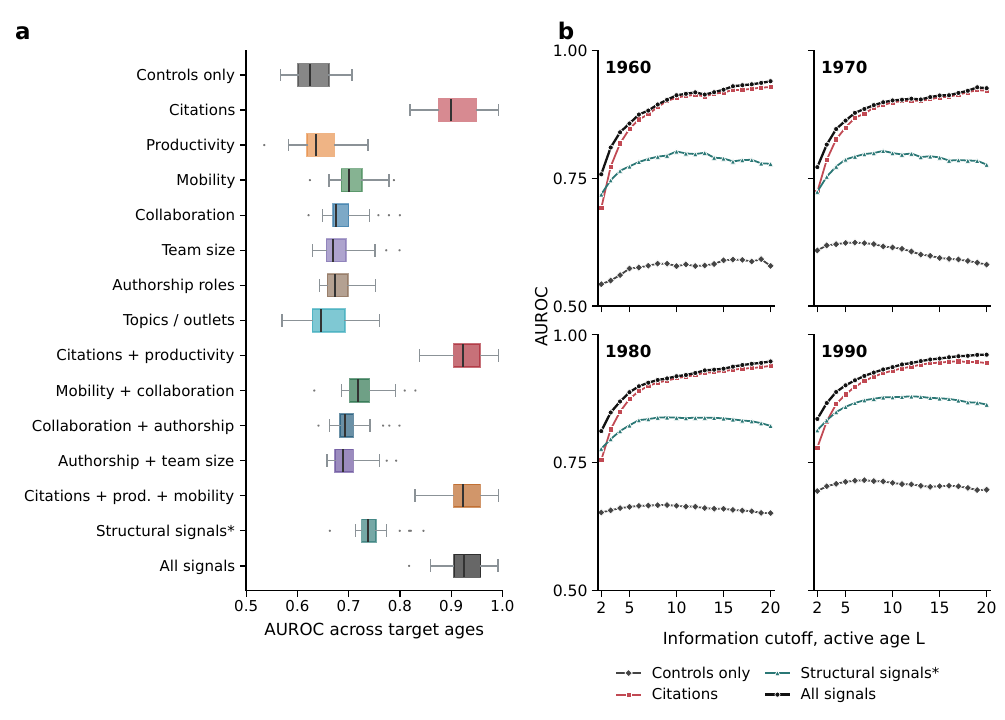}
    \caption{\textbf{Predicting sustained independence.}
    a) Here we consider scientists who reach sustained independence (1990 entry cohort). At each target age from 4 to 30, models use the preceding three active years to predict whether a first sustained transition begins in the target year. Each box summarizes the 27 age-specific AUROCs. The center line marks the median and the box spans the interquartile range. Whiskers extend to the most extreme values within 1.5 interquartile ranges of the box, and dots mark values beyond the whiskers.
    b) Here we ask whether scientists reach sustained independence (1960, 1970, 1980, and 1990 entry cohorts). Each point shows the AUROC for predicting whether a first sustained transition is observed after active year $L$ and by active year 30. Models use the first $L$ active years, with cutoffs from 2 to 20.
    Both panels use five-fold cross-validation by author. All signal models include first-year field and prior publication gaps as controls. An asterisk marks the combined structural signals, which cover mobility, collaboration, team size, authorship roles, and topics and outlets. }\label{fig:prediction}
\end{figure}

First, we focus on scholars who achieved sustained independence at some point in their career. We rely on the preceding three active years to predict whether a scientist's first sustained transition begins in the next active year. We date a transition to the year of the first confirmed rise if later observations show that it meets the persistence criterion used in Fig.~\ref{fig:Figure5}d--f. For the 1990 entry cohort, the median area under the receiver operating characteristic curve (AUROC) across 27 target ages is 0.93 with all signals and 0.62 with controls alone (Fig.~\ref{fig:prediction}a). Adding citations to the controls gives a median AUROC of 0.90. Adding mobility or the combined structural signals gives medians of 0.70 and 0.74, respectively.

For scientists who have yet to reach sustained independence, we use the first $L$ active years to predict whether they do so later in their observed career. We count transitions that begin after active year $L$ and by active age 30, using the follow-up available for each scientist. For example, a scientist whose career spans 30 calendar years has 28 active years if they publish nothing in two of those years. At a cutoff of five active years, we use active years 1--5 for prediction and years 6--28 for follow-up. We assign a negative label if no qualifying transition is observed during the available follow-up. Across the four cohorts shown in Fig.~\ref{fig:prediction}b, the all-signal model yields AUROCs of 0.86--0.90 with five active years of history and 0.93--0.96 with 20. Later cutoffs change both who is eligible and how far ahead the model predicts. In a separate comparison that holds the authors, outcomes, and validation folds fixed, the all-signal model also gives higher AUROC with five active years of history than with two (SI).

These patterns in predictive performance are robust across cohorts and predictor windows (Figs.~\hyperlink{fig-S121.2}{S121}--\hyperlink{fig-S132.2}{S132}). These results apply to the long careers selected for this study. Some of the predictive performance may reflect the use of citation and publication histories in the classifier that defines independence.

\section{Discussion}

Scientific independence is critical for academic success, so it is important to study the process that leads scientists to independence, when and how the transition occurs, and the features that make it more or less likely. In this paper we address these questions. Independence has become more and more achievable over time, but not everyone gets there. Over $20\%$ of scholars do not make it, when one considers all of science, with considerable disciplinary differences: becoming independent is far easier in the Life Sciences than in the Social Sciences. Over 90\% of those who succeed become independent 10 years or more after their first publication. Gender differences are visible in early cohorts, when female representation was small, but they are absent in later cohorts. As expected, highly cited scholars become independent earlier than the others. After independence is reached, it is likely that a scholar will keep taking leadership positions in future projects, at least in the most recent cohorts, with life scientists again leading their colleagues from other disciplines.

The prediction results suggest that differences associated with later sustained independence are detectable within the first few active years, before the transition (when it occurs).
 Citation histories provide particularly strong discrimination, but mobility, collaboration, and topics/outlets also improve on the controls when citations, productivity, team size, and authorship roles are excluded (see SI). These associations motivate hypotheses about how changing professional networks and research visibility precede leadership transitions; they do not establish causal mechanisms or the direction of individual effects. Bibliographic inputs also enter the brain-role classifier, so high AUROC may partly reflect overlap with the operational definition. Long-career selection and retrospective confirmation of persistence further limit generalization to young scientists who just started their career.

Our study and conclusions come with caveats. Defining independence is not straightforward and multiple proposals could be considered acceptable. We use a brain probability threshold of $50\%$ because it represents the plausible scenario in which scholars are more likely than not to be leaders in their articles. Also, we impose that the threshold be passed for two consecutive years, to mitigate the effect of lucky accidents. We manually verify that this criterion allows us to recover with good precision transitions to independence of dozens of visible scholars. We test different thresholds higher than $50\%$ and different numbers of consecutive years in which the threshold has to be exceeded. Results depend on such parameter choices but changes are minor and the high level take-home messages of our analysis hold. Overall, if a scholar passes the $50\%$ threshold, they are also likely to pass higher thresholds. For completeness, in the SI we show that if we choose a $10\%$ threshold for the average over all yearly papers, achieving independence becomes far easier.

Still, different independence criteria could be considered. For instance, one could impose that the brain probability should exceed $50\%$ in one paper only, instead of all papers (on average), as we do here. This would mean that it is enough to have some sort of leadership role in one paper to be deemed independent. Such criterion would make it far easier to clear the bar for scientists and might lead to earlier onsets. Our framework gives us the flexibility of testing different believable criteria, more or less stringent, and the advantage to run new scenarios in a reasonably short time for hundreds of thousands of scholars.

The code used for the analyses of this work can be found here: \href{https://github.com/filipinascimento/author-independence-reproduction}{github.com/filipinascimento/author-independence-reproduction}.

\section{Methods}
\subsection{Data source and sample construction}
We extract publication data from OpenAlex~\cite{priem2022openalex}, focusing on scientists whose careers began between 1950 and 1993 and who had accumulated at least 30 publications over a minimum career span of 30 years by 2023. This yields an initial sample of 1,048,272 authors. To ensure data quality and consistency in the identity of authors, we exclude authors with prolonged publication gaps, defined as a maximum gap year of 4 or more consecutive years without publications, yielding a final sample of 569,468 authors. To validate our gap year threshold, we compute Jaccard similarity indices between our sample and alternative samples using maximum gap years of $\leq$2 and $\leq$6 years. The high consistency observed across these thresholds (Table~\hyperlink{tab-S1.1}{S1}) supports the robustness of our filtering criterion. Additionally, we manually verify 500 randomly selected authors with gap years $\leq$4 by examining the consistency of research topics before and after publication gaps. All 500 cases show consistent topic patterns, confirming the continuity of author profiles across publication gaps. As a robustness check, we construct an alternative sample restricted to scientists with careers beginning in 1950-1983, having at least 40 years of career length by 2023, and publishing at least 40 papers. This more stringent criterion allows us to assess the sensitivity of our findings to sample selection.

\subsection{Author classification}
We assign each author to one of four broad domains based on the majority domain of their publications. Specifically, we first map each paper's topics to domain categories using OpenAlex's topic classification system. For each author, we calculate the proportion of papers in each domain and assign the author to the domain containing the plurality of their publications. Name-based gender inference is less reliable for names of Asian origin~\cite{santamaria2018comparison}. Following prior work~\cite{Huang2020}, we restrict gender inference based on the country of primary affiliation. %
 We exclude authors whose primary affiliations were in China (mainland, Hong Kong, Macau, and Taiwan), Malaysia, Japan, Singapore, the Democratic People`s Republic of Korea, the Republic of Korea. For the remaining authors, we apply the gender-guesser Python package to infer gender from first names, resulting in 264,775 male (46.5$\%$) and 75,619 female (13.3 $\%$) scientists in our analysis sample. The gender of the remaining 40.2$\%$ of authors could not be determined. In addition, we compare the annual proportions of male and female scientists in our sample with those reported in previous gender-related studies and find broadly consistent patterns over time \cite{Huang2020}. To identify highly-cited scientists while controlling for cohort and field effects, we stratify authors by domain and career start year into 44 cohorts, from 1950 to 1993. Within each domain-cohort combination, we classify the top 10$\%$ of authors by total career citations as highly-cited scientists. This within-cohort, within-domain approach ensures fair comparisons across time periods and disciplines.

\subsection{Measuring academic independence}
Building on the methodology developed by Xu et al. (2022)~\cite{Xu2022}, we quantify each author`s intellectual leadership role in their collaborative publications using a ``brain probability'' metric. Xu et al. (2022) analyzed contribution statements from Nature, PNAS, Science, and PLOS One to distinguish between ``brain'' roles (involving conceptualization, design, supervision, and manuscript writing) and ``muscle'' roles (involving data collection, analysis), training a machine learning classifier using 11 author-level features to predict the probability that an author played a brain role in a given paper. We extract these same 11 features for each author-paper pair in our dataset: (1) author's cumulative publication count prior to the focal paper, (2) relative ranking of feature (1) within the author team, (3) author's cumulative citation count prior to the focal paper, (4) relative ranking of feature (3) within the author team, (5) author's career age prior to the focal paper, (6) relative ranking of feature (5) within the author team, (7) number of unique references shared between the author's prior publications and the focal paper, (8) relative ranking of feature (7) within the author team, (9) number of total references shared between the author's prior publications and the focal paper, (10) relative ranking of feature (9) within the author team, and (11) author's position in the byline (normalized by team size) \cite{Xu2022}. For features involving ``prior publications'',  we consider  papers published before the focal paper's publication date, and the relative rankings are computed within each paper's author team. Applying Xu et al.'s trained model, we generate brain probability scores for each author on each of their publications. For each author in each active publication year, we compute the mean brain probability across all papers published by the author during that year.
This yields a time series of annual brain probabilities that smooths year-to-year variation while preserving the temporal evolution of each scientist's collaborative role.

We operationalize ``academic independence'' as the point when a scientist consistently assumes intellectual leadership in collaborative work, specifically defined as achieving a mean annual brain probability $\geq$0.50 for two consecutive active years. The threshold of 0.50 represents strong evidence of consistent leadership roles, while the two-year requirement ensures this is not a transient phenomenon (we test alternative thresholds of 0.10, 0.85, 0.90 and 0.95 in our robustness tests).

We employ two complementary approaches to measure academic independence across careers. First, to assess the overall prevalence of achieving independence (Fig. 2), we examine whether each author ever achieved the independence criterion at any point during their entire observed career, which extends up to 2023 for all authors in our sample. This measure captures the lifetime probability of achieving academic independence regardless of career length. Second, to analyze the timing and sustainability of independence (Figs. 3-4), we restrict our focus to the first 30 career years to ensure comparability across cohorts with varying career lengths.

For temporal analyses, we distinguish between two measures of career time: (1) active years, only counting the years when an author published at least one paper thereby excluding gaps in publication, and (2) calendar years, which counts all years from the first publication regardless of publication activity. Our main analyses (Figures. 3-4) use active career years to focus on the actual time scientists spend engaged in research, but we provide corresponding analyses using calendar years in the SI to assess the robustness of this temporal definition. For the active career year approach, we record: (1) whether independence was achieved within the first 30 active career years (a binary indicator), (2) time to independence (number of active years from career start to the first year meeting the criterion), and (3) sustained independence status (described below). Authors who never met the independence criterion within their first 30 active career years are classified as ``never independent" for the temporal analyses in Fig. 2, though they may have achieved independence later in their careers or when measured in calendar years.

\subsection{Defining sustained independence}
To distinguish between transient and lasting independence, we introduce the concept of ``sustained independence.'' An author is classified as sustained independent if they maintain academic independence (i.e., mean annual brain probability $\geq$0.50) for at least half of their remaining active years after first reaching independence. Formally, let $t_i$ denote the active year when author $i$ first achieves independence, and let $T_i$ denote the total observed active career length for author $i$. Define $S_i$ as the number of active years after $t_i$ in which author $i$ maintains brain probability $\geq$0.50. Author $i$ achieves sustained independence if

\begin{equation}
    \frac{S_i}{(T_i-t_i\ )}\geq 0.5.
\end{equation}

Where $T_i-t_i$ represents the number of active years remaining after reaching independence. Note that in this calculation, only active years (years with at least one publication) are counted in both the numerator and the denominator. This metric captures whether independence represents a stable career transition rather than a temporary phase.

\subsection{Identifying the paths to reach independence}
To systematically identify and compare distinct pathways to academic independence, we model each scientist's career as a trajectory in the space of annual average brain probabilities and apply unsupervised clustering techniques. This approach allows us to uncover recurring patterns in the evolution of intellectual leadership without imposing \emph{a priori} assumptions about when or how independence should emerge.

We employ $k$-means clustering~\cite{liao2005clustering} on the 30-dimensional time series of annual average brain probabilities, using Euclidean distance to capture differences in both the magnitude and temporal progression of independence. Although more complex time-series distances exist, Euclidean distance provides a transparent and interpretable measure that performs well when trajectories are aligned in time and of equal length, as is the case here. This approach has been widely used to classify developmental, career, and behavioral trajectories in longitudinal data. The optimal number of clusters is determined using the elbow method. The resulting model with six clusters captures the principal modes of variation in the trajectories while avoiding over-fragmentation. These clusters are not driven by noise or short-term fluctuations: within-cluster trajectories exhibit high coherence, and centroid curves provide a clear and interpretable summary of each pathway (as observed in Fig.~\ref{fig:Figure1}).

Our clustering analysis reveals two qualitatively distinct regimes. The first consists of trajectories that never achieve sustained academic independence or do so only transiently (Clusters~1 and~2). The second consists of trajectories that converge to stable independence, differing primarily in the speed of this transition (Clusters~3–6).  By identifying these canonical pathways, this analysis complements threshold-based measures of independence and provides a richer account of career dynamics. Rather than asking whether or when a scientist becomes independent, this framework highlights \emph{how} independence emerges, persists, or decreases over time, offering a more informative view of academic career development.

\subsection[Prediction models and evaluation]{Prediction models and evaluation}
\label{sec:prediction-methods}
To assess whether the publication record provides early signals of sustained independence, we use the history available at a given career age to predict the first transition to sustained independence. We estimate the probability that the transition begins in the next active year and, in a separate analysis, the probability that it begins at any point in the observed career after that age.

Both of the considered prediction analyses use the five entry years shown in Fig.~\ref{fig:Figure3} (1950, 1960, 1970, 1980, and 1990). %
In total there are 52,940 eligible scientists whose first publication falls in one of those five years (Table~\hyperlink{tab-S3.2}{S3}). We include a scientist in a model if we have the publication history needed for the prediction (SI) and enough observations afterward to determine the outcome.

For both predictions, we assess persistence from the first confirmed rise using the remaining observed active years, as defined in Eq.~(1). If the rise is sustained, we date the transition to the active year in which it began.

In the first prediction task, for each target active year, we use the preceding three active years to predict whether the first sustained transition begins in that year. We also test windows of one, five, and all preceding active years (SI). We exclude scientists who reached sustained independence before the target age. For everyone else, we require observations through the next active year so we can check whether a rise in the target year meets the two-year independence criterion. Scientists with a later transition or no observed transition are negative cases for that target. For example, a scientist whose first sustained transition begins at age 8 is a negative case in the model for age 7, which uses their publication history from ages 4--6. The same scientist is a positive case in the model for age 8, which uses their publication history from ages 5--7. In the SI, we repeat the timing analysis using only scientists who reach sustained independence by active age 30.

In the second prediction task, we use the first $L$ active years to predict whether scientists reach sustained independence later in their observed careers. At each cutoff, we include scientists who have yet to reach sustained independence and publish in at least one later year. We assign a positive label if the first sustained transition begins after $L$ and by active age 30. We assign a negative label when no qualifying transition begins in the observed active years in that interval. The scientist in the previous example, whose first sustained transition begins at age 8, is a positive case at a cutoff of five active years. At a cutoff of eight active years, that scientist is ineligible because the transition has already begun.

Table~\ref{tab:prediction-features} defines the two controls and 14 annual signals. The signals describe citation and publication activity, affiliations, collaboration, team size, authorship roles, research topics, and publication venues. All models include first-year scientific domain and prior publication gaps. We assign the domain from the primary topics of first-year papers. The gap control counts all years without publications through the cutoff, even for models with a shorter predictor window. We compare models with the controls alone, with selected groups of signals, and with all 14 signals. Brain probabilities define the outcomes.

\begin{table}[!htbp]
\centering
\caption{\textbf{Controls and prediction signals.} The last column shows how we combine annual values across the predictor window.}
\label{tab:prediction-features}
\small
\setlength{\tabcolsep}{4pt}
\renewcommand{\arraystretch}{1.15}
\begin{tabularx}{\linewidth}{@{}>{\raggedright\arraybackslash}p{2.10cm}>{\raggedright\arraybackslash}p{3.50cm}>{\raggedright\arraybackslash}X>{\raggedright\arraybackslash}p{1.55cm}@{}}
\toprule
Group & Feature & Definition & Summary \\
\midrule
\multirow[t]{2}{=}{Controls} & First-year scientific domain & Most frequent broad domain among first-year papers. & \\
& Prior publication gaps & Number of calendar years without publications from career entry through the cutoff. & \\
\addlinespace[0.9em]
Citations & Non-self citing works & Number of distinct works that cite papers by the scientist and do not list the scientist as an author. & Sum \\
\addlinespace[0.3em]
Productivity & Papers & Number of distinct works attributed to the scientist. & Sum \\
\addlinespace[0.3em]
\multirow[t]{3}{=}{Mobility} & New institutions & Number of institutions first recorded as affiliations of the scientist. & Sum \\
& Change in listed institutions & Equals 1 when affiliation records are available for both the current and previous active years and the listed institutions differ. Otherwise, it equals 0. & Sum \\
& New-institution share & New institutions divided by all distinct institutions recorded for the scientist that year. & Mean \\
\addlinespace[0.3em]
\multirow[t]{3}{=}{Collaboration} & New coauthors & Number of coauthors first recorded in the active year. & Sum \\
& Distinct coauthors & Number of distinct other authors on that year's papers. & Mean \\
& New-coauthor share & New coauthors divided by all distinct coauthors observed that year. & Mean \\
\addlinespace[0.3em]
Team size & Mean team size & Mean number of distinct observed authors per work, including the focal author. & Mean \\
\addlinespace[0.3em]
\multirow[t]{3}{=}{Authorship} & First-author share & Share of papers listing the scientist as first author among those with a recorded author position. & Mean \\
& Last-author share & Share of papers listing the scientist as last author among those with a recorded author position. & Mean \\
& Corresponding-author share & Share of papers listing the scientist as corresponding author among those with a recorded corresponding-author flag. & Mean \\
\addlinespace[0.3em]
\multirow[t]{2}{=}{Topics and venues} & Distinct topics & Number of distinct OpenAlex primary topics among papers published that year. & Mean \\
& Distinct publication venues & Number of different publication venues (e.g., journals) represented among papers published that year. & Mean \\
\bottomrule
\end{tabularx}
\end{table}

We reconstruct citation histories from reference links and the publication year of each citing work. We count each citing work once per scientist and discard citation links dated before the cited paper. Citations received during a gap count toward the next active year if it falls within the predictor window.

An institution or coauthor is new in the first active year in which it appears in the publication record. For example, if a scientist lists one university in one active year and adds a second in the next, we record a change in the second year. We sum these annual indicators over the predictor window. A share is missing if its denominator is zero.

We sum or average the annual signals over the predictor window as shown in Table~\ref{tab:prediction-features}. Means use the available values. Except in the one-year specification, we also include the value in the last year and the change from the first to the last year, divided by the number of active-year steps between them. For example, annual paper counts of 2, 3, and 6 give a total of 11, a last value of 6, and a change of 2 papers per active year, since the count increases by four over two steps. When the window contains only one active year, the change is zero if the value is observed. We transform count and team-size levels by taking the logarithm of one plus the value. We keep shares, publication gaps, the affiliation-change indicator and its sum, and changes over the window on their original scales.

We fit separate L2-regularized logistic regressions for each cohort and target age or cutoff, with a fixed inverse regularization strength ($C=0.1$). We use five-fold cross-validation, assigning each scientist to a fixed fold using a hash of the OpenAlex author identifier. Within a cohort and target age or cutoff, model comparisons use the same scientists and folds. Within each training fold, we estimate medians for imputation, means and standard deviations for scaling, and one-hot encodings for scientific domain. We compute AUROC from the pooled held-out predictions. Each comparison requires at least ten cases of each class overall and at least five of each in every training fold. We check that the predictor histories end before the target period and verify outcomes against the individual career records. The SI compares cutoffs using the same sample, outcomes, and folds and reports analyses that omit one signal group at a time.

\FloatBarrier

\section*{Acknowledgments}

S. F. acknowledges the support of the grant NNF24SA0092140 from the Novo Nordisk Foundation.
D. R. A. acknowledges financial support from the São Paulo Research Foundation (FAPESP grant nos. 2020/14817-2, 2020/06271-0, 2022/13890-3 and 2025/00944-6), CAPES (Finance Code 001) and the National Council for Scientific and Technological Development (CNPq-Brazil, grant no. 304189/2025-1).
We thank James Evans and Fengli Xu for sharing their code to compute the brain probabilities.
This work utilized Indiana University Jetstream2 CPU through allocation CIS230183 from the Advanced Cyber-infrastructure Coordination Ecosystem: Services \& Support (ACCESS) program, which is supported by National Science Foundation grants \#2138259, \#2138286, \#2138307, \#2137603, and \#2138296.

\clearpage
\bibliographystyle{naturemag}
\bibliography{pnas_pnas117_4431}

\begin{thebibliography}{10}
\expandafter\ifx\csname url\endcsname\relax
  \def\url#1{\texttt{#1}}\fi
\expandafter\ifx\csname urlprefix\endcsname\relax\def\urlprefix{URL }\fi
\providecommand{\bibinfo}[2]{#2}
\providecommand{\eprint}[2][]{\url{#2}}

\bibitem{van2019measuring}
\bibinfo{author}{Van~den Besselaar, P.} \& \bibinfo{author}{Sandstr{\"o}m, U.}
\newblock \bibinfo{title}{Measuring researcher independence using bibliometric
  data: A proposal for a new performance indicator}.
\newblock \emph{\bibinfo{journal}{PloS one}} \textbf{\bibinfo{volume}{14}},
  \bibinfo{pages}{e0202712} (\bibinfo{year}{2019}).

\bibitem{ma2020mentorship}
\bibinfo{author}{Ma, Y.}, \bibinfo{author}{Mukherjee, S.} \&
  \bibinfo{author}{Uzzi, B.}
\newblock \bibinfo{title}{Mentorship and prot{\'e}g{\'e} success in stem
  fields}.
\newblock \emph{\bibinfo{journal}{Proceedings of the National Academy of
  Sciences}} \textbf{\bibinfo{volume}{117}}, \bibinfo{pages}{14077--14083}
  (\bibinfo{year}{2020}).

\bibitem{sun2024academic}
\bibinfo{author}{Sun, Y.}, \bibinfo{author}{Caccioli, F.}, \bibinfo{author}{Li,
  X.} \& \bibinfo{author}{Livan, G.}
\newblock \bibinfo{title}{The academic great gatsby curve}.
\newblock \emph{\bibinfo{journal}{Journal of the Royal Society Interface}}
  \textbf{\bibinfo{volume}{21}}, \bibinfo{pages}{20240173}
  (\bibinfo{year}{2024}).

\bibitem{patsali2024research}
\bibinfo{author}{Patsali, S.}, \bibinfo{author}{Pezzoni, M.} \&
  \bibinfo{author}{Visentin, F.}
\newblock \bibinfo{title}{Research independence: drivers and impact on phd
  students’ careers}.
\newblock \emph{\bibinfo{journal}{Studies in Higher Education}}
  \textbf{\bibinfo{volume}{49}}, \bibinfo{pages}{2560--2583}
  (\bibinfo{year}{2024}).

\bibitem{xing2024exaptationacademicmenteescareer}
\bibinfo{author}{Xing, Y.} \emph{et~al.}
\newblock \bibinfo{title}{Exaptation: Academic mentees' career pathway to be
  independent and impactful} (\bibinfo{year}{2024}).
\newblock \urlprefix\url{https://arxiv.org/abs/2408.16992}.
\newblock \eprint{2408.16992}.

\bibitem{mcalpine2016becoming}
\bibinfo{author}{McAlpine, L.}
\newblock \bibinfo{title}{Becoming a pi: From ‘doing’to
  ‘managing’research}.
\newblock \emph{\bibinfo{journal}{Teaching in Higher Education}}
  \textbf{\bibinfo{volume}{21}}, \bibinfo{pages}{49--63}
  (\bibinfo{year}{2016}).

\bibitem{moller2022researcher}
\bibinfo{author}{M{\"o}ller, T.}, \bibinfo{author}{Mom, C.} \&
  \bibinfo{author}{Van~den Besselaar, P.}
\newblock \bibinfo{title}{What is researcher independence and how can it be
  measured}.
\newblock In \emph{\bibinfo{booktitle}{Proceedings 26th international
  conference on science and technology indicators, STI}}, vol.
  \bibinfo{volume}{2022} (\bibinfo{year}{2022}).

\bibitem{laudel2008apprentice}
\bibinfo{author}{Laudel, G.} \& \bibinfo{author}{Gl{\"a}ser, J.}
\newblock \bibinfo{title}{From apprentice to colleague: The metamorphosis of
  early career researchers}.
\newblock \emph{\bibinfo{journal}{Higher Education}}
  \textbf{\bibinfo{volume}{55}}, \bibinfo{pages}{387--406}
  (\bibinfo{year}{2008}).

\bibitem{robinson2020task}
\bibinfo{author}{Robinson-Garcia, N.}, \bibinfo{author}{Costas, R.},
  \bibinfo{author}{Sugimoto, C.~R.}, \bibinfo{author}{Larivi{\`e}re, V.} \&
  \bibinfo{author}{Nane, G.~F.}
\newblock \bibinfo{title}{Task specialization across research careers}.
\newblock \emph{\bibinfo{journal}{eLife}} \textbf{\bibinfo{volume}{9}},
  \bibinfo{pages}{e60586} (\bibinfo{year}{2020}).

\bibitem{Xu2022}
\bibinfo{author}{Xu, F.}, \bibinfo{author}{Wu, L.} \& \bibinfo{author}{Evans,
  J.}
\newblock \bibinfo{title}{Flat teams drive scientific innovation}.
\newblock \emph{\bibinfo{journal}{Proceedings of the National Academy of
  Sciences}} \textbf{\bibinfo{volume}{119}}, \bibinfo{pages}{e2200927119}
  (\bibinfo{year}{2022}).
\newblock \urlprefix\url{https://www.pnas.org/doi/abs/10.1073/pnas.2200927119}.
\newblock \eprint{https://www.pnas.org/doi/pdf/10.1073/pnas.2200927119}.

\bibitem{jain1988algorithms}
\bibinfo{author}{Jain, A.~K.} \& \bibinfo{author}{Dubes, R.~C.}
\newblock \emph{\bibinfo{title}{Algorithms for clustering data}}
  (\bibinfo{publisher}{Prentice-Hall, Inc.}, \bibinfo{year}{1988}).

\bibitem{priem2022openalex}
\bibinfo{author}{Priem, J.}, \bibinfo{author}{Piwowar, H.} \&
  \bibinfo{author}{Orr, R.}
\newblock \bibinfo{title}{{OpenAlex}: A fully-open index of scholarly works,
  authors, venues, institutions, and concepts} (\bibinfo{year}{2022}).
\newblock \urlprefix\url{https://arxiv.org/abs/2205.01833}.
\newblock \eprint{2205.01833}.

\bibitem{santamaria2018comparison}
\bibinfo{author}{Santamar{\'i}a, L.} \& \bibinfo{author}{Mihaljevi{\'c}, H.}
\newblock \bibinfo{title}{Comparison and benchmark of name-to-gender inference
  services}.
\newblock \emph{\bibinfo{journal}{PeerJ Computer Science}}
  \textbf{\bibinfo{volume}{4}}, \bibinfo{pages}{e156} (\bibinfo{year}{2018}).

\bibitem{Huang2020}
\bibinfo{author}{Huang, J.}, \bibinfo{author}{Gates, A.~J.},
  \bibinfo{author}{Sinatra, R.} \& \bibinfo{author}{Barab{\'a}si, A.-L.}
\newblock \bibinfo{title}{Historical comparison of gender inequality in
  scientific careers across countries and disciplines}.
\newblock \emph{\bibinfo{journal}{Proceedings of the National Academy of
  Sciences}} \textbf{\bibinfo{volume}{117}}, \bibinfo{pages}{4609--4616}
  (\bibinfo{year}{2020}).
\newblock \urlprefix\url{https://www.pnas.org/doi/abs/10.1073/pnas.1914221117}.
\newblock \eprint{https://www.pnas.org/doi/pdf/10.1073/pnas.1914221117}.

\bibitem{liao2005clustering}
\bibinfo{author}{Liao, T.~W.}
\newblock \bibinfo{title}{Clustering of time series data—a survey}.
\newblock \emph{\bibinfo{journal}{Pattern recognition}}
  \textbf{\bibinfo{volume}{38}}, \bibinfo{pages}{1857--1874}
  (\bibinfo{year}{2005}).

\end{thebibliography}

\clearpage
\appendix
\newgeometry{left=1.4cm,right=1.4cm,top=1.5cm,bottom=1.9cm,footskip=1cm}
\setlength{\parindent}{0pt}
\setlength{\parskip}{4pt}
\captionsetup{font=small,justification=justified,singlelinecheck=false,skip=4pt}
\hypertarget{appendix-start}{}\section*{Appendix. Supplementary Information}
\addcontentsline{toc}{section}{Appendix. Supplementary Information}

\hyperlink{fig-S1.2}{Figures S1--S12}\quad Independence by field\par
\hyperlink{fig-S13.2}{Figures S13--S24}\quad Independence by gender\par
\hyperlink{fig-S25.2}{Figures S25--S36}\quad Independence by citation impact\par
\hyperlink{fig-S37.2}{Figures S37--S48}\quad Distribution of time to independence\par
\hyperlink{fig-S49.2}{Figures S49--S60}\quad Time to independence by field\par
\hyperlink{fig-S61.2}{Figures S61--S72}\quad Time to independence by gender\par
\hyperlink{fig-S73.2}{Figures S73--S84}\quad Time to independence by citation impact\par
\hyperlink{fig-S85.2}{Figures S85--S96}\quad Sustained independence by field\par
\hyperlink{fig-S97.2}{Figures S97--S108}\quad Sustained independence by gender\par
\hyperlink{fig-S109.2}{Figures S109--S120}\quad Sustained independence by citation impact\par

\medskip
\hyperlink{tab-S1.1}{Table S1}\quad Sample overlap across publication-gap thresholds\par
\hyperlink{tab-S2.1}{Table S2}\quad Independence by cohort and gender\par
\hyperlink{pred-analysis.1}{Tables S3--S8}\quad Prediction cohorts, validation, and sensitivity analyses\par
\hyperlink{fig-S121.2}{Figures S121--S133}\quad Prediction results\par
\clearpage
\pdfbookmark[1]{Robustness figures S1 to S120}{robustness-figures}

\suppfigure{\includegraphics[width=\linewidth,height=0.81\textheight,keepaspectratio]{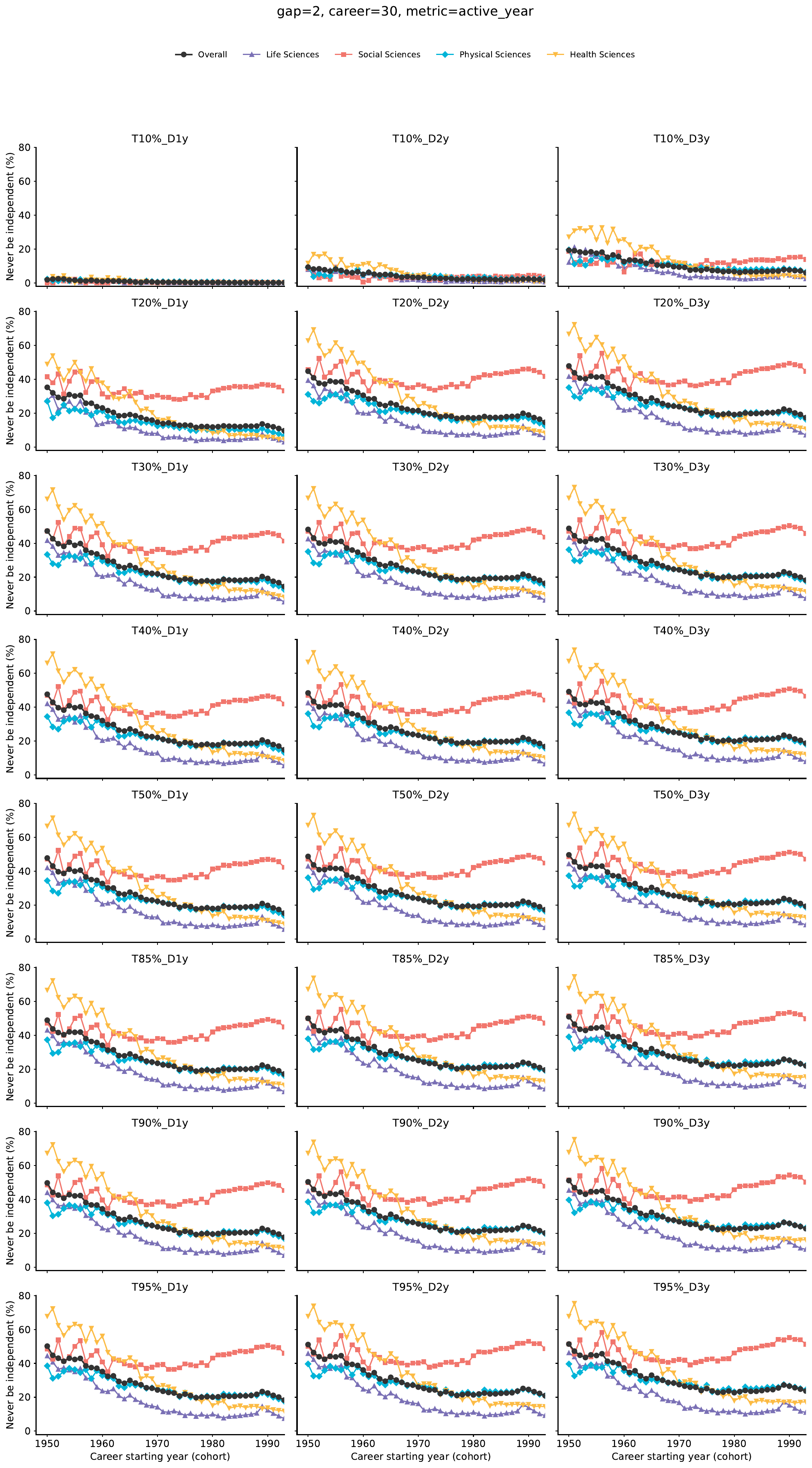}}
{S1}
{\textbf{Robustness of the disciplinary patterns in academic independence in Fig.~2a to a two-year career-gap threshold.}
Replication of the analysis in Fig.~2a using a two-year career-gap threshold and a 30-year career window, with career time measured in active years. All other definitions and analytical procedures are identical to those used in the main analysis.}

\suppfigure{\includegraphics[width=\linewidth,height=0.81\textheight,keepaspectratio]{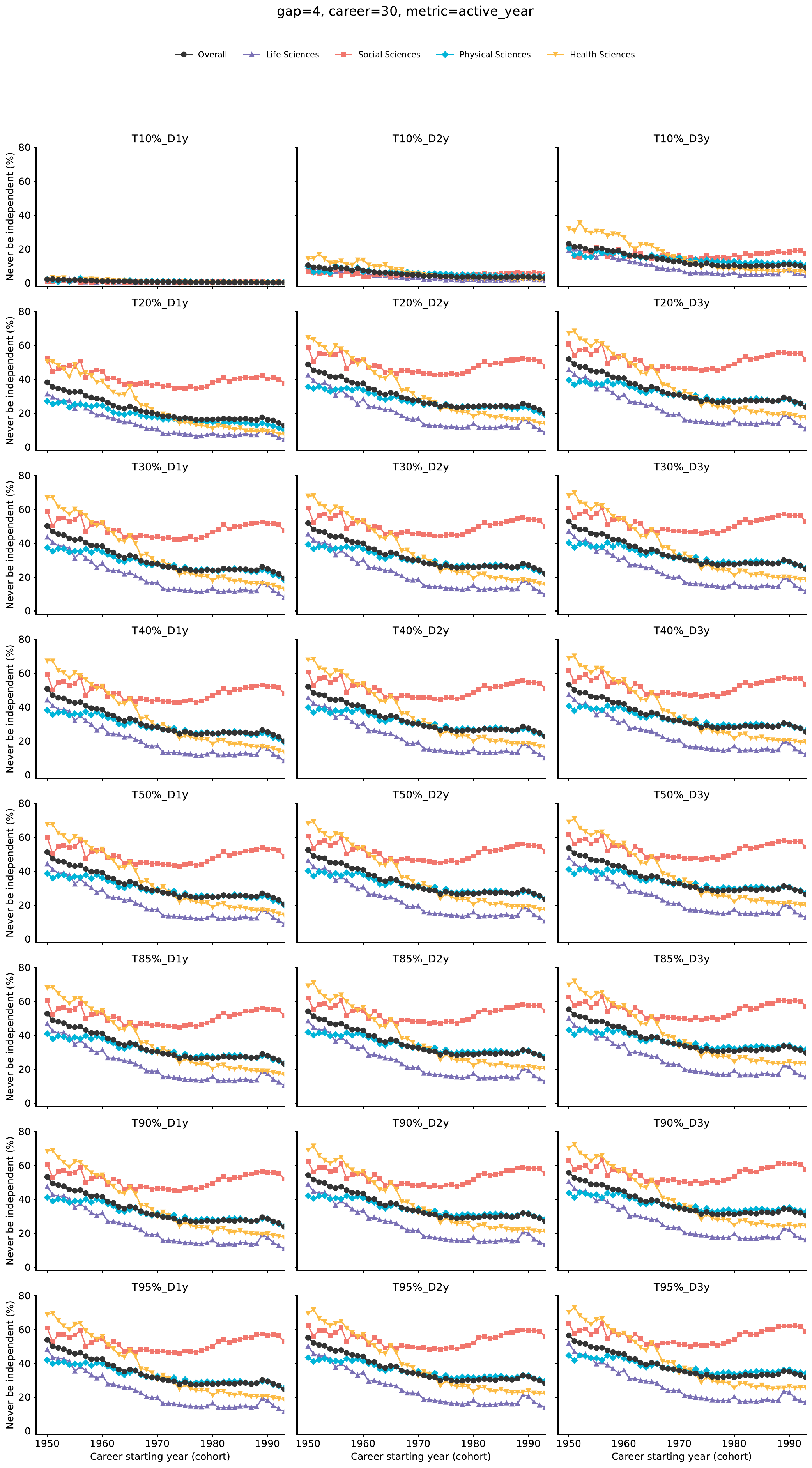}}
{S2}
{\textbf{Robustness of the disciplinary patterns in academic independence in Fig.~2a to a four-year career-gap threshold.}
Replication of the analysis in Fig.~2a using a four-year career-gap threshold and a 30-year career window, with career time measured in active years. All other definitions and analytical procedures are identical to those used in the main analysis.}

\suppfigure{\includegraphics[width=\linewidth,height=0.81\textheight,keepaspectratio]{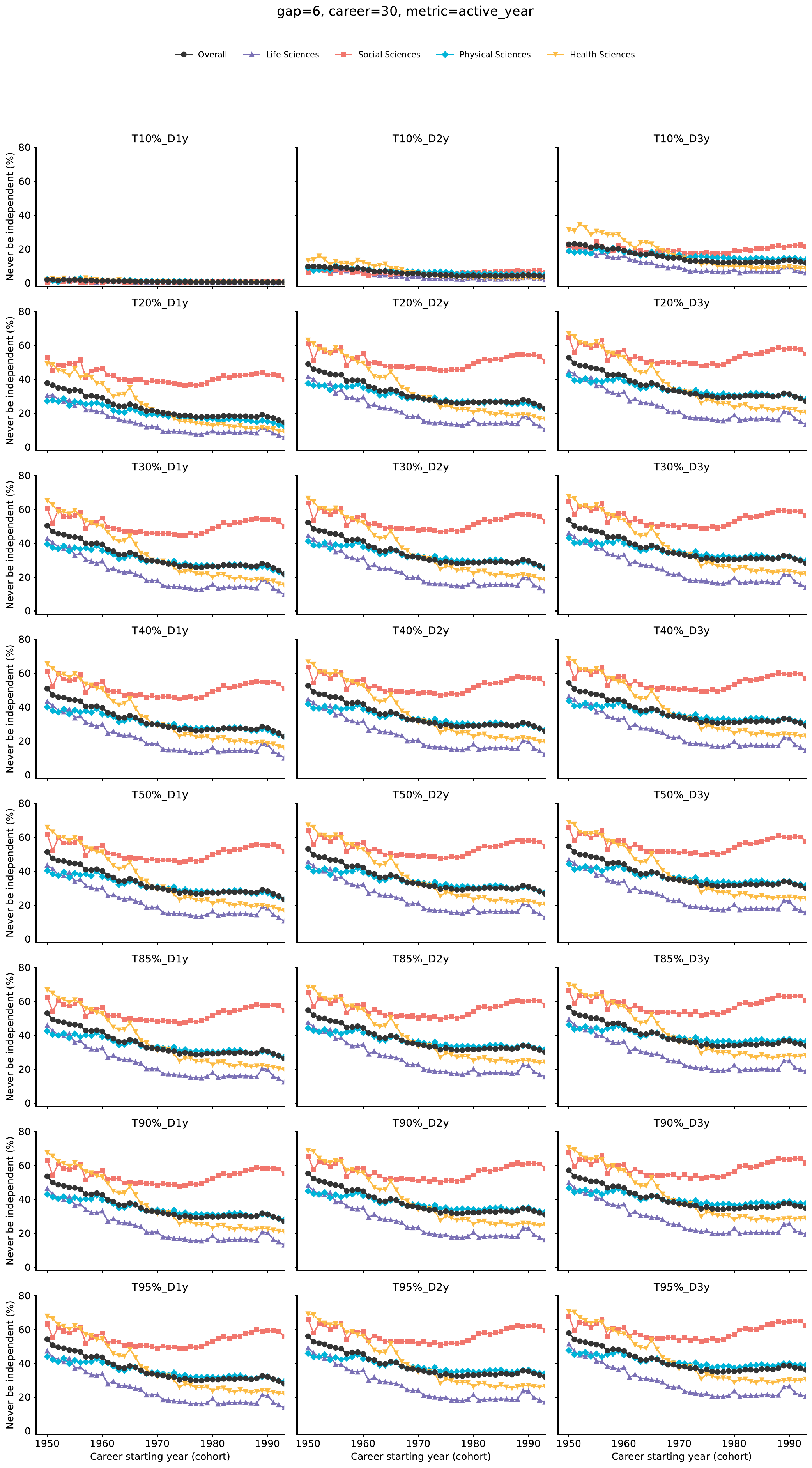}}
{S3}
{\textbf{Robustness of the disciplinary patterns in academic independence in Fig.~2a to a six-year career-gap threshold.}
Replication of the analysis in Fig.~2a using a six-year career-gap threshold and a 30-year career window, with career time measured in active years. All other definitions and analytical procedures are identical to those used in the main analysis.}

\suppfigure{\includegraphics[width=\linewidth,height=0.81\textheight,keepaspectratio]{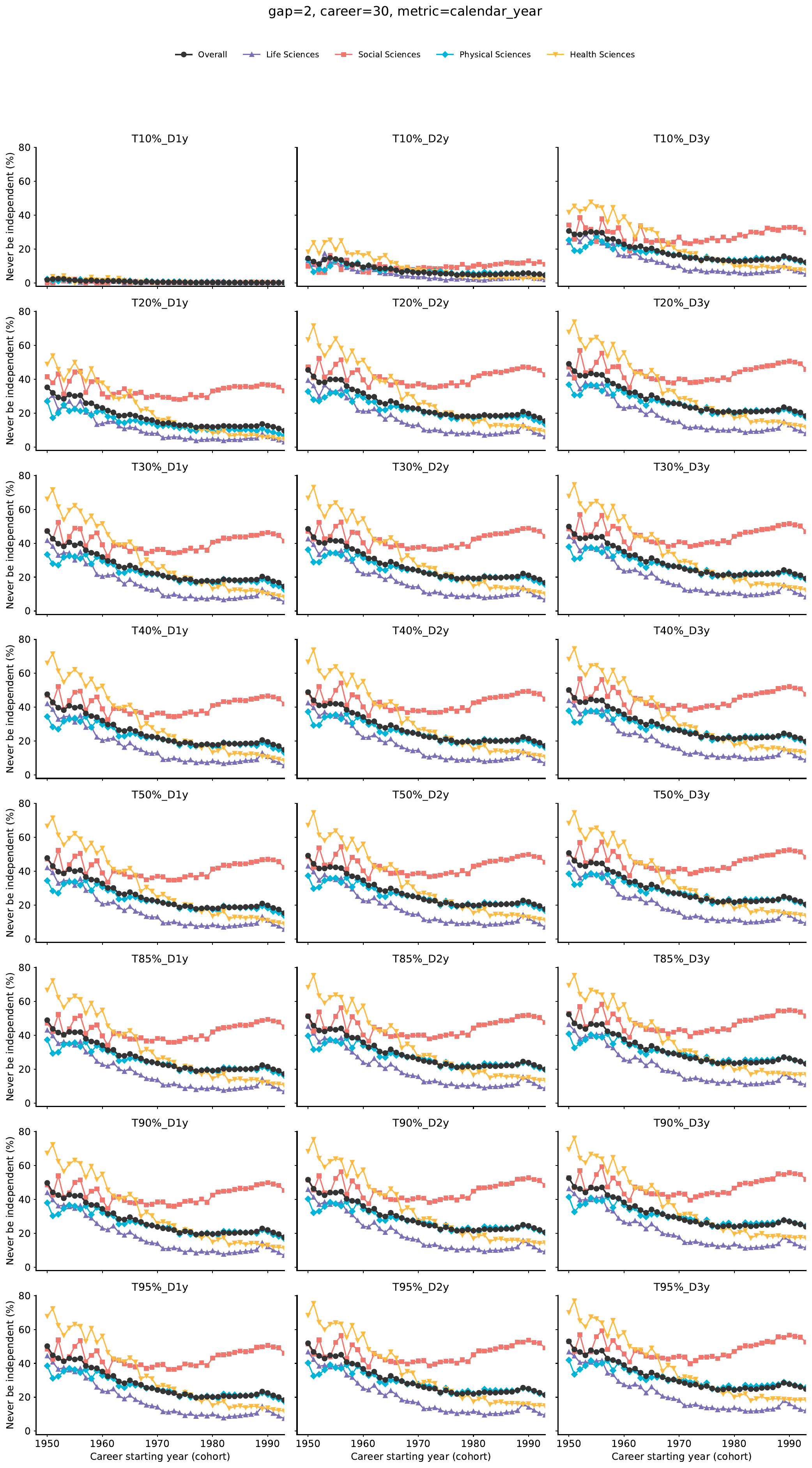}}
{S4}
{\textbf{Robustness of the disciplinary patterns in academic independence in Fig.~2a to a two-year career-gap threshold.}
Replication of the analysis in Fig.~2a using a two-year career-gap threshold and a 30-year career window, with career time measured in calendar years. All other definitions and analytical procedures are identical to those used in the main analysis.}

\suppfigure{\includegraphics[width=\linewidth,height=0.81\textheight,keepaspectratio]{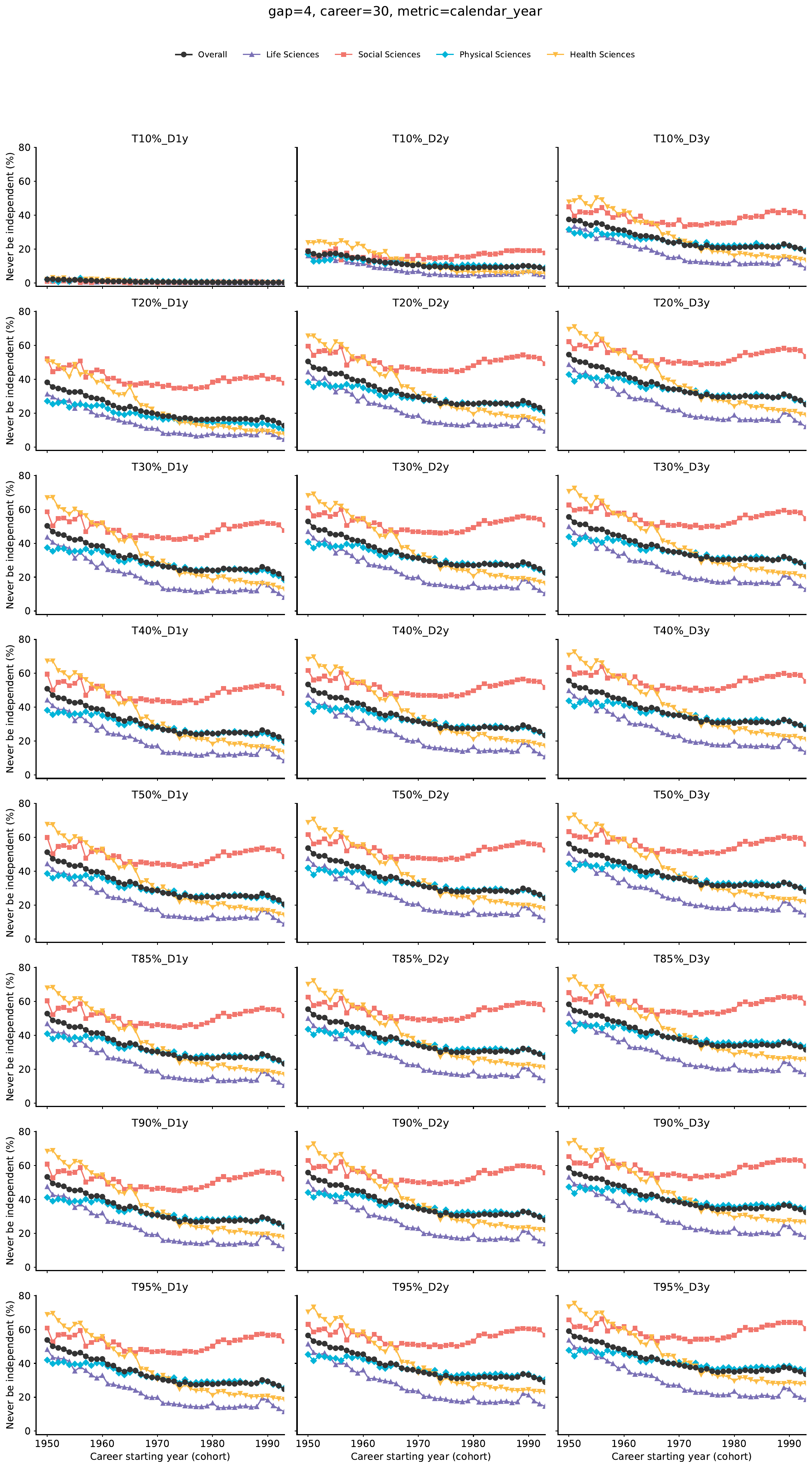}}
{S5}
{\textbf{Robustness of the disciplinary patterns in academic independence in Fig.~2a to a four-year career-gap threshold.}
Replication of the analysis in Fig.~2a using a four-year career-gap threshold and a 30-year career window, with career time measured in calendar years. All other definitions and analytical procedures are identical to those used in the main analysis.}

\suppfigure{\includegraphics[width=\linewidth,height=0.81\textheight,keepaspectratio]{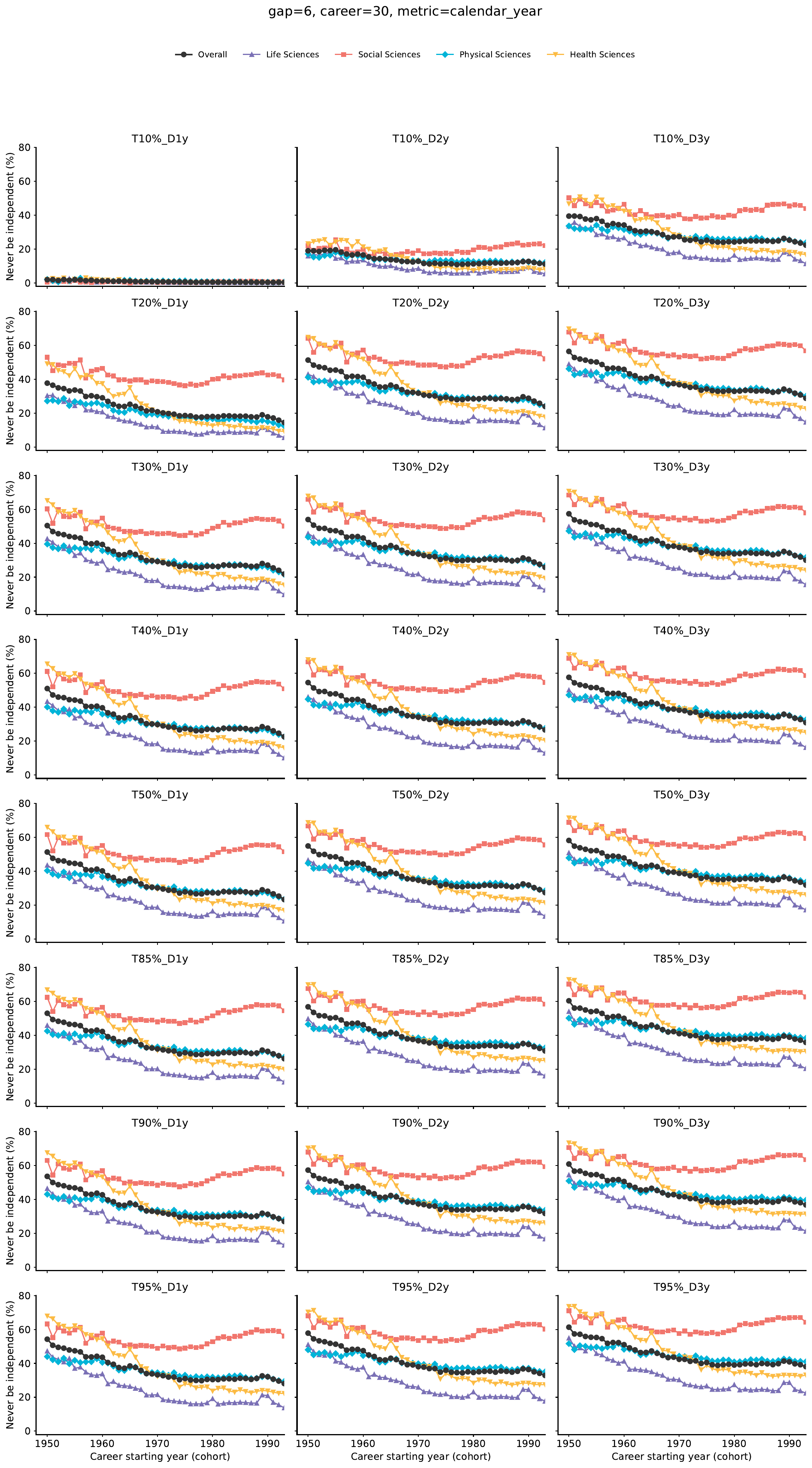}}
{S6}
{\textbf{Robustness of the disciplinary patterns in academic independence in Fig.~2a to a six-year career-gap threshold.}
Replication of the analysis in Fig.~2a using a six-year career-gap threshold and a 30-year career window, with career time measured in calendar years. All other definitions and analytical procedures are identical to those used in the main analysis.}

\suppfigure{\includegraphics[width=\linewidth,height=0.81\textheight,keepaspectratio]{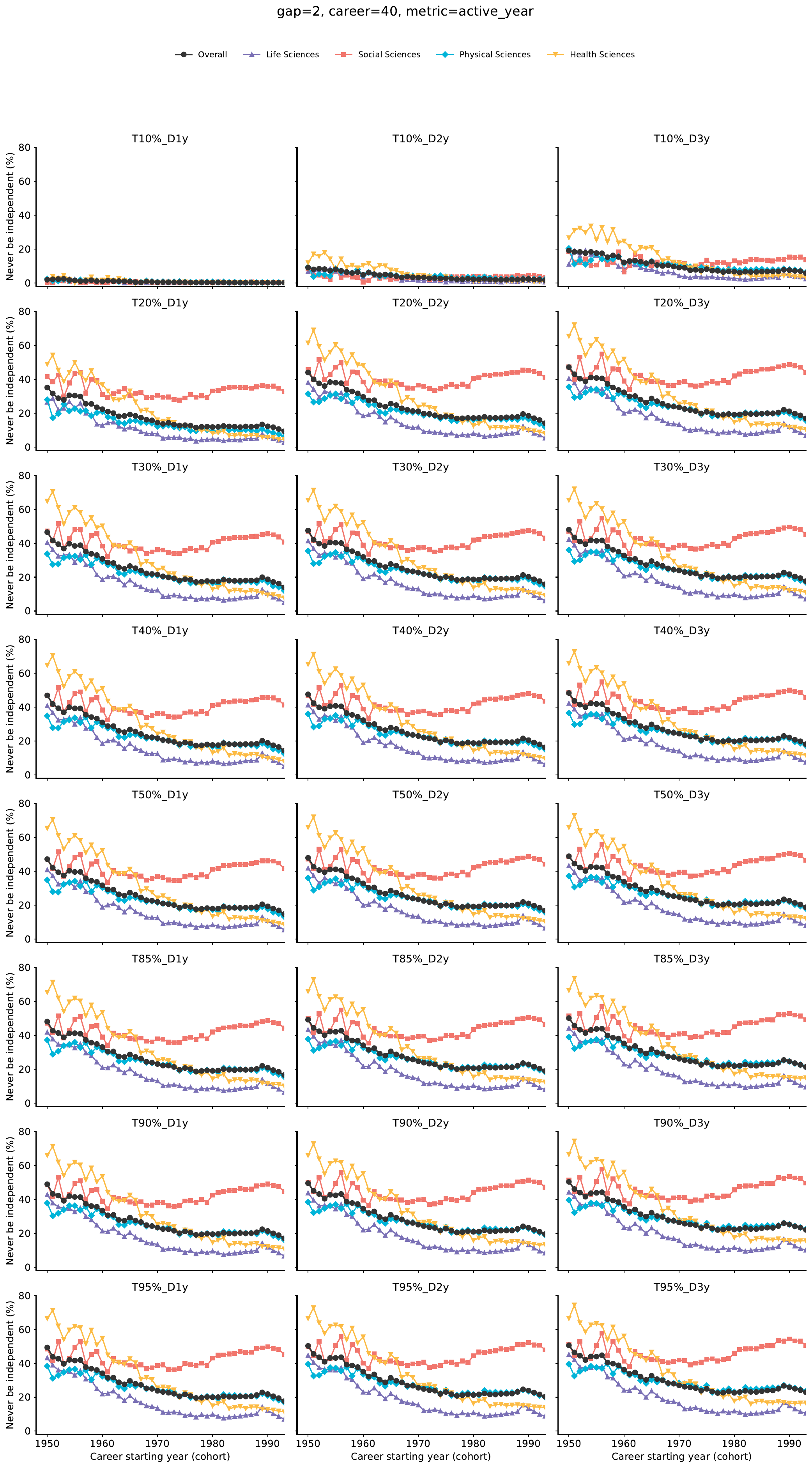}}
{S7}
{\textbf{Robustness of the disciplinary patterns in academic independence in Fig.~2a to a two-year career-gap threshold.}
Replication of the analysis in Fig.~2a using a two-year career-gap threshold and a 40-year career window, with career time measured in active years. All other definitions and analytical procedures are identical to those used in the main analysis.}

\suppfigure{\includegraphics[width=\linewidth,height=0.81\textheight,keepaspectratio]{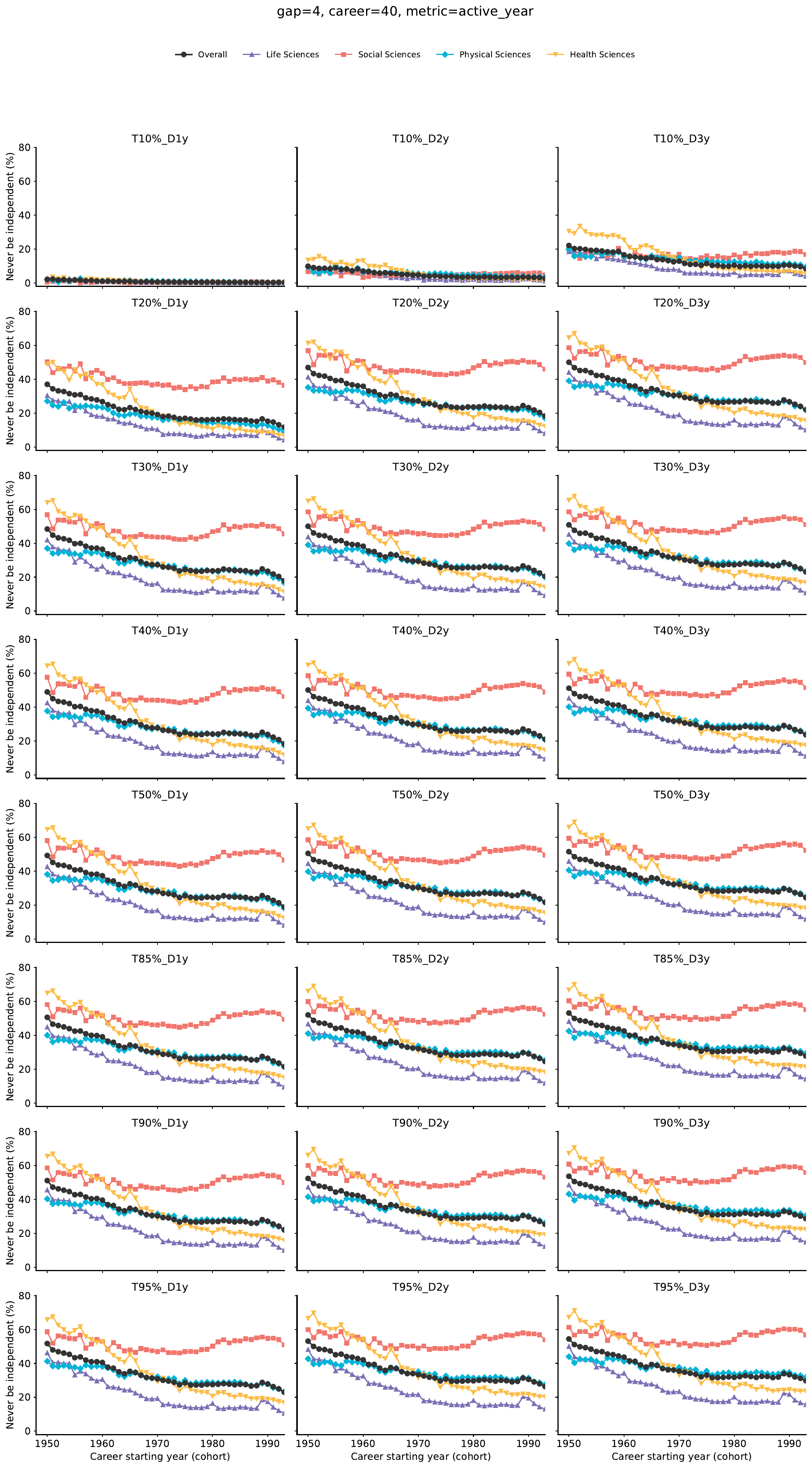}}
{S8}
{\textbf{Robustness of the disciplinary patterns in academic independence in Fig.~2a to a four-year career-gap threshold.}
Replication of the analysis in Fig.~2a using a four-year career-gap threshold and a 40-year career window, with career time measured in active years. All other definitions and analytical procedures are identical to those used in the main analysis.}

\suppfigure{\includegraphics[width=\linewidth,height=0.81\textheight,keepaspectratio]{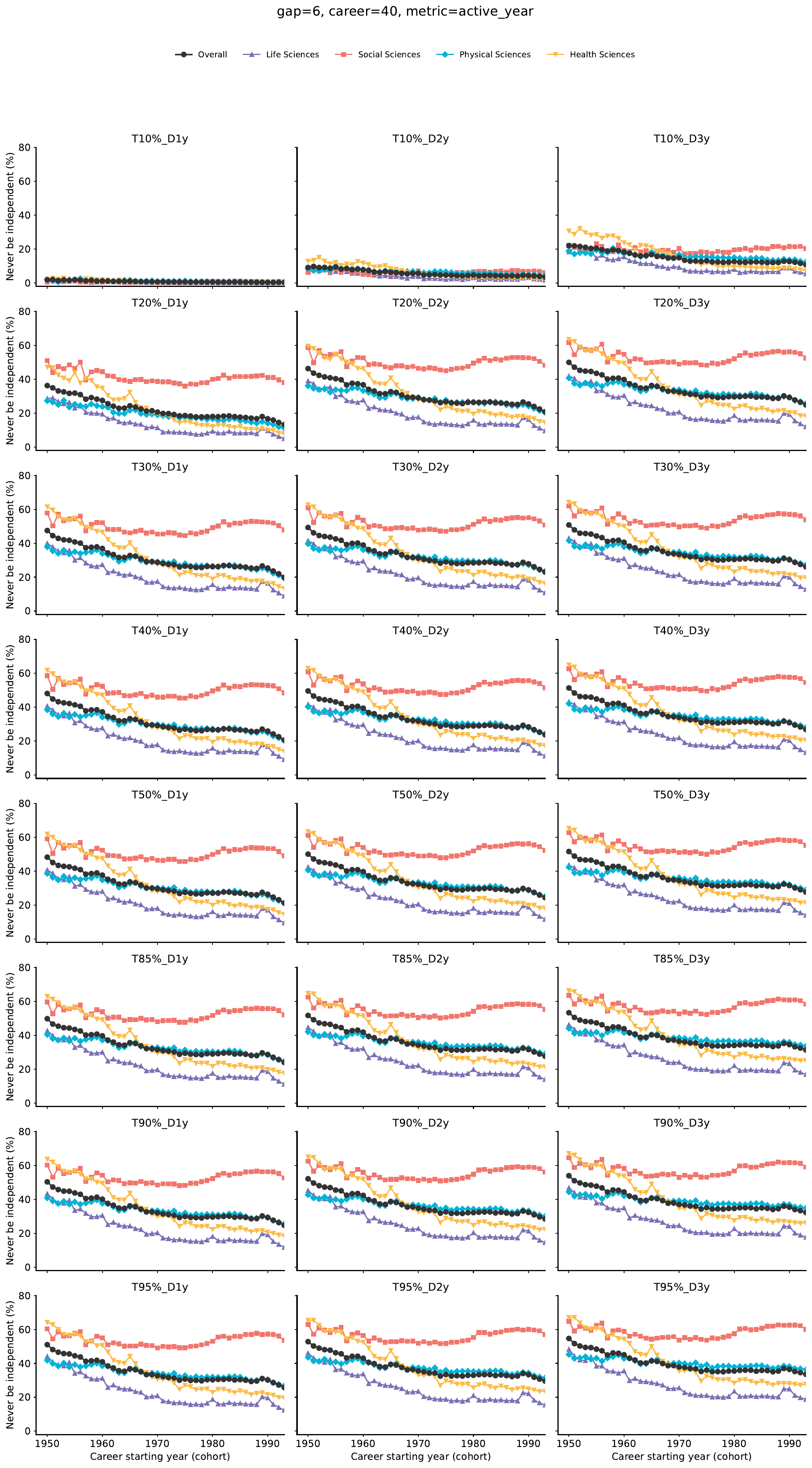}}
{S9}
{\textbf{Robustness of the disciplinary patterns in academic independence in Fig.~2a to a six-year career-gap threshold.}
Replication of the analysis in Fig.~2a using a six-year career-gap threshold and a 40-year career window, with career time measured in active years. All other definitions and analytical procedures are identical to those used in the main analysis.}

\suppfigure{\includegraphics[width=\linewidth,height=0.81\textheight,keepaspectratio]{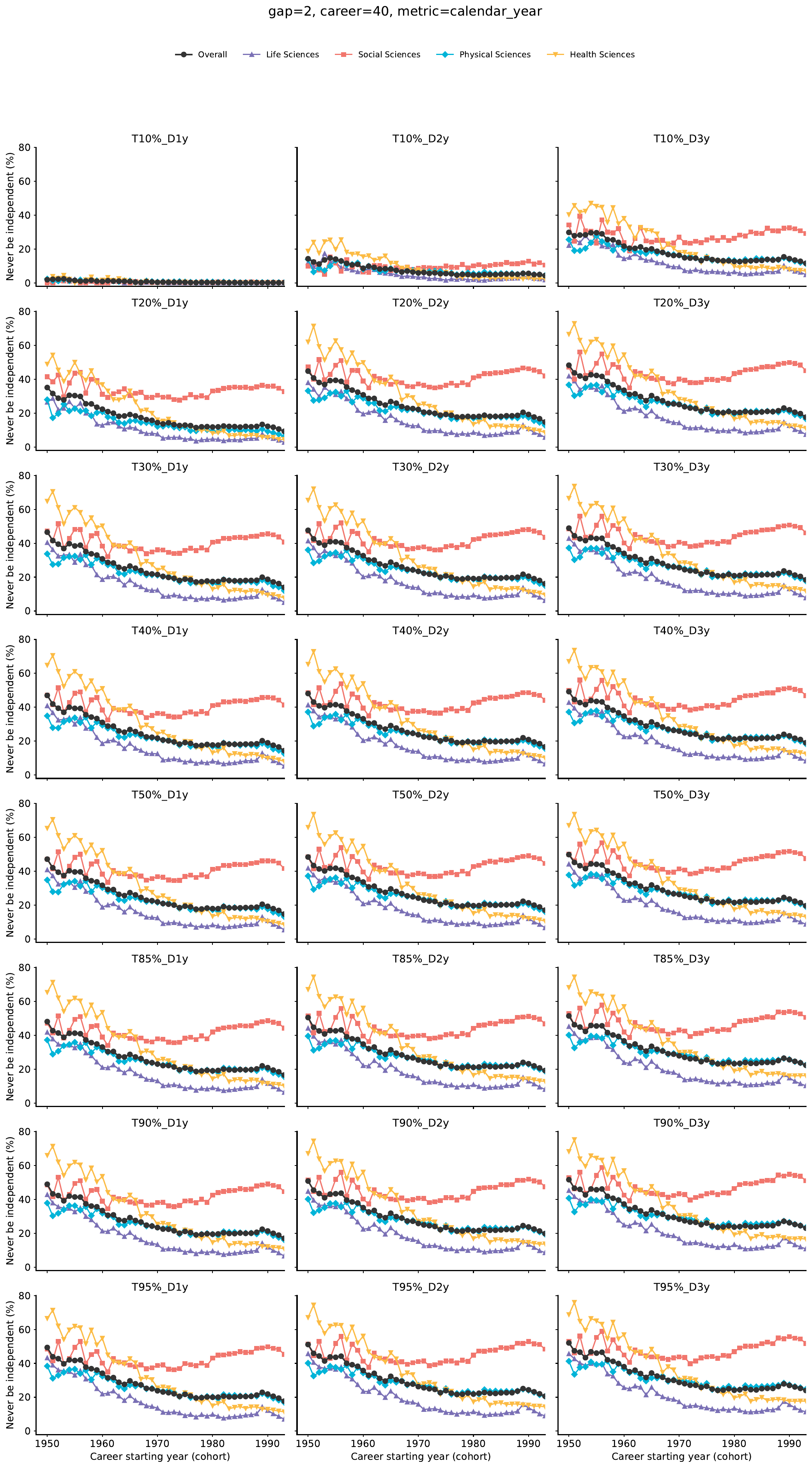}}
{S10}
{\textbf{Robustness of the disciplinary patterns in academic independence in Fig.~2a to a two-year career-gap threshold.}
Replication of the analysis in Fig.~2a using a two-year career-gap threshold and a 40-year career window, with career time measured in calendar years. All other definitions and analytical procedures are identical to those used in the main analysis.}

\suppfigure{\includegraphics[width=\linewidth,height=0.81\textheight,keepaspectratio]{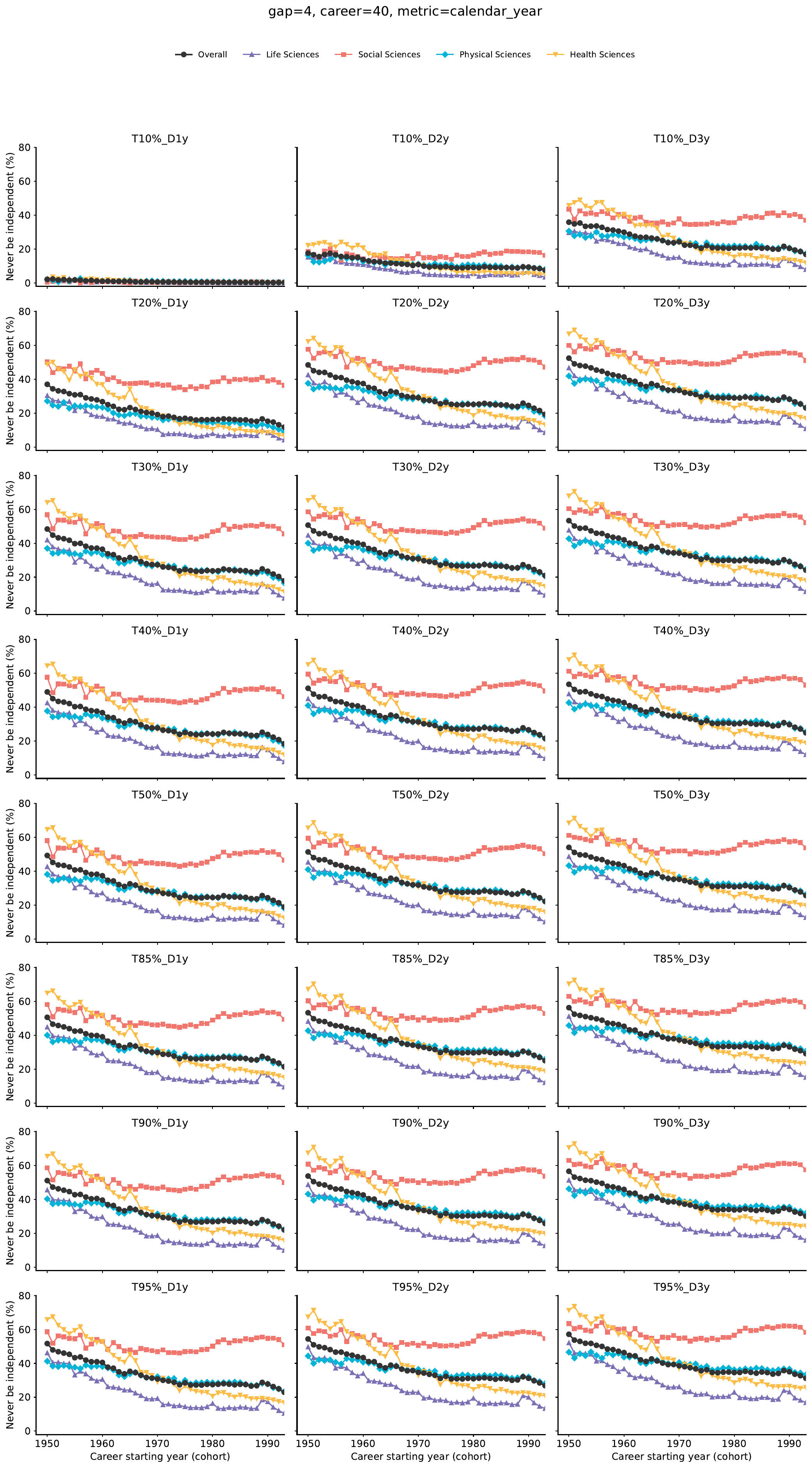}}
{S11}
{\textbf{Robustness of the disciplinary patterns in academic independence in Fig.~2a to a four-year career-gap threshold.}
Replication of the analysis in Fig.~2a using a four-year career-gap threshold and a 40-year career window, with career time measured in calendar years. All other definitions and analytical procedures are identical to those used in the main analysis.}

\suppfigure{\includegraphics[width=\linewidth,height=0.81\textheight,keepaspectratio]{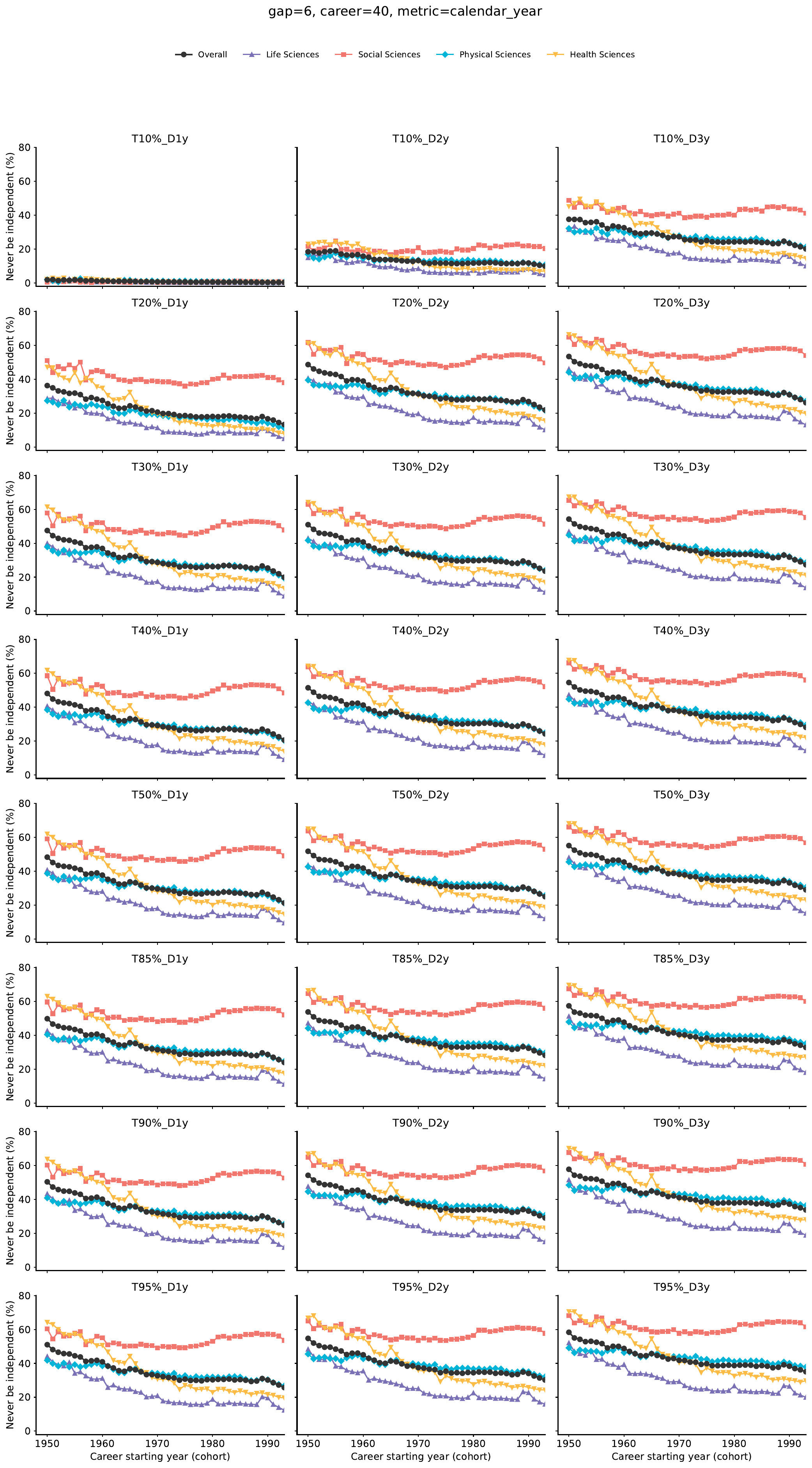}}
{S12}
{\textbf{Robustness of the disciplinary patterns in academic independence in Fig.~2a to a six-year career-gap threshold.}
Replication of the analysis in Fig.~2a using a six-year career-gap threshold and a 40-year career window, with career time measured in calendar years. All other definitions and analytical procedures are identical to those used in the main analysis.}

\suppfigure{\includegraphics[width=\linewidth,height=0.81\textheight,keepaspectratio]{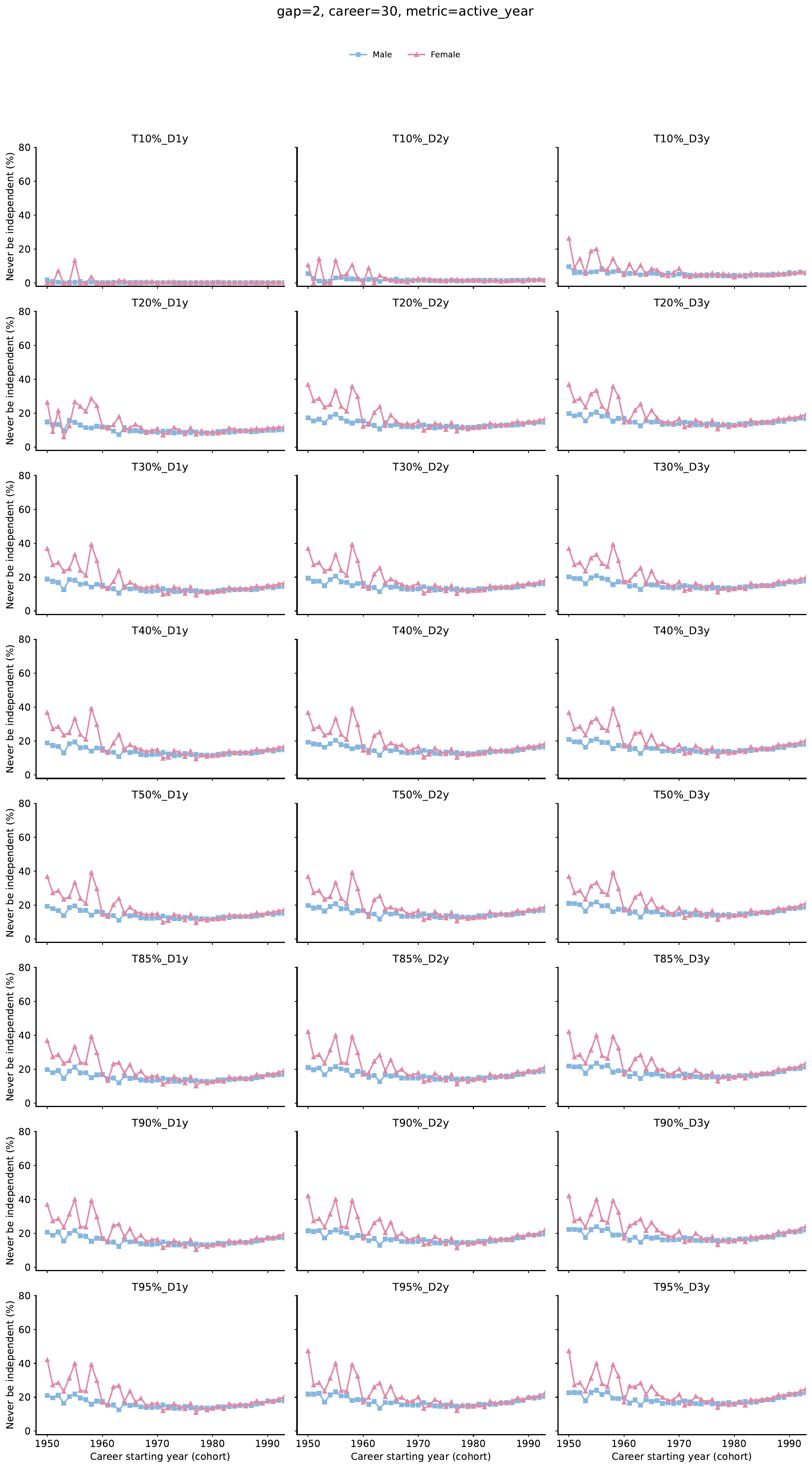}}
{S13}
{\textbf{Robustness of the gender patterns in academic independence in Fig.~2b to a two-year career-gap threshold.}
Replication of the analysis in Fig.~2b using a two-year career-gap threshold and a 30-year career window, with career time measured in active years. All other definitions and analytical procedures are identical to those used in the main analysis.}

\suppfigure{\includegraphics[width=\linewidth,height=0.81\textheight,keepaspectratio]{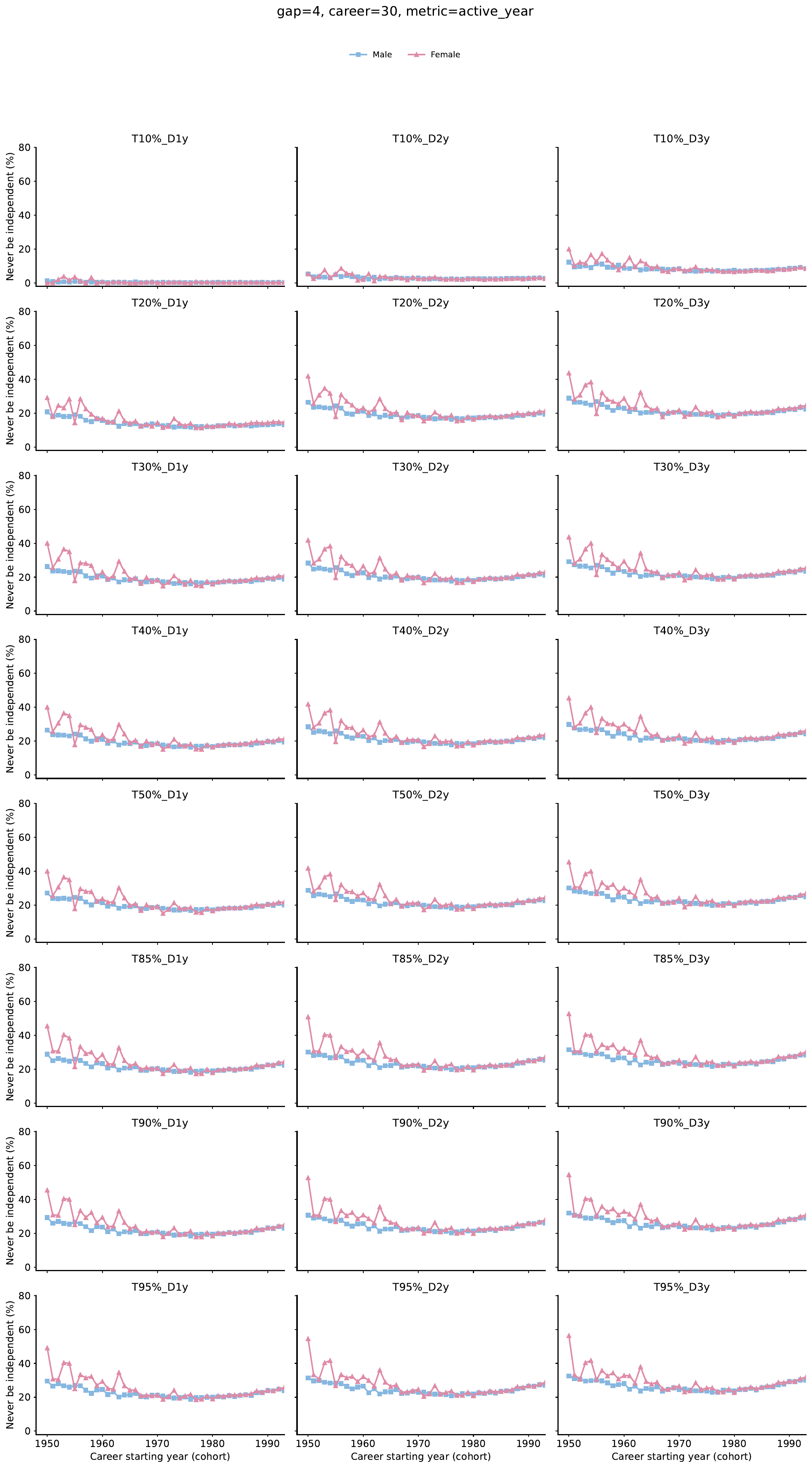}}
{S14}
{\textbf{Robustness of the gender patterns in academic independence in Fig.~2b to a four-year career-gap threshold.}
Replication of the analysis in Fig.~2b using a four-year career-gap threshold and a 30-year career window, with career time measured in active years. All other definitions and analytical procedures are identical to those used in the main analysis.}

\suppfigure{\includegraphics[width=\linewidth,height=0.81\textheight,keepaspectratio]{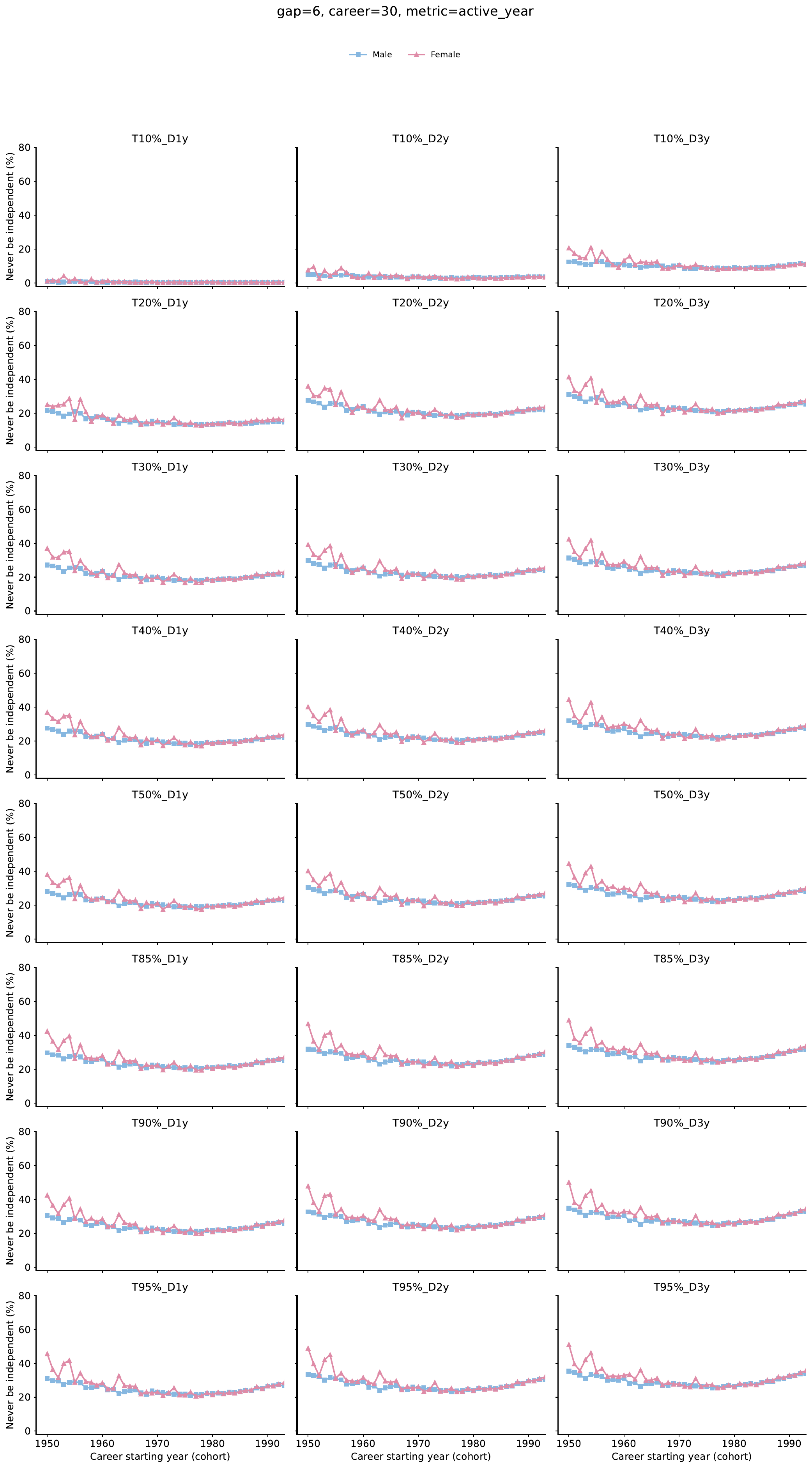}}
{S15}
{\textbf{Robustness of the gender patterns in academic independence in Fig.~2b to a six-year career-gap threshold.}
Replication of the analysis in Fig.~2b using a six-year career-gap threshold and a 30-year career window, with career time measured in active years. All other definitions and analytical procedures are identical to those used in the main analysis.}

\suppfigure{\includegraphics[width=\linewidth,height=0.81\textheight,keepaspectratio]{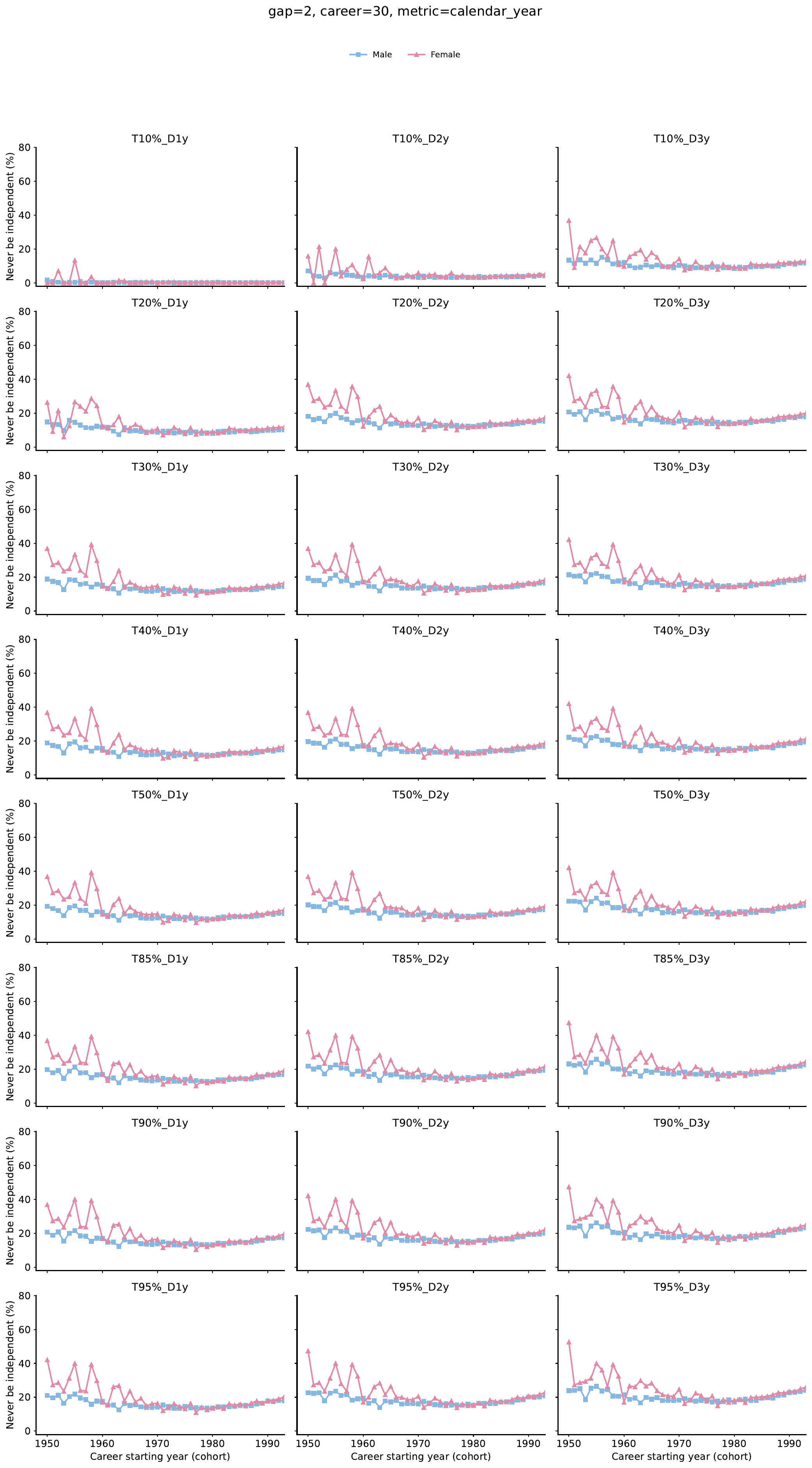}}
{S16}
{\textbf{Robustness of the gender patterns in academic independence in Fig.~2b to a two-year career-gap threshold.}
Replication of the analysis in Fig.~2b using a two-year career-gap threshold and a 30-year career window, with career time measured in calendar years. All other definitions and analytical procedures are identical to those used in the main analysis.}

\suppfigure{\includegraphics[width=\linewidth,height=0.81\textheight,keepaspectratio]{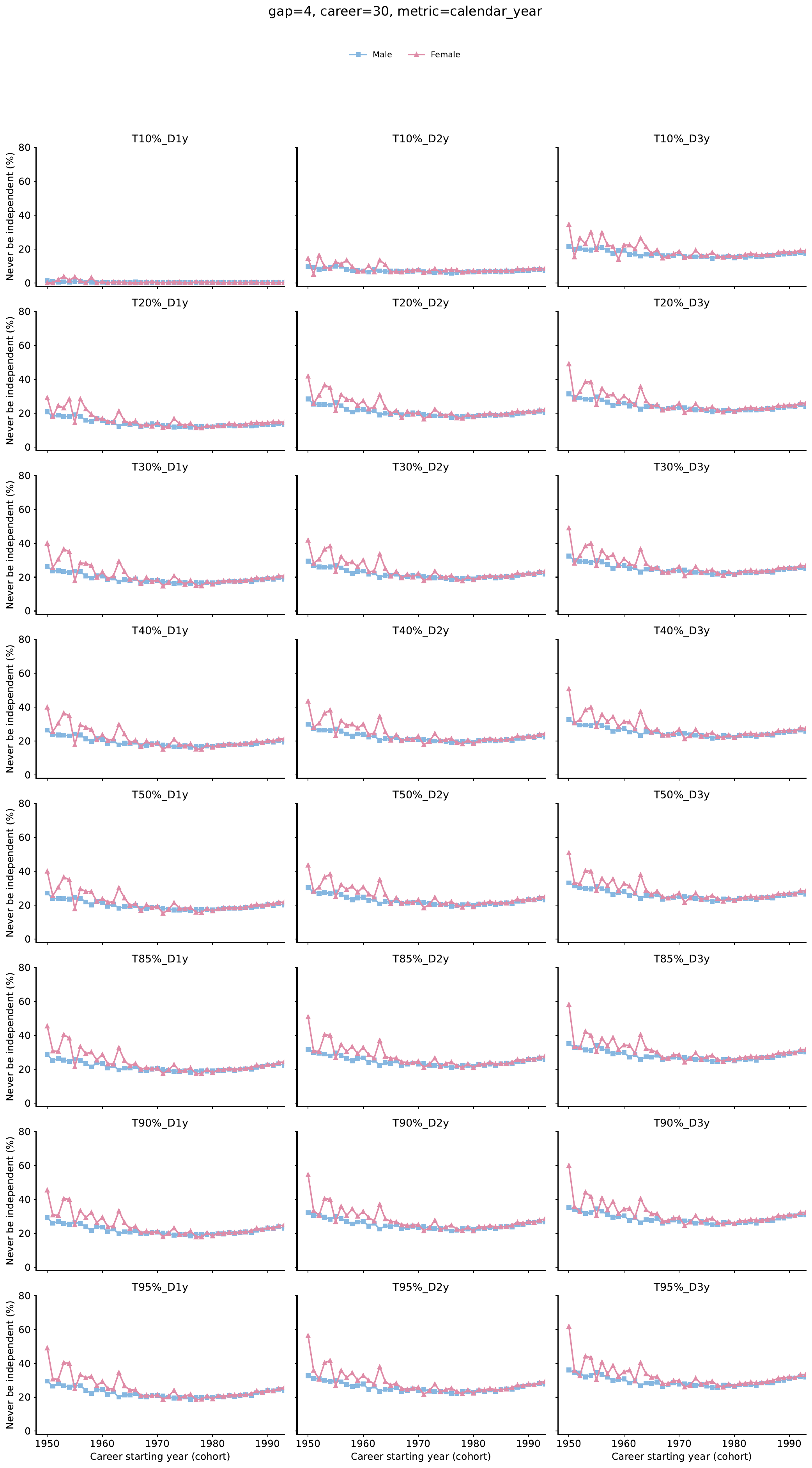}}
{S17}
{\textbf{Robustness of the gender patterns in academic independence in Fig.~2b to a four-year career-gap threshold.}
Replication of the analysis in Fig.~2b using a four-year career-gap threshold and a 30-year career window, with career time measured in calendar years. All other definitions and analytical procedures are identical to those used in the main analysis.}

\suppfigure{\includegraphics[width=\linewidth,height=0.81\textheight,keepaspectratio]{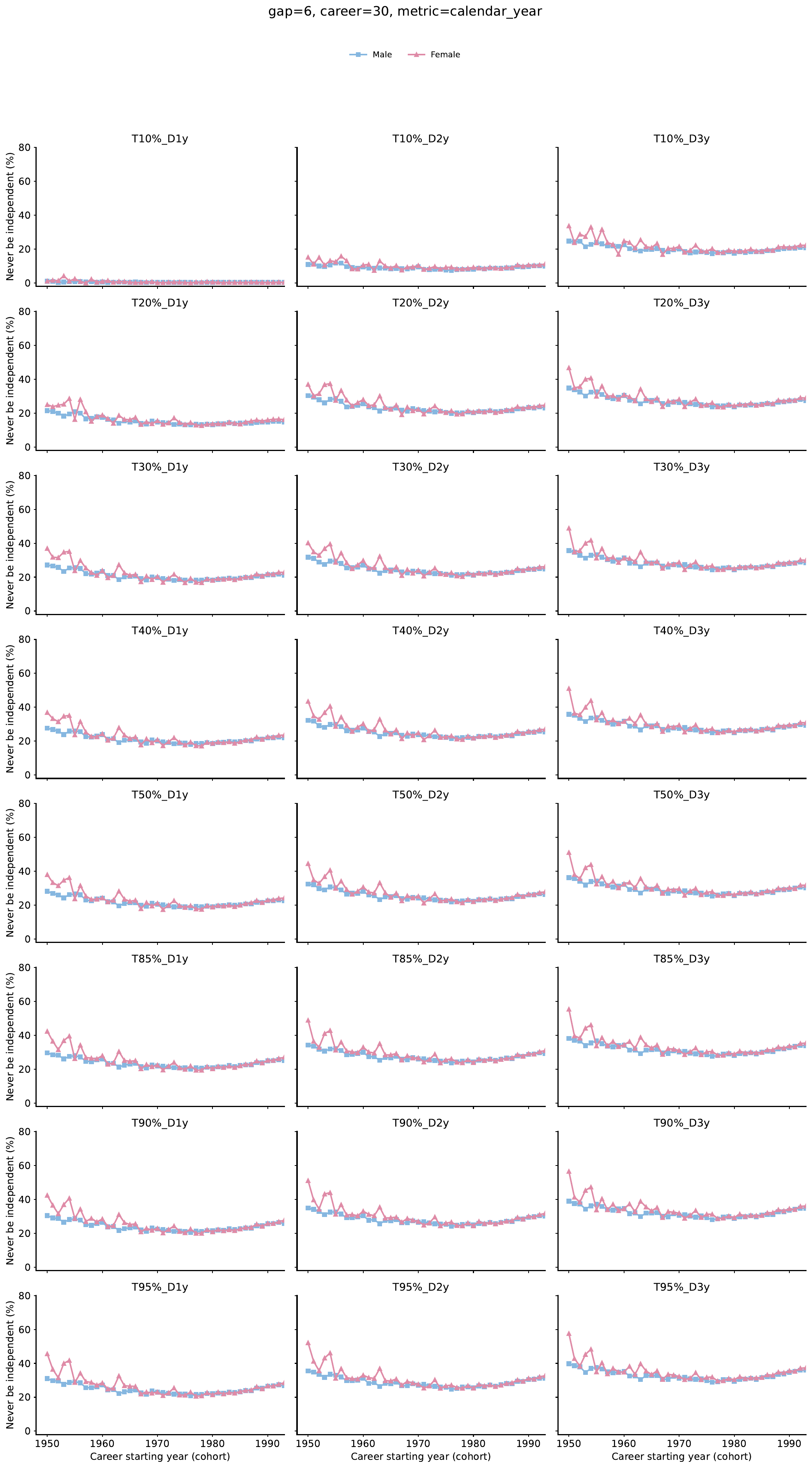}}
{S18}
{\textbf{Robustness of the gender patterns in academic independence in Fig.~2b to a six-year career-gap threshold.}
Replication of the analysis in Fig.~2b using a six-year career-gap threshold and a 30-year career window, with career time measured in calendar years. All other definitions and analytical procedures are identical to those used in the main analysis.}

\suppfigure{\includegraphics[width=\linewidth,height=0.81\textheight,keepaspectratio]{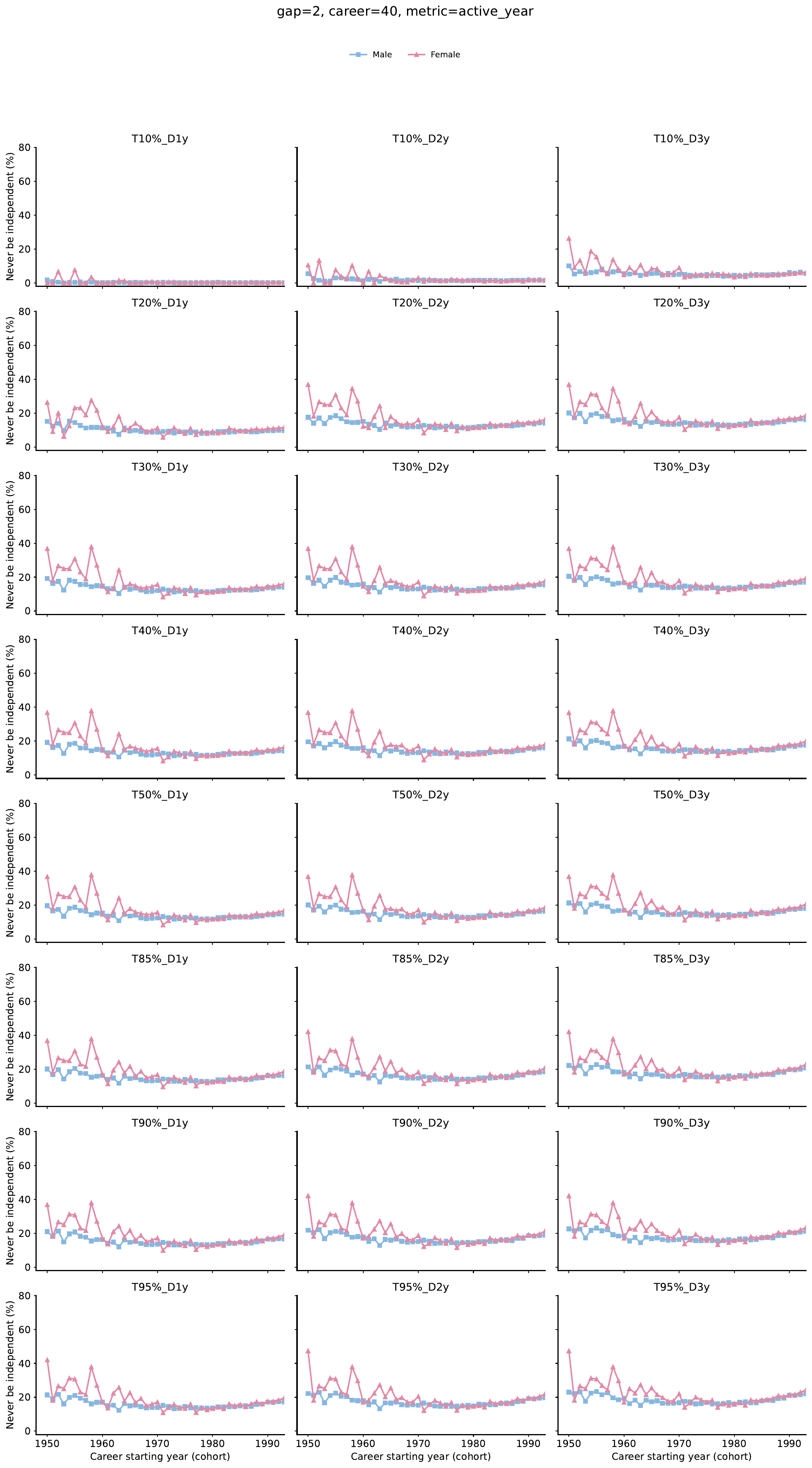}}
{S19}
{\textbf{Robustness of the gender patterns in academic independence in Fig.~2b to a two-year career-gap threshold.}
Replication of the analysis in Fig.~2b using a two-year career-gap threshold and a 40-year career window, with career time measured in active years. All other definitions and analytical procedures are identical to those used in the main analysis.}

\suppfigure{\includegraphics[width=\linewidth,height=0.81\textheight,keepaspectratio]{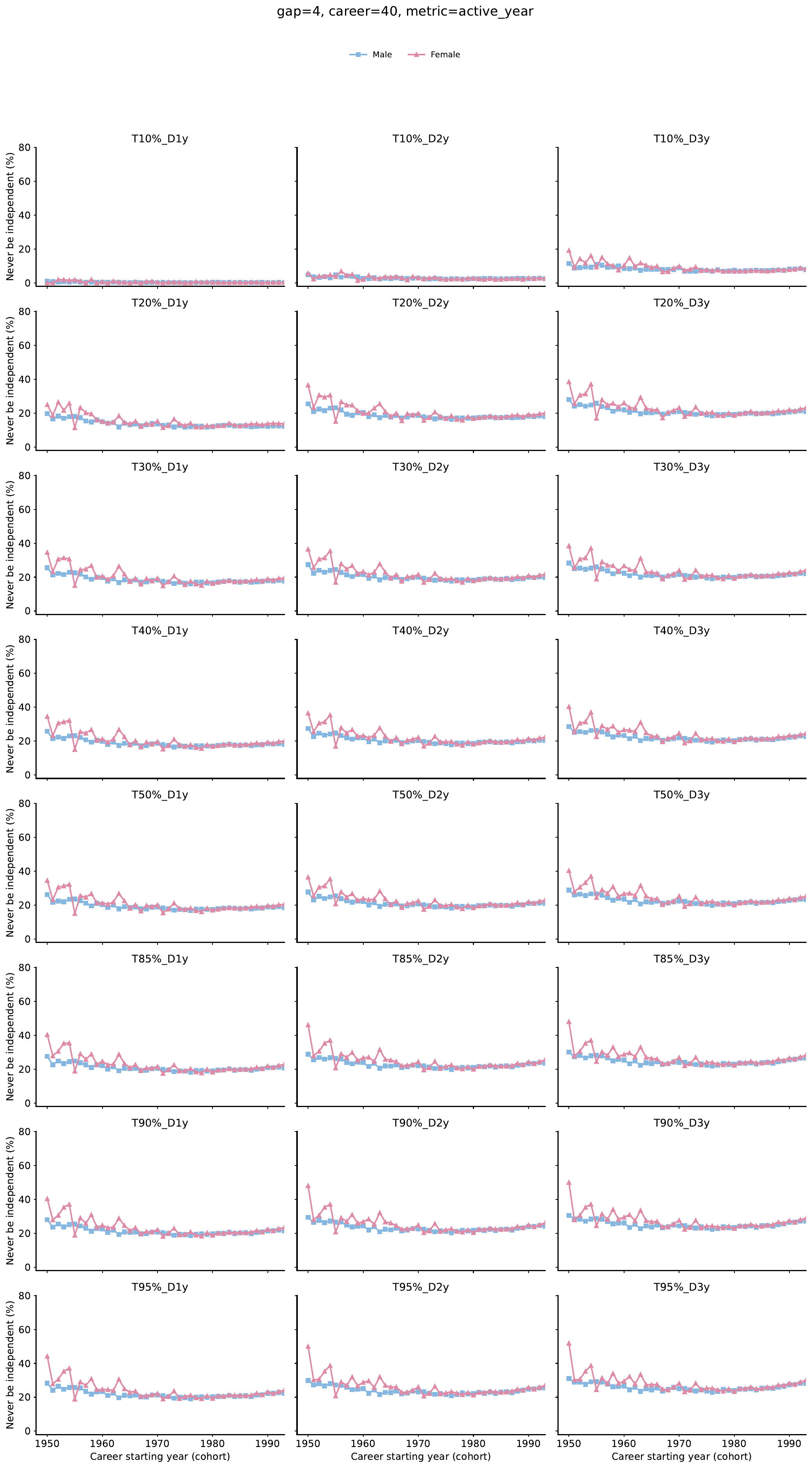}}
{S20}
{\textbf{Robustness of the gender patterns in academic independence in Fig.~2b to a four-year career-gap threshold.}
Replication of the analysis in Fig.~2b using a four-year career-gap threshold and a 40-year career window, with career time measured in active years. All other definitions and analytical procedures are identical to those used in the main analysis.}

\suppfigure{\includegraphics[width=\linewidth,height=0.81\textheight,keepaspectratio]{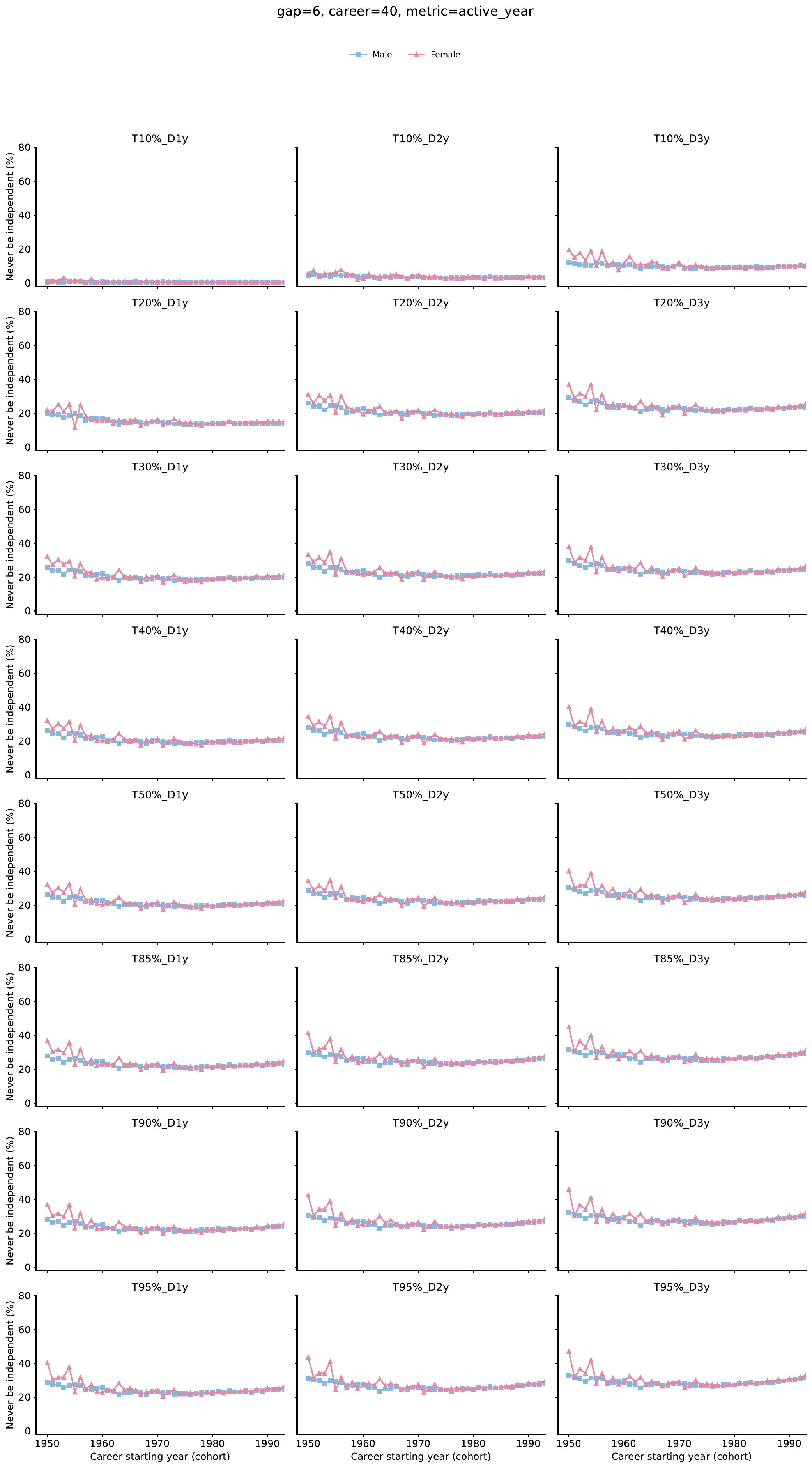}}
{S21}
{\textbf{Robustness of the gender patterns in academic independence in Fig.~2b to a six-year career-gap threshold.}
Replication of the analysis in Fig.~2b using a six-year career-gap threshold and a 40-year career window, with career time measured in active years. All other definitions and analytical procedures are identical to those used in the main analysis.}

\suppfigure{\includegraphics[width=\linewidth,height=0.81\textheight,keepaspectratio]{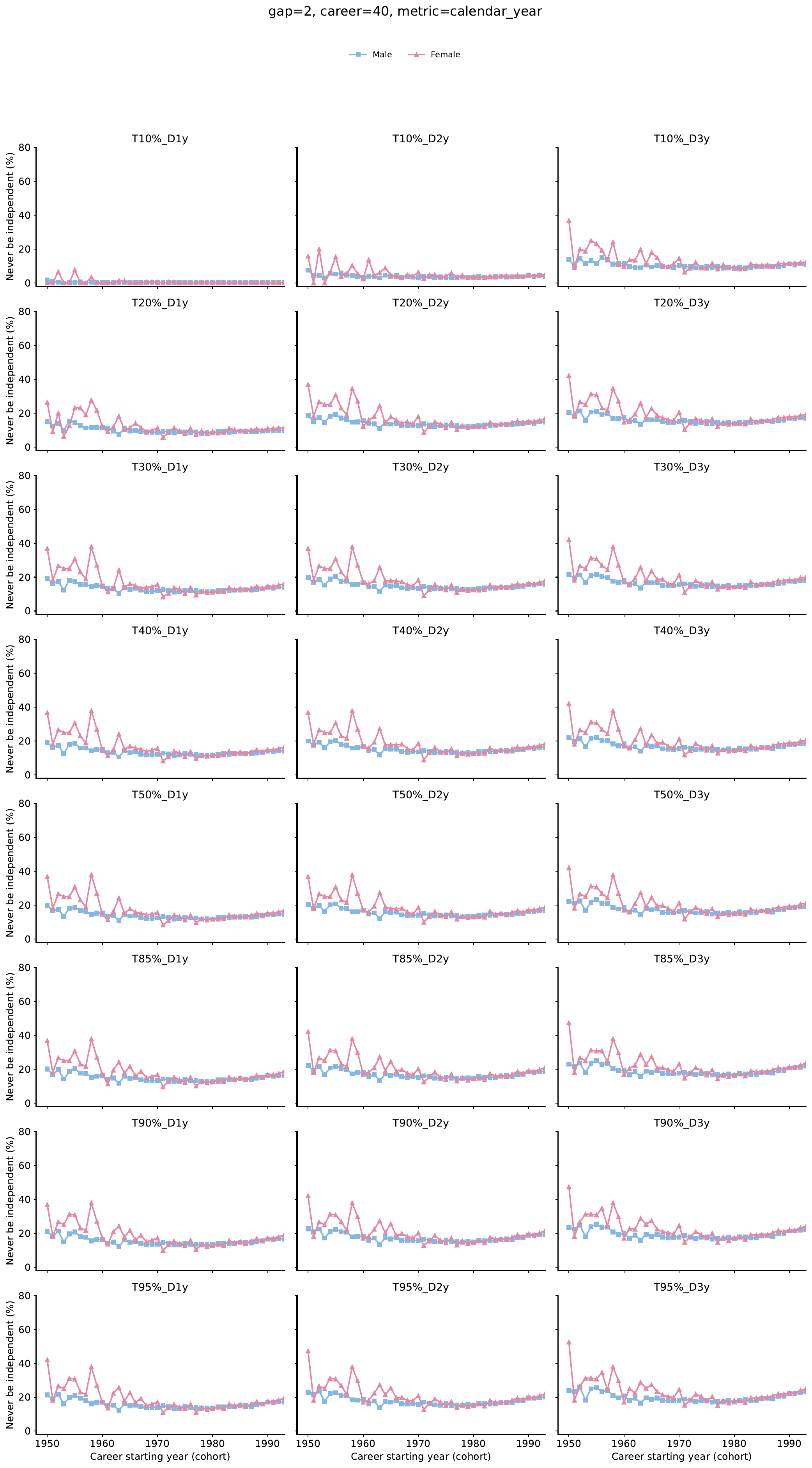}}
{S22}
{\textbf{Robustness of the gender patterns in academic independence in Fig.~2b to a two-year career-gap threshold.}
Replication of the analysis in Fig.~2b using a two-year career-gap threshold and a 40-year career window, with career time measured in calendar years. All other definitions and analytical procedures are identical to those used in the main analysis.}

\suppfigure{\includegraphics[width=\linewidth,height=0.81\textheight,keepaspectratio]{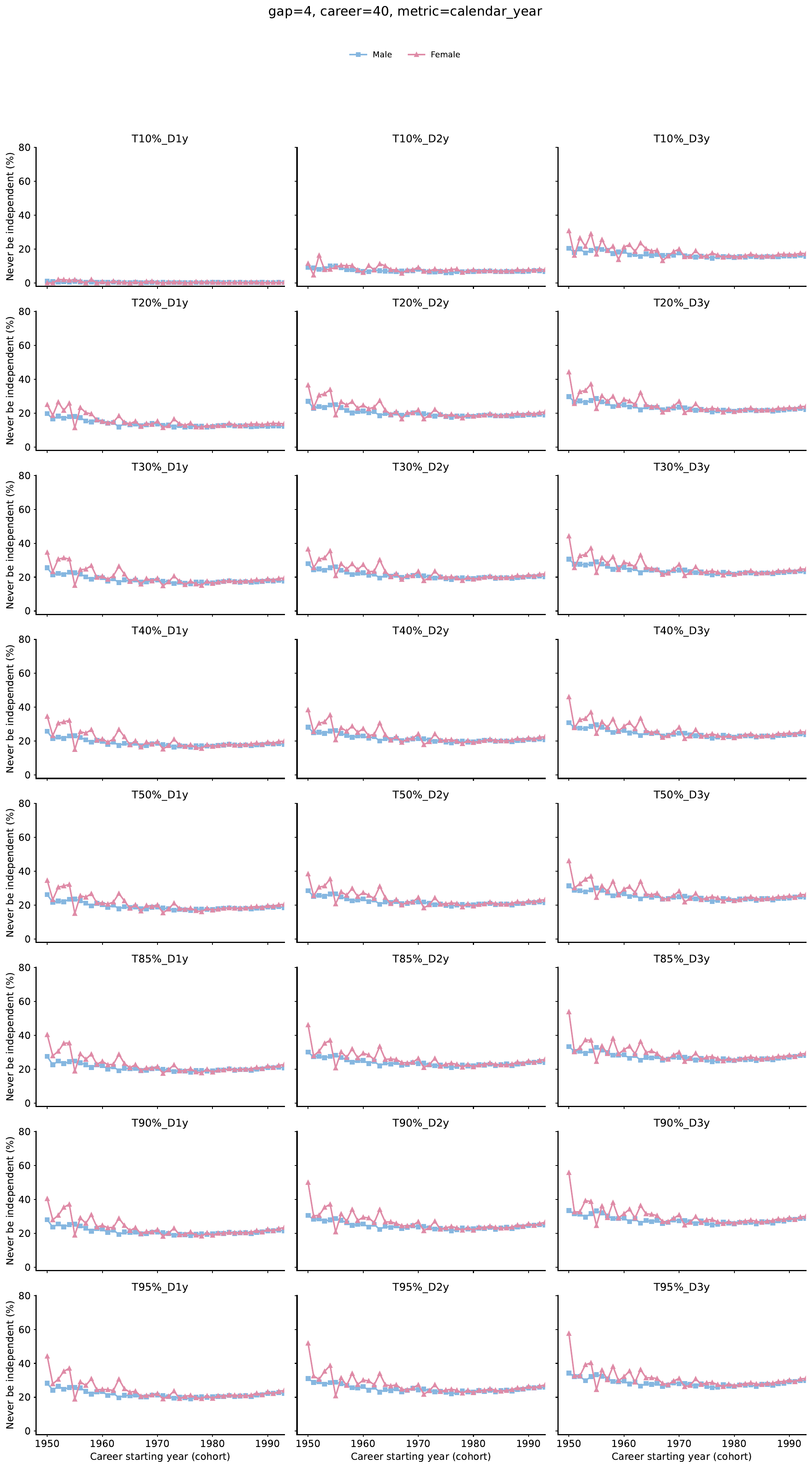}}
{S23}
{\textbf{Robustness of the gender patterns in academic independence in Fig.~2b to a four-year career-gap threshold.}
Replication of the analysis in Fig.~2b using a four-year career-gap threshold and a 40-year career window, with career time measured in calendar years. All other definitions and analytical procedures are identical to those used in the main analysis.}

\suppfigure{\includegraphics[width=\linewidth,height=0.81\textheight,keepaspectratio]{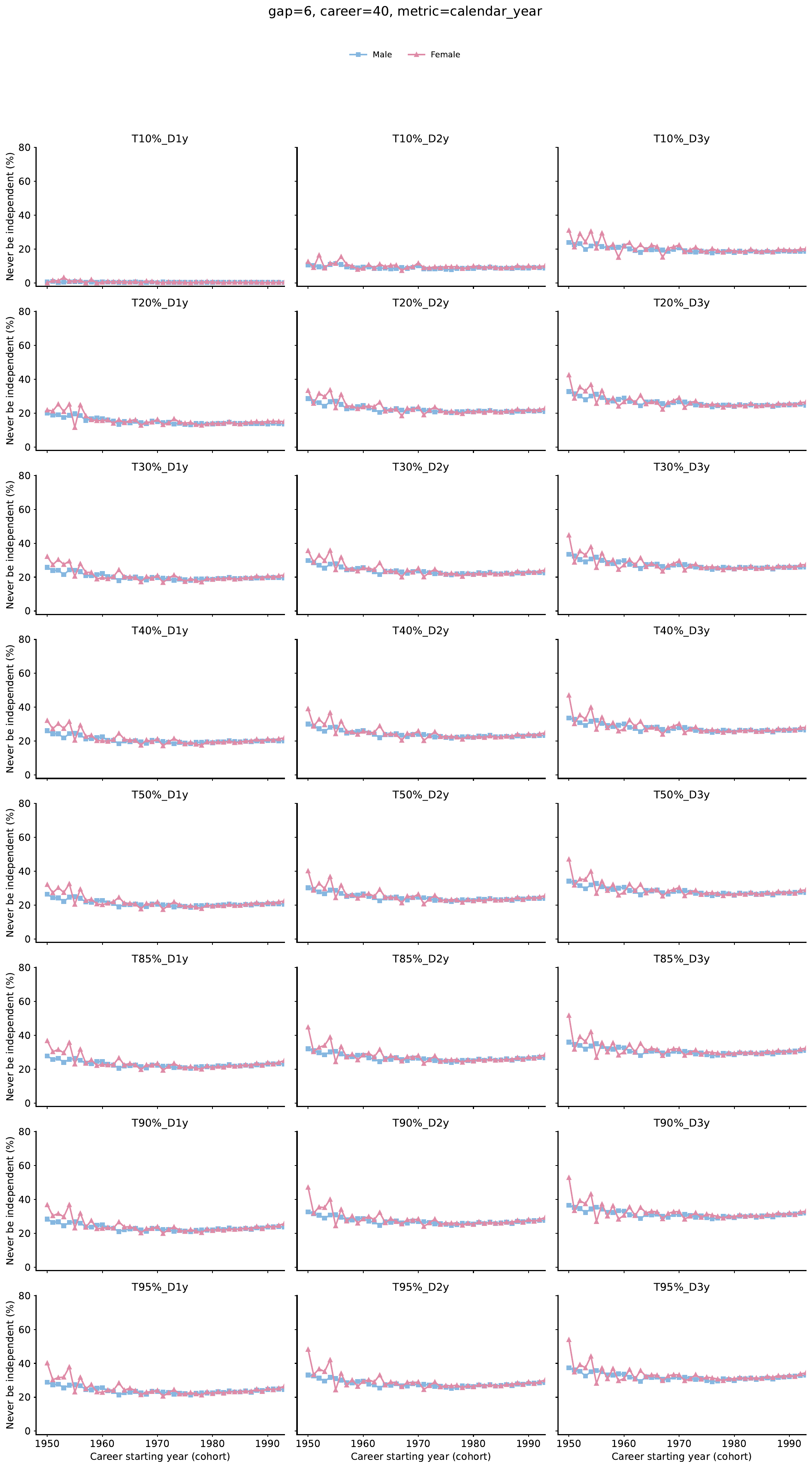}}
{S24}
{\textbf{Robustness of the gender patterns in academic independence in Fig.~2b to a six-year career-gap threshold.}
Replication of the analysis in Fig.~2b using a six-year career-gap threshold and a 40-year career window, with career time measured in calendar years. All other definitions and analytical procedures are identical to those used in the main analysis.}

\suppfigure{\includegraphics[width=\linewidth,height=0.81\textheight,keepaspectratio]{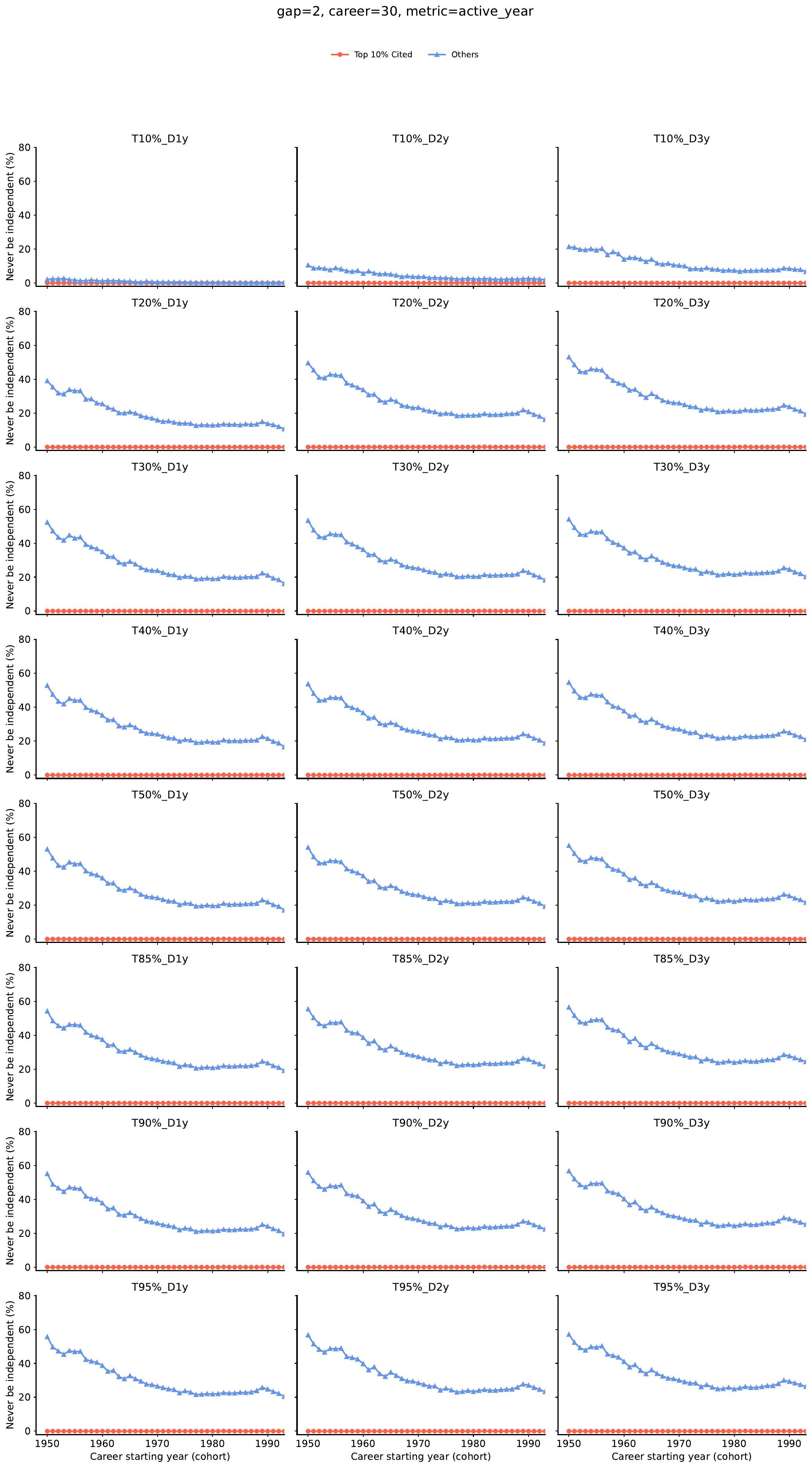}}
{S25}
{\textbf{Robustness of the differences in academic independence between highly cited and other scientists in Fig.~2c to a two-year career-gap threshold.}
Replication of the analysis in Fig.~2c comparing the top 10\% most-cited scientists with other scientists, using a two-year career-gap threshold and a 30-year career window, with career time measured in active years. All other definitions and analytical procedures are identical to those used in the main analysis.}

\suppfigure{\includegraphics[width=\linewidth,height=0.81\textheight,keepaspectratio]{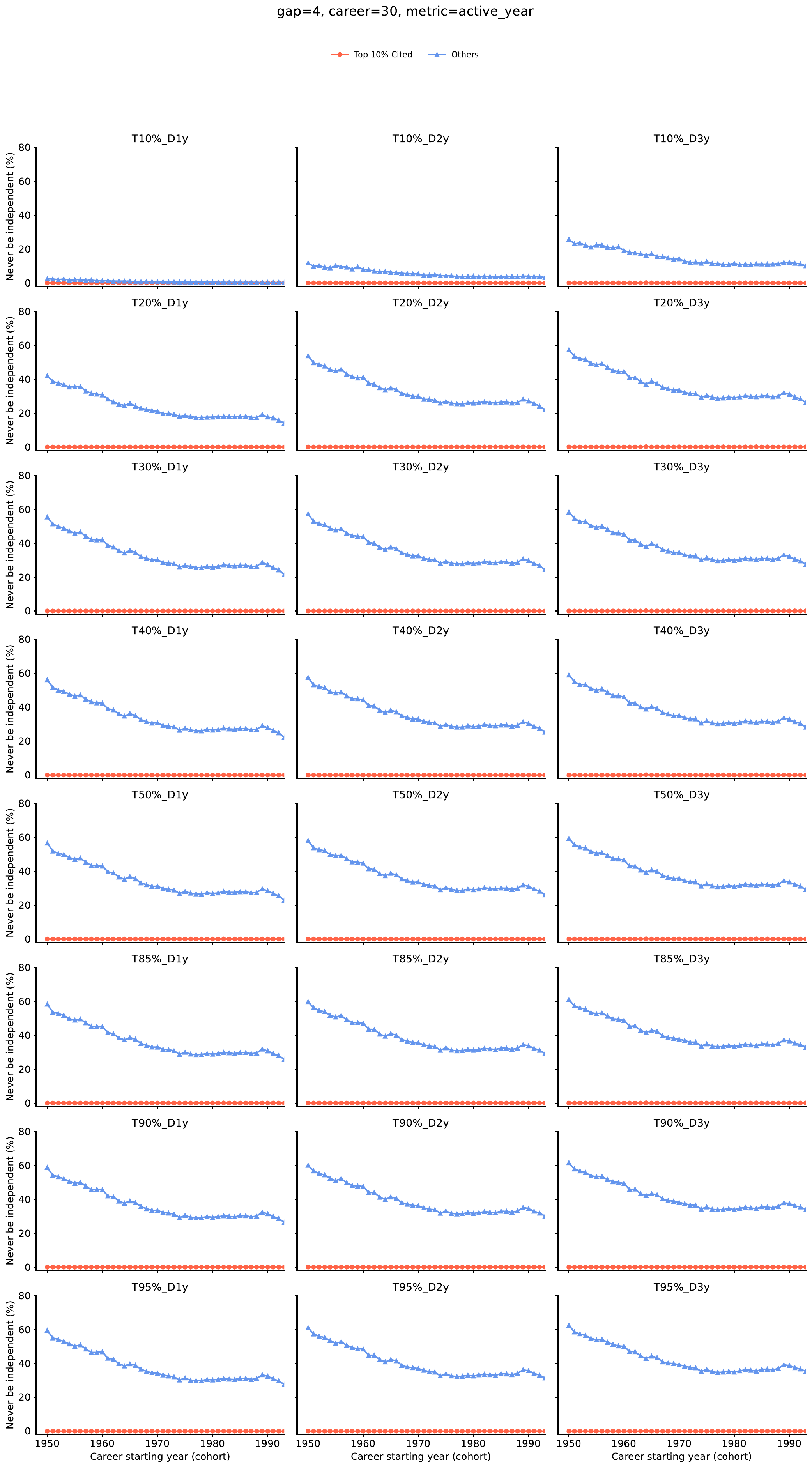}}
{S26}
{\textbf{Robustness of the differences in academic independence between highly cited and other scientists in Fig.~2c to a four-year career-gap threshold.}
Replication of the analysis in Fig.~2c comparing the top 10\% most-cited scientists with other scientists, using a four-year career-gap threshold and a 30-year career window, with career time measured in active years. All other definitions and analytical procedures are identical to those used in the main analysis.}

\suppfigure{\includegraphics[width=\linewidth,height=0.81\textheight,keepaspectratio]{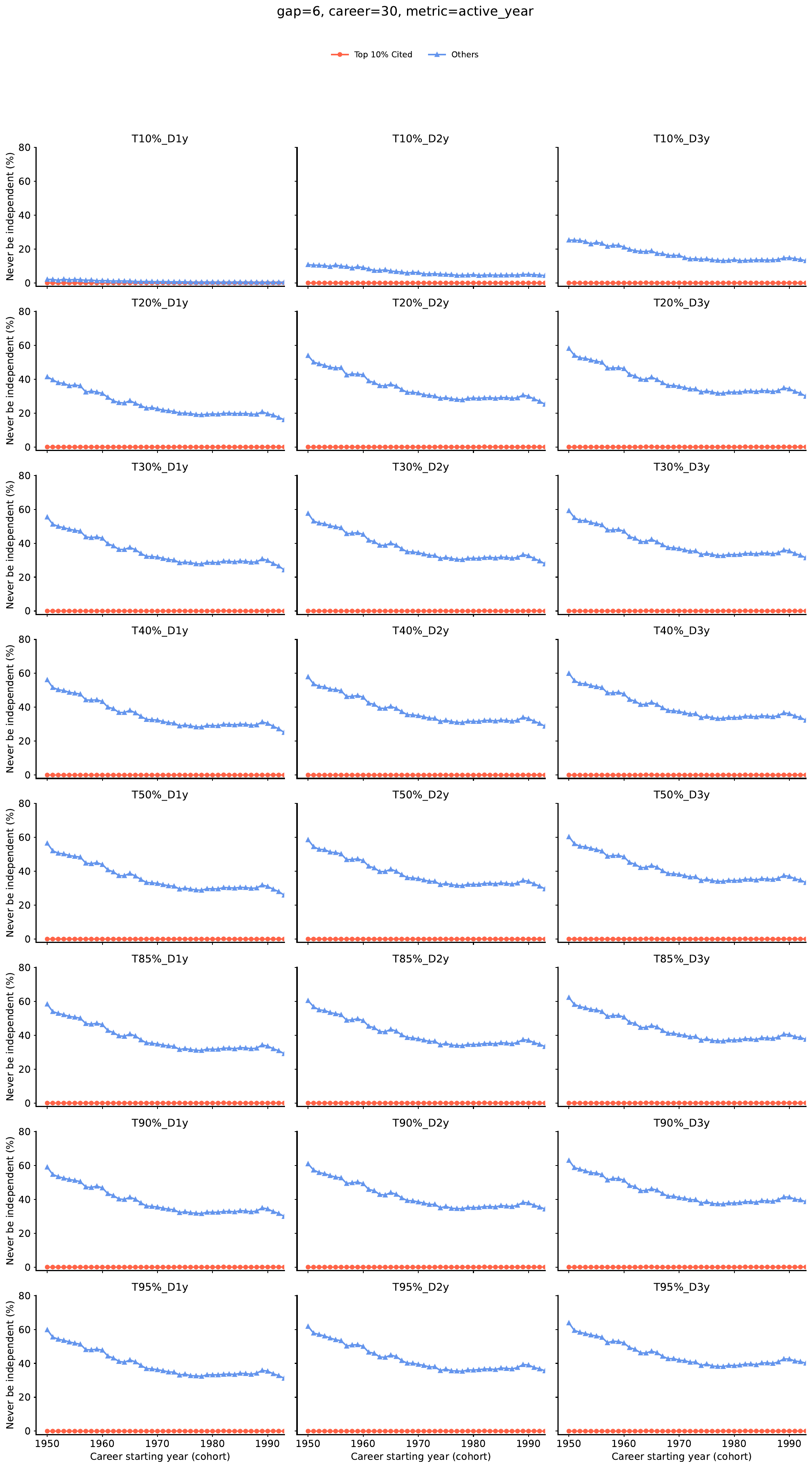}}
{S27}
{\textbf{Robustness of the differences in academic independence between highly cited and other scientists in Fig.~2c to a six-year career-gap threshold.}
Replication of the analysis in Fig.~2c comparing the top 10\% most-cited scientists with other scientists, using a six-year career-gap threshold and a 30-year career window, with career time measured in active years. All other definitions and analytical procedures are identical to those used in the main analysis.}

\suppfigure{\includegraphics[width=\linewidth,height=0.81\textheight,keepaspectratio]{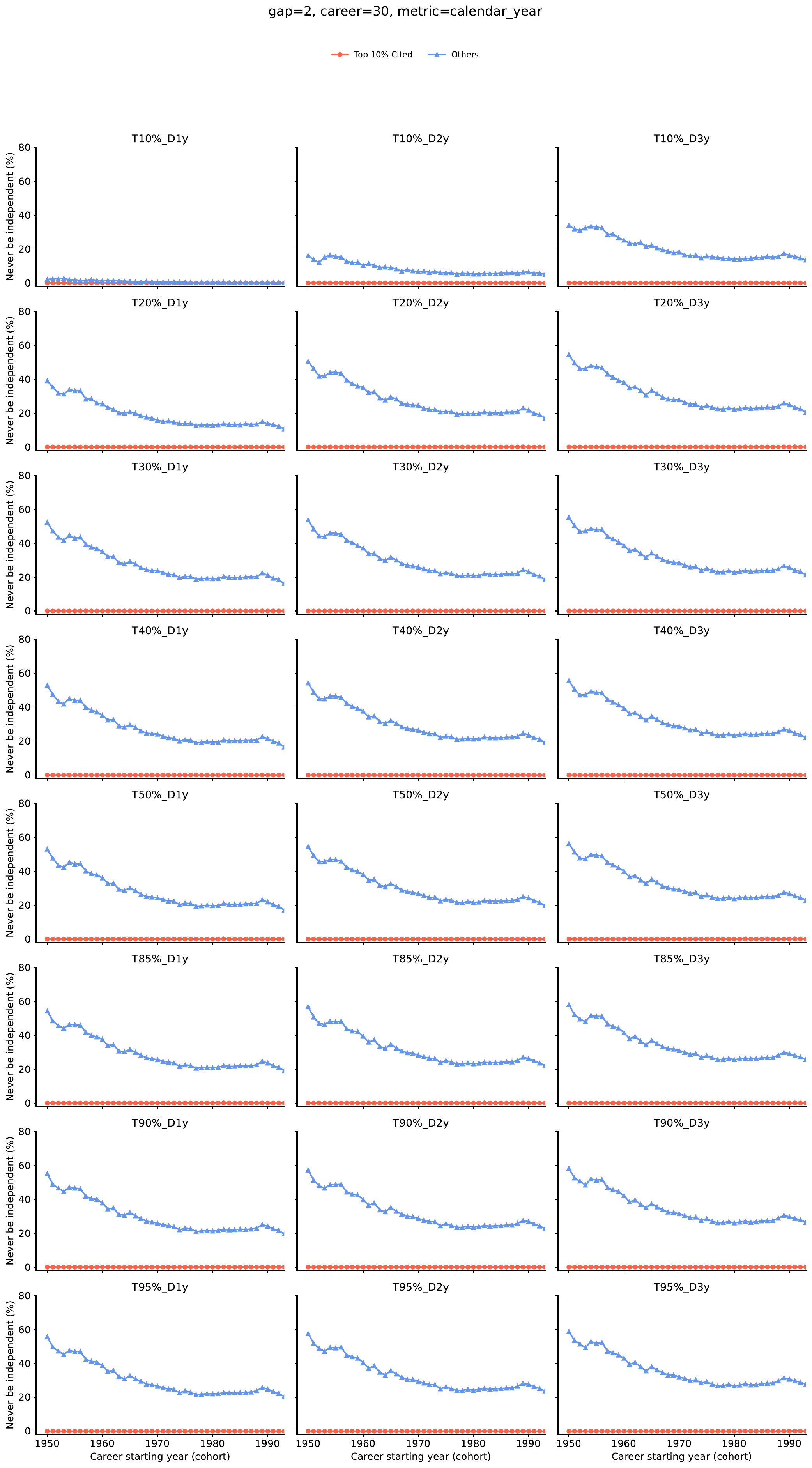}}
{S28}
{\textbf{Robustness of the differences in academic independence between highly cited and other scientists in Fig.~2c to a two-year career-gap threshold.}
Replication of the analysis in Fig.~2c comparing the top 10\% most-cited scientists with other scientists, using a two-year career-gap threshold and a 30-year career window, with career time measured in calendar years. All other definitions and analytical procedures are identical to those used in the main analysis.}

\suppfigure{\includegraphics[width=\linewidth,height=0.81\textheight,keepaspectratio]{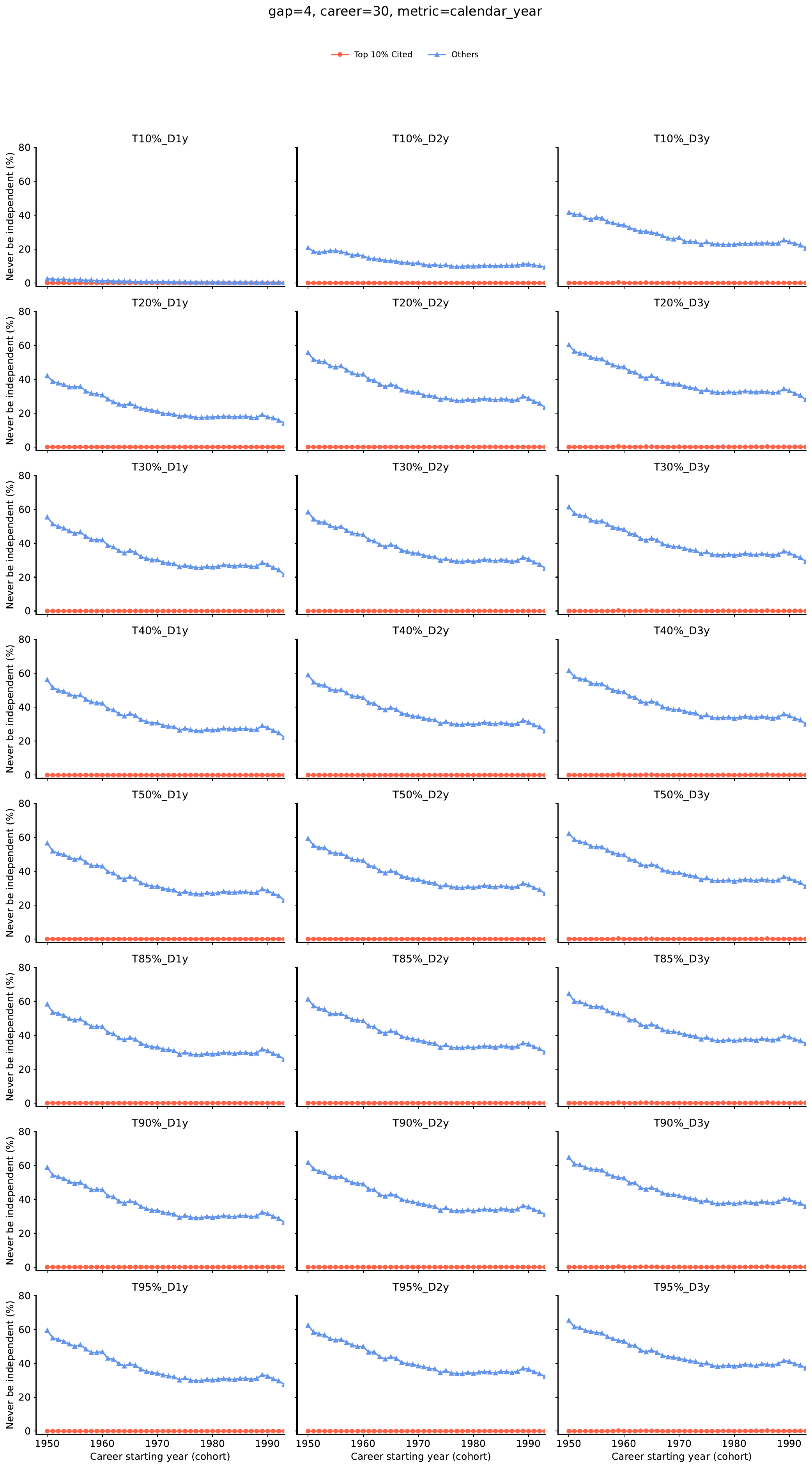}}
{S29}
{\textbf{Robustness of the differences in academic independence between highly cited and other scientists in Fig.~2c to a four-year career-gap threshold.}
Replication of the analysis in Fig.~2c comparing the top 10\% most-cited scientists with other scientists, using a four-year career-gap threshold and a 30-year career window, with career time measured in calendar years. All other definitions and analytical procedures are identical to those used in the main analysis.}

\suppfigure{\includegraphics[width=\linewidth,height=0.81\textheight,keepaspectratio]{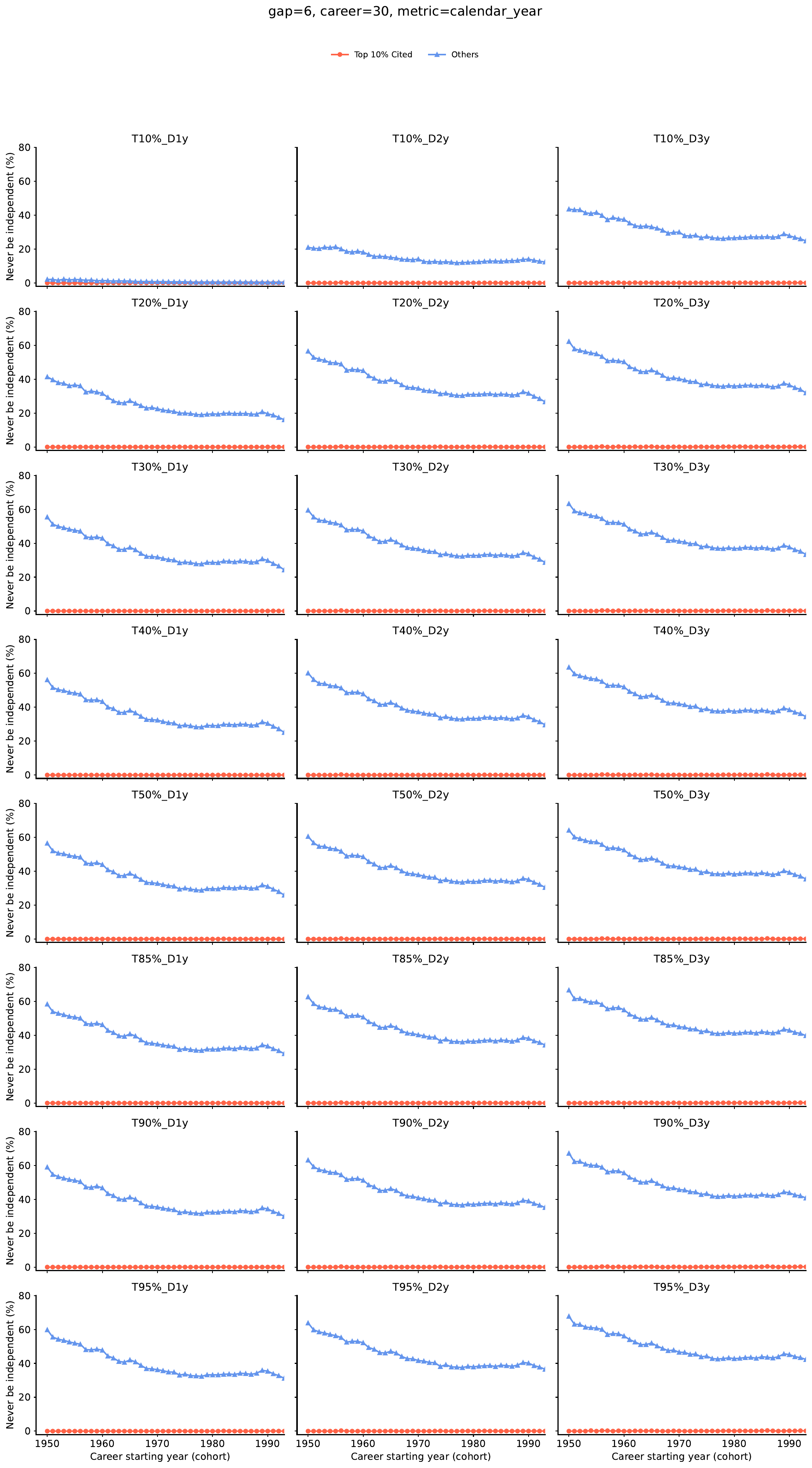}}
{S30}
{\textbf{Robustness of the differences in academic independence between highly cited and other scientists in Fig.~2c to a six-year career-gap threshold.}
Replication of the analysis in Fig.~2c comparing the top 10\% most-cited scientists with other scientists, using a six-year career-gap threshold and a 30-year career window, with career time measured in calendar years. All other definitions and analytical procedures are identical to those used in the main analysis.}

\suppfigure{\includegraphics[width=\linewidth,height=0.81\textheight,keepaspectratio]{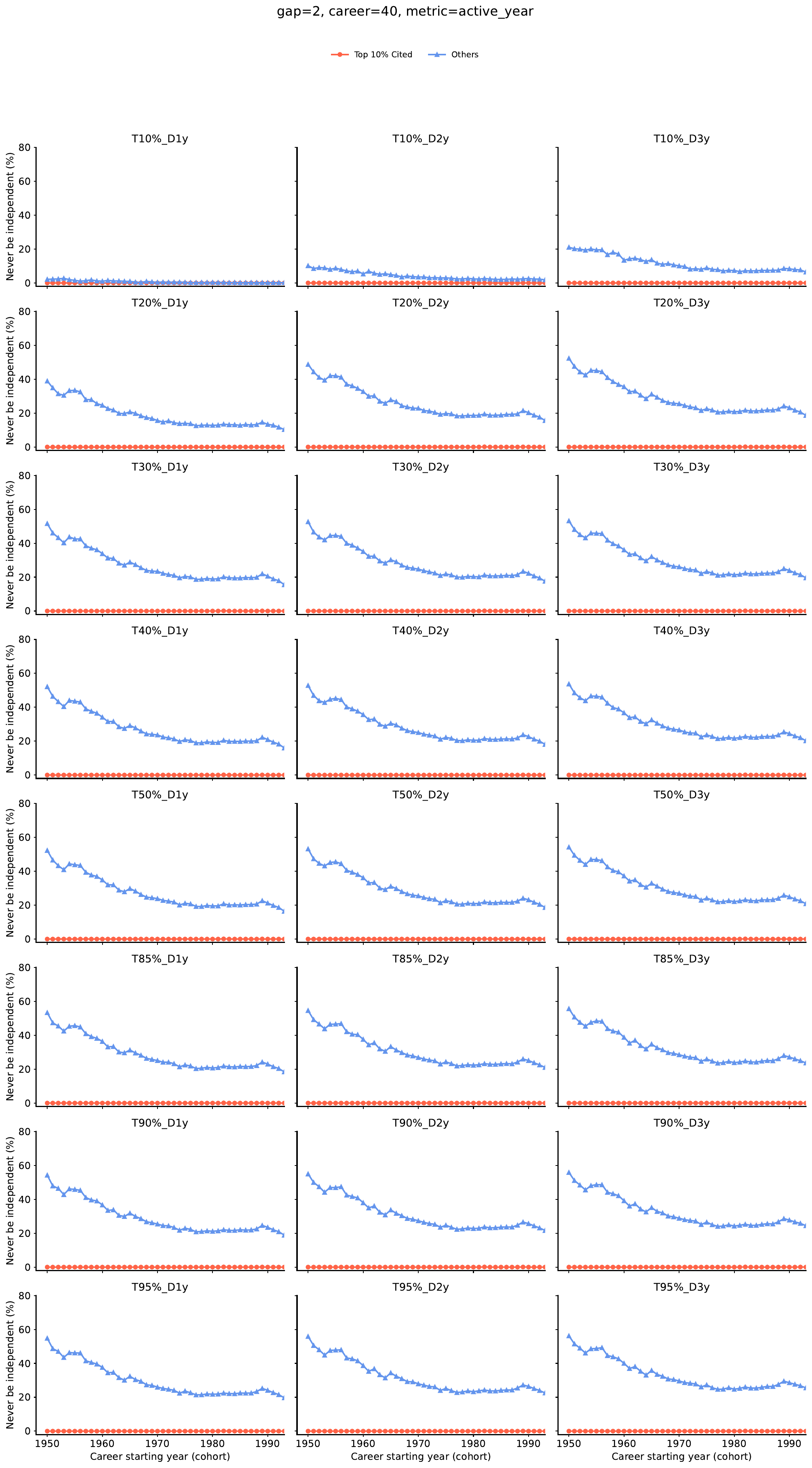}}
{S31}
{\textbf{Robustness of the differences in academic independence between highly cited and other scientists in Fig.~2c to a two-year career-gap threshold.}
Replication of the analysis in Fig.~2c comparing the top 10\% most-cited scientists with other scientists, using a two-year career-gap threshold and a 40-year career window, with career time measured in active years. All other definitions and analytical procedures are identical to those used in the main analysis.}

\suppfigure{\includegraphics[width=\linewidth,height=0.81\textheight,keepaspectratio]{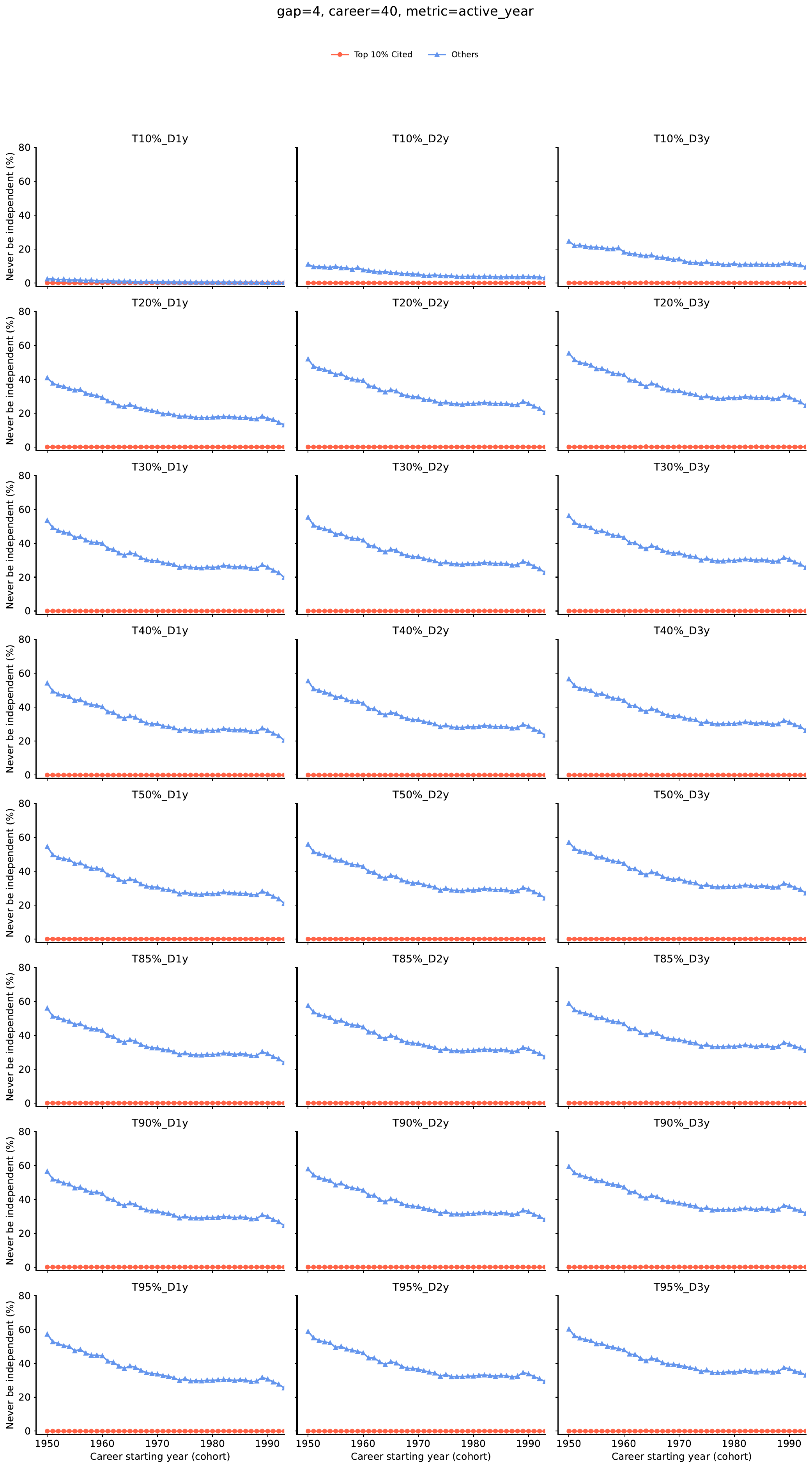}}
{S32}
{\textbf{Robustness of the differences in academic independence between highly cited and other scientists in Fig.~2c to a four-year career-gap threshold.}
Replication of the analysis in Fig.~2c comparing the top 10\% most-cited scientists with other scientists, using a four-year career-gap threshold and a 40-year career window, with career time measured in active years. All other definitions and analytical procedures are identical to those used in the main analysis.}

\suppfigure{\includegraphics[width=\linewidth,height=0.81\textheight,keepaspectratio]{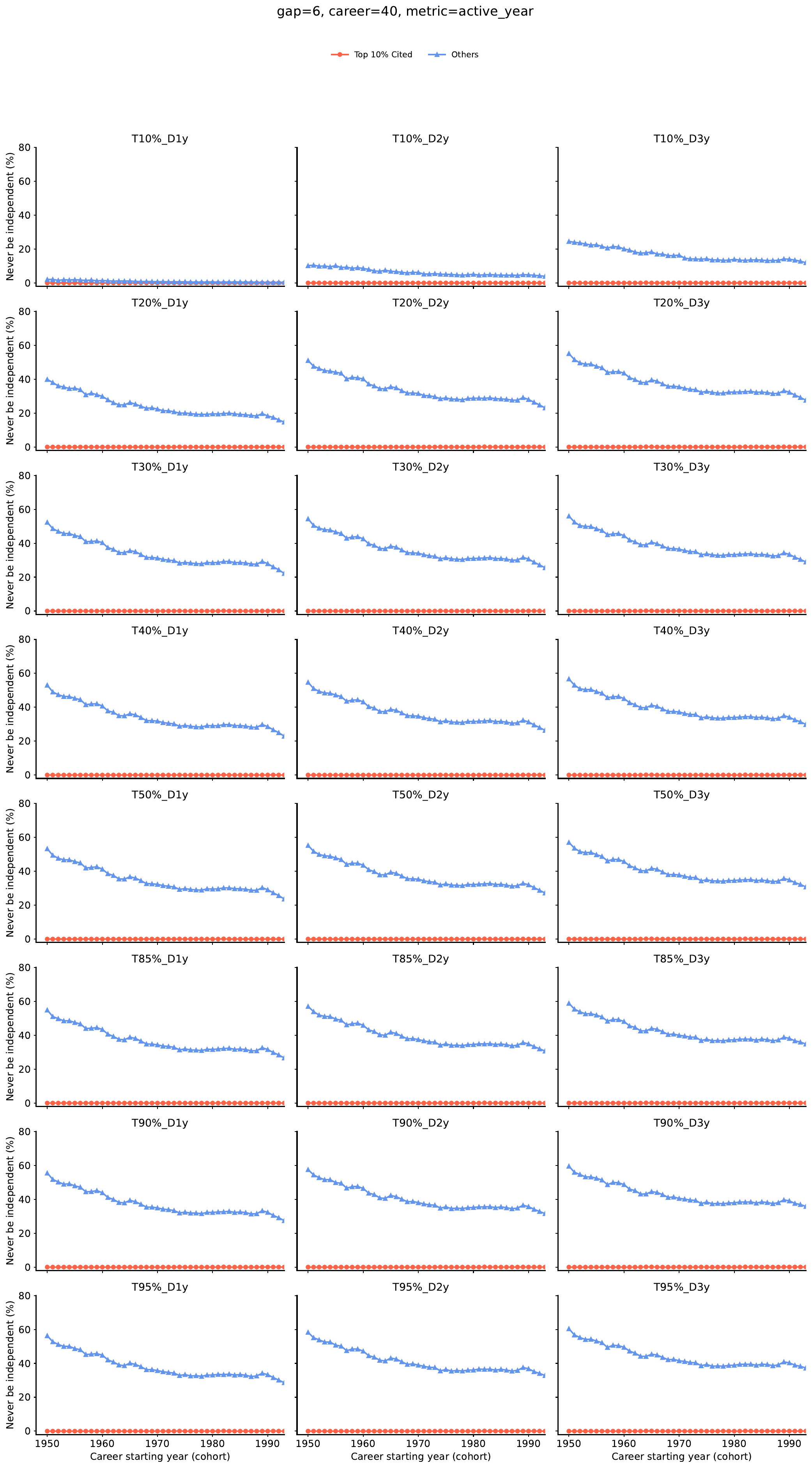}}
{S33}
{\textbf{Robustness of the differences in academic independence between highly cited and other scientists in Fig.~2c to a six-year career-gap threshold.}
Replication of the analysis in Fig.~2c comparing the top 10\% most-cited scientists with other scientists, using a six-year career-gap threshold and a 40-year career window, with career time measured in active years. All other definitions and analytical procedures are identical to those used in the main analysis.}

\suppfigure{\includegraphics[width=\linewidth,height=0.81\textheight,keepaspectratio]{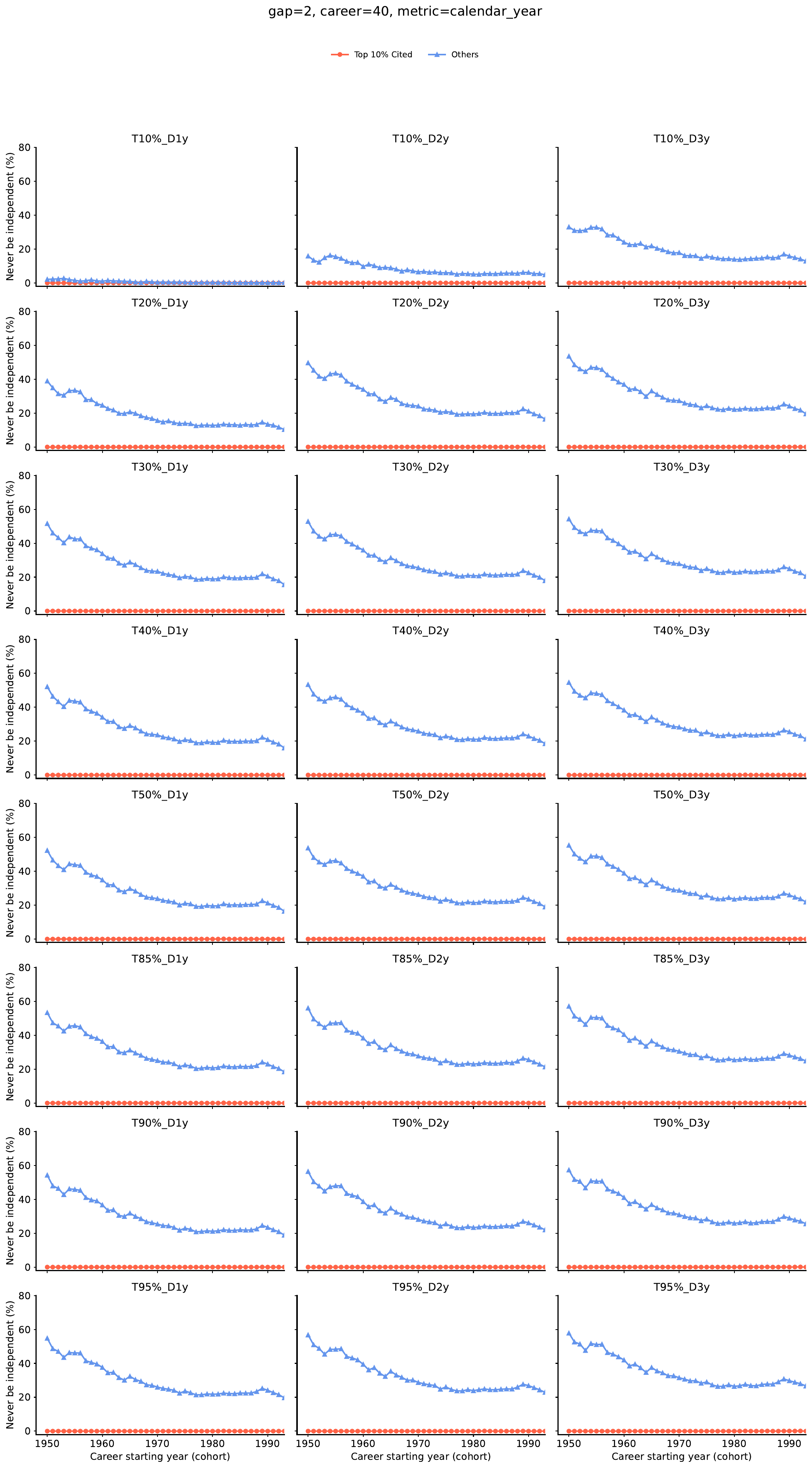}}
{S34}
{\textbf{Robustness of the differences in academic independence between highly cited and other scientists in Fig.~2c to a two-year career-gap threshold.}
Replication of the analysis in Fig.~2c comparing the top 10\% most-cited scientists with other scientists, using a two-year career-gap threshold and a 40-year career window, with career time measured in calendar years. All other definitions and analytical procedures are identical to those used in the main analysis.}

\suppfigure{\includegraphics[width=\linewidth,height=0.81\textheight,keepaspectratio]{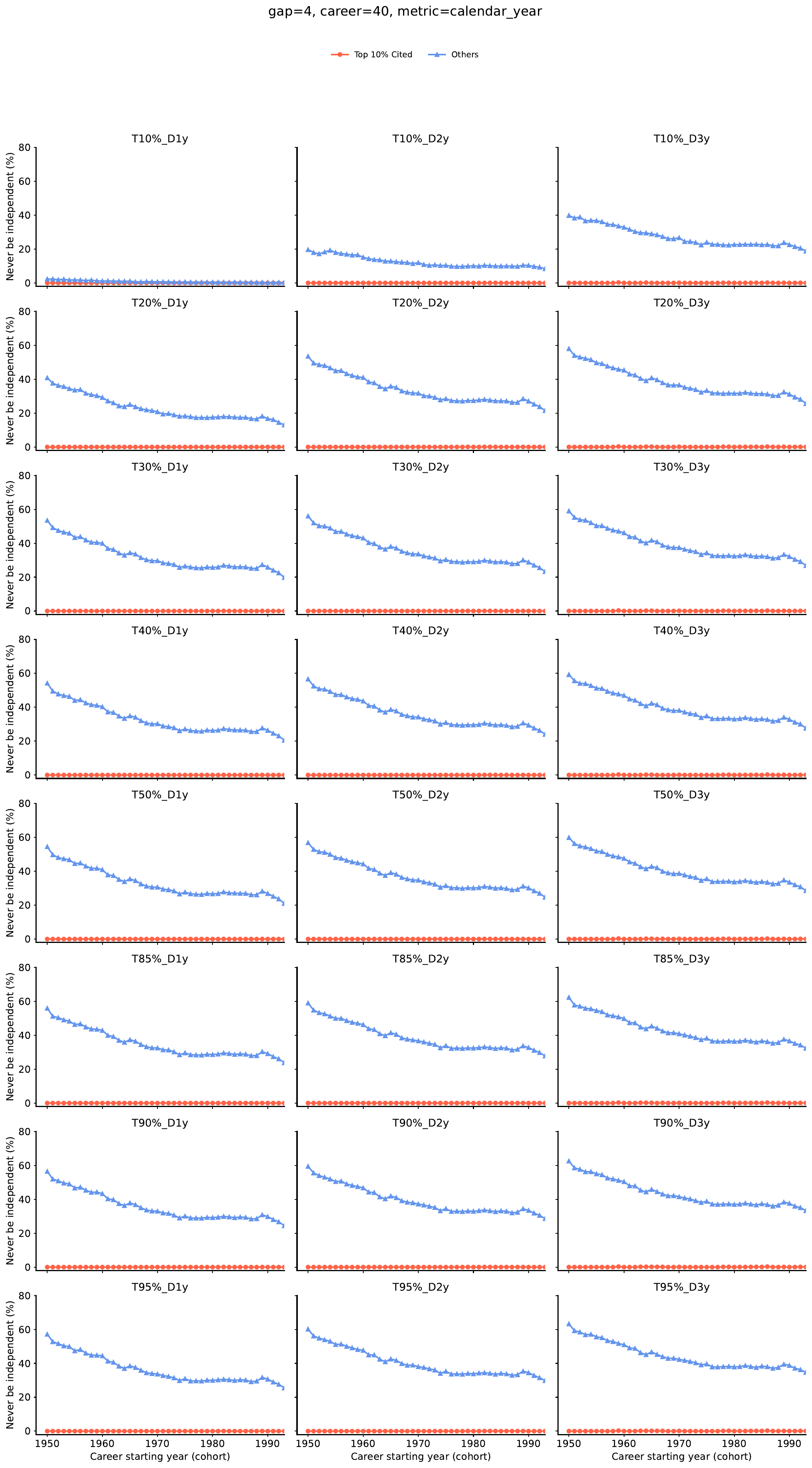}}
{S35}
{\textbf{Robustness of the differences in academic independence between highly cited and other scientists in Fig.~2c to a four-year career-gap threshold.}
Replication of the analysis in Fig.~2c comparing the top 10\% most-cited scientists with other scientists, using a four-year career-gap threshold and a 40-year career window, with career time measured in calendar years. All other definitions and analytical procedures are identical to those used in the main analysis.}

\suppfigure{\includegraphics[width=\linewidth,height=0.81\textheight,keepaspectratio]{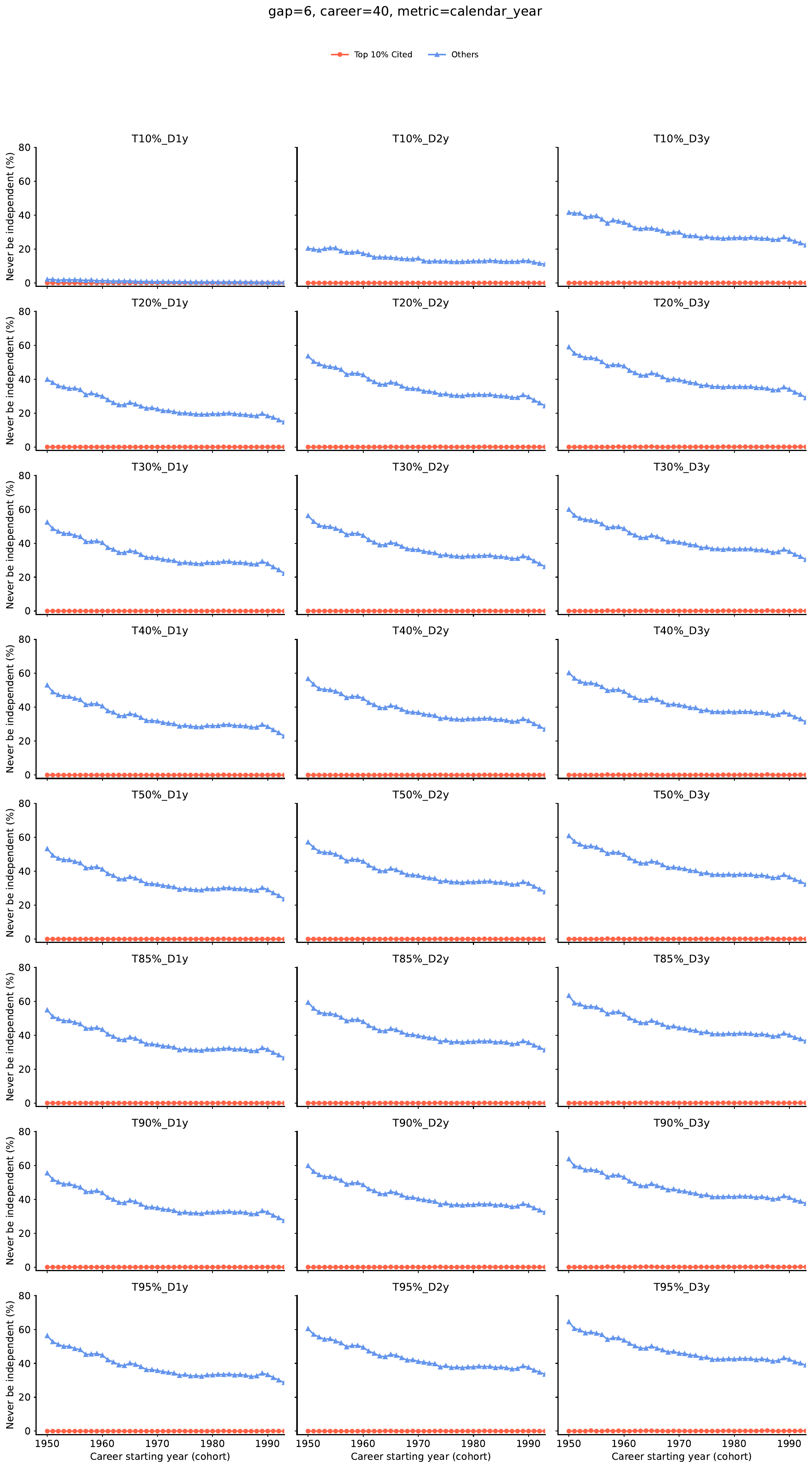}}
{S36}
{\textbf{Robustness of the differences in academic independence between highly cited and other scientists in Fig.~2c to a six-year career-gap threshold.}
Replication of the analysis in Fig.~2c comparing the top 10\% most-cited scientists with other scientists, using a six-year career-gap threshold and a 40-year career window, with career time measured in calendar years. All other definitions and analytical procedures are identical to those used in the main analysis.}

\suppfigure{\includegraphics[width=\linewidth,height=0.81\textheight,keepaspectratio]{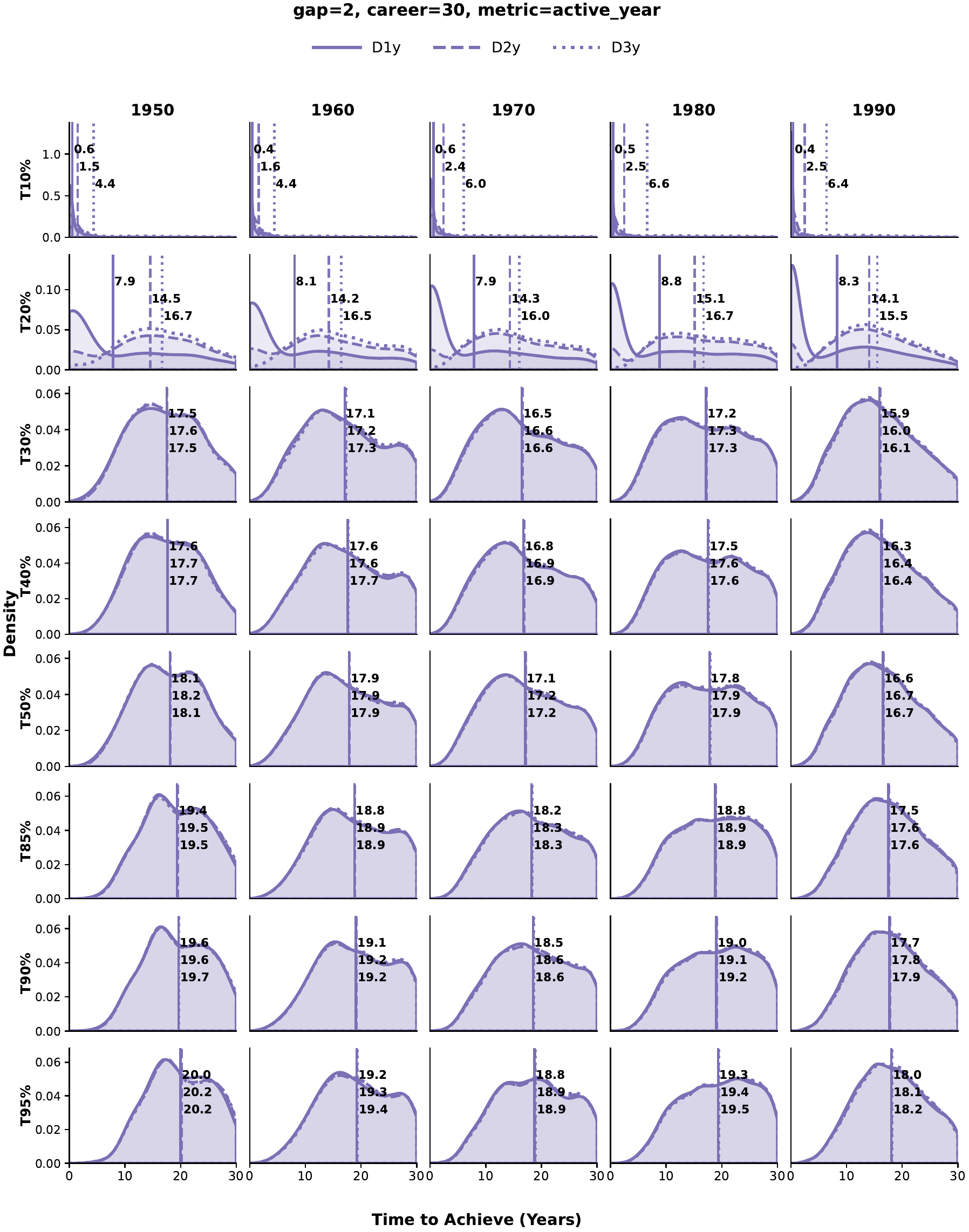}}
{S37}
{\textbf{Robustness of the distribution of time to academic independence in Fig.~3 to a two-year career-gap threshold.}
Replication of the analysis in Fig.~3 using a two-year career-gap threshold and a 30-year career window, with career time measured in active years. All other definitions and analytical procedures are identical to those used in the main analysis.}

\suppfigure{\includegraphics[width=\linewidth,height=0.81\textheight,keepaspectratio]{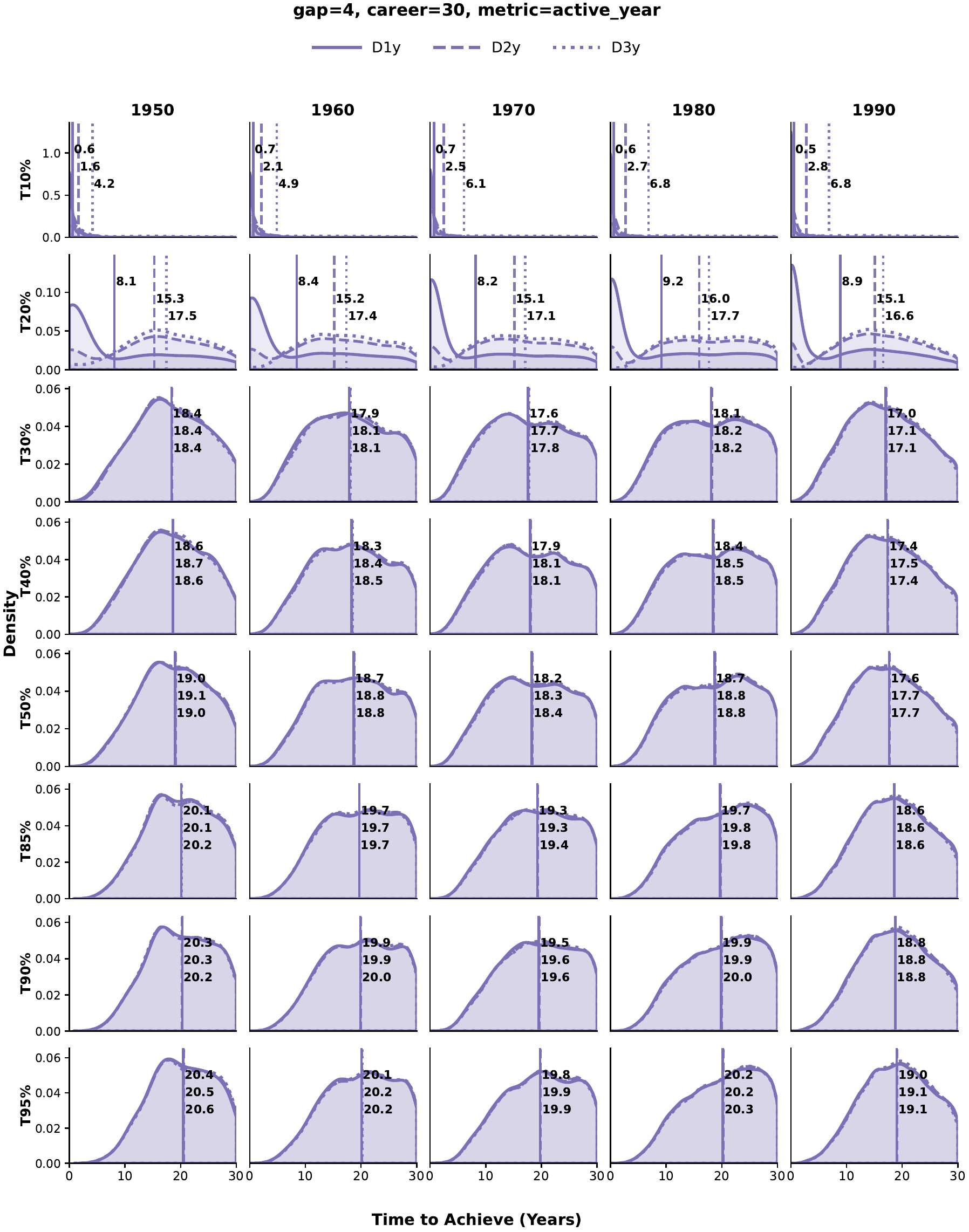}}
{S38}
{\textbf{Robustness of the distribution of time to academic independence in Fig.~3 to a four-year career-gap threshold.}
Replication of the analysis in Fig.~3 using a four-year career-gap threshold and a 30-year career window, with career time measured in active years. All other definitions and analytical procedures are identical to those used in the main analysis.}

\suppfigure{\includegraphics[width=\linewidth,height=0.81\textheight,keepaspectratio]{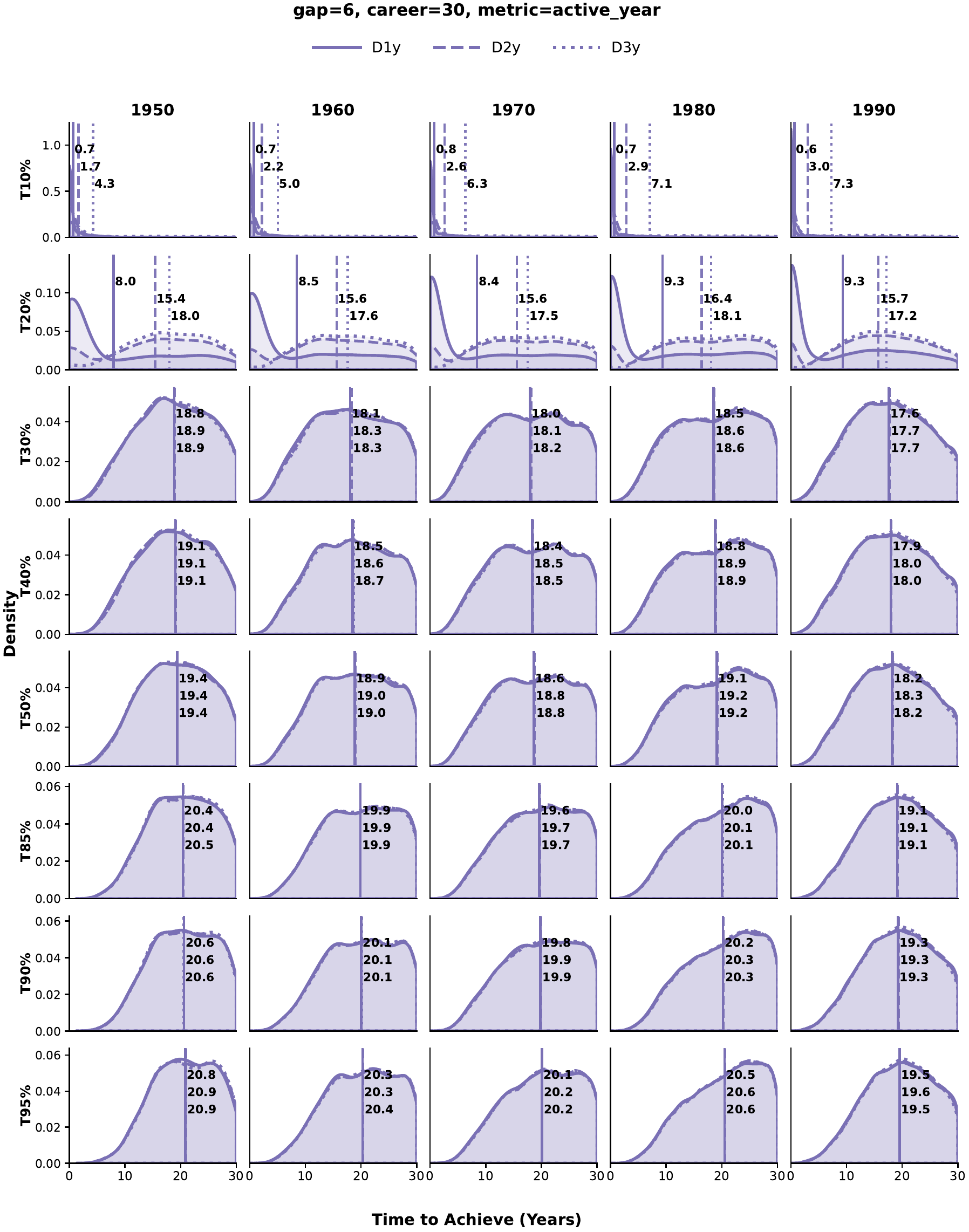}}
{S39}
{\textbf{Robustness of the distribution of time to academic independence in Fig.~3 to a six-year career-gap threshold.}
Replication of the analysis in Fig.~3 using a six-year career-gap threshold and a 30-year career window, with career time measured in active years. All other definitions and analytical procedures are identical to those used in the main analysis.}

\suppfigure{\includegraphics[width=\linewidth,height=0.81\textheight,keepaspectratio]{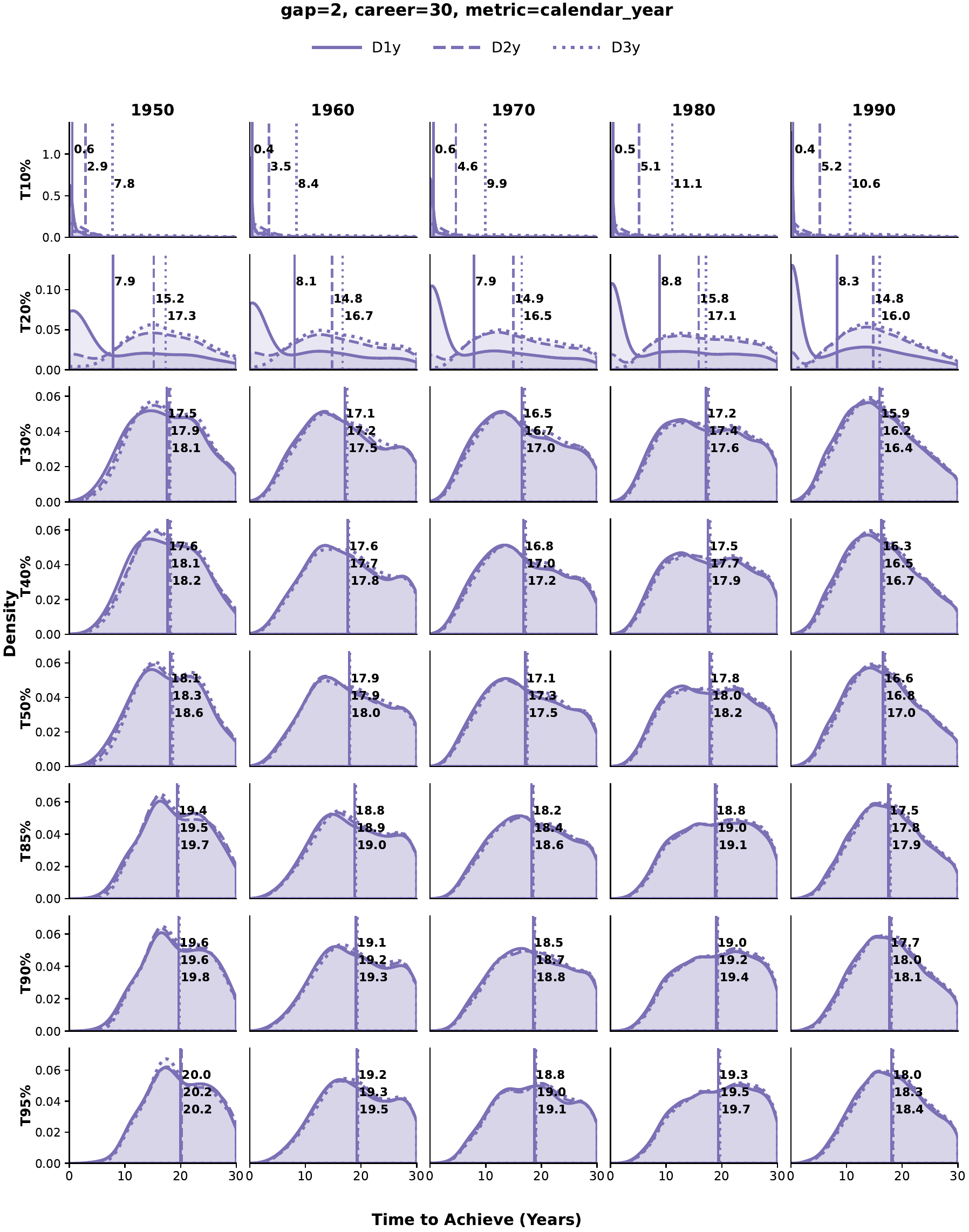}}
{S40}
{\textbf{Robustness of the distribution of time to academic independence in Fig.~3 to a two-year career-gap threshold.}
Replication of the analysis in Fig.~3 using a two-year career-gap threshold and a 30-year career window, with career time measured in calendar years. All other definitions and analytical procedures are identical to those used in the main analysis.}

\suppfigure{\includegraphics[width=\linewidth,height=0.81\textheight,keepaspectratio]{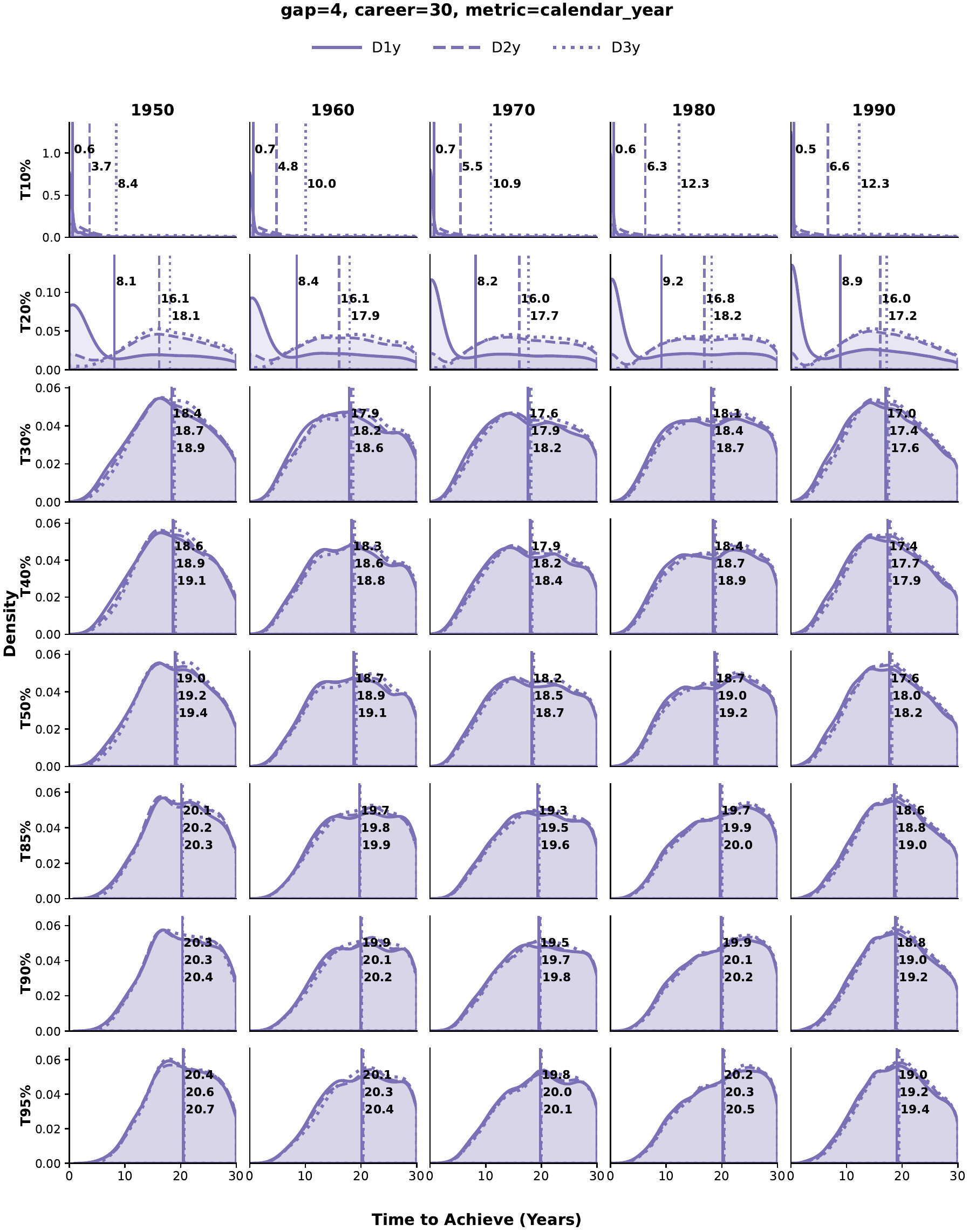}}
{S41}
{\textbf{Robustness of the distribution of time to academic independence in Fig.~3 to a four-year career-gap threshold.}
Replication of the analysis in Fig.~3 using a four-year career-gap threshold and a 30-year career window, with career time measured in calendar years. All other definitions and analytical procedures are identical to those used in the main analysis.}

\suppfigure{\includegraphics[width=\linewidth,height=0.81\textheight,keepaspectratio]{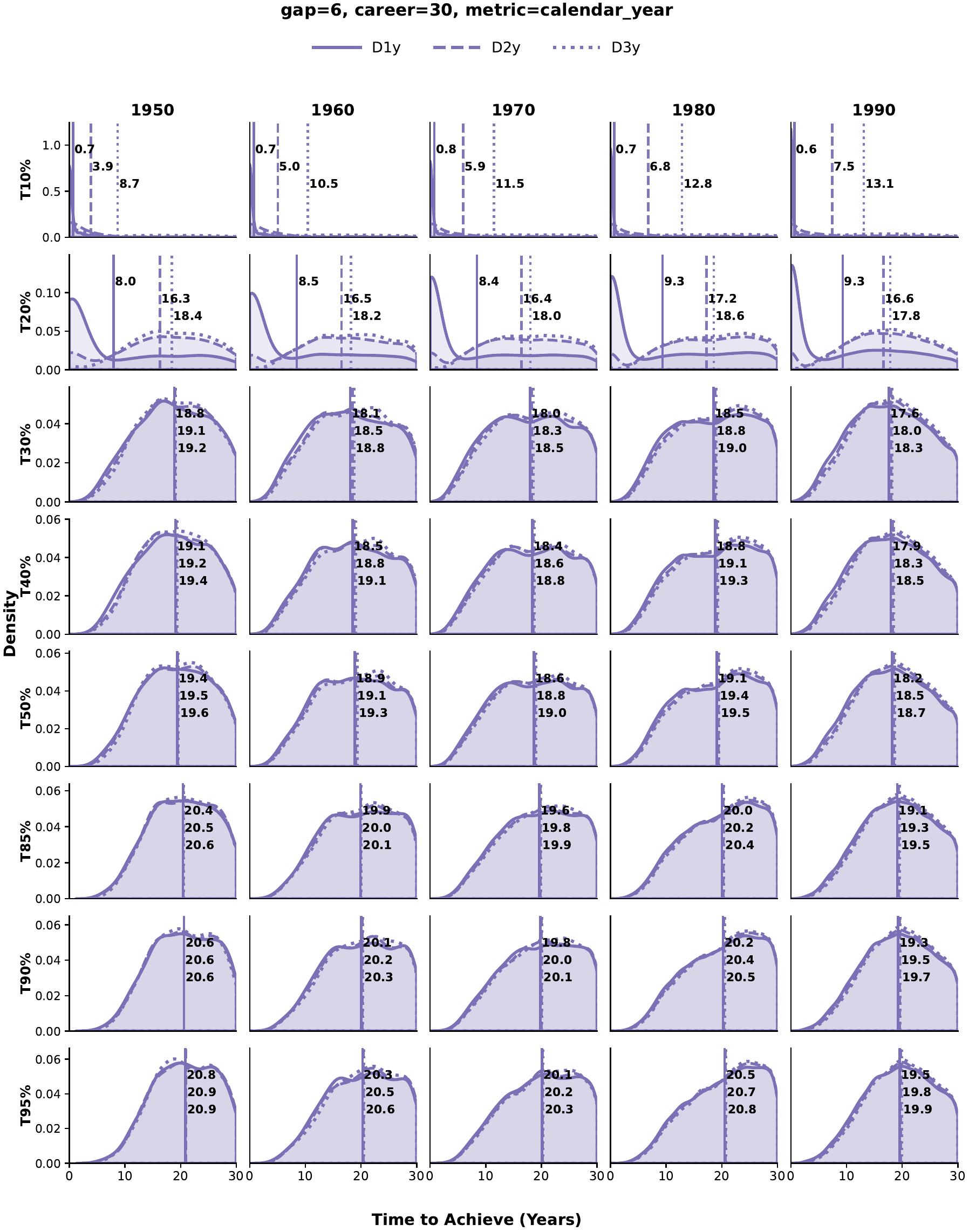}}
{S42}
{\textbf{Robustness of the distribution of time to academic independence in Fig.~3 to a six-year career-gap threshold.}
Replication of the analysis in Fig.~3 using a six-year career-gap threshold and a 30-year career window, with career time measured in calendar years. All other definitions and analytical procedures are identical to those used in the main analysis.}

\suppfigure{\includegraphics[width=\linewidth,height=0.81\textheight,keepaspectratio]{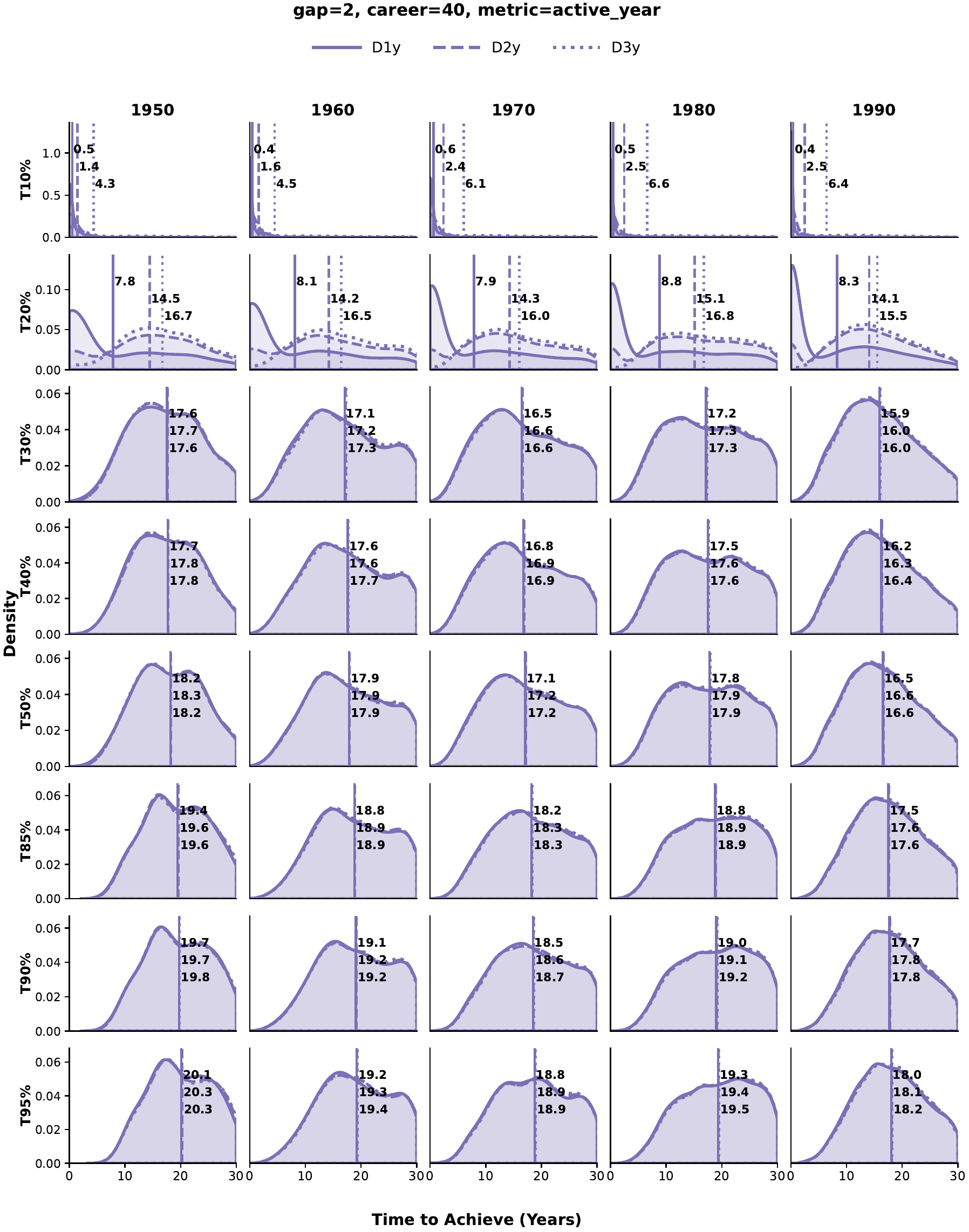}}
{S43}
{\textbf{Robustness of the distribution of time to academic independence in Fig.~3 to a two-year career-gap threshold.}
Replication of the analysis in Fig.~3 using a two-year career-gap threshold and a 40-year career window, with career time measured in active years. All other definitions and analytical procedures are identical to those used in the main analysis.}

\suppfigure{\includegraphics[width=\linewidth,height=0.81\textheight,keepaspectratio]{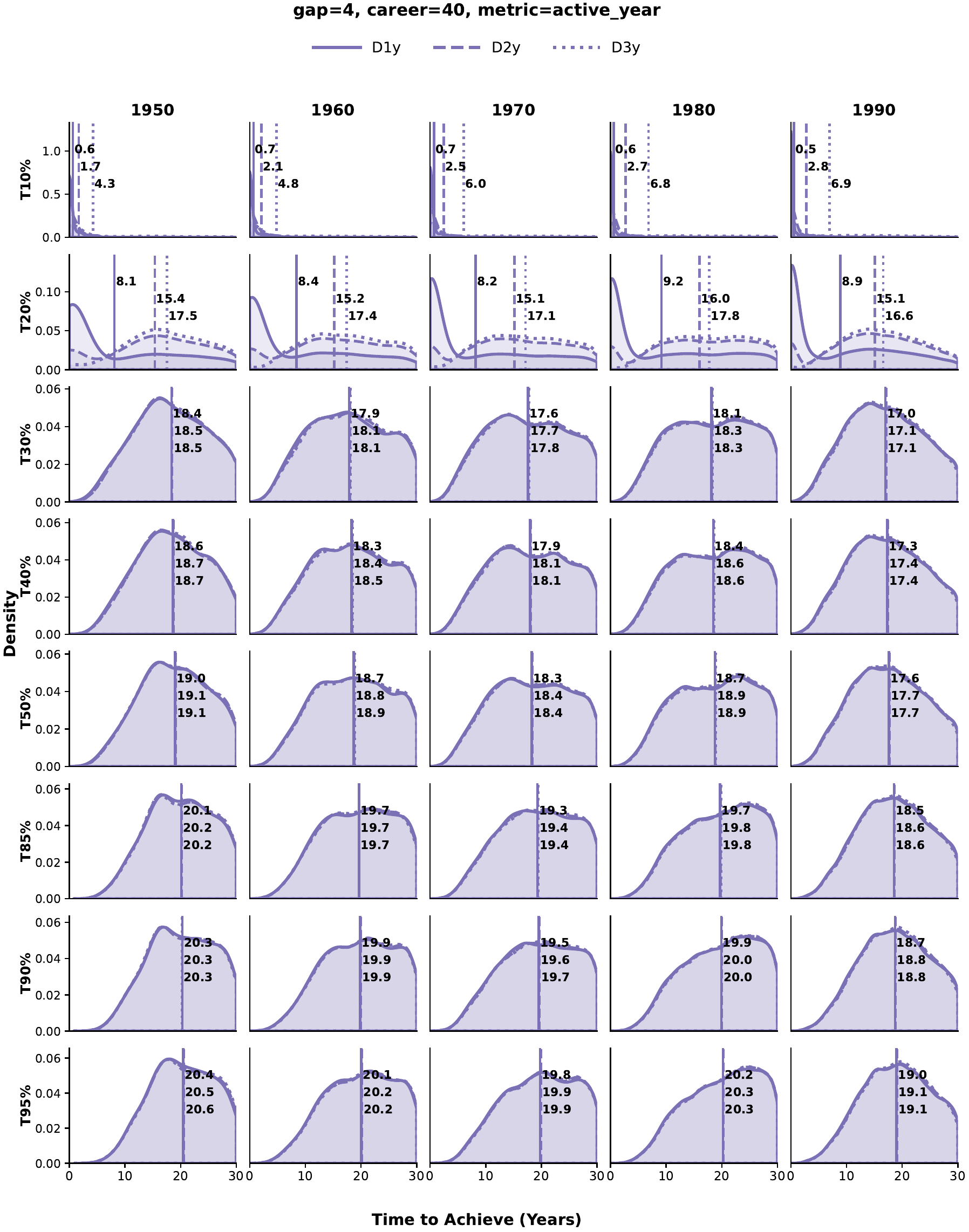}}
{S44}
{\textbf{Robustness of the distribution of time to academic independence in Fig.~3 to a four-year career-gap threshold.}
Replication of the analysis in Fig.~3 using a four-year career-gap threshold and a 40-year career window, with career time measured in active years. All other definitions and analytical procedures are identical to those used in the main analysis.}

\suppfigure{\includegraphics[width=\linewidth,height=0.81\textheight,keepaspectratio]{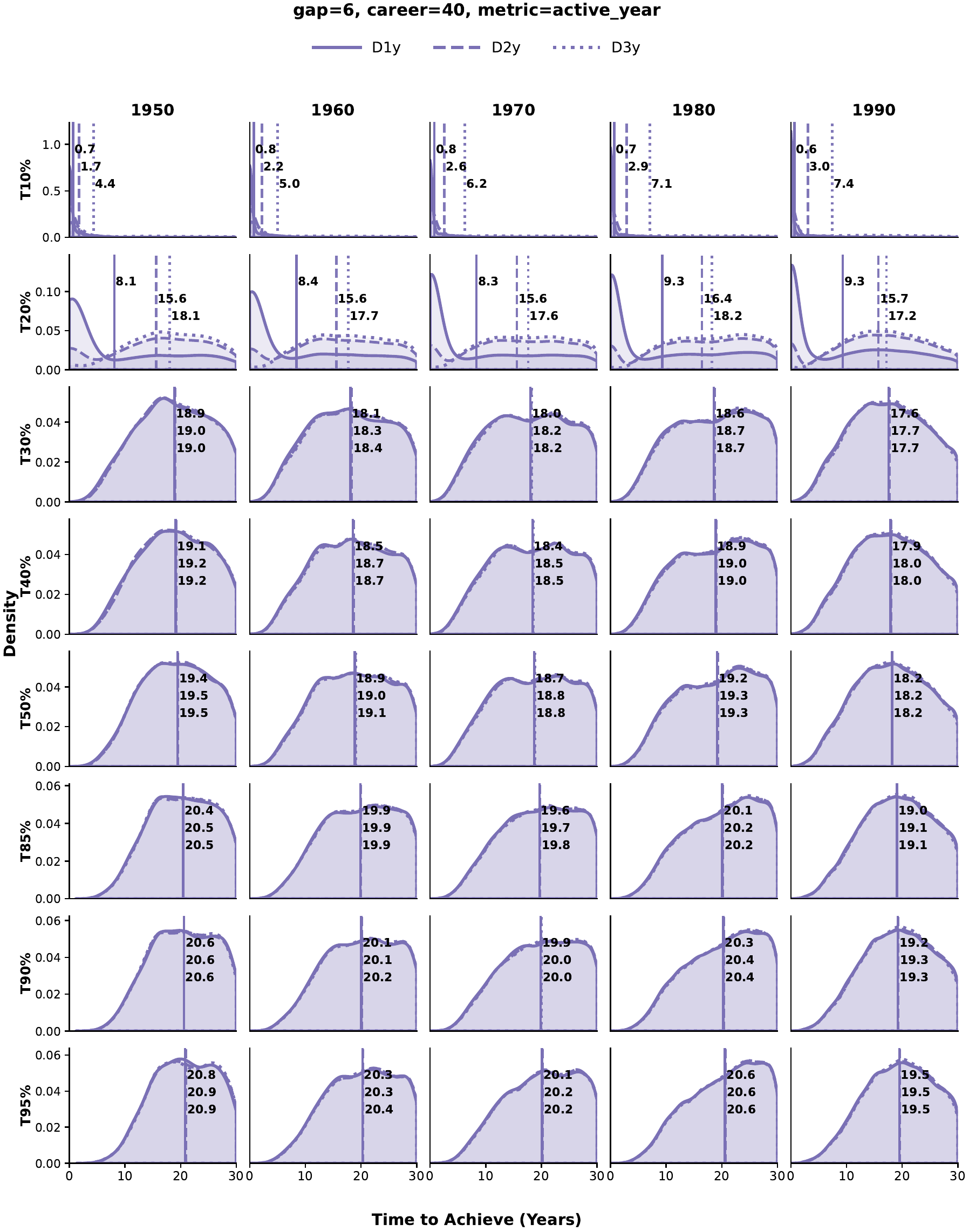}}
{S45}
{\textbf{Robustness of the distribution of time to academic independence in Fig.~3 to a six-year career-gap threshold.}
Replication of the analysis in Fig.~3 using a six-year career-gap threshold and a 40-year career window, with career time measured in active years. All other definitions and analytical procedures are identical to those used in the main analysis.}

\suppfigure{\includegraphics[width=\linewidth,height=0.81\textheight,keepaspectratio]{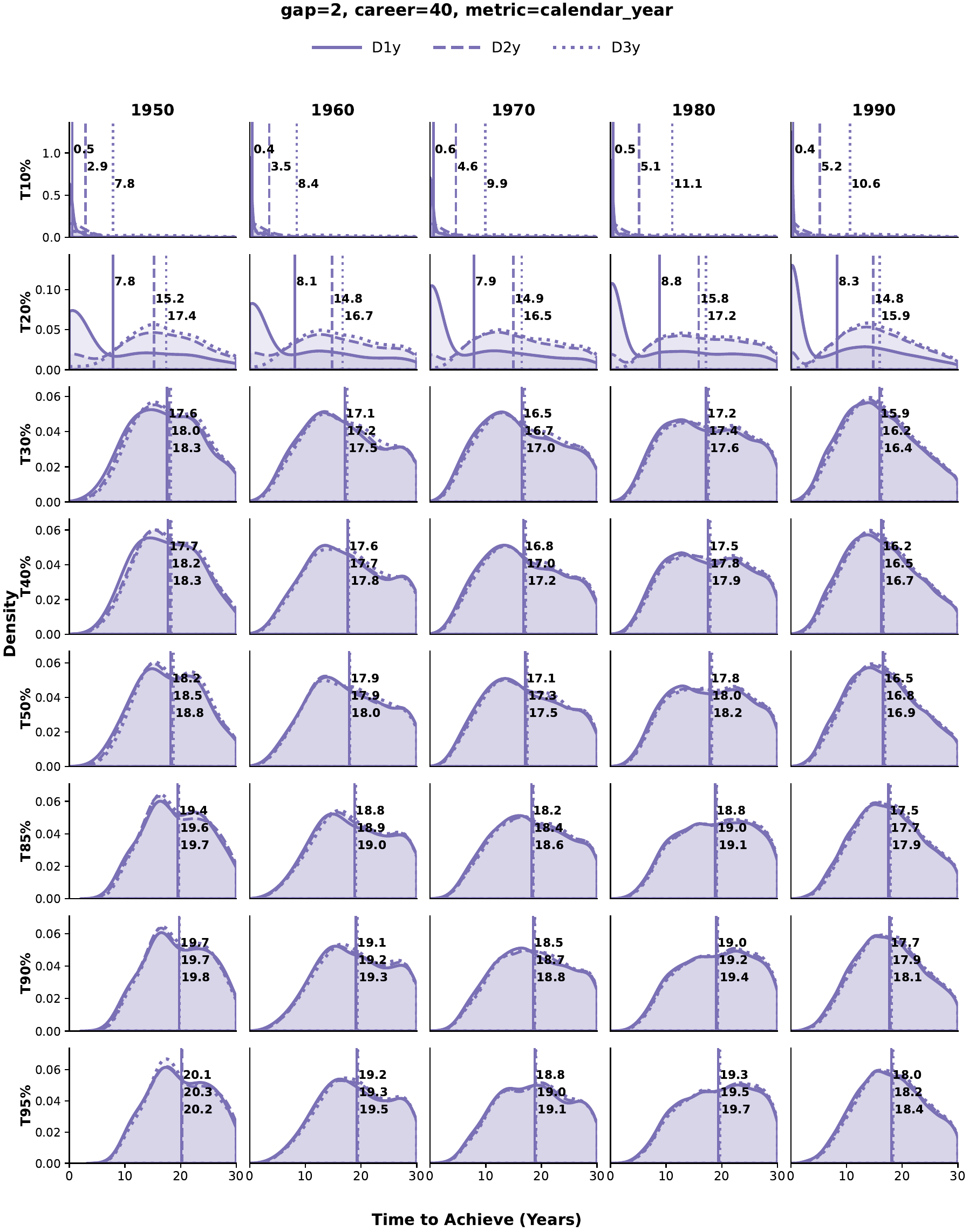}}
{S46}
{\textbf{Robustness of the distribution of time to academic independence in Fig.~3 to a two-year career-gap threshold.}
Replication of the analysis in Fig.~3 using a two-year career-gap threshold and a 40-year career window, with career time measured in calendar years. All other definitions and analytical procedures are identical to those used in the main analysis.}

\suppfigure{\includegraphics[width=\linewidth,height=0.81\textheight,keepaspectratio]{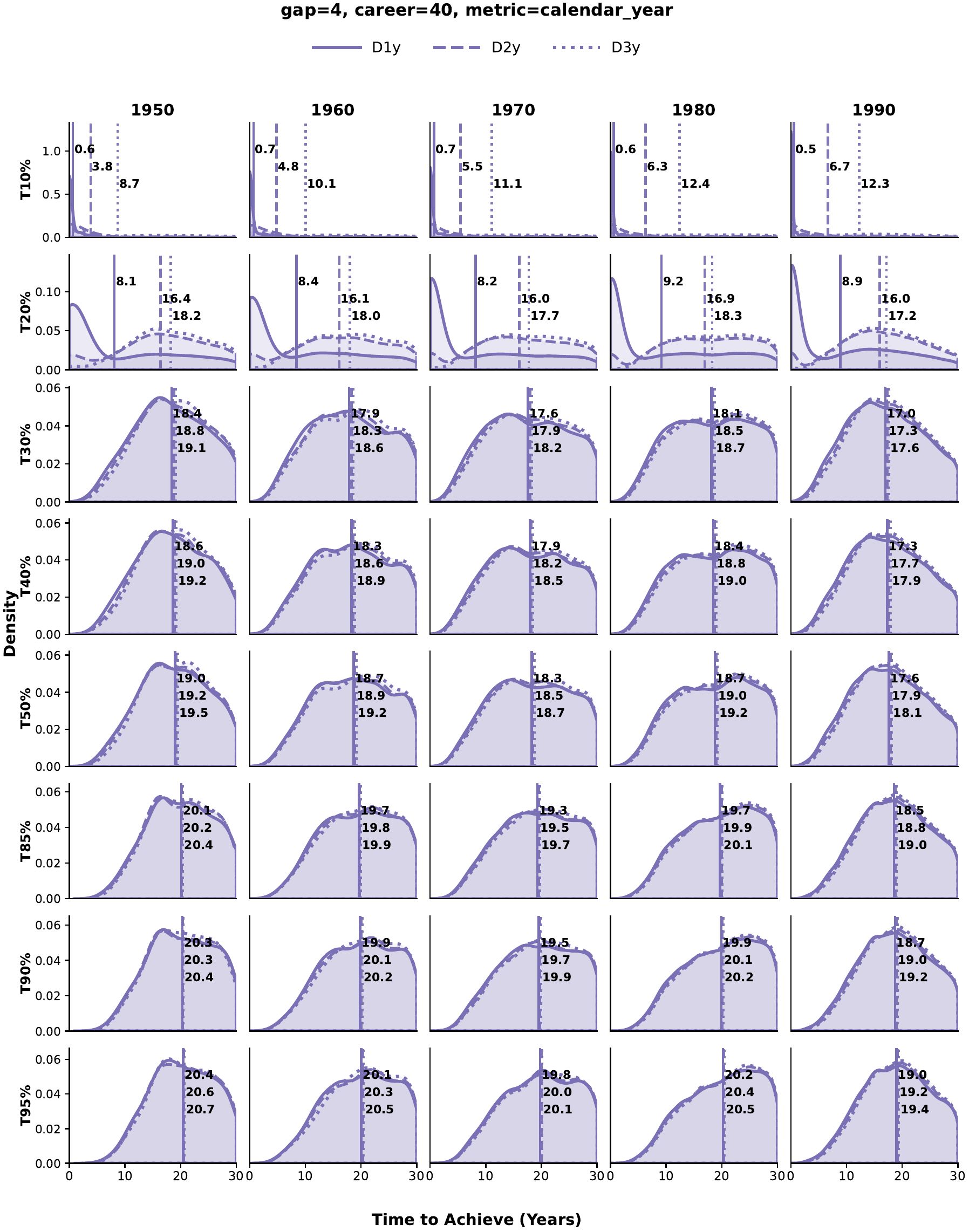}}
{S47}
{\textbf{Robustness of the distribution of time to academic independence in Fig.~3 to a four-year career-gap threshold.}
Replication of the analysis in Fig.~3 using a four-year career-gap threshold and a 40-year career window, with career time measured in calendar years. All other definitions and analytical procedures are identical to those used in the main analysis.}

\suppfigure{\includegraphics[width=\linewidth,height=0.81\textheight,keepaspectratio]{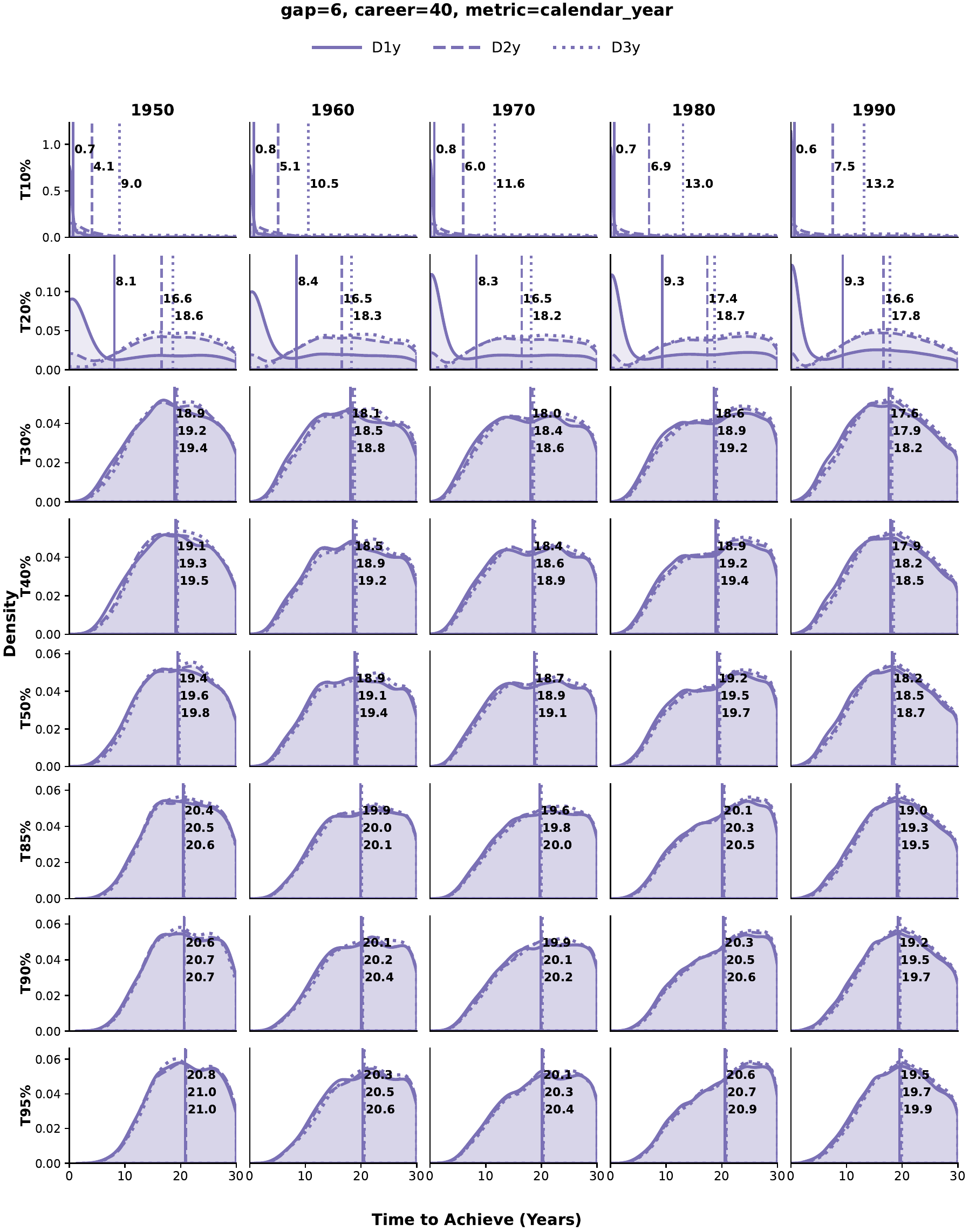}}
{S48}
{\textbf{Robustness of the distribution of time to academic independence in Fig.~3 to a six-year career-gap threshold.}
Replication of the analysis in Fig.~3 using a six-year career-gap threshold and a 40-year career window, with career time measured in calendar years. All other definitions and analytical procedures are identical to those used in the main analysis.}

\suppfigure{\includegraphics[width=\linewidth,height=0.81\textheight,keepaspectratio]{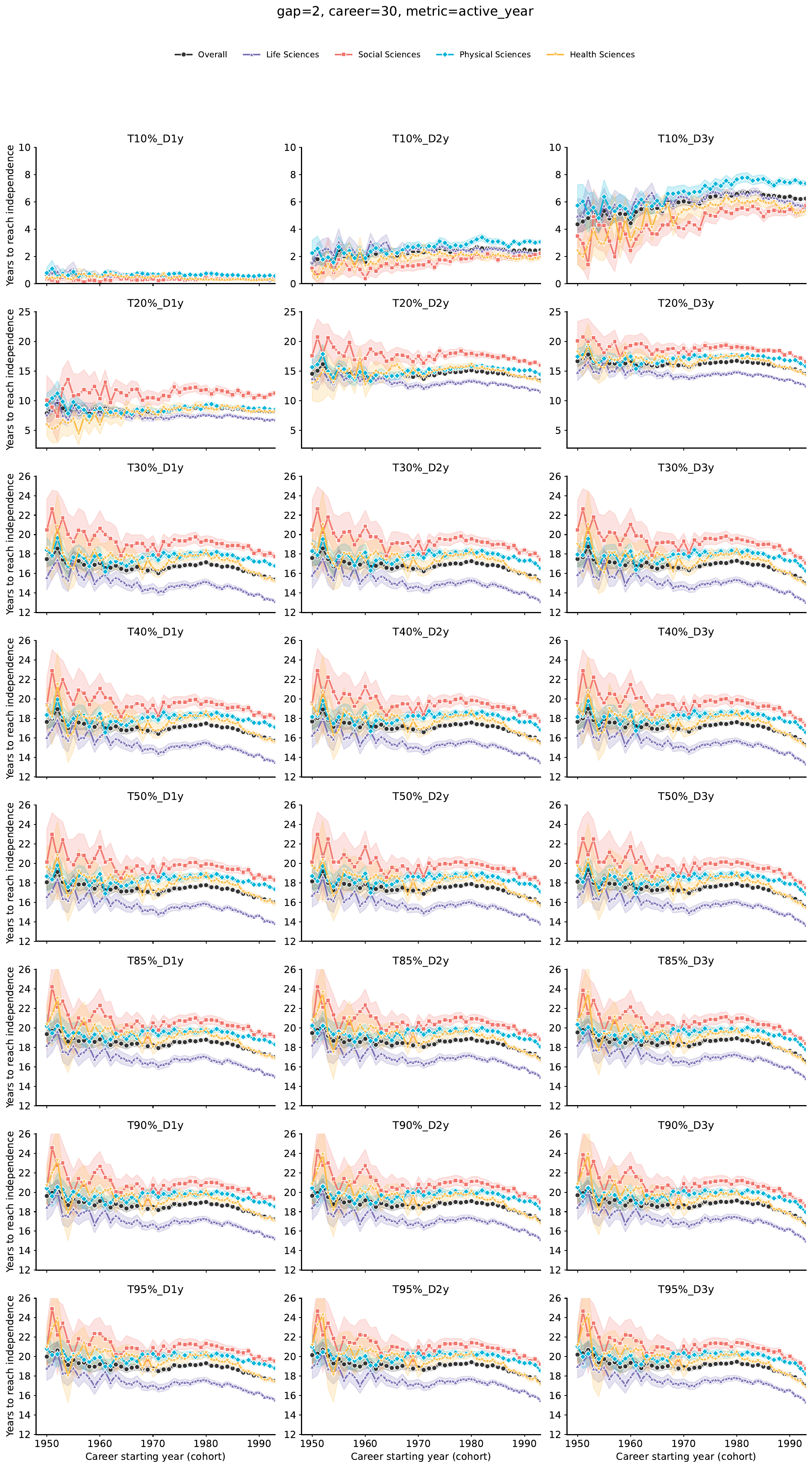}}
{S49}
{\textbf{Robustness of disciplinary differences in time to reach academic independence in Fig.~\ref{fig:Figure5}a: two-year gap, 30-year career window, and active-year career time.} Replication of the analysis in Fig.~\ref{fig:Figure5}a under the indicated parameter specification. All other definitions and analytical procedures are identical to those used in the main analysis.}

\suppfigure{\includegraphics[width=\linewidth,height=0.81\textheight,keepaspectratio]{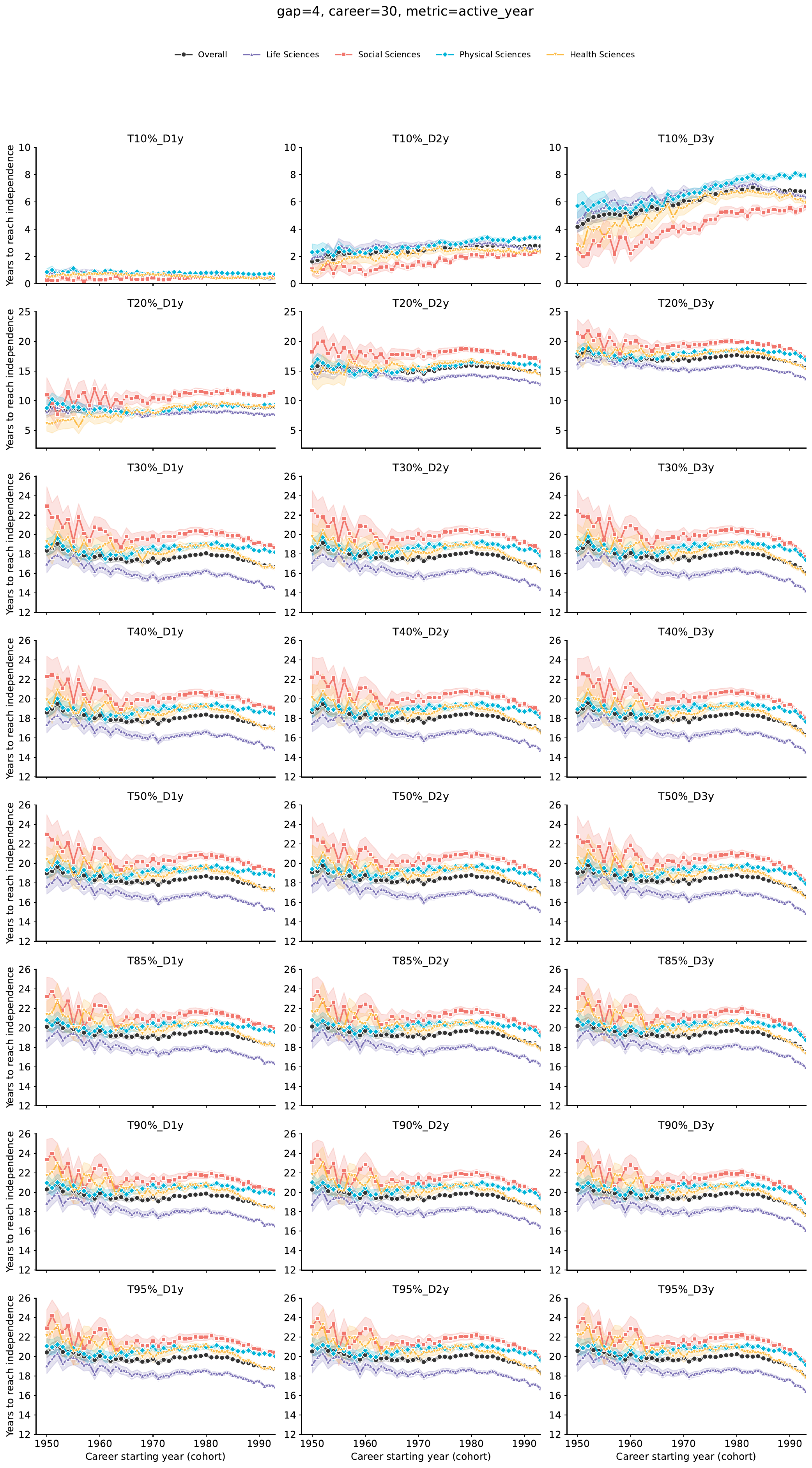}}
{S50}
{\textbf{Robustness of disciplinary differences in time to reach academic independence in Fig.~\ref{fig:Figure5}a: four-year gap, 30-year career window, and active-year career time.} Replication of the analysis in Fig.~\ref{fig:Figure5}a under the indicated parameter specification. All other definitions and analytical procedures are identical to those used in the main analysis.}

\suppfigure{\includegraphics[width=\linewidth,height=0.81\textheight,keepaspectratio]{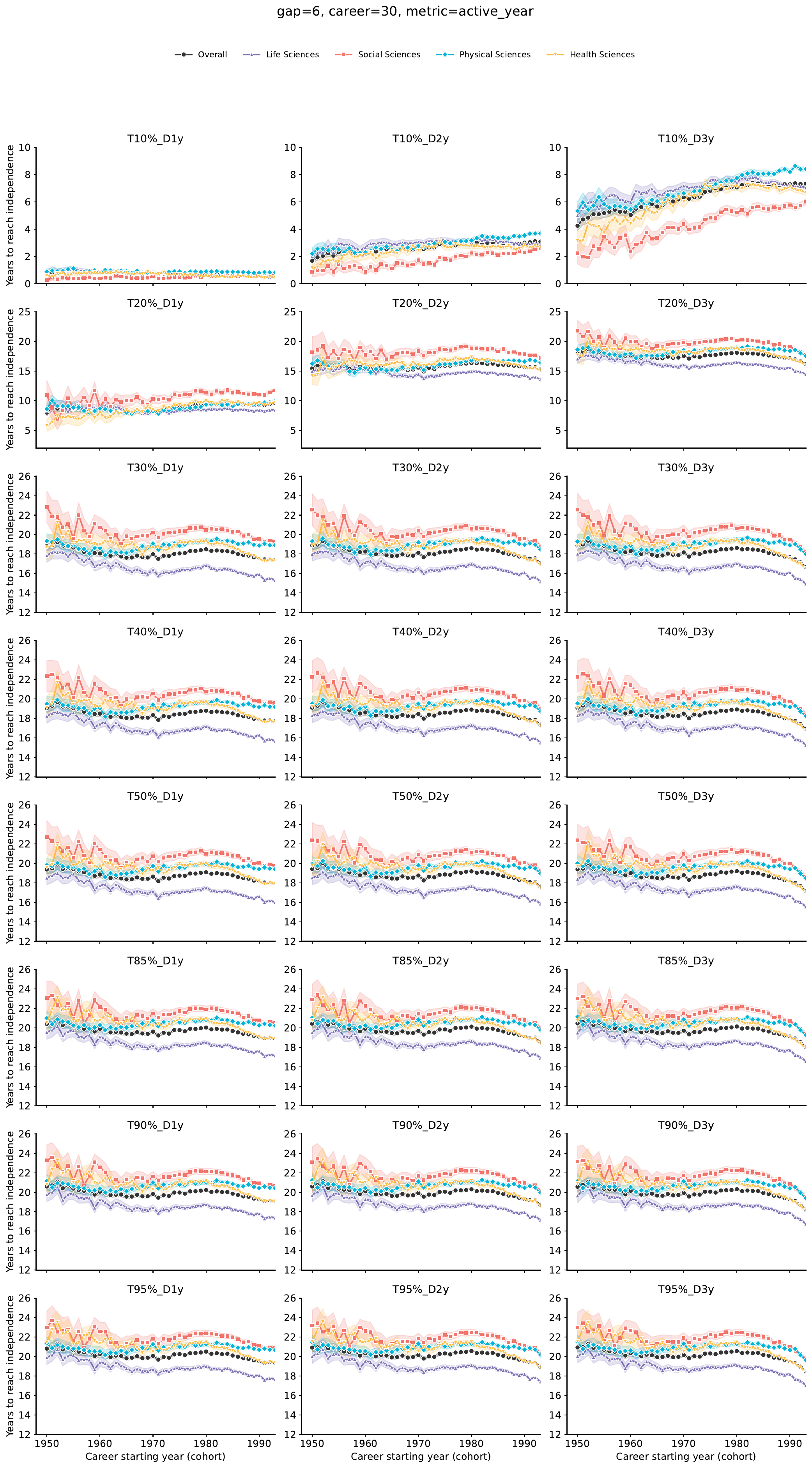}}
{S51}
{\textbf{Robustness of disciplinary differences in time to reach academic independence in Fig.~\ref{fig:Figure5}a: six-year gap, 30-year career window, and active-year career time.} Replication of the analysis in Fig.~\ref{fig:Figure5}a under the indicated parameter specification. All other definitions and analytical procedures are identical to those used in the main analysis.}

\suppfigure{\includegraphics[width=\linewidth,height=0.81\textheight,keepaspectratio]{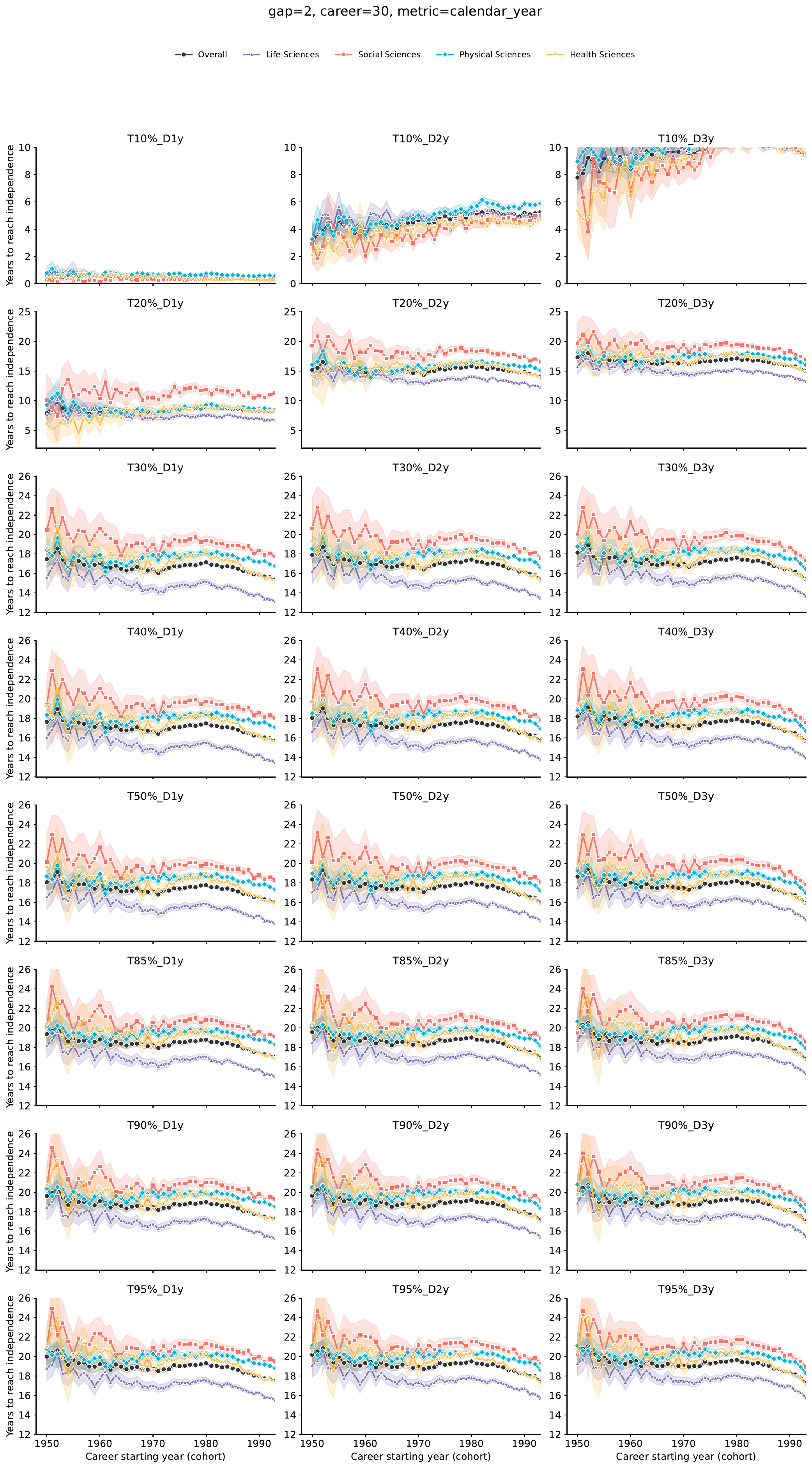}}
{S52}
{\textbf{Robustness of disciplinary differences in time to reach academic independence in Fig.~\ref{fig:Figure5}a: two-year gap, 30-year career window, and calendar-year career time.} Replication of the analysis in Fig.~\ref{fig:Figure5}a under the indicated parameter specification. All other definitions and analytical procedures are identical to those used in the main analysis.}

\suppfigure{\includegraphics[width=\linewidth,height=0.81\textheight,keepaspectratio]{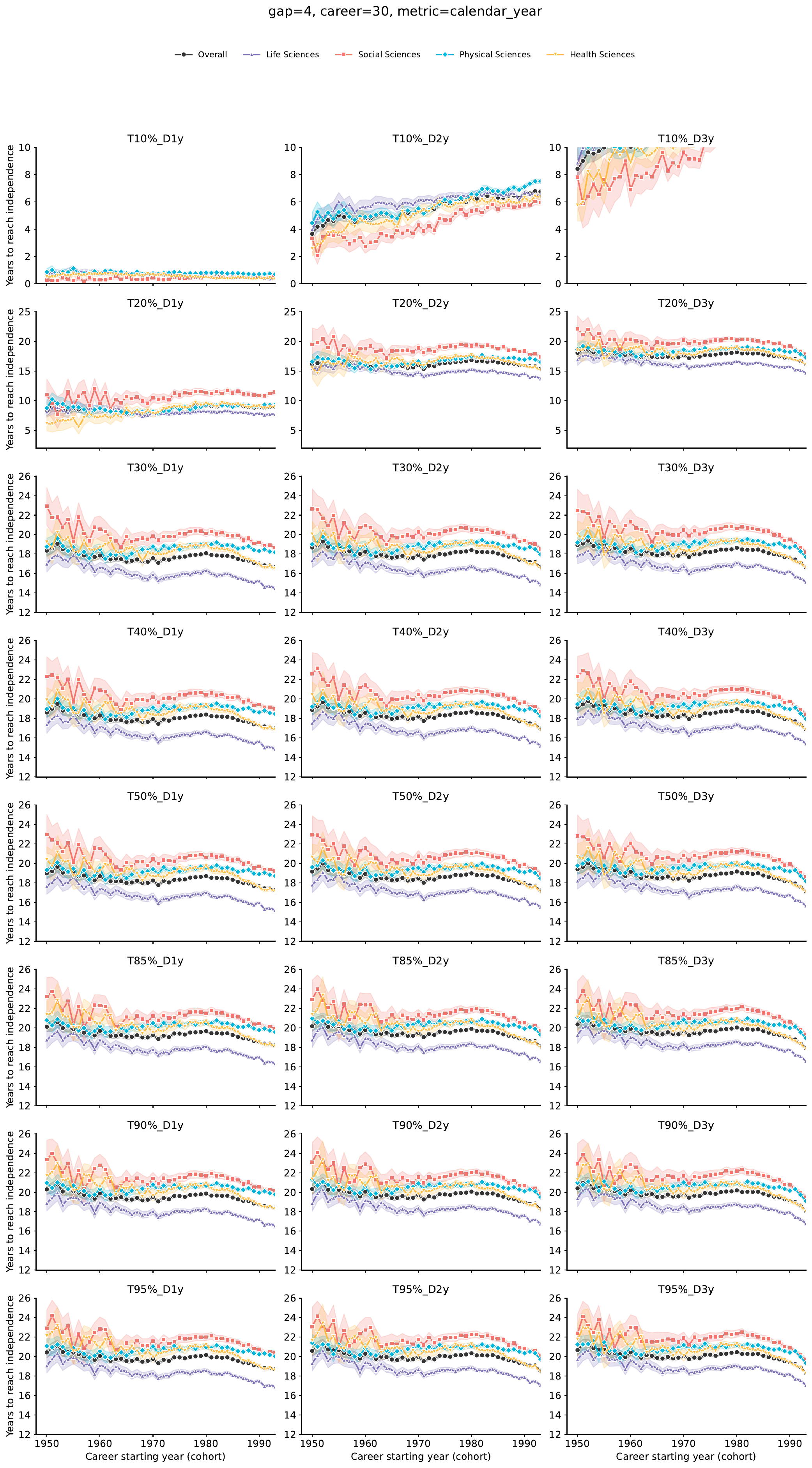}}
{S53}
{\textbf{Robustness of disciplinary differences in time to reach academic independence in Fig.~\ref{fig:Figure5}a: four-year gap, 30-year career window, and calendar-year career time.} Replication of the analysis in Fig.~\ref{fig:Figure5}a under the indicated parameter specification. All other definitions and analytical procedures are identical to those used in the main analysis.}

\suppfigure{\includegraphics[width=\linewidth,height=0.81\textheight,keepaspectratio]{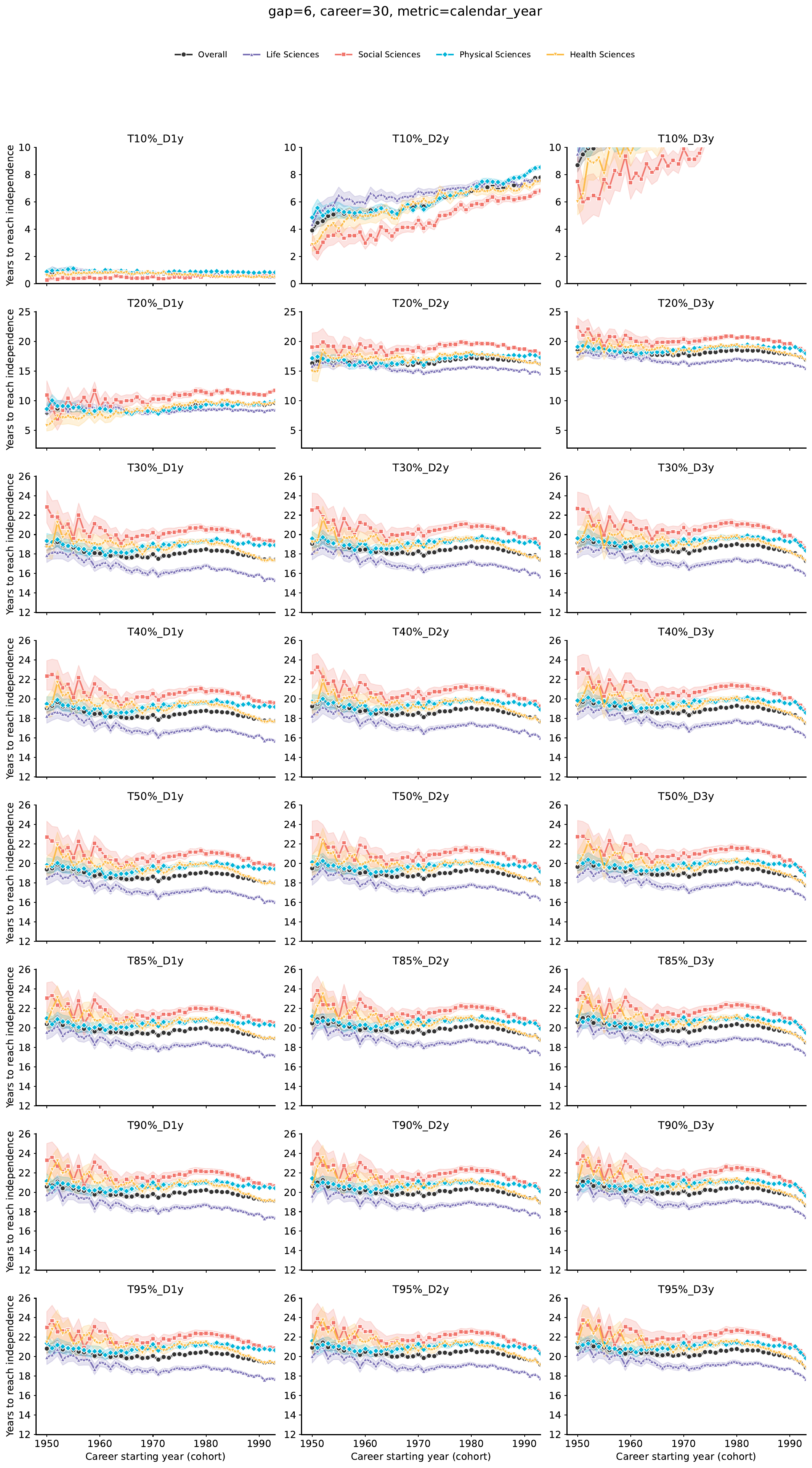}}
{S54}
{\textbf{Robustness of disciplinary differences in time to reach academic independence in Fig.~\ref{fig:Figure5}a: six-year gap, 30-year career window, and calendar-year career time.} Replication of the analysis in Fig.~\ref{fig:Figure5}a under the indicated parameter specification. All other definitions and analytical procedures are identical to those used in the main analysis.}

\suppfigure{\includegraphics[width=\linewidth,height=0.81\textheight,keepaspectratio]{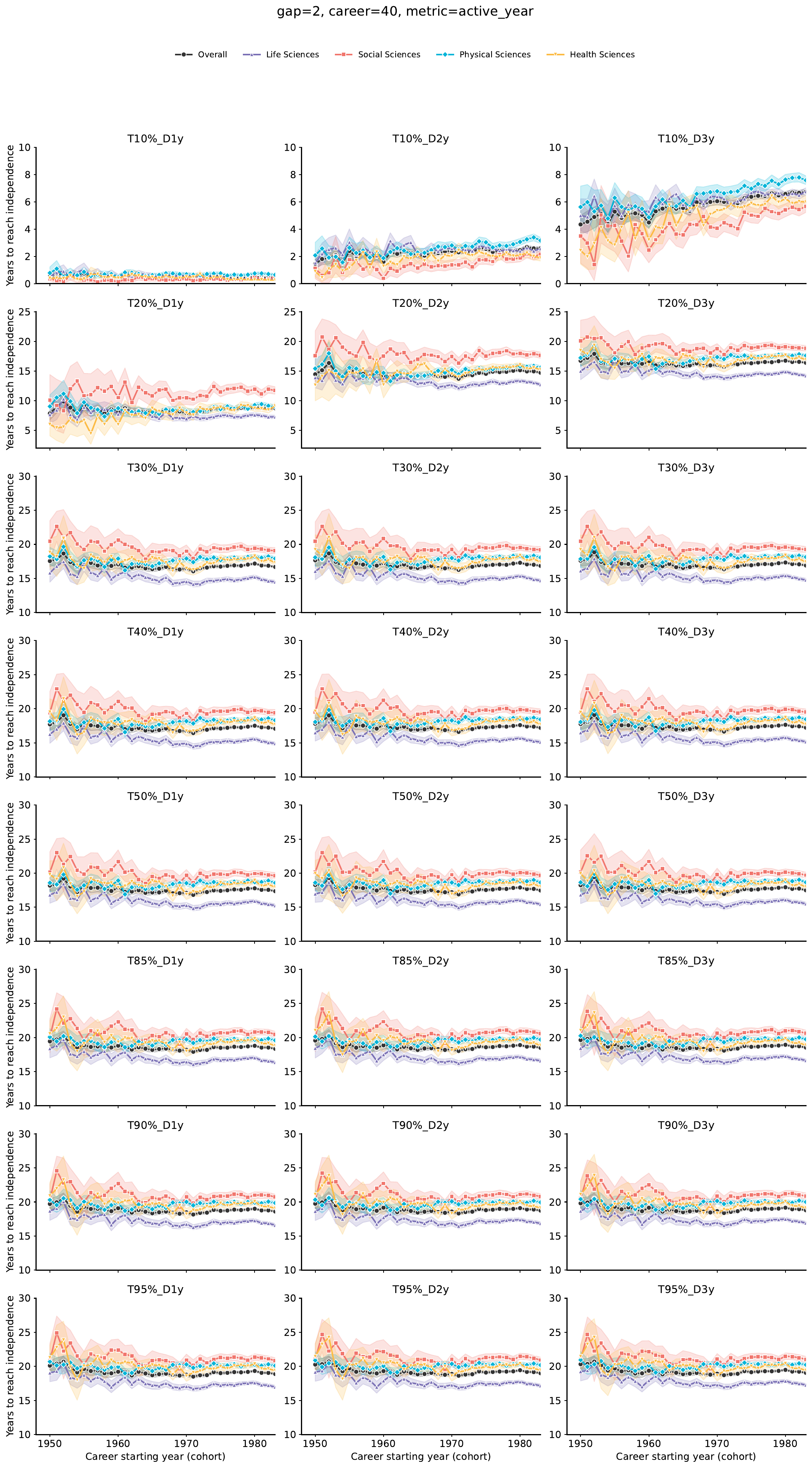}}
{S55}
{\textbf{Robustness of disciplinary differences in time to reach academic independence in Fig.~\ref{fig:Figure5}a: two-year gap, 40-year career window, and active-year career time.} Replication of the analysis in Fig.~\ref{fig:Figure5}a under the indicated parameter specification. All other definitions and analytical procedures are identical to those used in the main analysis.}

\suppfigure{\includegraphics[width=\linewidth,height=0.81\textheight,keepaspectratio]{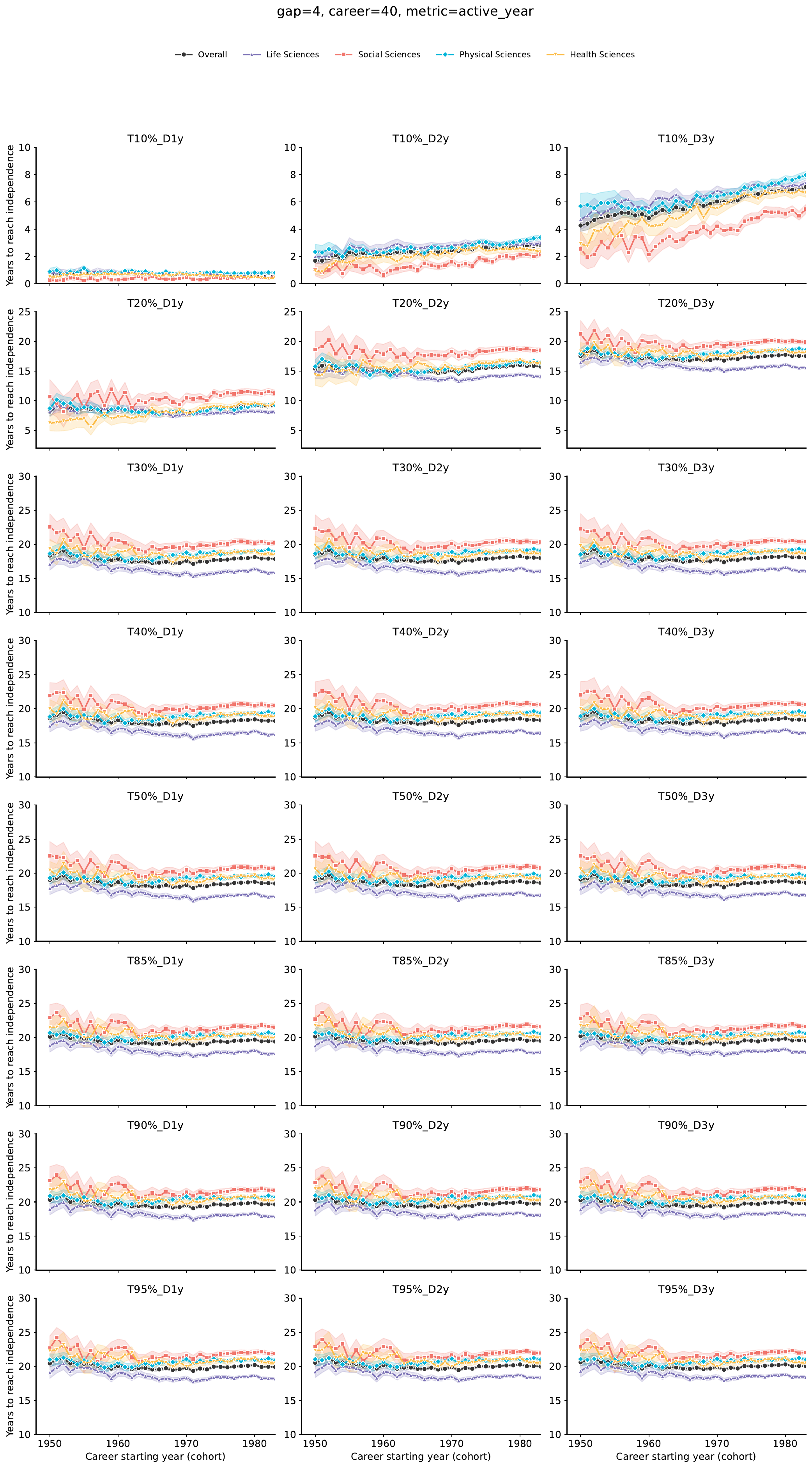}}
{S56}
{\textbf{Robustness of disciplinary differences in time to reach academic independence in Fig.~\ref{fig:Figure5}a: four-year gap, 40-year career window, and active-year career time.} Replication of the analysis in Fig.~\ref{fig:Figure5}a under the indicated parameter specification. All other definitions and analytical procedures are identical to those used in the main analysis.}

\suppfigure{\includegraphics[width=\linewidth,height=0.81\textheight,keepaspectratio]{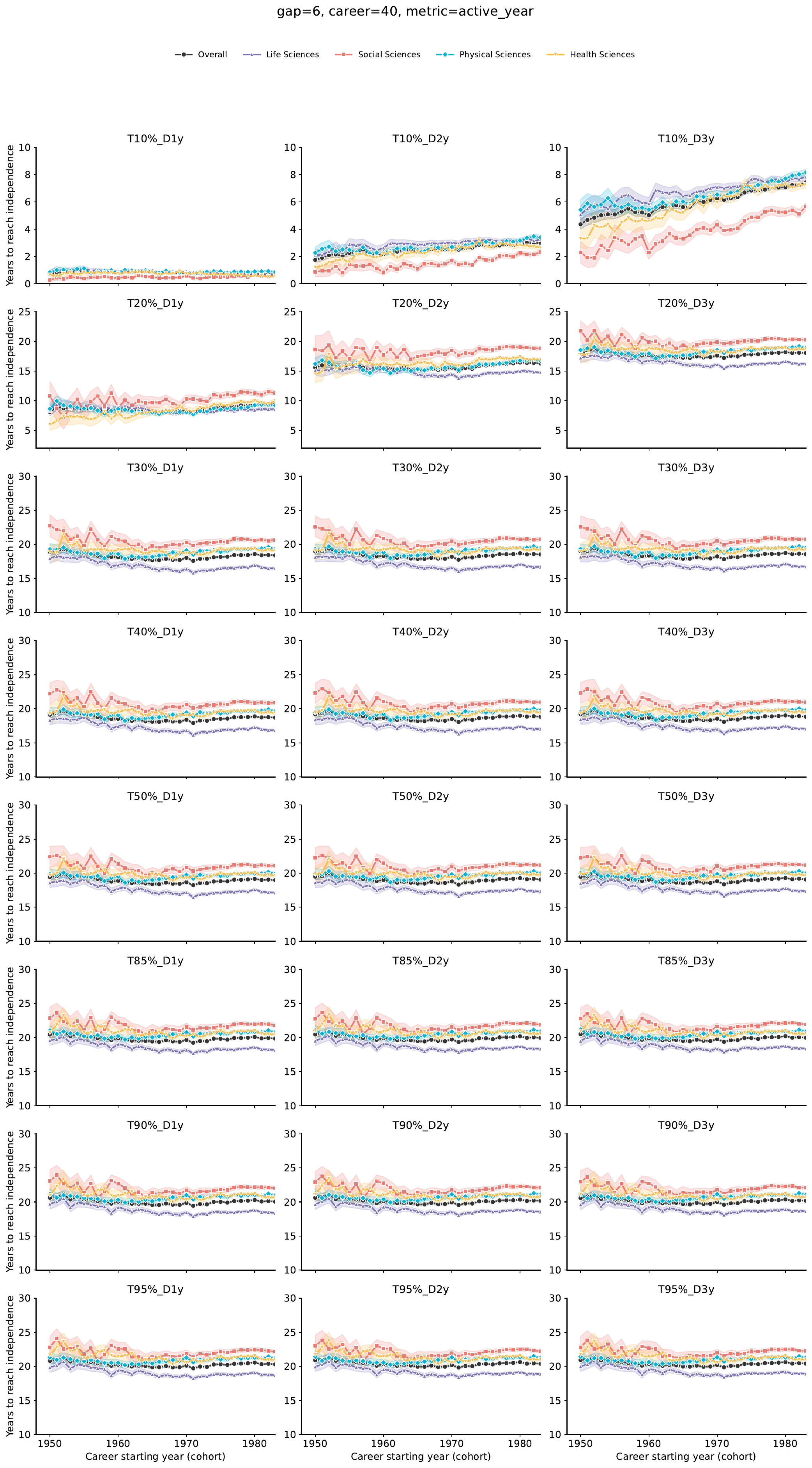}}
{S57}
{\textbf{Robustness of disciplinary differences in time to reach academic independence in Fig.~\ref{fig:Figure5}a: six-year gap, 40-year career window, and active-year career time.} Replication of the analysis in Fig.~\ref{fig:Figure5}a under the indicated parameter specification. All other definitions and analytical procedures are identical to those used in the main analysis.}

\suppfigure{\includegraphics[width=\linewidth,height=0.81\textheight,keepaspectratio]{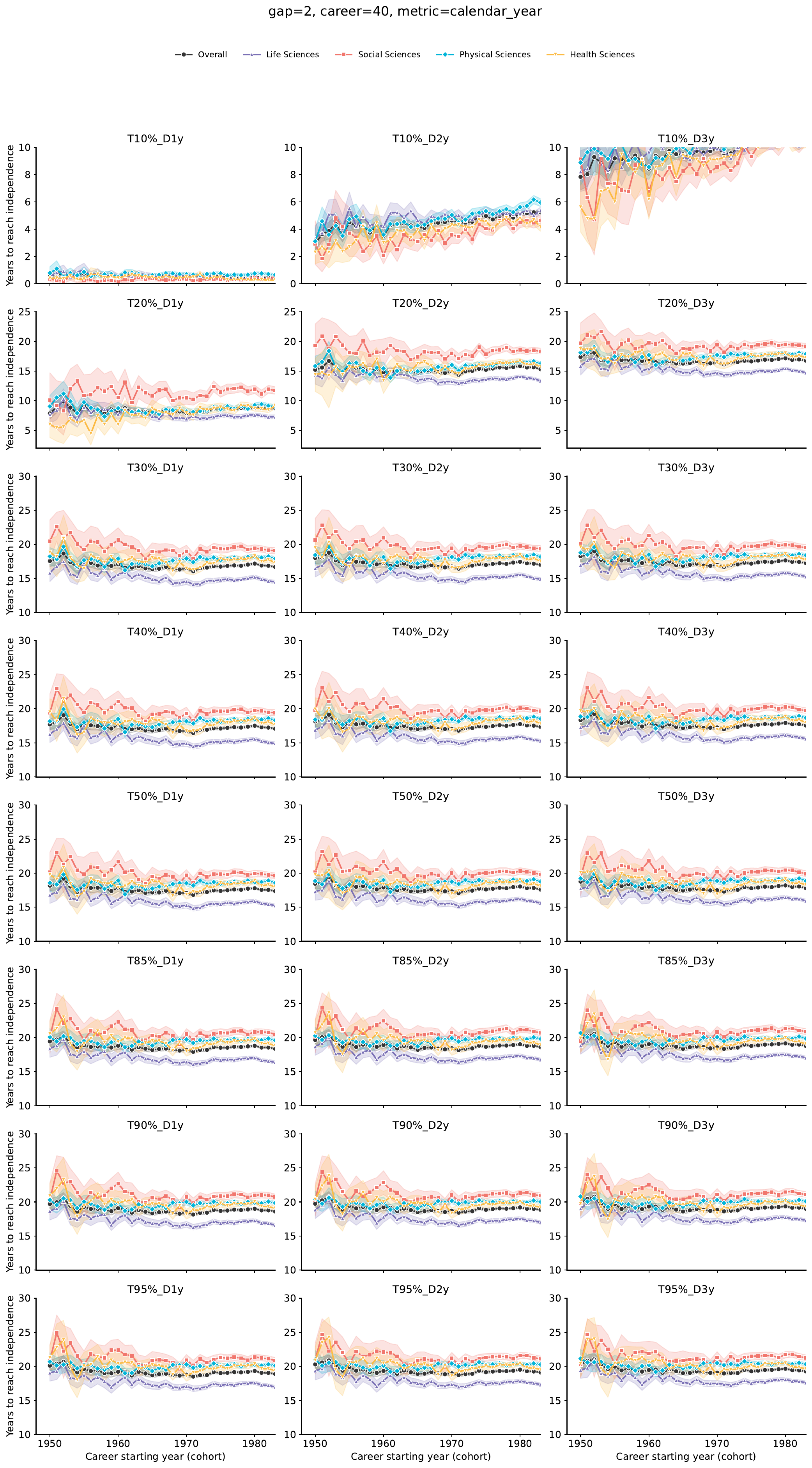}}
{S58}
{\textbf{Robustness of disciplinary differences in time to reach academic independence in Fig.~\ref{fig:Figure5}a: two-year gap, 40-year career window, and calendar-year career time.} Replication of the analysis in Fig.~\ref{fig:Figure5}a under the indicated parameter specification. All other definitions and analytical procedures are identical to those used in the main analysis.}

\suppfigure{\includegraphics[width=\linewidth,height=0.81\textheight,keepaspectratio]{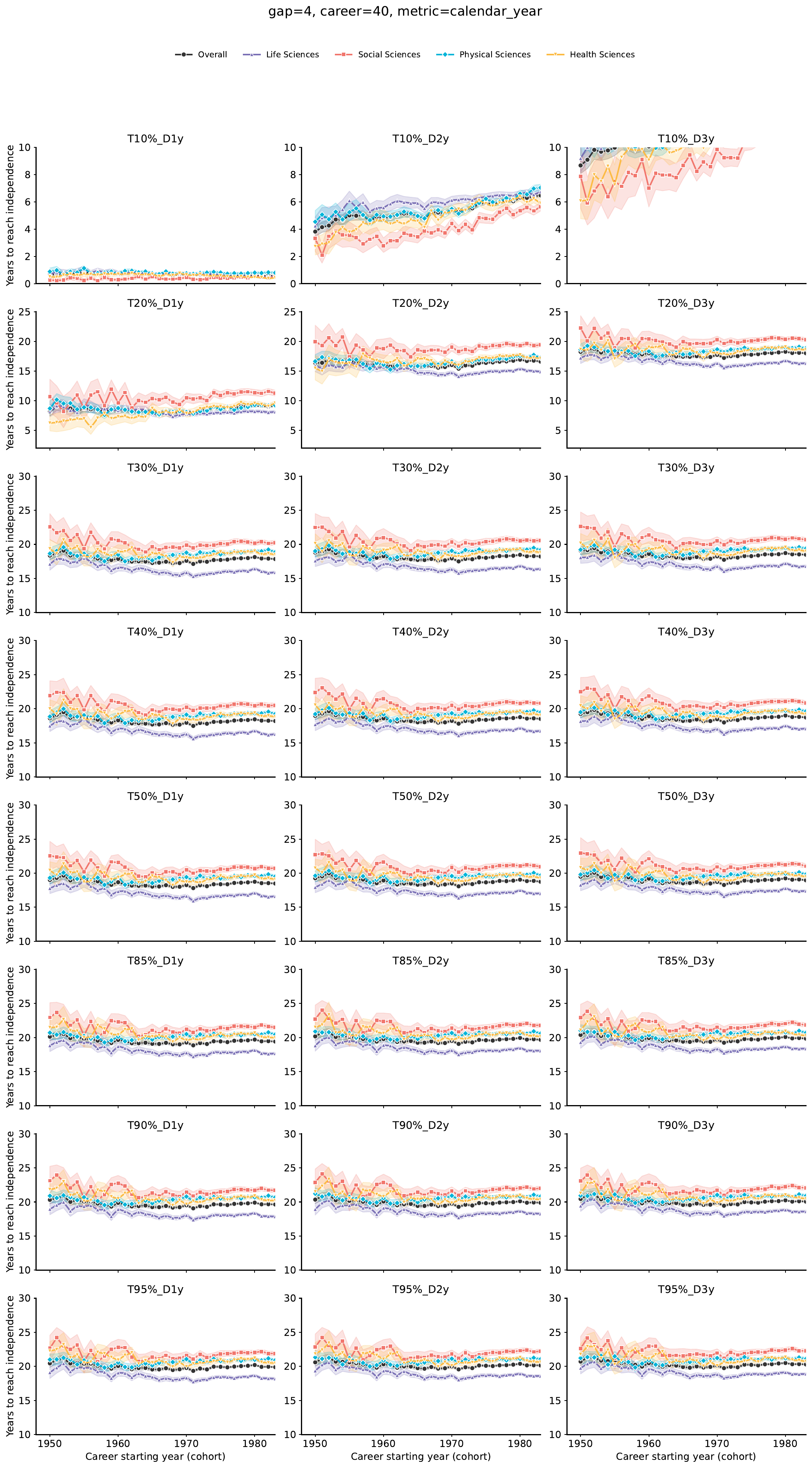}}
{S59}
{\textbf{Robustness of disciplinary differences in time to reach academic independence in Fig.~\ref{fig:Figure5}a: four-year gap, 40-year career window, and calendar-year career time.} Replication of the analysis in Fig.~\ref{fig:Figure5}a under the indicated parameter specification. All other definitions and analytical procedures are identical to those used in the main analysis.}

\suppfigure{\includegraphics[width=\linewidth,height=0.81\textheight,keepaspectratio]{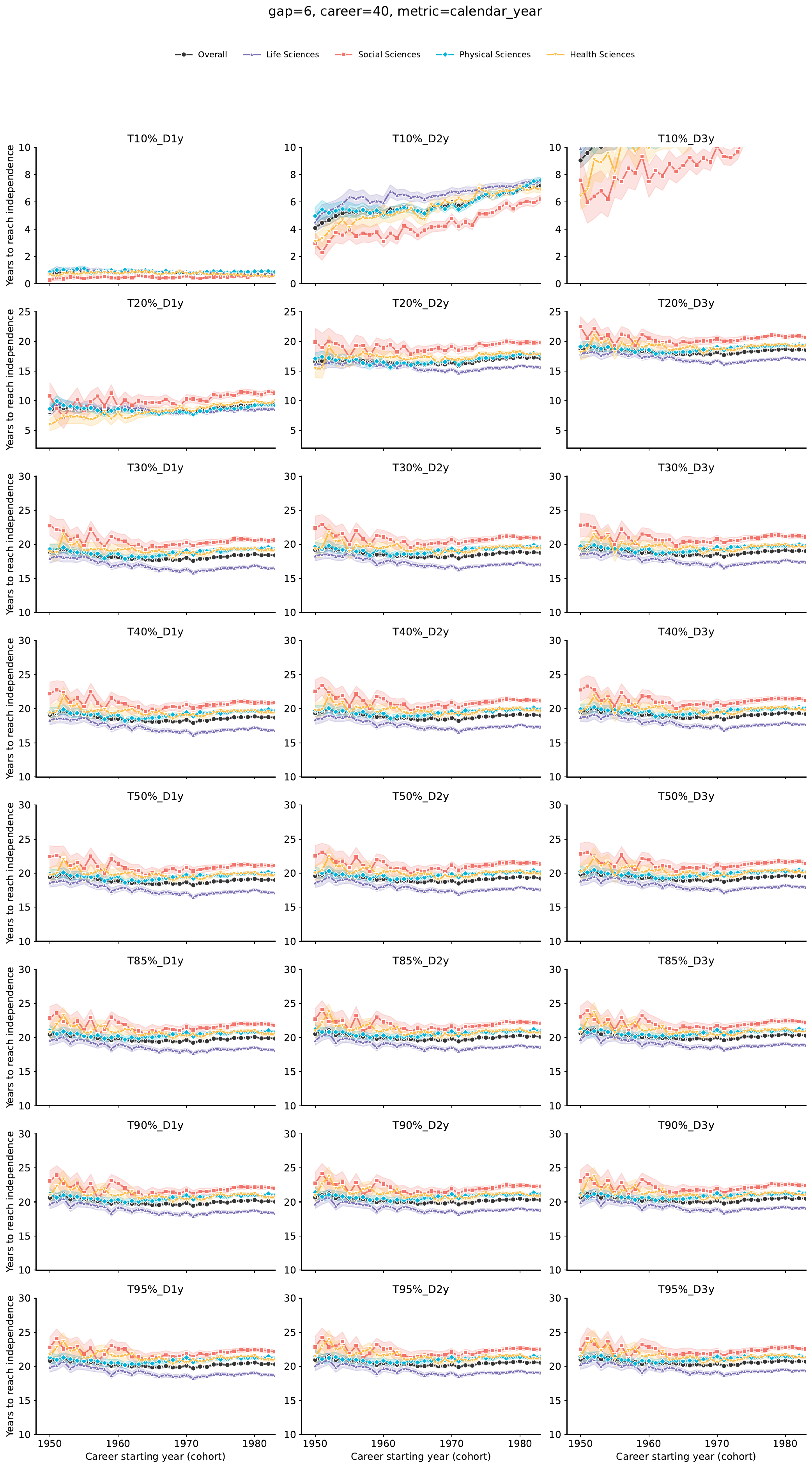}}
{S60}
{\textbf{Robustness of disciplinary differences in time to reach academic independence in Fig.~\ref{fig:Figure5}a: six-year gap, 40-year career window, and calendar-year career time.} Replication of the analysis in Fig.~\ref{fig:Figure5}a under the indicated parameter specification. All other definitions and analytical procedures are identical to those used in the main analysis.}

\suppfigure{\includegraphics[width=\linewidth,height=0.81\textheight,keepaspectratio]{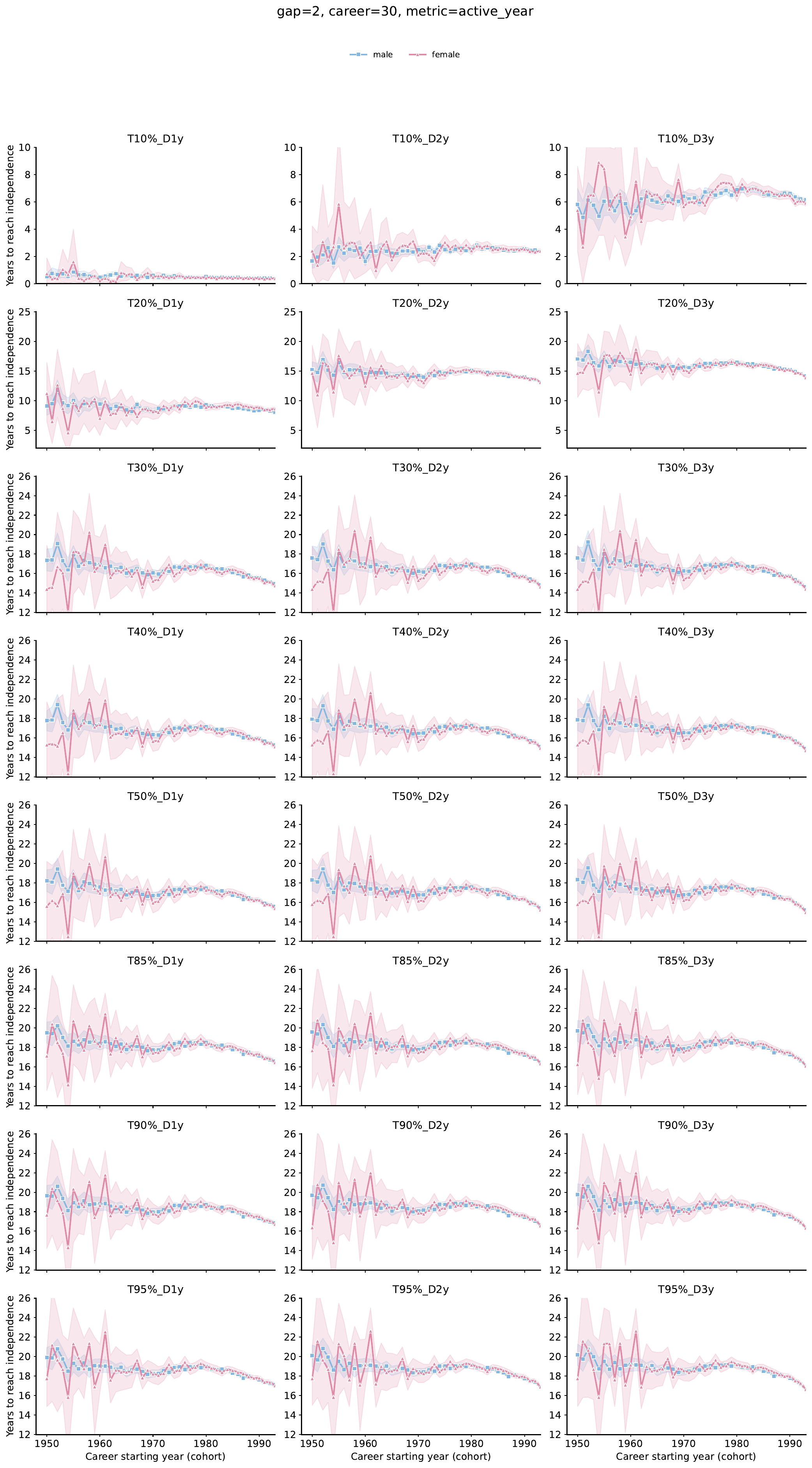}}
{S61}
{\textbf{Robustness of gender differences in time to reach academic independence in Fig.~\ref{fig:Figure5}b: two-year gap, 30-year career window, and active-year career time.} Replication of the analysis in Fig.~\ref{fig:Figure5}b under the indicated parameter specification. All other definitions and analytical procedures are identical to those used in the main analysis.}

\suppfigure{\includegraphics[width=\linewidth,height=0.81\textheight,keepaspectratio]{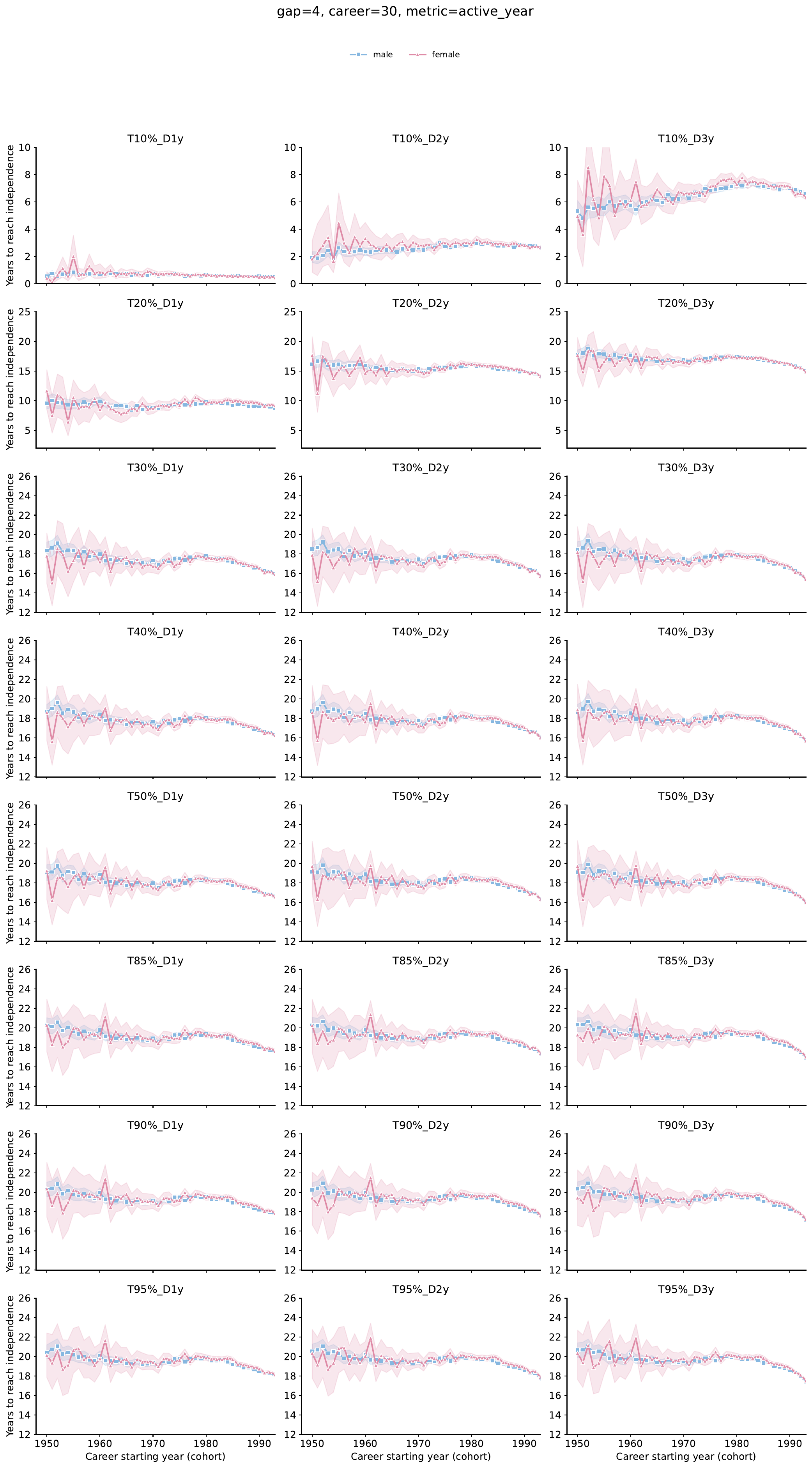}}
{S62}
{\textbf{Robustness of gender differences in time to reach academic independence in Fig.~\ref{fig:Figure5}b: four-year gap, 30-year career window, and active-year career time.} Replication of the analysis in Fig.~\ref{fig:Figure5}b under the indicated parameter specification. All other definitions and analytical procedures are identical to those used in the main analysis.}

\suppfigure{\includegraphics[width=\linewidth,height=0.81\textheight,keepaspectratio]{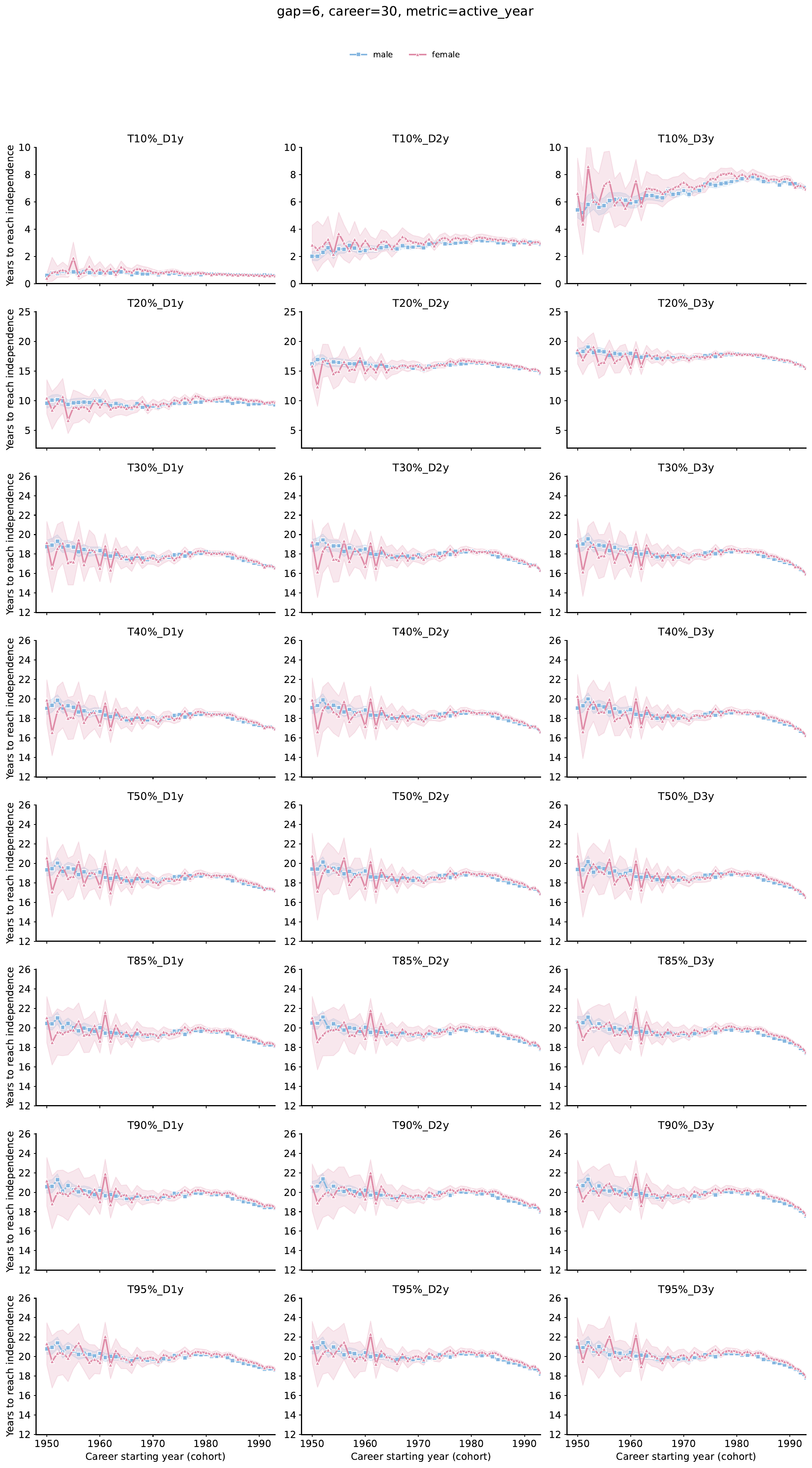}}
{S63}
{\textbf{Robustness of gender differences in time to reach academic independence in Fig.~\ref{fig:Figure5}b: six-year gap, 30-year career window, and active-year career time.} Replication of the analysis in Fig.~\ref{fig:Figure5}b under the indicated parameter specification. All other definitions and analytical procedures are identical to those used in the main analysis.}

\suppfigure{\includegraphics[width=\linewidth,height=0.81\textheight,keepaspectratio]{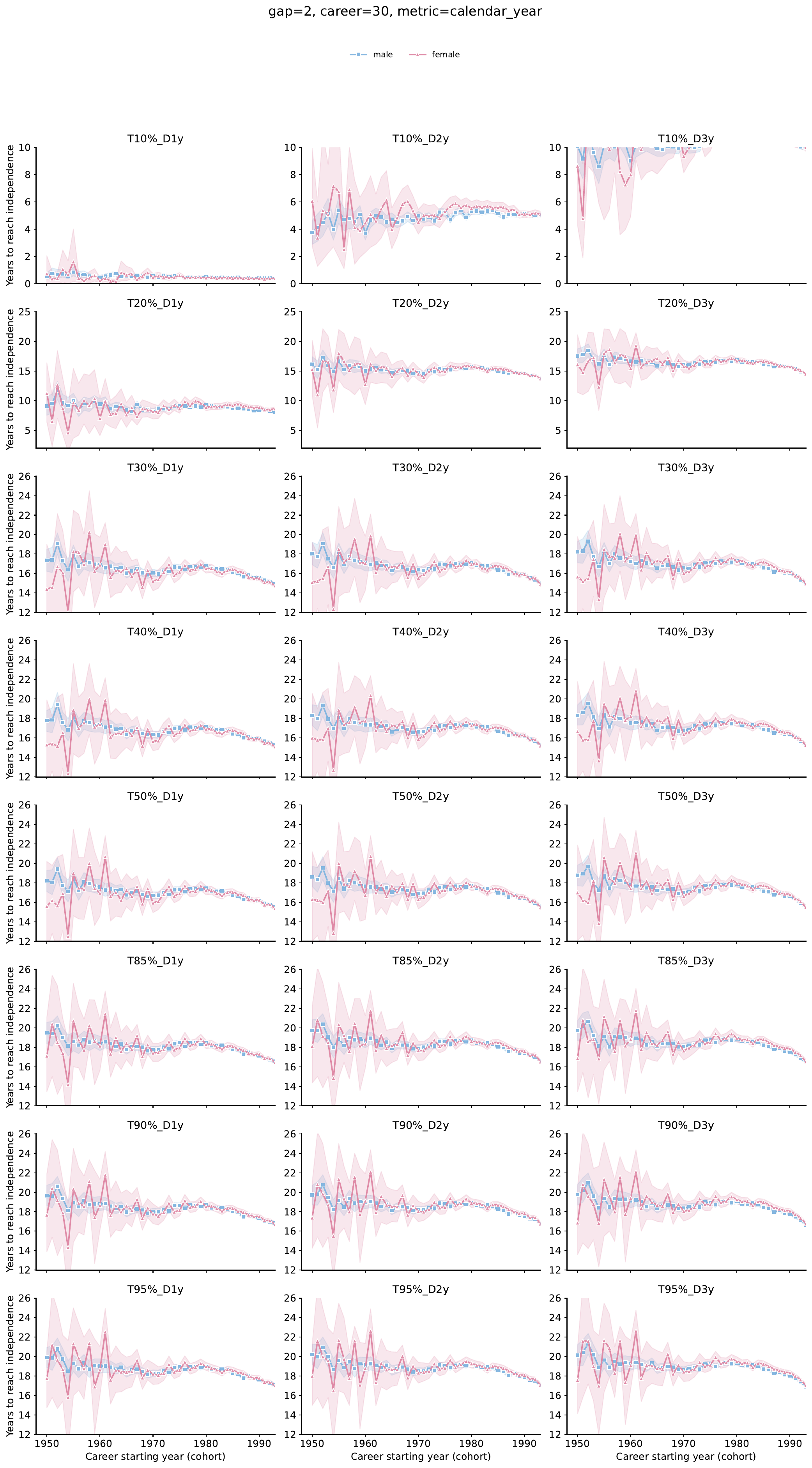}}
{S64}
{\textbf{Robustness of gender differences in time to reach academic independence in Fig.~\ref{fig:Figure5}b: two-year gap, 30-year career window, and calendar-year career time.} Replication of the analysis in Fig.~\ref{fig:Figure5}b under the indicated parameter specification. All other definitions and analytical procedures are identical to those used in the main analysis.}

\suppfigure{\includegraphics[width=\linewidth,height=0.81\textheight,keepaspectratio]{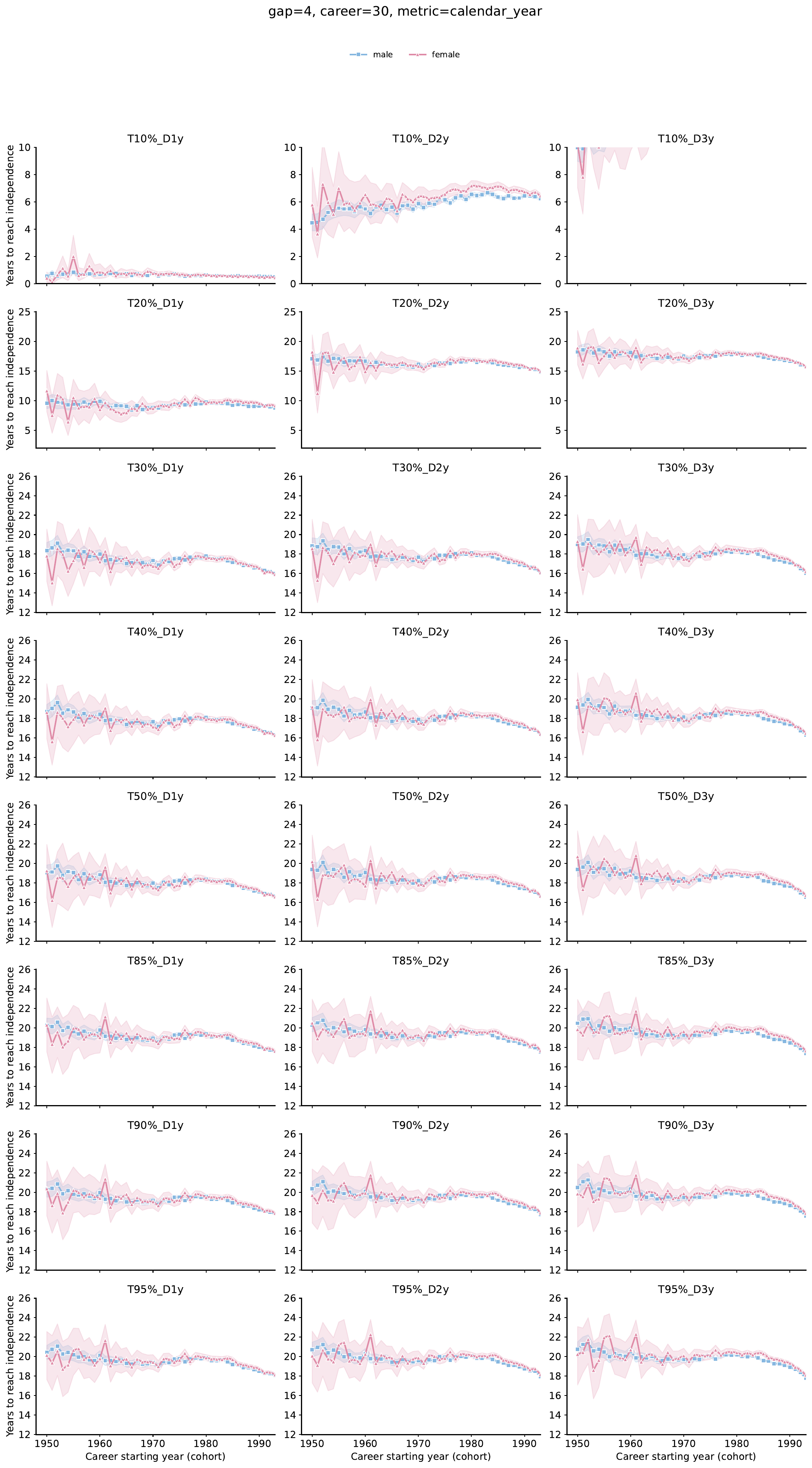}}
{S65}
{\textbf{Robustness of gender differences in time to reach academic independence in Fig.~\ref{fig:Figure5}b: four-year gap, 30-year career window, and calendar-year career time.} Replication of the analysis in Fig.~\ref{fig:Figure5}b under the indicated parameter specification. All other definitions and analytical procedures are identical to those used in the main analysis.}

\suppfigure{\includegraphics[width=\linewidth,height=0.81\textheight,keepaspectratio]{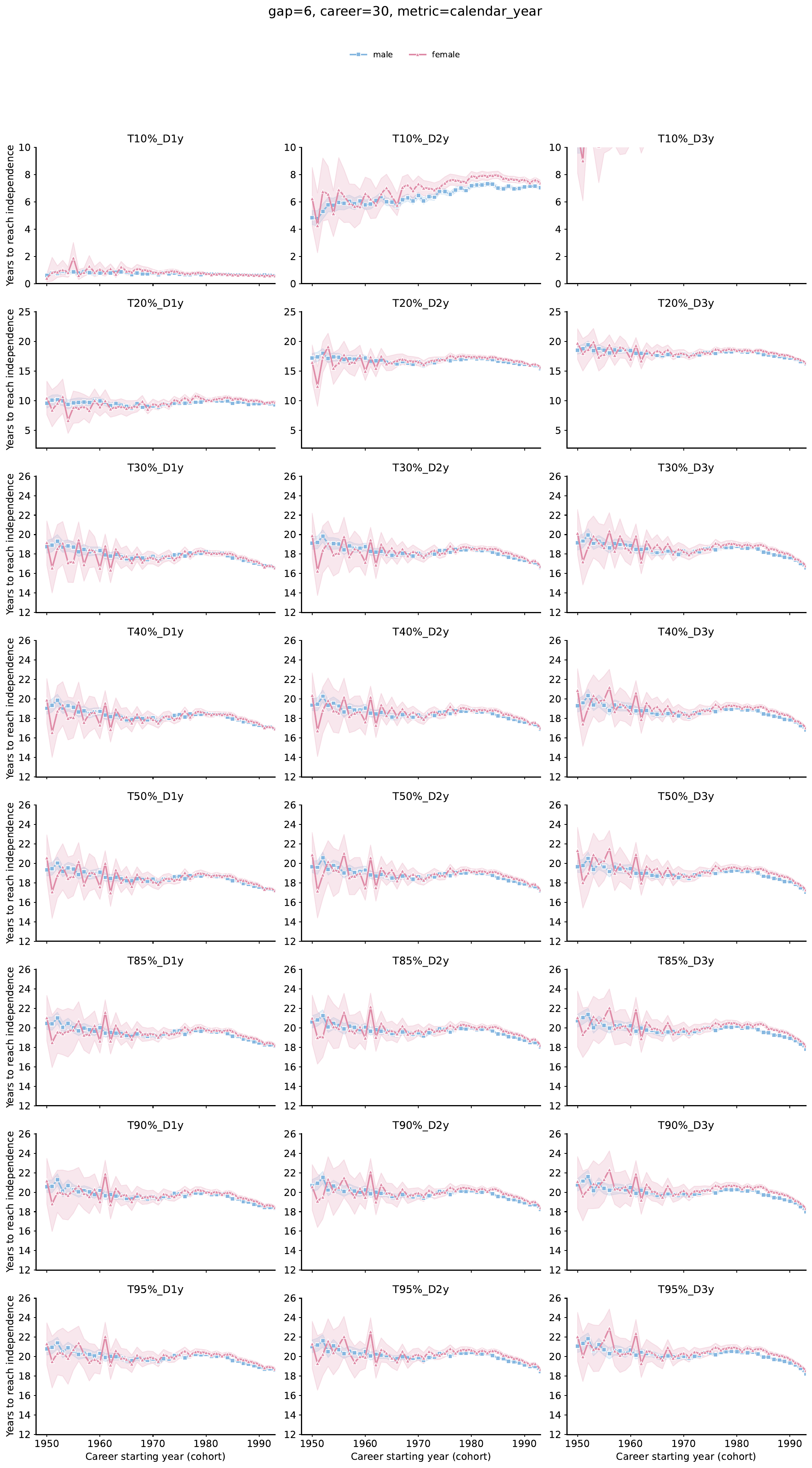}}
{S66}
{\textbf{Robustness of gender differences in time to reach academic independence in Fig.~\ref{fig:Figure5}b: six-year gap, 30-year career window, and calendar-year career time.} Replication of the analysis in Fig.~\ref{fig:Figure5}b under the indicated parameter specification. All other definitions and analytical procedures are identical to those used in the main analysis.}

\suppfigure{\includegraphics[width=\linewidth,height=0.81\textheight,keepaspectratio]{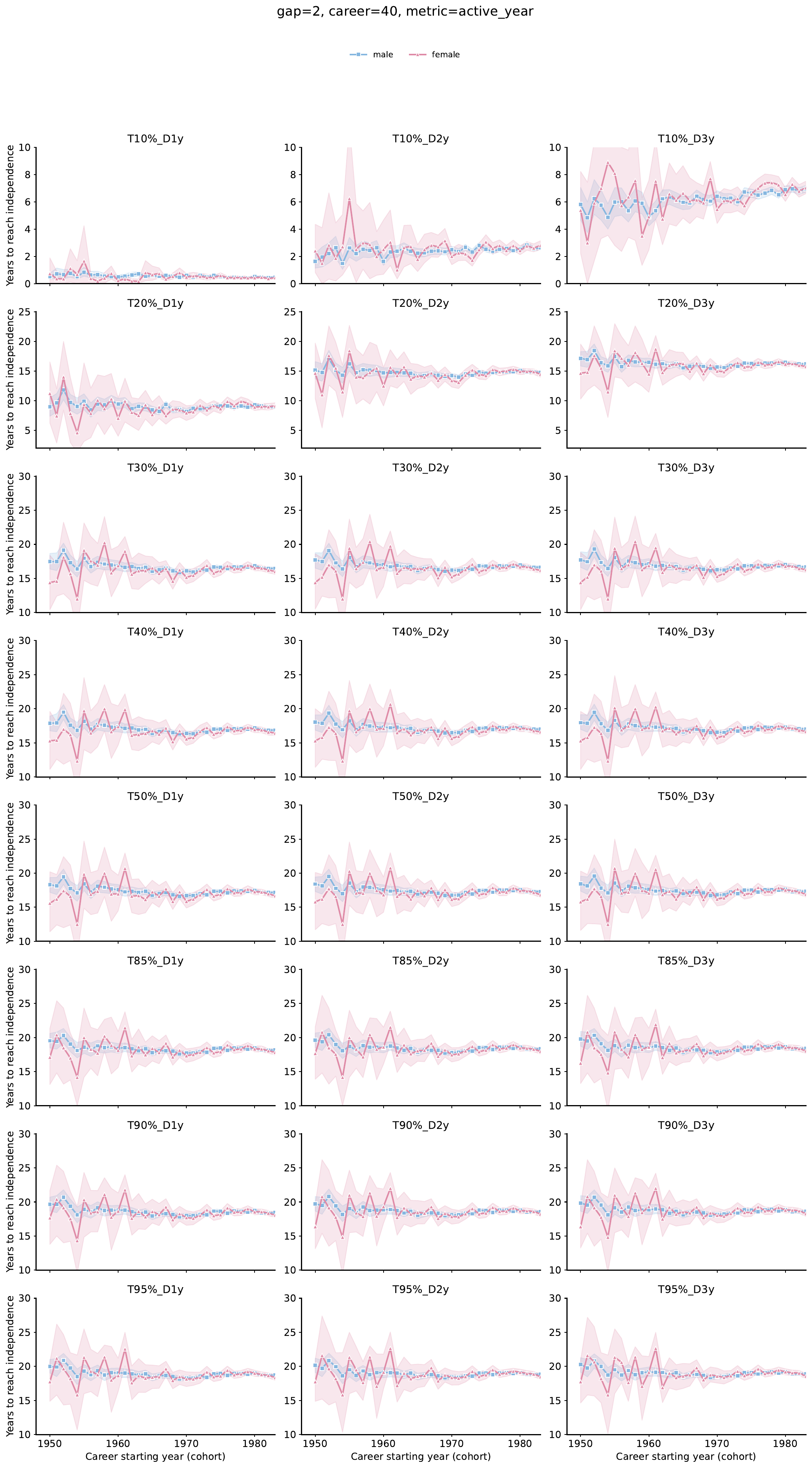}}
{S67}
{\textbf{Robustness of gender differences in time to reach academic independence in Fig.~\ref{fig:Figure5}b: two-year gap, 40-year career window, and active-year career time.} Replication of the analysis in Fig.~\ref{fig:Figure5}b under the indicated parameter specification. All other definitions and analytical procedures are identical to those used in the main analysis.}

\suppfigure{\includegraphics[width=\linewidth,height=0.81\textheight,keepaspectratio]{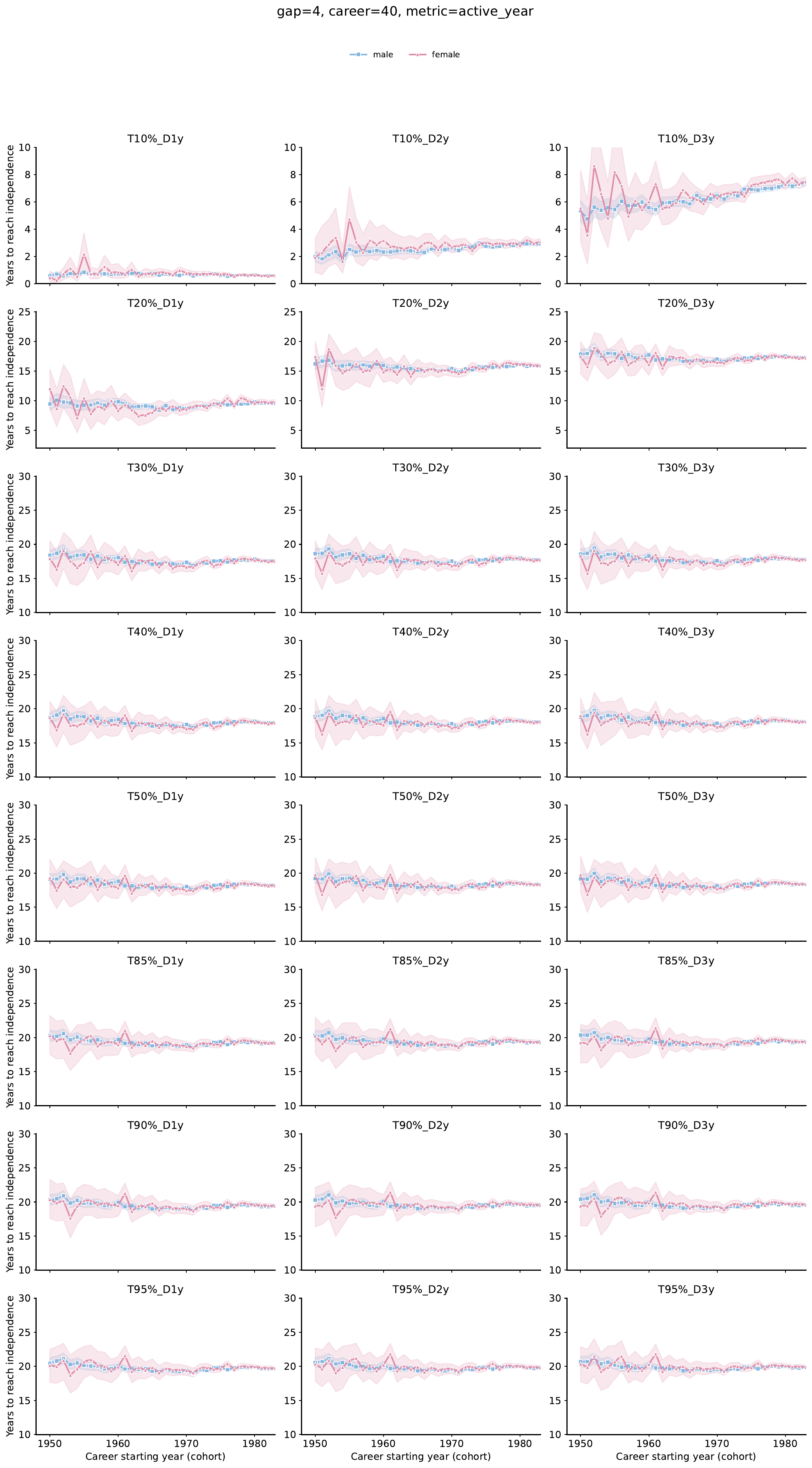}}
{S68}
{\textbf{Robustness of gender differences in time to reach academic independence in Fig.~\ref{fig:Figure5}b: four-year gap, 40-year career window, and active-year career time.} Replication of the analysis in Fig.~\ref{fig:Figure5}b under the indicated parameter specification. All other definitions and analytical procedures are identical to those used in the main analysis.}

\suppfigure{\includegraphics[width=\linewidth,height=0.81\textheight,keepaspectratio]{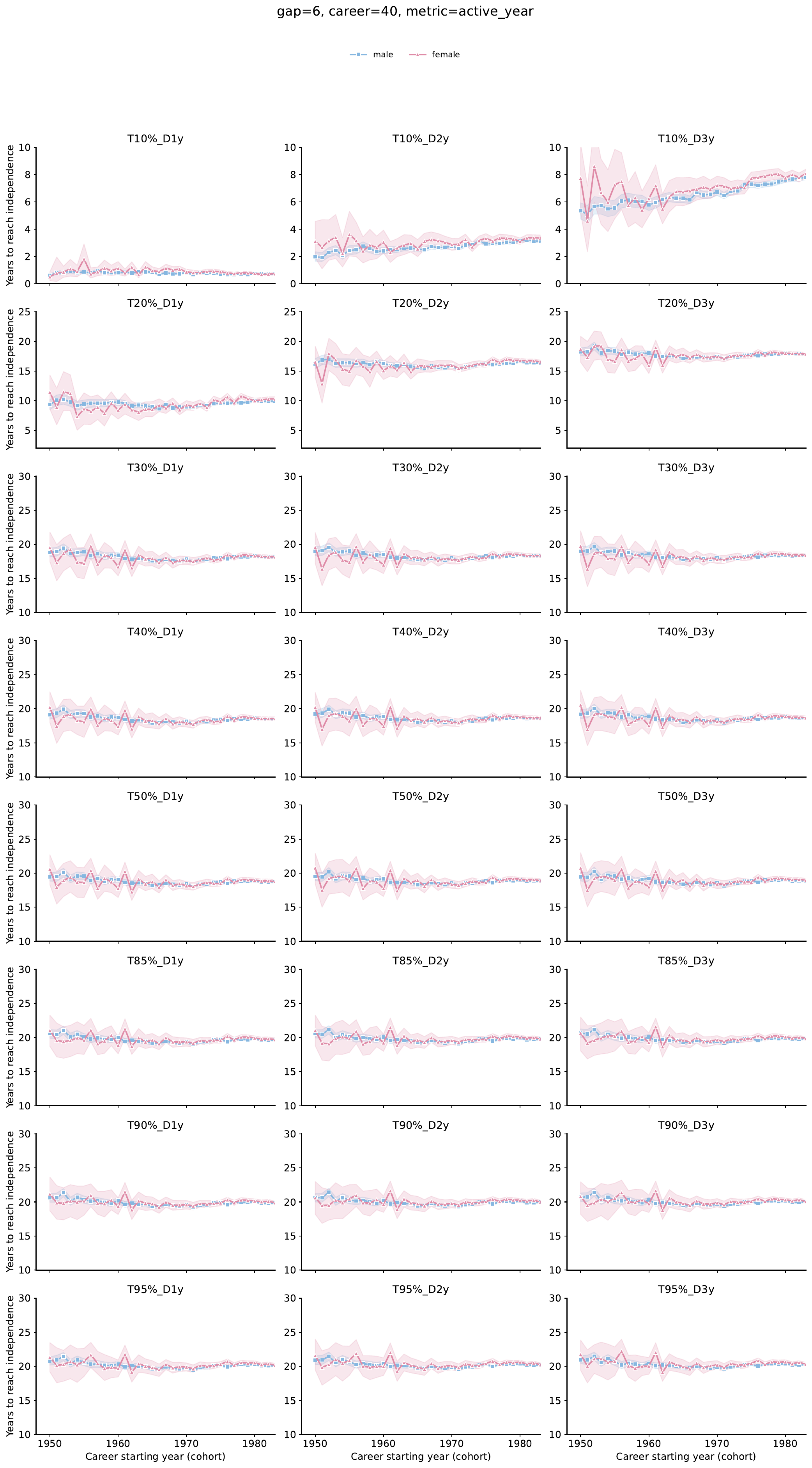}}
{S69}
{\textbf{Robustness of gender differences in time to reach academic independence in Fig.~\ref{fig:Figure5}b: six-year gap, 40-year career window, and active-year career time.} Replication of the analysis in Fig.~\ref{fig:Figure5}b under the indicated parameter specification. All other definitions and analytical procedures are identical to those used in the main analysis.}

\suppfigure{\includegraphics[width=\linewidth,height=0.81\textheight,keepaspectratio]{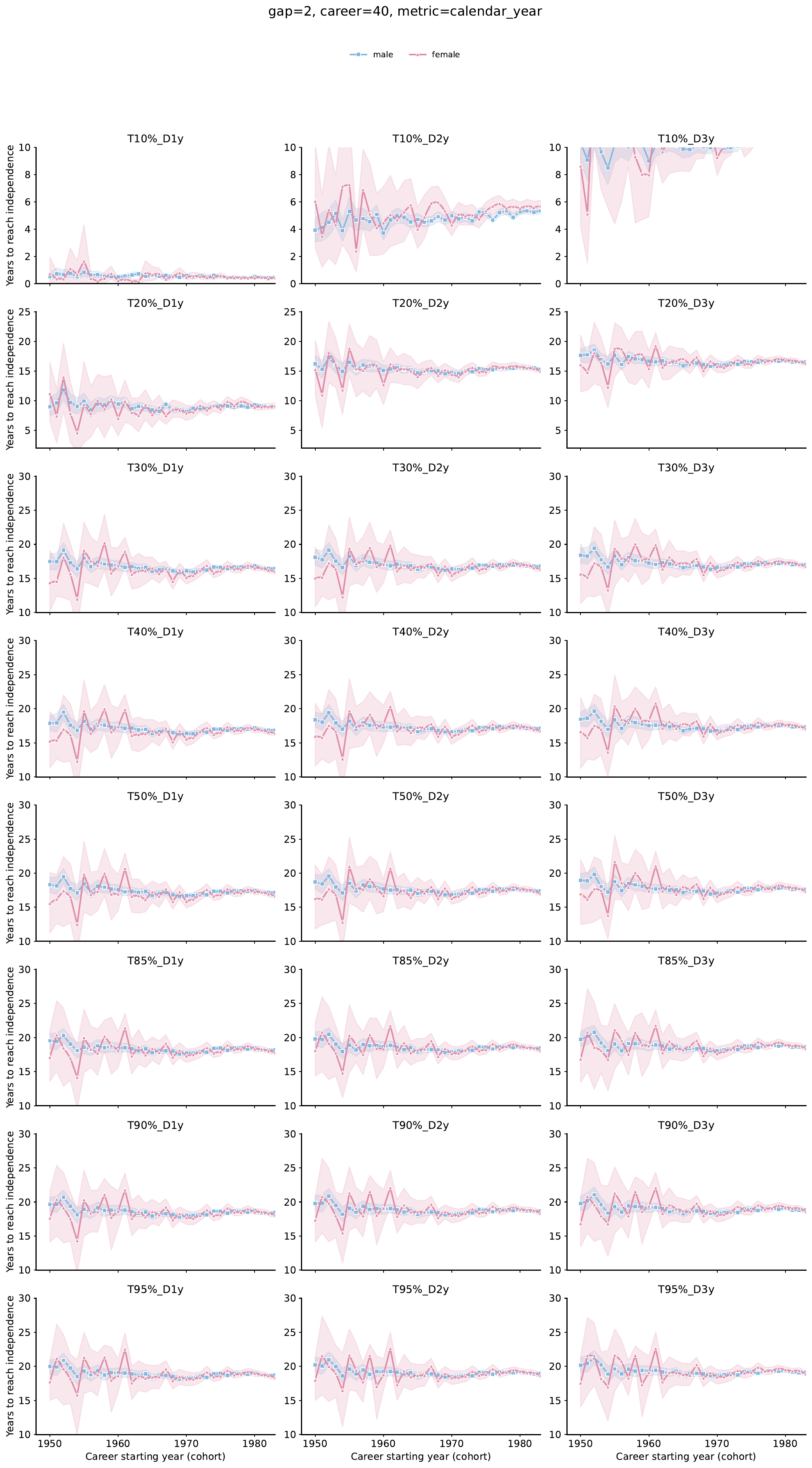}}
{S70}
{\textbf{Robustness of gender differences in time to reach academic independence in Fig.~\ref{fig:Figure5}b: two-year gap, 40-year career window, and calendar-year career time.} Replication of the analysis in Fig.~\ref{fig:Figure5}b under the indicated parameter specification. All other definitions and analytical procedures are identical to those used in the main analysis.}

\suppfigure{\includegraphics[width=\linewidth,height=0.81\textheight,keepaspectratio]{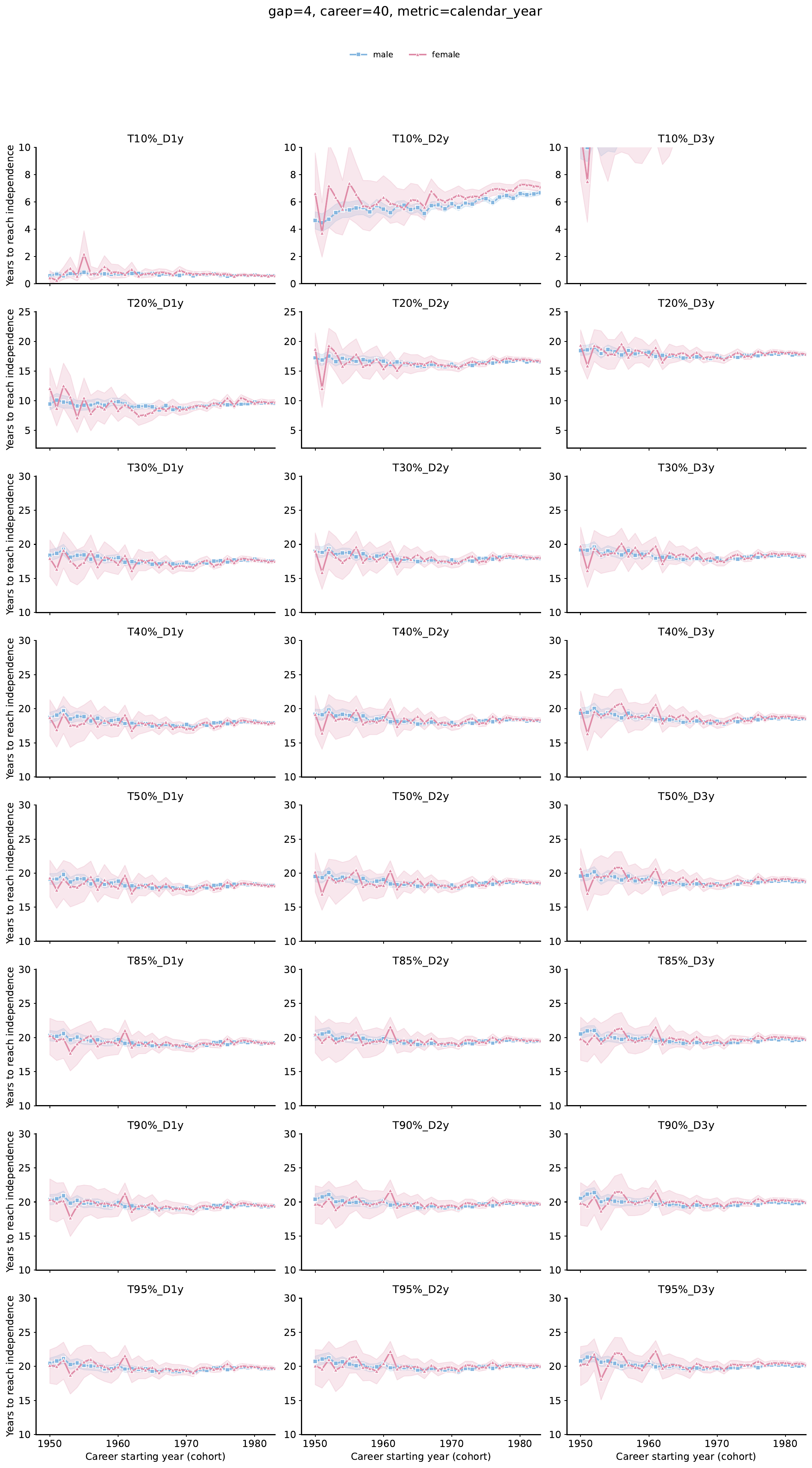}}
{S71}
{\textbf{Robustness of gender differences in time to reach academic independence in Fig.~\ref{fig:Figure5}b: four-year gap, 40-year career window, and calendar-year career time.} Replication of the analysis in Fig.~\ref{fig:Figure5}b under the indicated parameter specification. All other definitions and analytical procedures are identical to those used in the main analysis.}

\suppfigure{\includegraphics[width=\linewidth,height=0.81\textheight,keepaspectratio]{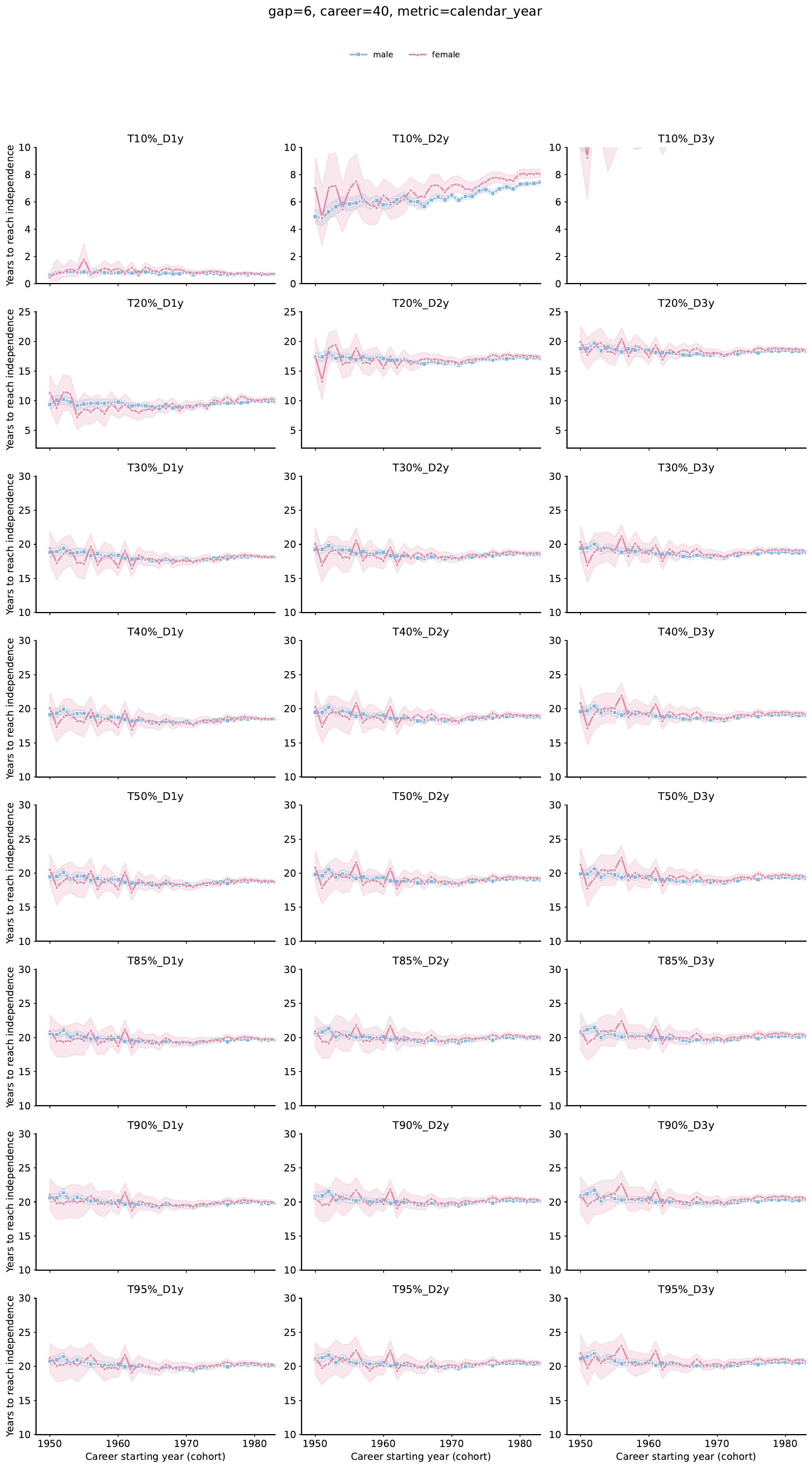}}
{S72}
{\textbf{Robustness of gender differences in time to reach academic independence in Fig.~\ref{fig:Figure5}b: six-year gap, 40-year career window, and calendar-year career time.} Replication of the analysis in Fig.~\ref{fig:Figure5}b under the indicated parameter specification. All other definitions and analytical procedures are identical to those used in the main analysis.}

\suppfigure{\includegraphics[width=\linewidth,height=0.81\textheight,keepaspectratio]{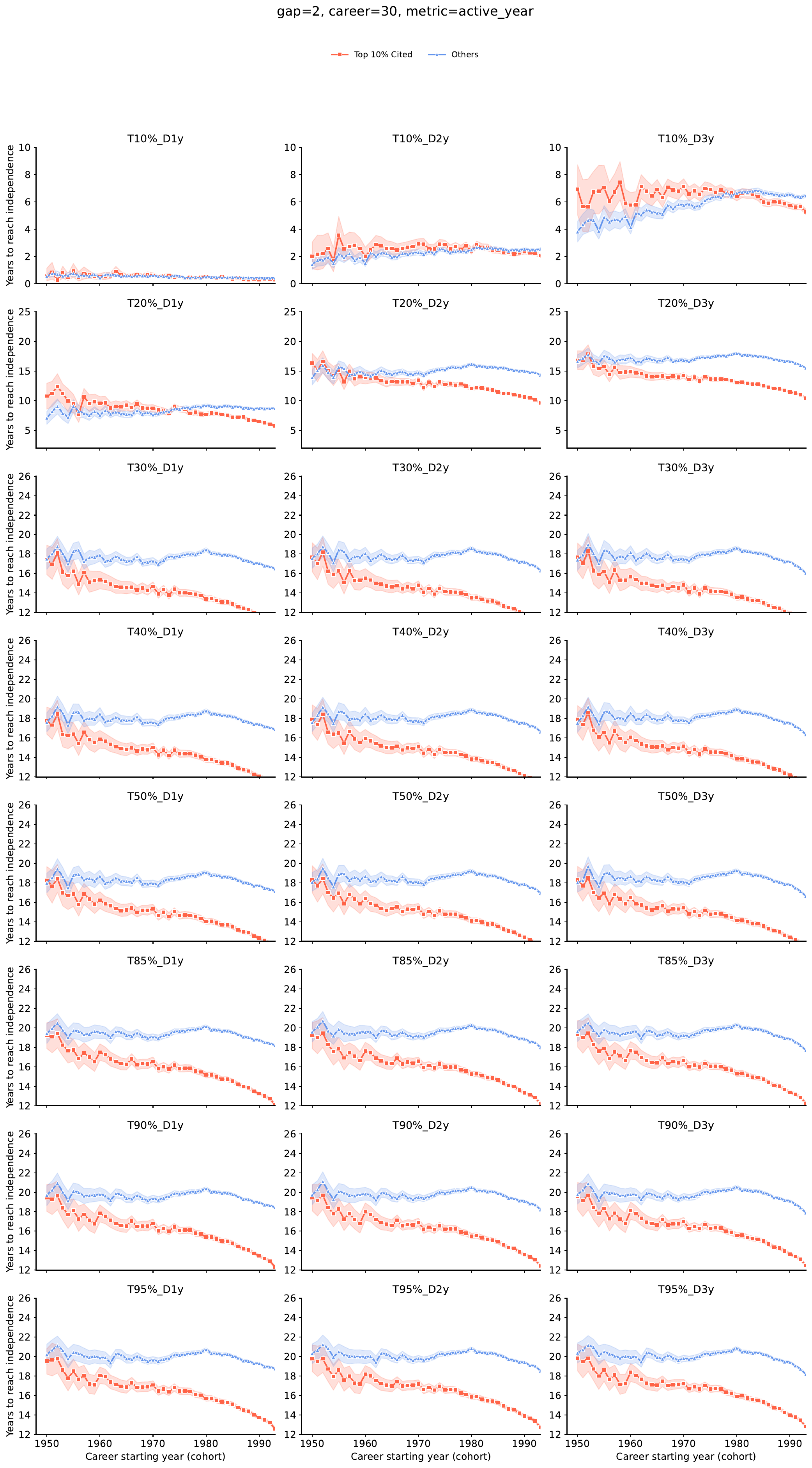}}
{S73}
{\textbf{Robustness of differences in time to reach academic independence by citation impact in Fig.~\ref{fig:Figure5}c: two-year gap, 30-year career window, and active-year career time.}
Replication of the analysis in Fig.~\ref{fig:Figure5}c comparing the top 10\% most-cited scientists with other scientists under the indicated parameter specification. All other definitions and analytical procedures are identical to those used in the main analysis.}

\suppfigure{\includegraphics[width=\linewidth,height=0.81\textheight,keepaspectratio]{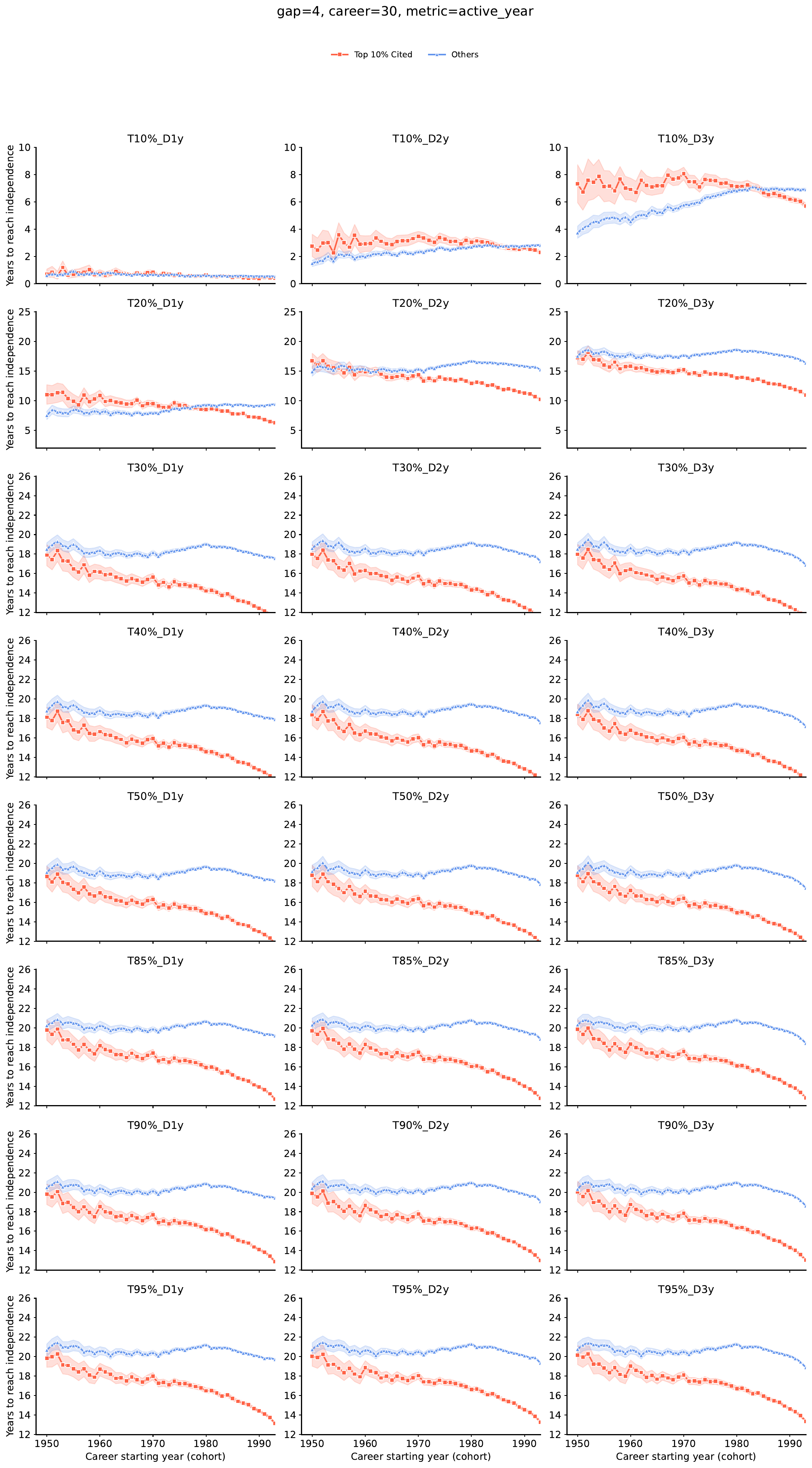}}
{S74}
{\textbf{Robustness of differences in time to reach academic independence by citation impact in Fig.~\ref{fig:Figure5}c: four-year gap, 30-year career window, and active-year career time.}
Replication of the analysis in Fig.~\ref{fig:Figure5}c comparing the top 10\% most-cited scientists with other scientists under the indicated parameter specification. All other definitions and analytical procedures are identical to those used in the main analysis.}

\suppfigure{\includegraphics[width=\linewidth,height=0.81\textheight,keepaspectratio]{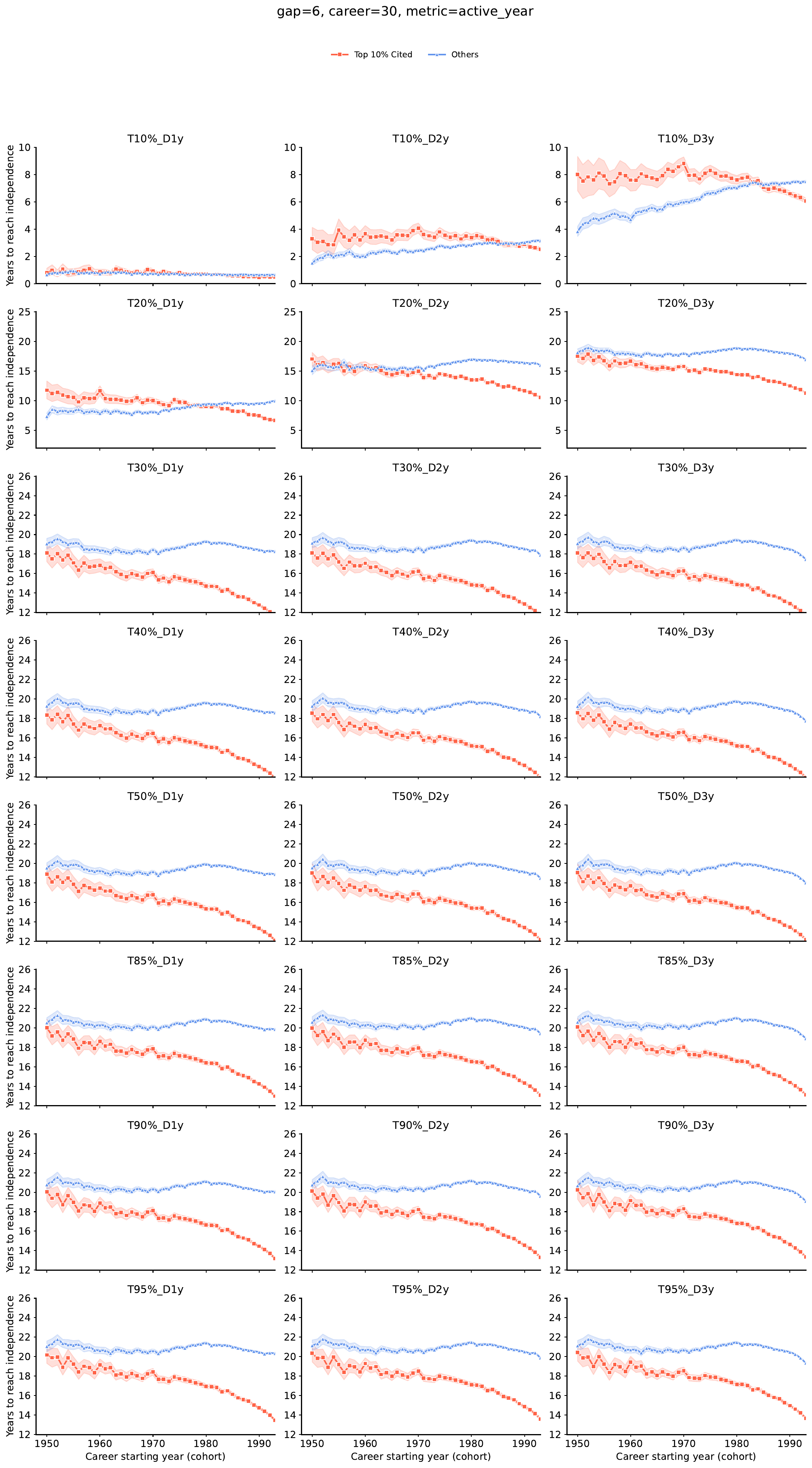}}
{S75}
{\textbf{Robustness of differences in time to reach academic independence by citation impact in Fig.~\ref{fig:Figure5}c: six-year gap, 30-year career window, and active-year career time.}
Replication of the analysis in Fig.~\ref{fig:Figure5}c comparing the top 10\% most-cited scientists with other scientists under the indicated parameter specification. All other definitions and analytical procedures are identical to those used in the main analysis.}

\suppfigure{\includegraphics[width=\linewidth,height=0.81\textheight,keepaspectratio]{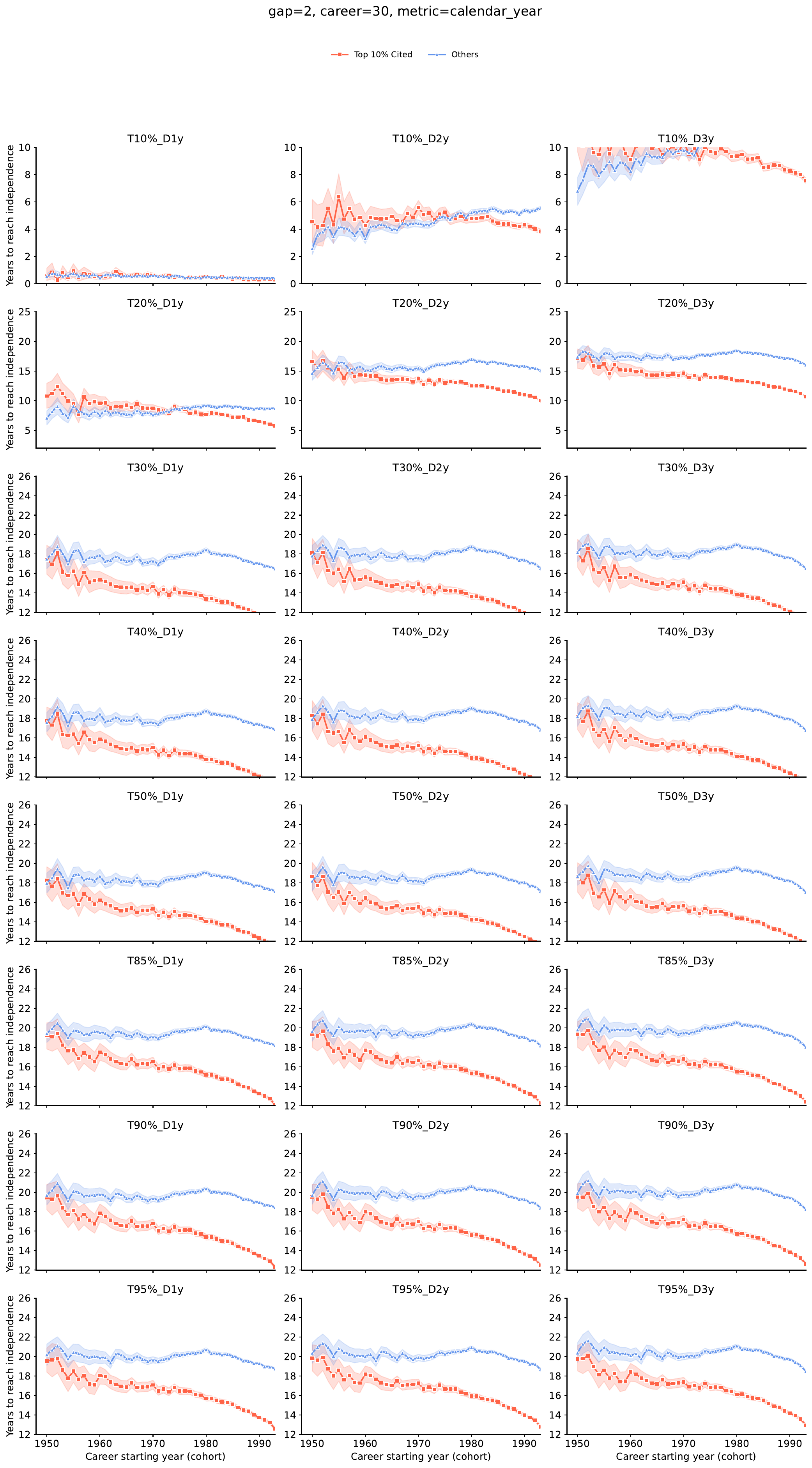}}
{S76}
{\textbf{Robustness of differences in time to reach academic independence by citation impact in Fig.~\ref{fig:Figure5}c: two-year gap, 30-year career window, and calendar-year career time.}
Replication of the analysis in Fig.~\ref{fig:Figure5}c comparing the top 10\% most-cited scientists with other scientists under the indicated parameter specification. All other definitions and analytical procedures are identical to those used in the main analysis.}

\suppfigure{\includegraphics[width=\linewidth,height=0.81\textheight,keepaspectratio]{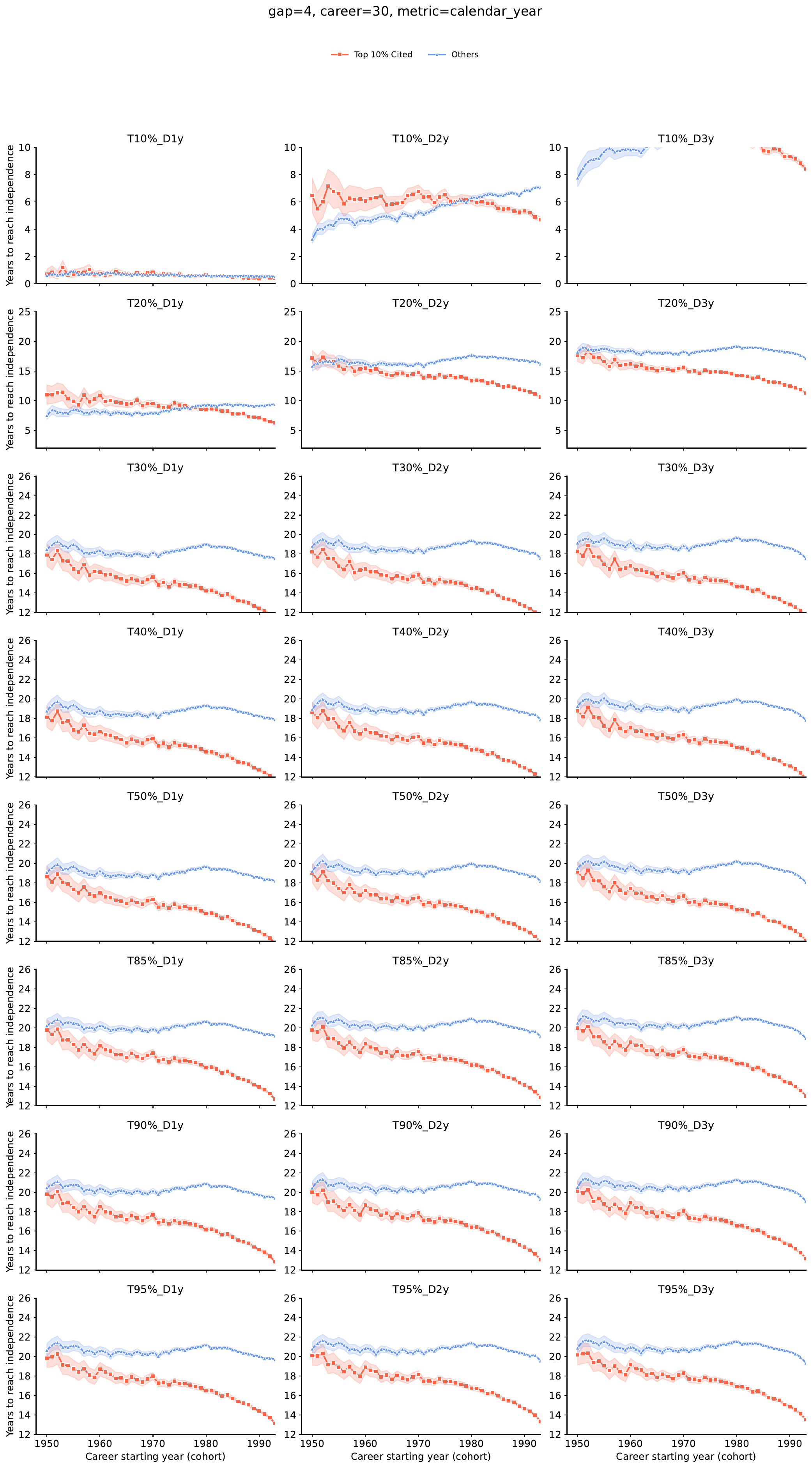}}
{S77}
{\textbf{Robustness of differences in time to reach academic independence by citation impact in Fig.~\ref{fig:Figure5}c: four-year gap, 30-year career window, and calendar-year career time.}
Replication of the analysis in Fig.~\ref{fig:Figure5}c comparing the top 10\% most-cited scientists with other scientists under the indicated parameter specification. All other definitions and analytical procedures are identical to those used in the main analysis.}

\suppfigure{\includegraphics[width=\linewidth,height=0.81\textheight,keepaspectratio]{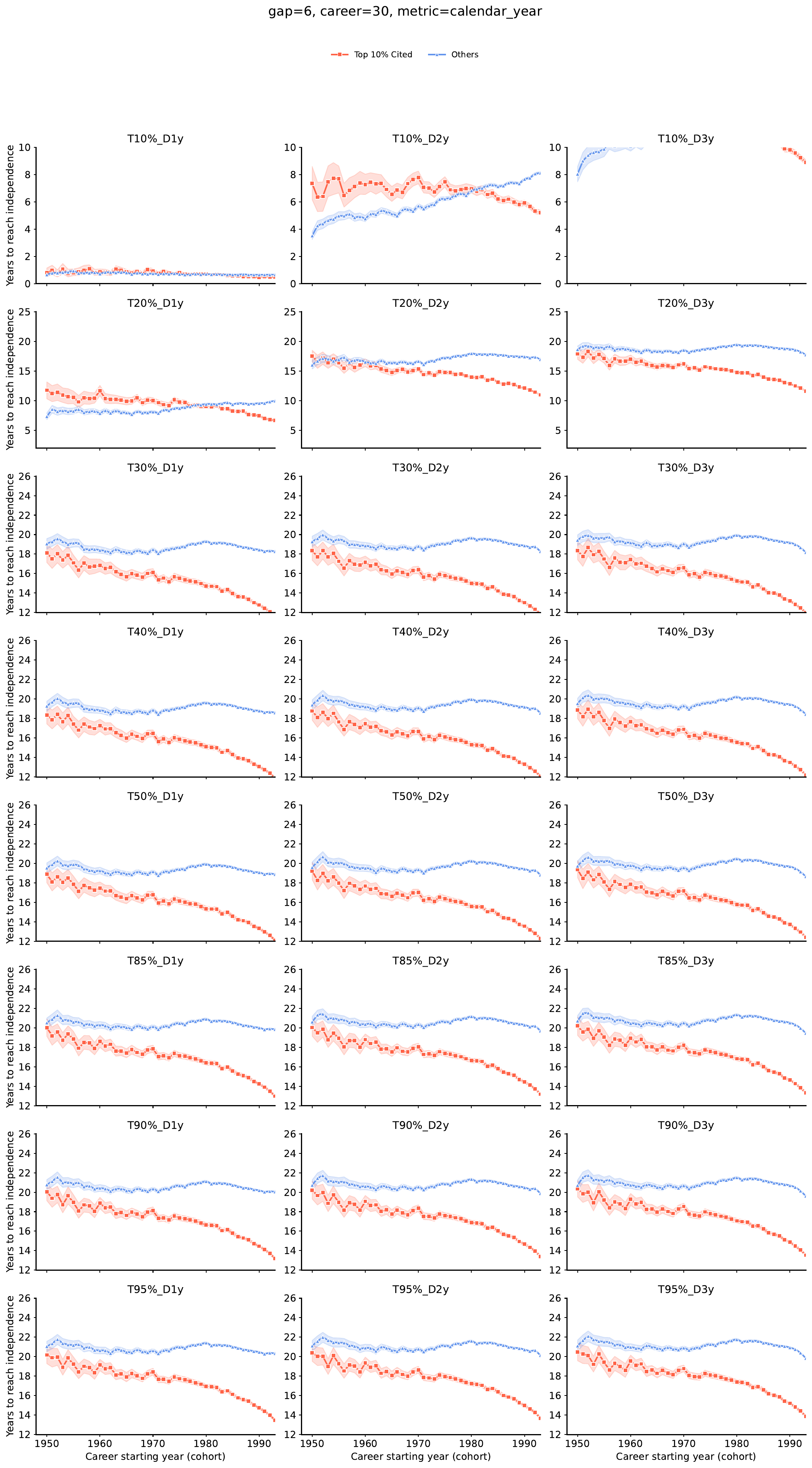}}
{S78}
{\textbf{Robustness of differences in time to reach academic independence by citation impact in Fig.~\ref{fig:Figure5}c: six-year gap, 30-year career window, and calendar-year career time.}
Replication of the analysis in Fig.~\ref{fig:Figure5}c comparing the top 10\% most-cited scientists with other scientists under the indicated parameter specification. All other definitions and analytical procedures are identical to those used in the main analysis.}

\suppfigure{\includegraphics[width=\linewidth,height=0.81\textheight,keepaspectratio]{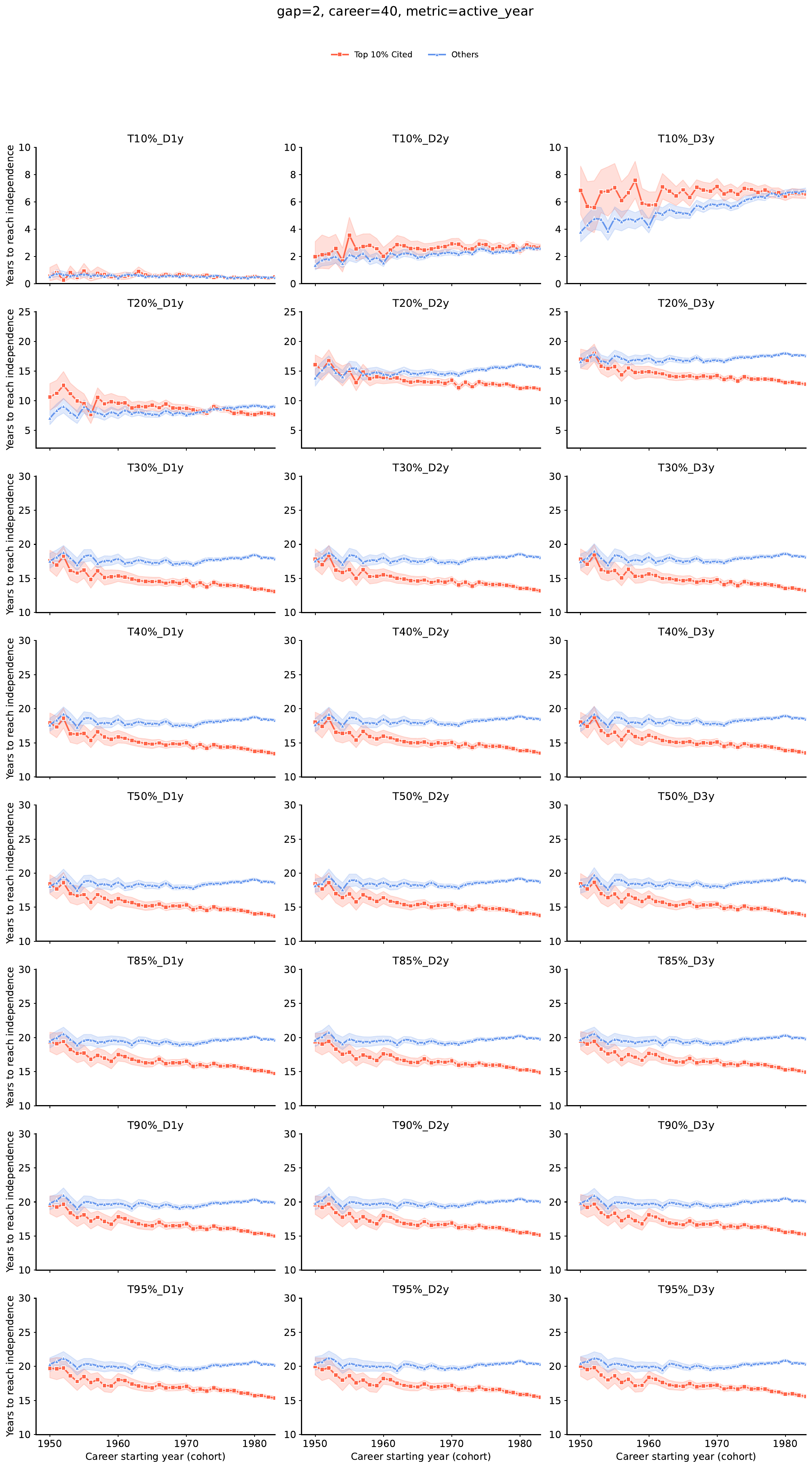}}
{S79}
{\textbf{Robustness of differences in time to reach academic independence by citation impact in Fig.~\ref{fig:Figure5}c: two-year gap, 40-year career window, and active-year career time.}
Replication of the analysis in Fig.~\ref{fig:Figure5}c comparing the top 10\% most-cited scientists with other scientists under the indicated parameter specification. All other definitions and analytical procedures are identical to those used in the main analysis.}

\suppfigure{\includegraphics[width=\linewidth,height=0.81\textheight,keepaspectratio]{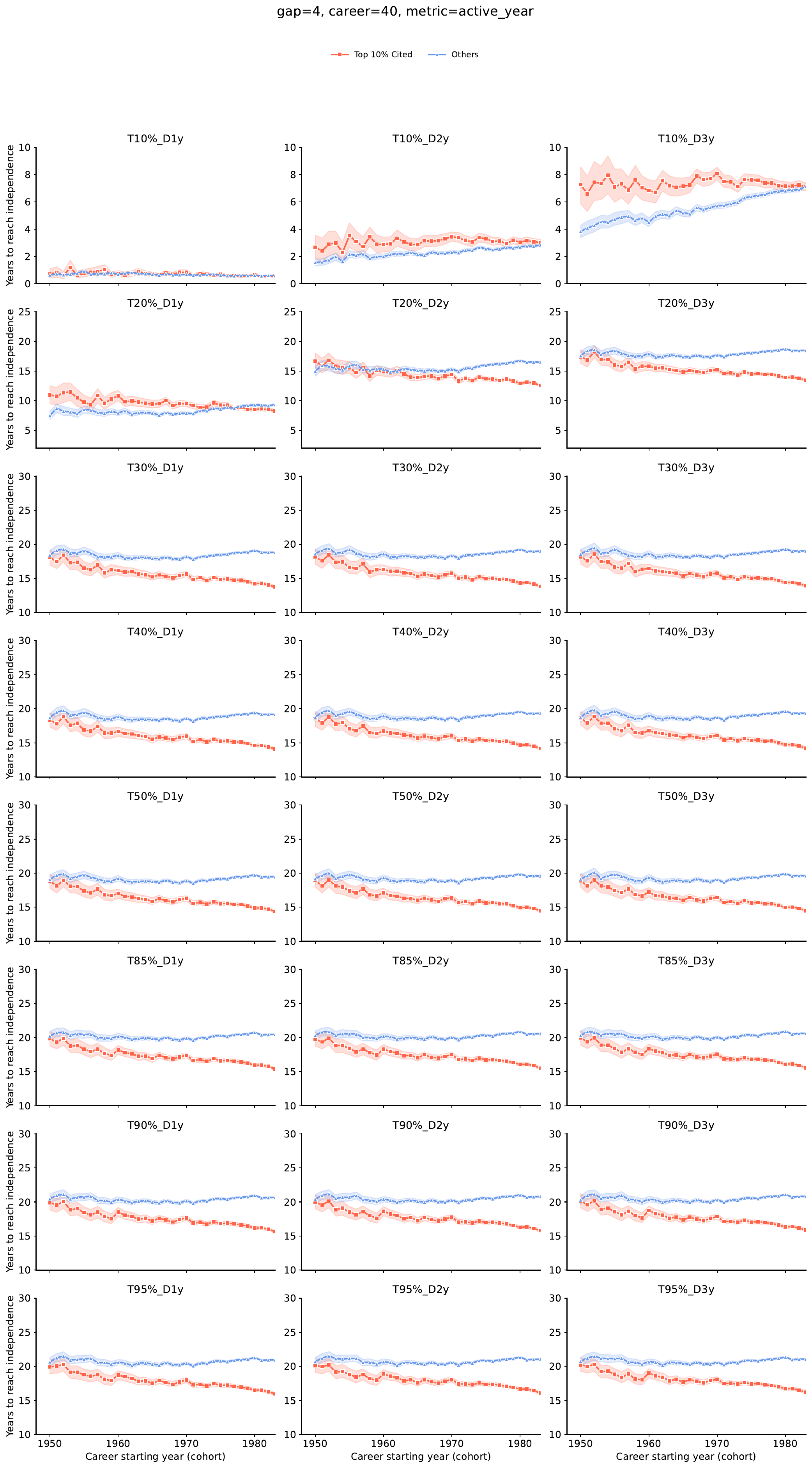}}
{S80}
{\textbf{Robustness of differences in time to reach academic independence by citation impact in Fig.~\ref{fig:Figure5}c: four-year gap, 40-year career window, and active-year career time.}
Replication of the analysis in Fig.~\ref{fig:Figure5}c comparing the top 10\% most-cited scientists with other scientists under the indicated parameter specification. All other definitions and analytical procedures are identical to those used in the main analysis.}

\suppfigure{\includegraphics[width=\linewidth,height=0.81\textheight,keepaspectratio]{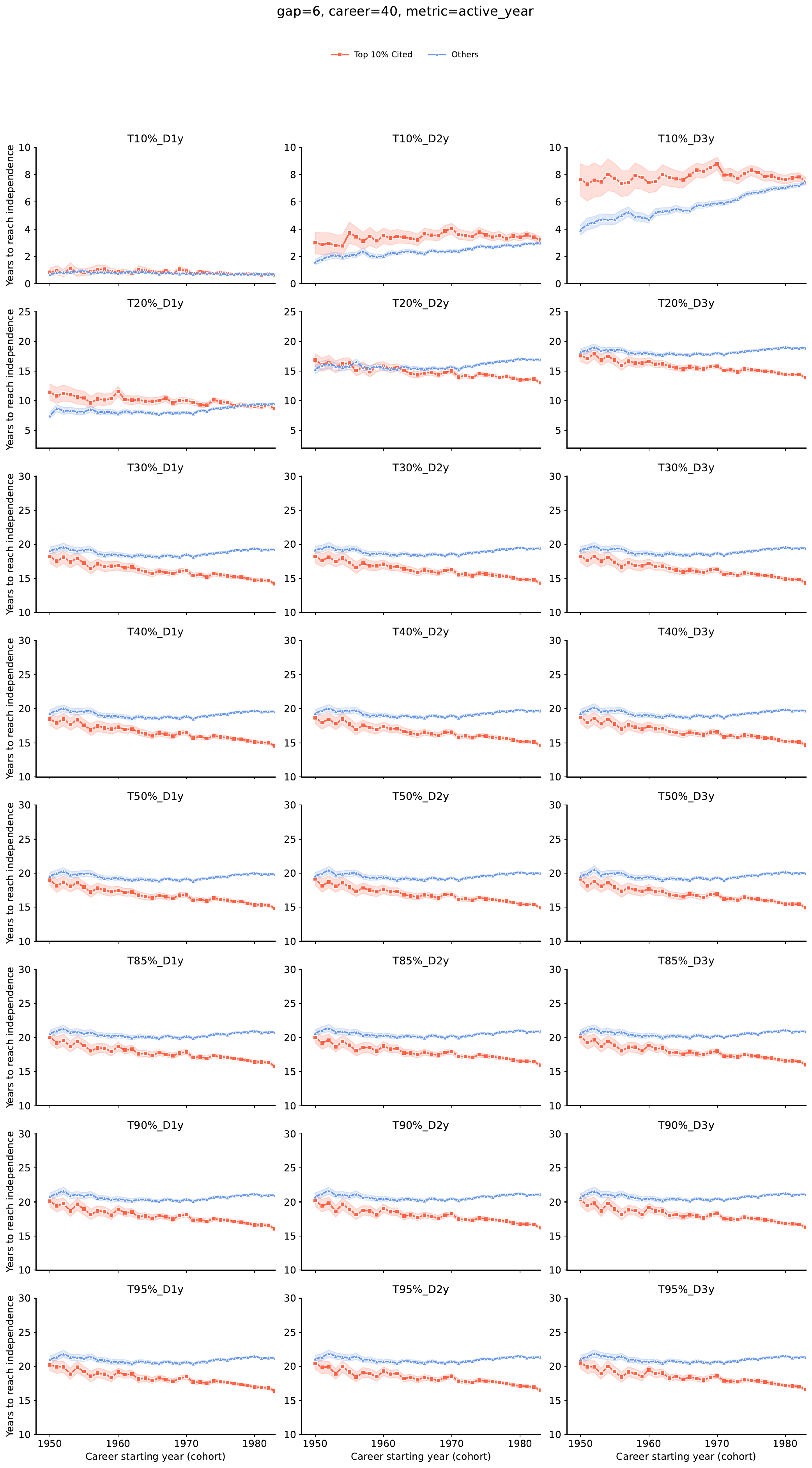}}
{S81}
{\textbf{Robustness of differences in time to reach academic independence by citation impact in Fig.~\ref{fig:Figure5}c: six-year gap, 40-year career window, and active-year career time.}
Replication of the analysis in Fig.~\ref{fig:Figure5}c comparing the top 10\% most-cited scientists with other scientists under the indicated parameter specification. All other definitions and analytical procedures are identical to those used in the main analysis.}

\suppfigure{\includegraphics[width=\linewidth,height=0.81\textheight,keepaspectratio]{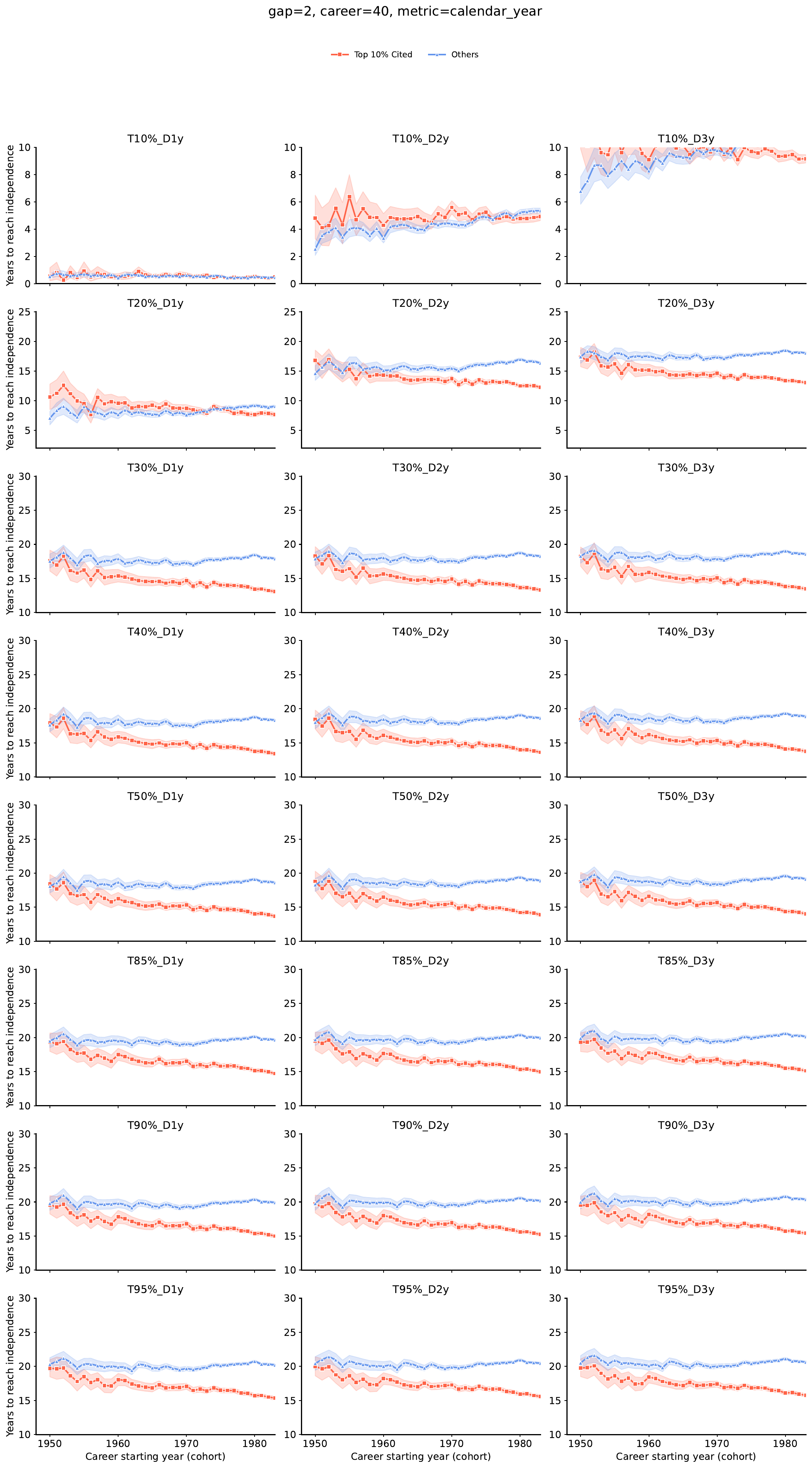}}
{S82}
{\textbf{Robustness of differences in time to reach academic independence by citation impact in Fig.~\ref{fig:Figure5}c: two-year gap, 40-year career window, and calendar-year career time.}
Replication of the analysis in Fig.~\ref{fig:Figure5}c comparing the top 10\% most-cited scientists with other scientists under the indicated parameter specification. All other definitions and analytical procedures are identical to those used in the main analysis.}

\suppfigure{\includegraphics[width=\linewidth,height=0.81\textheight,keepaspectratio]{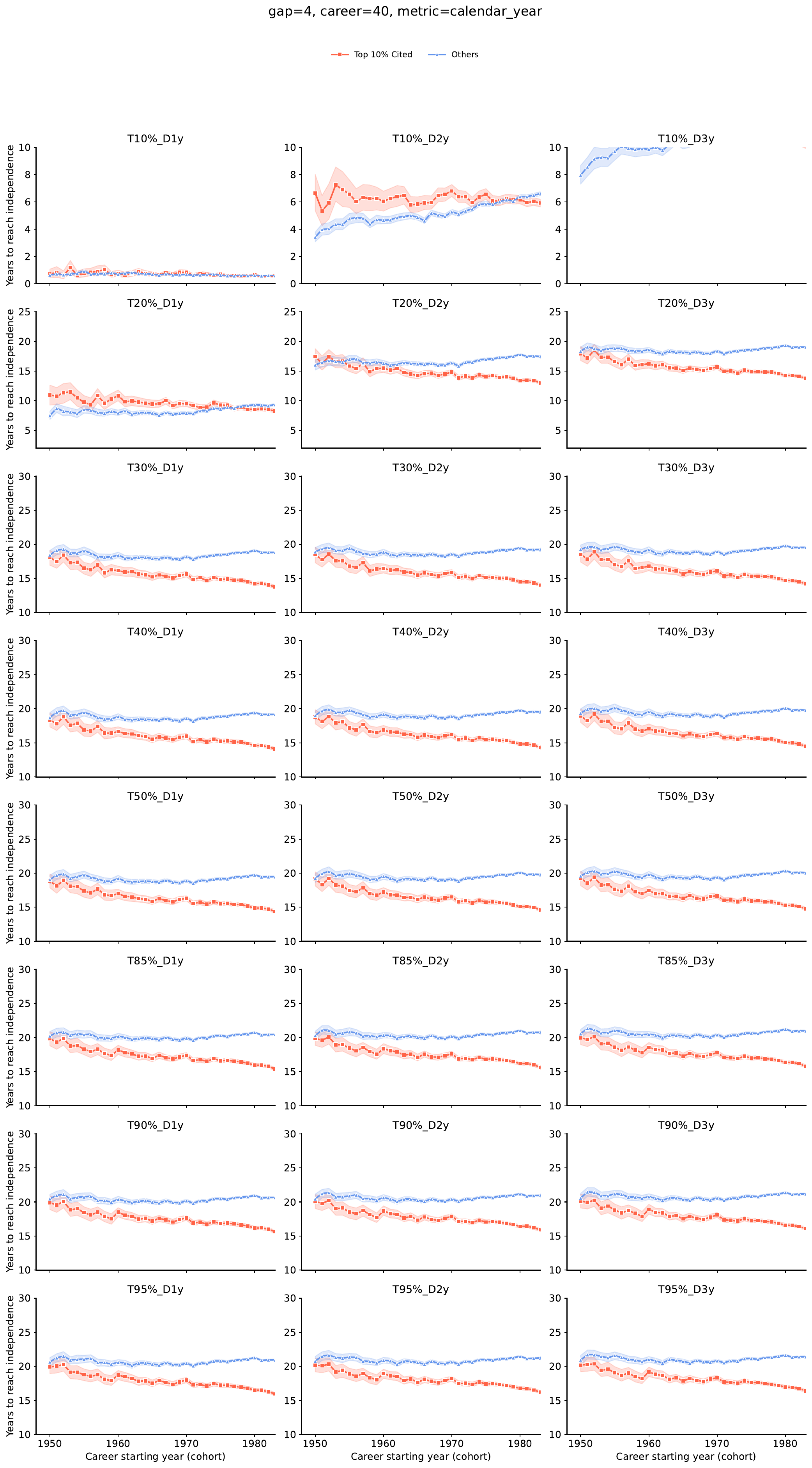}}
{S83}
{\textbf{Robustness of differences in time to reach academic independence by citation impact in Fig.~\ref{fig:Figure5}c: four-year gap, 40-year career window, and calendar-year career time.}
Replication of the analysis in Fig.~\ref{fig:Figure5}c comparing the top 10\% most-cited scientists with other scientists under the indicated parameter specification. All other definitions and analytical procedures are identical to those used in the main analysis.}

\suppfigure{\includegraphics[width=\linewidth,height=0.81\textheight,keepaspectratio]{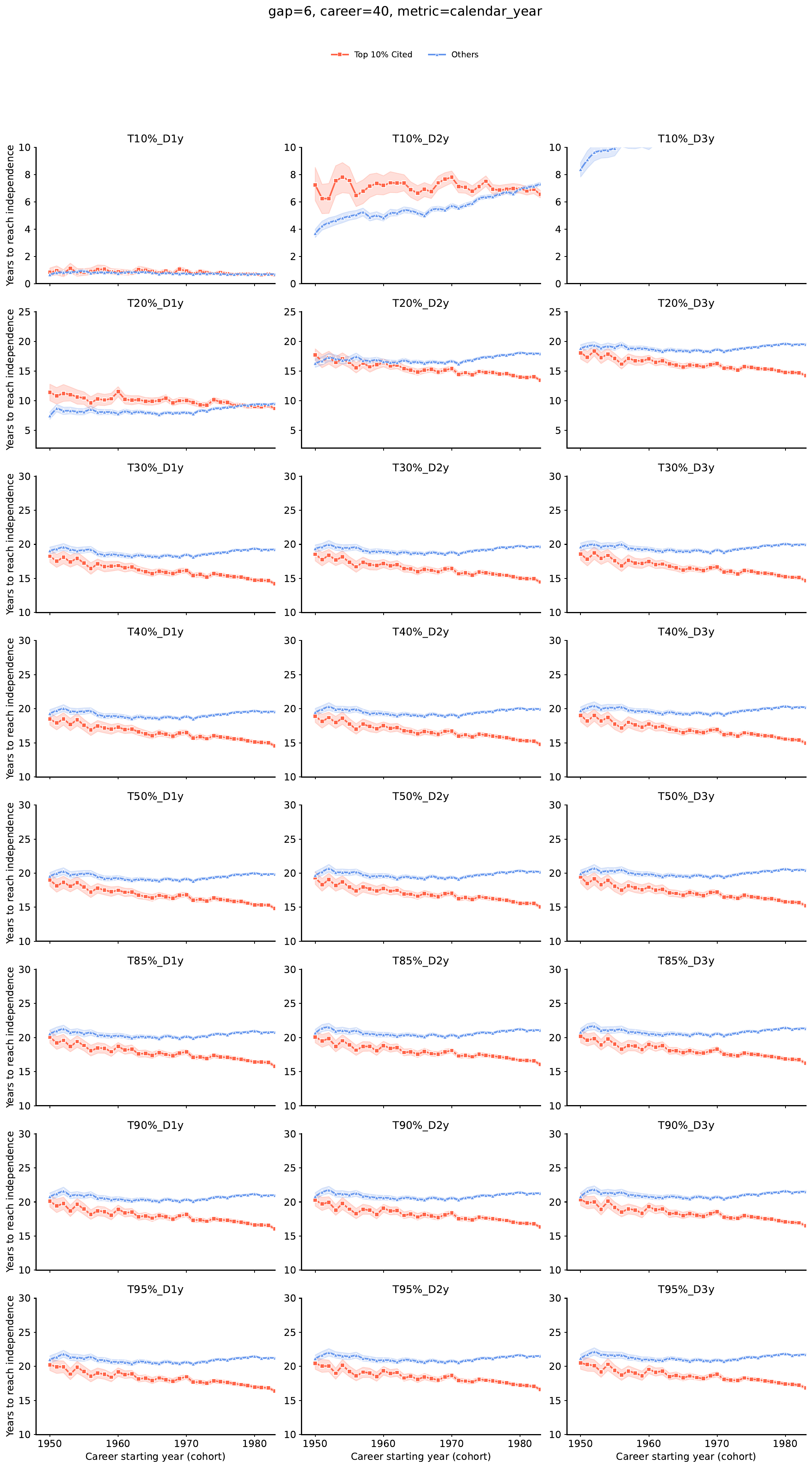}}
{S84}
{\textbf{Robustness of differences in time to reach academic independence by citation impact in Fig.~\ref{fig:Figure5}c: six-year gap, 40-year career window, and calendar-year career time.}
Replication of the analysis in Fig.~\ref{fig:Figure5}c comparing the top 10\% most-cited scientists with other scientists under the indicated parameter specification. All other definitions and analytical procedures are identical to those used in the main analysis.}

\suppfigure{\includegraphics[width=\linewidth,height=0.81\textheight,keepaspectratio]{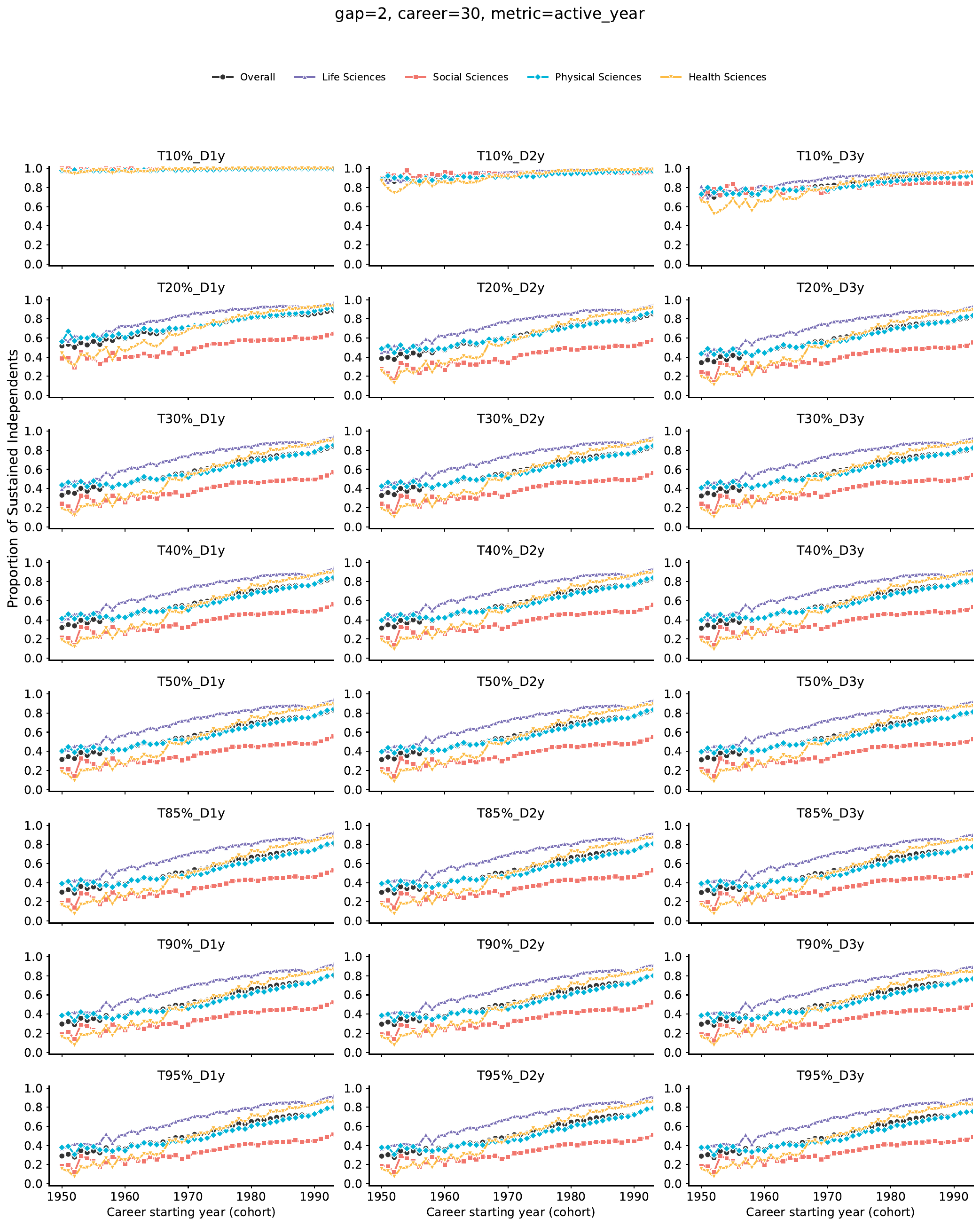}}
{S85}
{\textbf{Robustness of disciplinary differences in sustained independence in Fig.~\ref{fig:Figure5}d: two-year gap, 30-year career window, and active-year career time.}
Replication of the analysis in Fig.~\ref{fig:Figure5}d across scientific domains under the indicated parameter specification. All other definitions and analytical procedures are identical to those used in the main analysis.}

\suppfigure{\includegraphics[width=\linewidth,height=0.81\textheight,keepaspectratio]{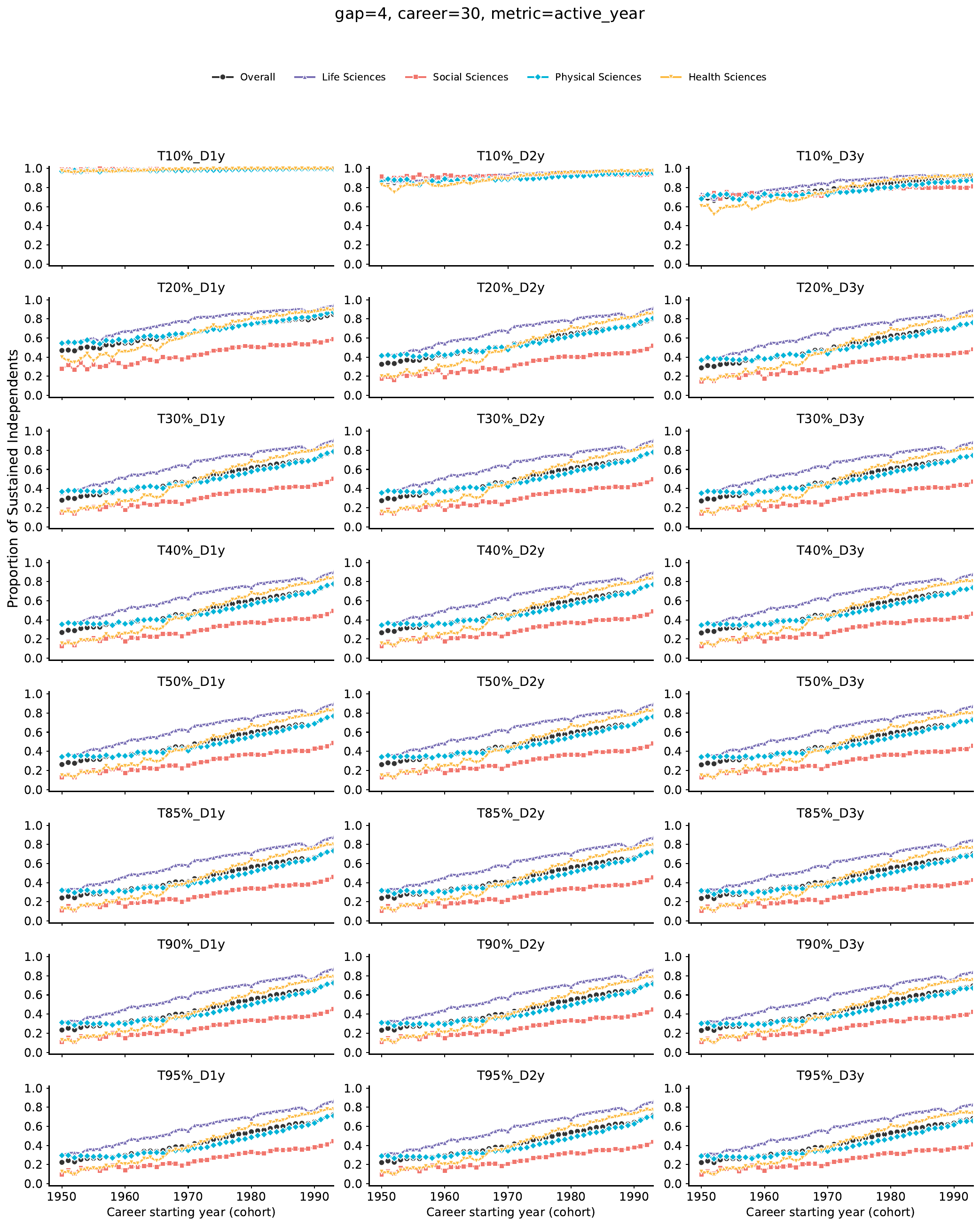}}
{S86}
{\textbf{Robustness of disciplinary differences in sustained independence in Fig.~\ref{fig:Figure5}d: four-year gap, 30-year career window, and active-year career time.}
Replication of the analysis in Fig.~\ref{fig:Figure5}d across scientific domains under the indicated parameter specification. All other definitions and analytical procedures are identical to those used in the main analysis.}

\suppfigure{\includegraphics[width=\linewidth,height=0.81\textheight,keepaspectratio]{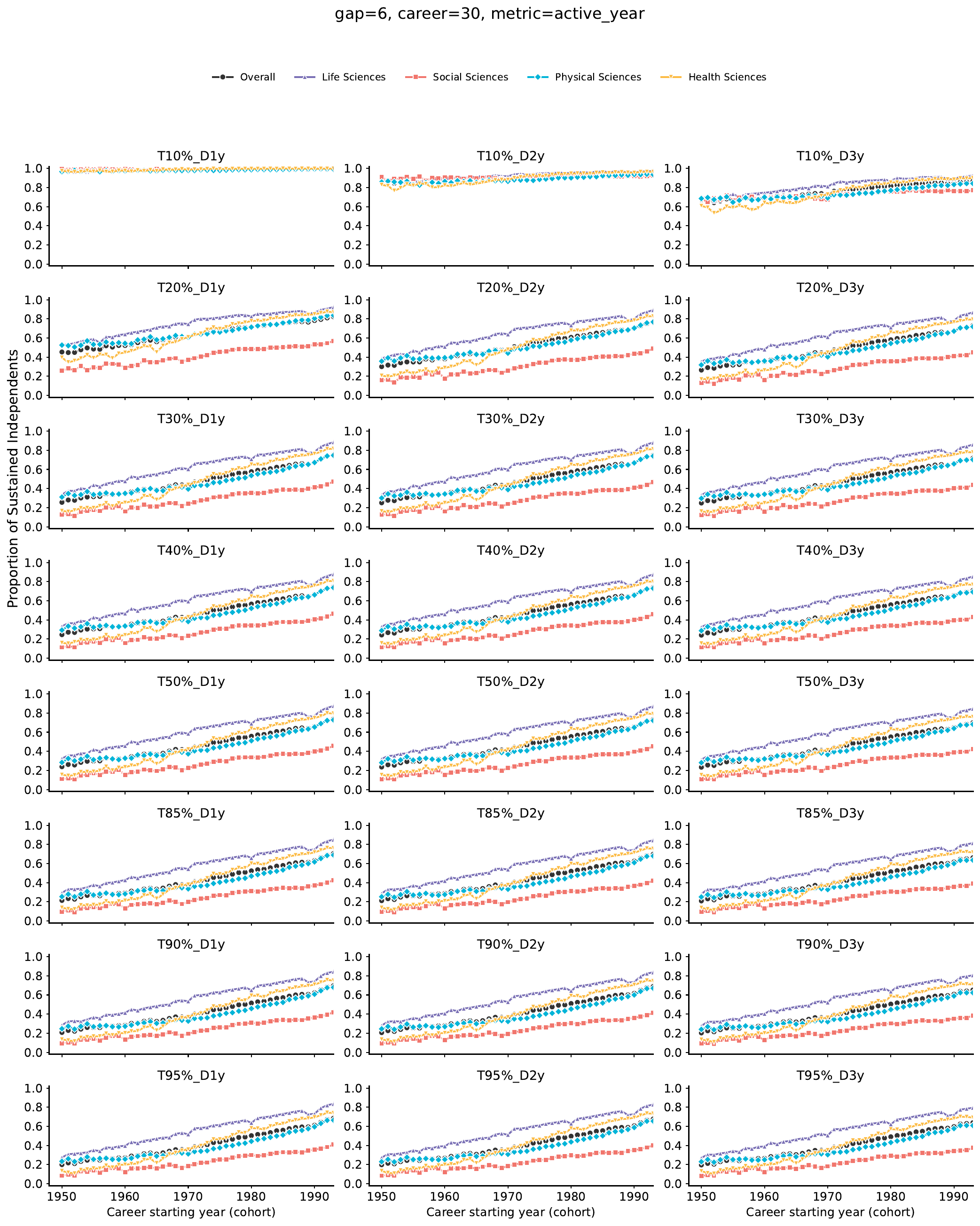}}
{S87}
{\textbf{Robustness of disciplinary differences in sustained independence in Fig.~\ref{fig:Figure5}d: six-year gap, 30-year career window, and active-year career time.}
Replication of the analysis in Fig.~\ref{fig:Figure5}d across scientific domains under the indicated parameter specification. All other definitions and analytical procedures are identical to those used in the main analysis.}

\suppfigure{\includegraphics[width=\linewidth,height=0.81\textheight,keepaspectratio]{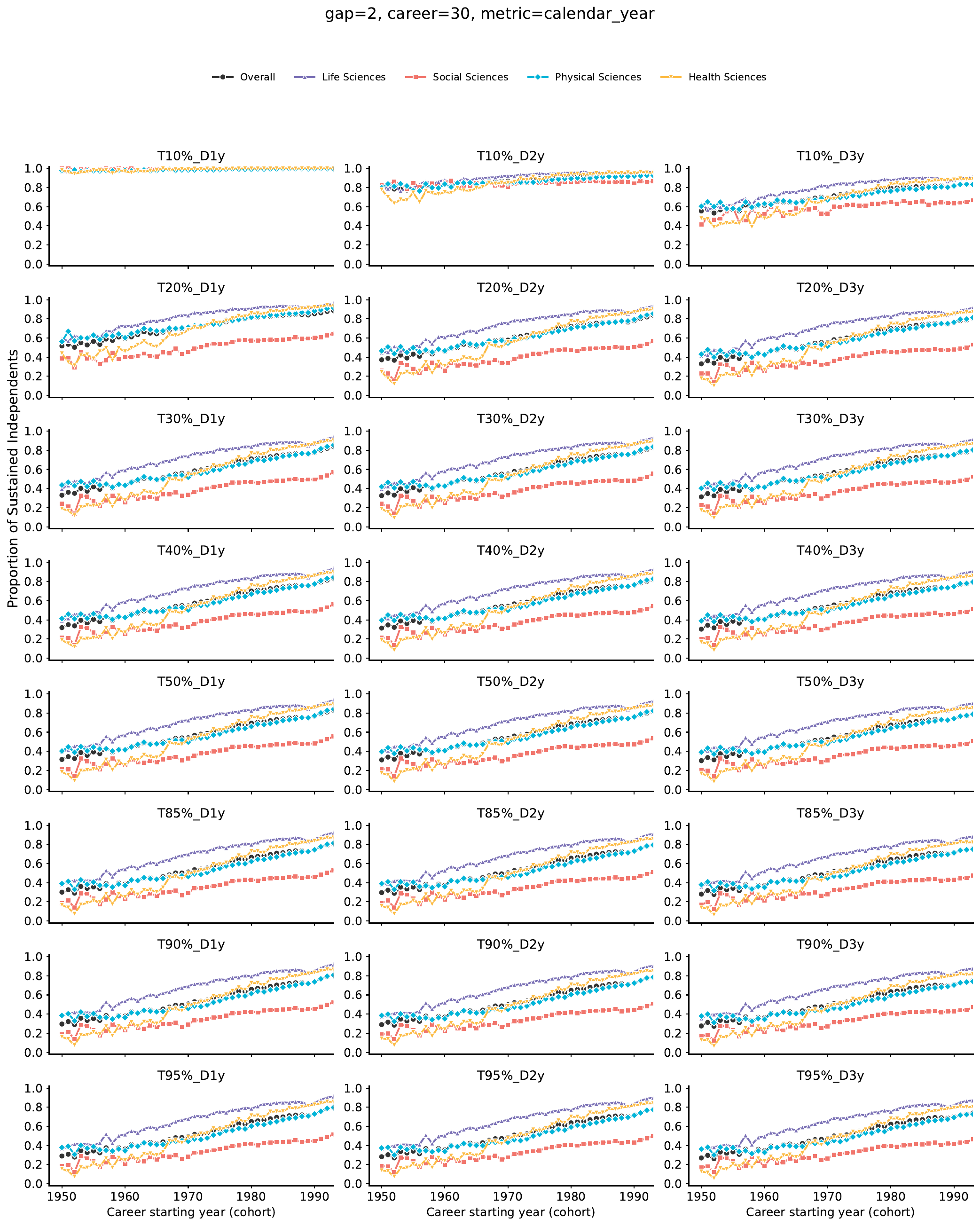}}
{S88}
{\textbf{Robustness of disciplinary differences in sustained independence in Fig.~\ref{fig:Figure5}d: two-year gap, 30-year career window, and calendar-year career time.}
Replication of the analysis in Fig.~\ref{fig:Figure5}d across scientific domains under the indicated parameter specification. All other definitions and analytical procedures are identical to those used in the main analysis.}

\suppfigure{\includegraphics[width=\linewidth,height=0.81\textheight,keepaspectratio]{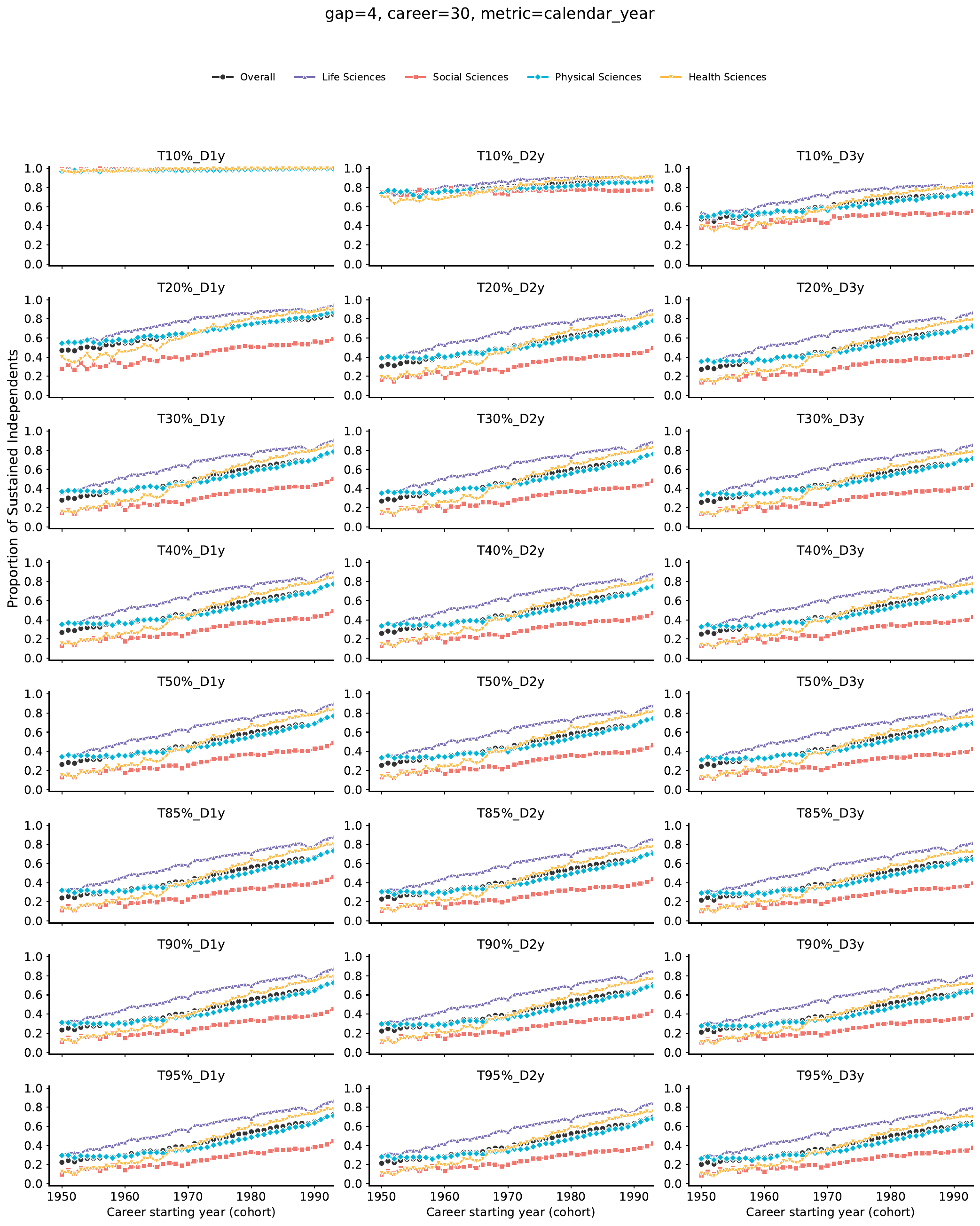}}
{S89}
{\textbf{Robustness of disciplinary differences in sustained independence in Fig.~\ref{fig:Figure5}d: four-year gap, 30-year career window, and calendar-year career time.}
Replication of the analysis in Fig.~\ref{fig:Figure5}d across scientific domains under the indicated parameter specification. All other definitions and analytical procedures are identical to those used in the main analysis.}

\suppfigure{\includegraphics[width=\linewidth,height=0.81\textheight,keepaspectratio]{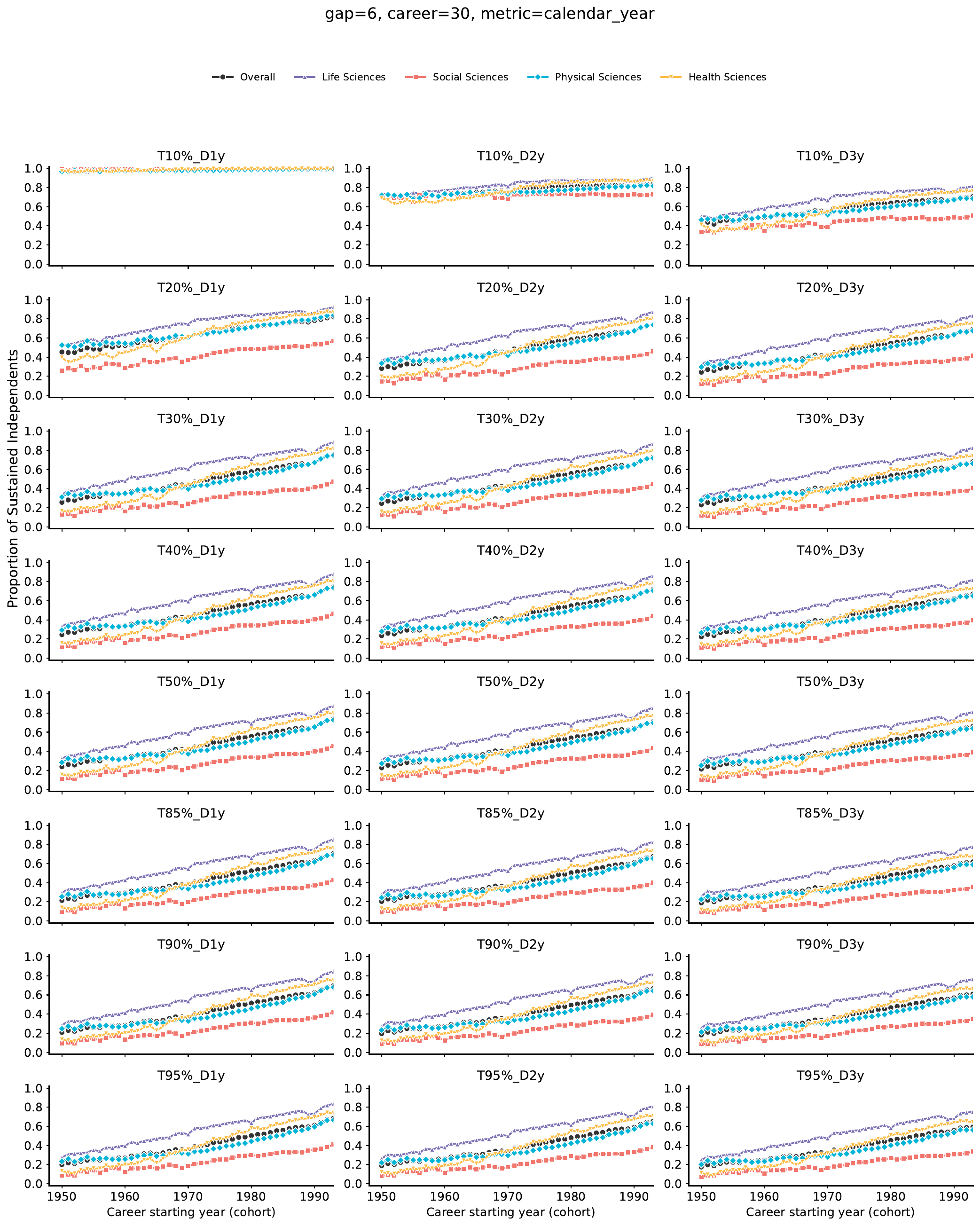}}
{S90}
{\textbf{Robustness of disciplinary differences in sustained independence in Fig.~\ref{fig:Figure5}d: six-year gap, 30-year career window, and calendar-year career time.}
Replication of the analysis in Fig.~\ref{fig:Figure5}d across scientific domains under the indicated parameter specification. All other definitions and analytical procedures are identical to those used in the main analysis.}

\suppfigure{\includegraphics[width=\linewidth,height=0.81\textheight,keepaspectratio]{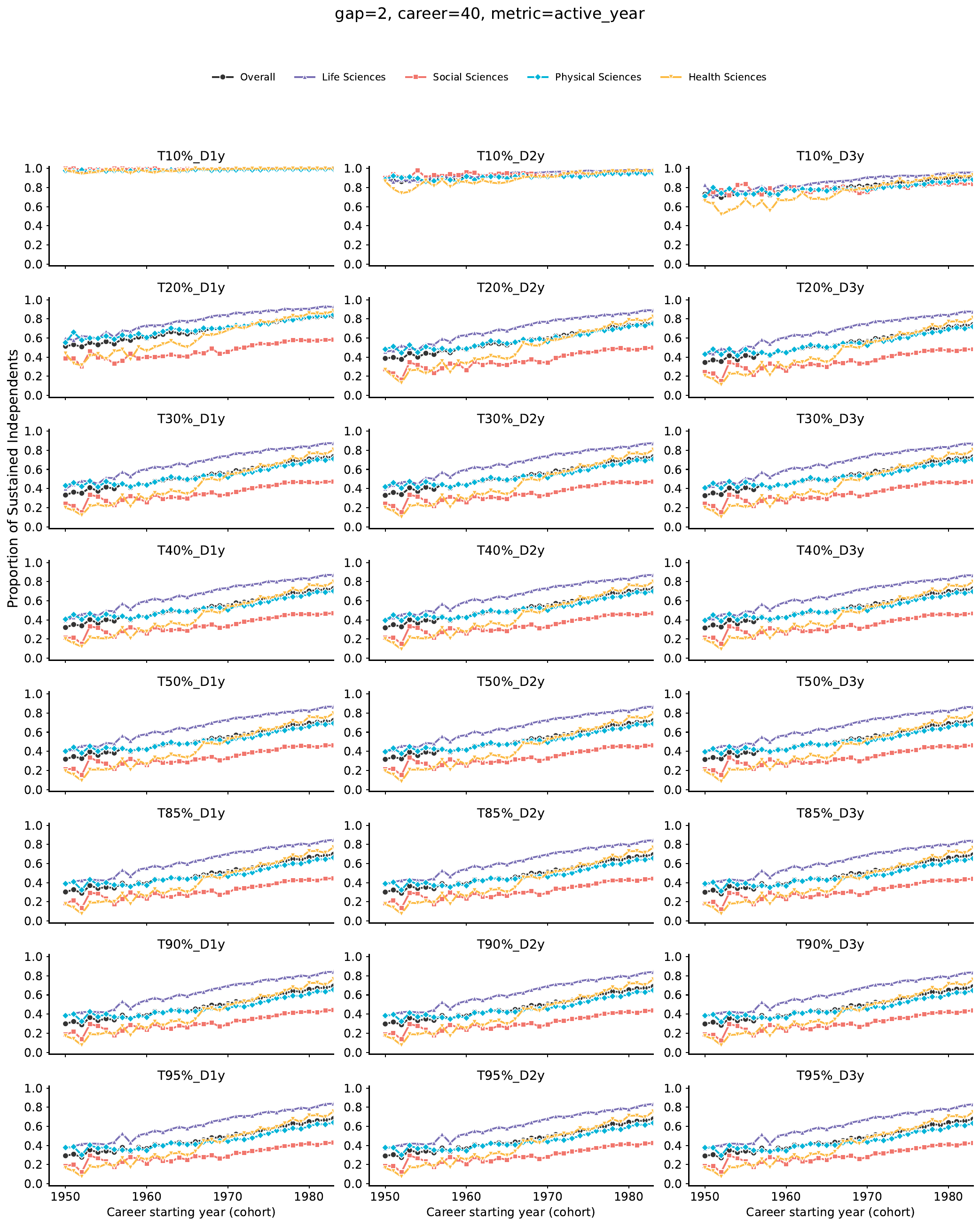}}
{S91}
{\textbf{Robustness of disciplinary differences in sustained independence in Fig.~\ref{fig:Figure5}d: two-year gap, 40-year career window, and active-year career time.}
Replication of the analysis in Fig.~\ref{fig:Figure5}d across scientific domains under the indicated parameter specification. All other definitions and analytical procedures are identical to those used in the main analysis.}

\suppfigure{\includegraphics[width=\linewidth,height=0.81\textheight,keepaspectratio]{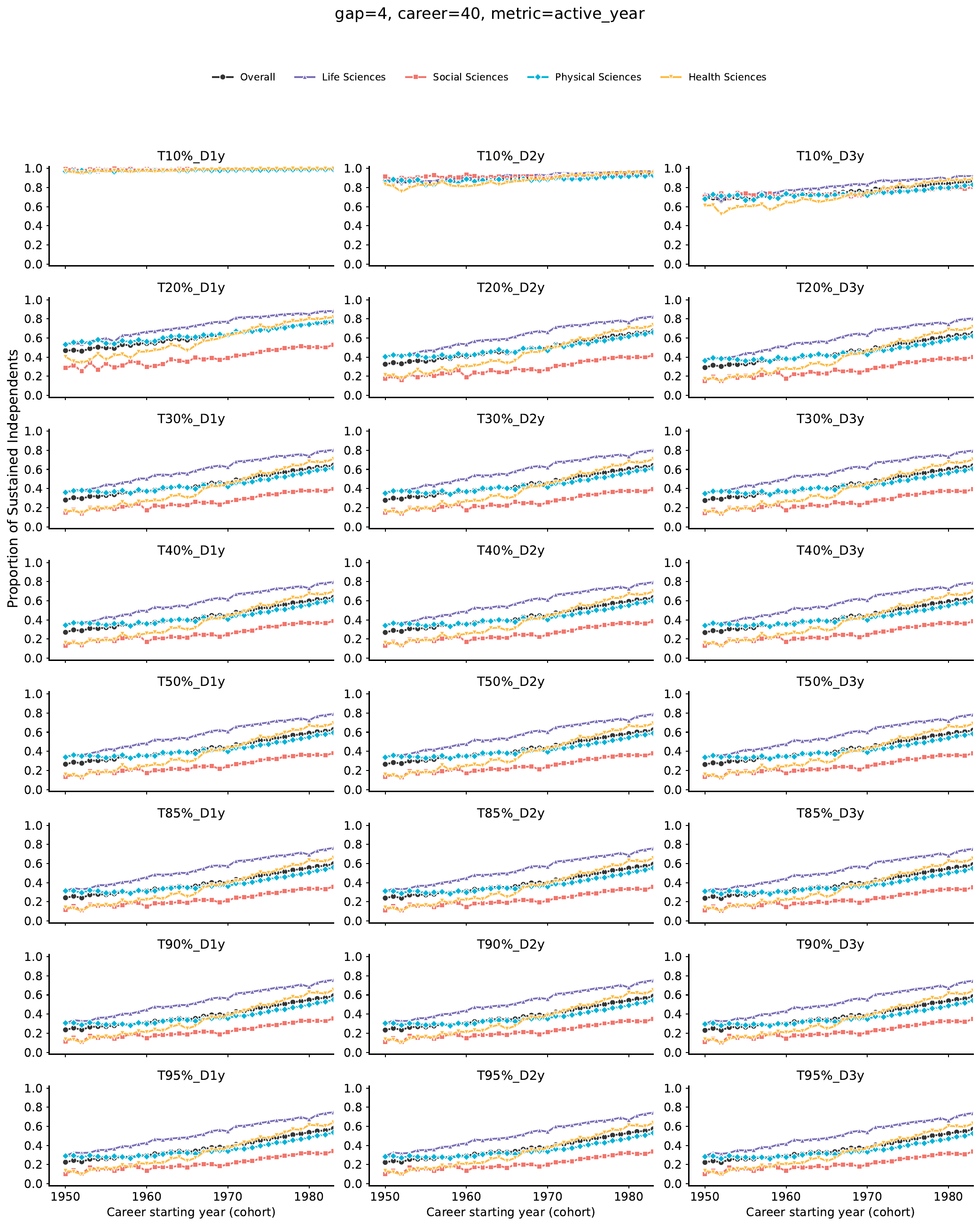}}
{S92}
{\textbf{Robustness of disciplinary differences in sustained independence in Fig.~\ref{fig:Figure5}d: four-year gap, 40-year career window, and active-year career time.}
Replication of the analysis in Fig.~\ref{fig:Figure5}d across scientific domains under the indicated parameter specification. All other definitions and analytical procedures are identical to those used in the main analysis.}

\suppfigure{\includegraphics[width=\linewidth,height=0.81\textheight,keepaspectratio]{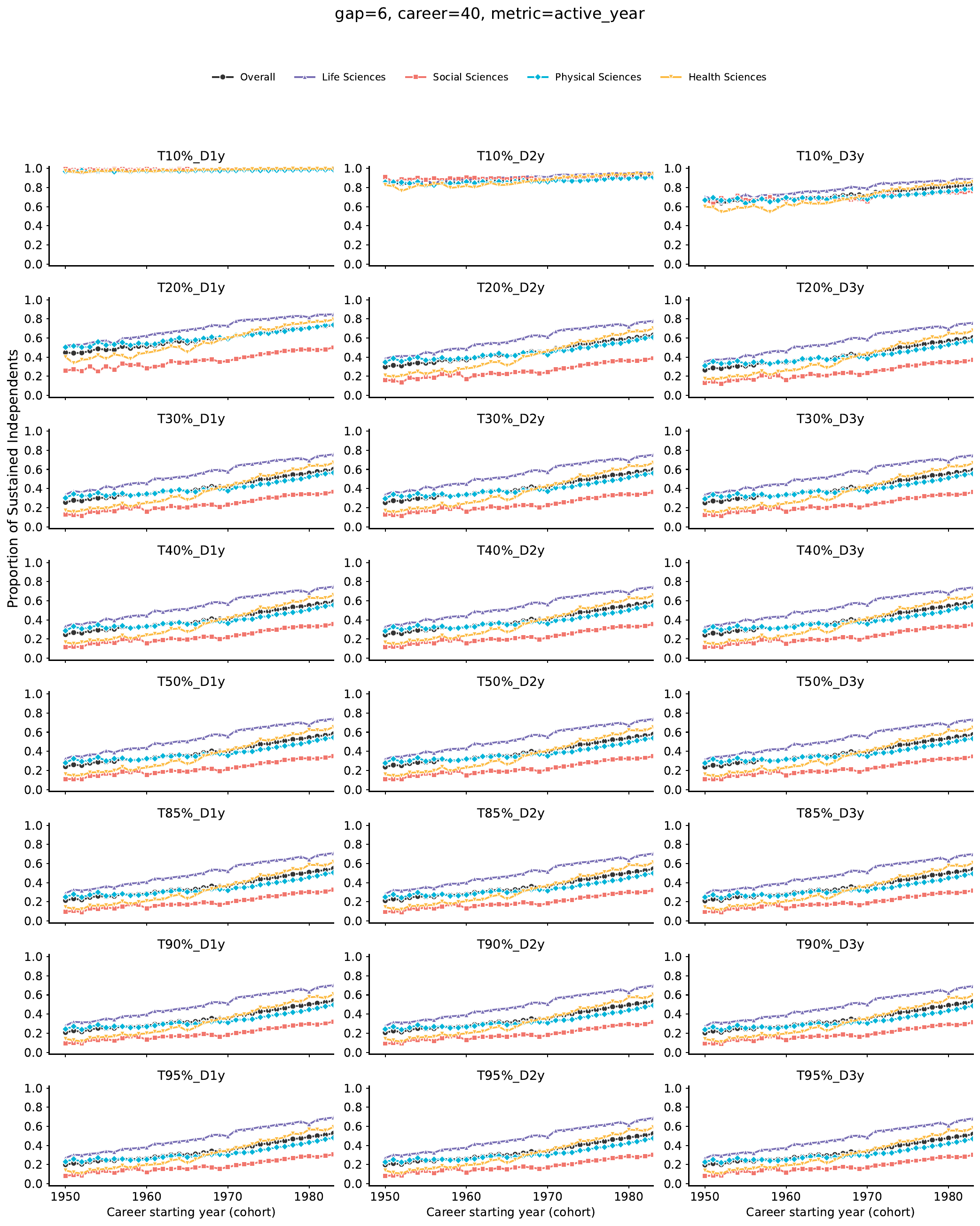}}
{S93}
{\textbf{Robustness of disciplinary differences in sustained independence in Fig.~\ref{fig:Figure5}d: six-year gap, 40-year career window, and active-year career time.}
Replication of the analysis in Fig.~\ref{fig:Figure5}d across scientific domains under the indicated parameter specification. All other definitions and analytical procedures are identical to those used in the main analysis.}

\suppfigure{\includegraphics[width=\linewidth,height=0.81\textheight,keepaspectratio]{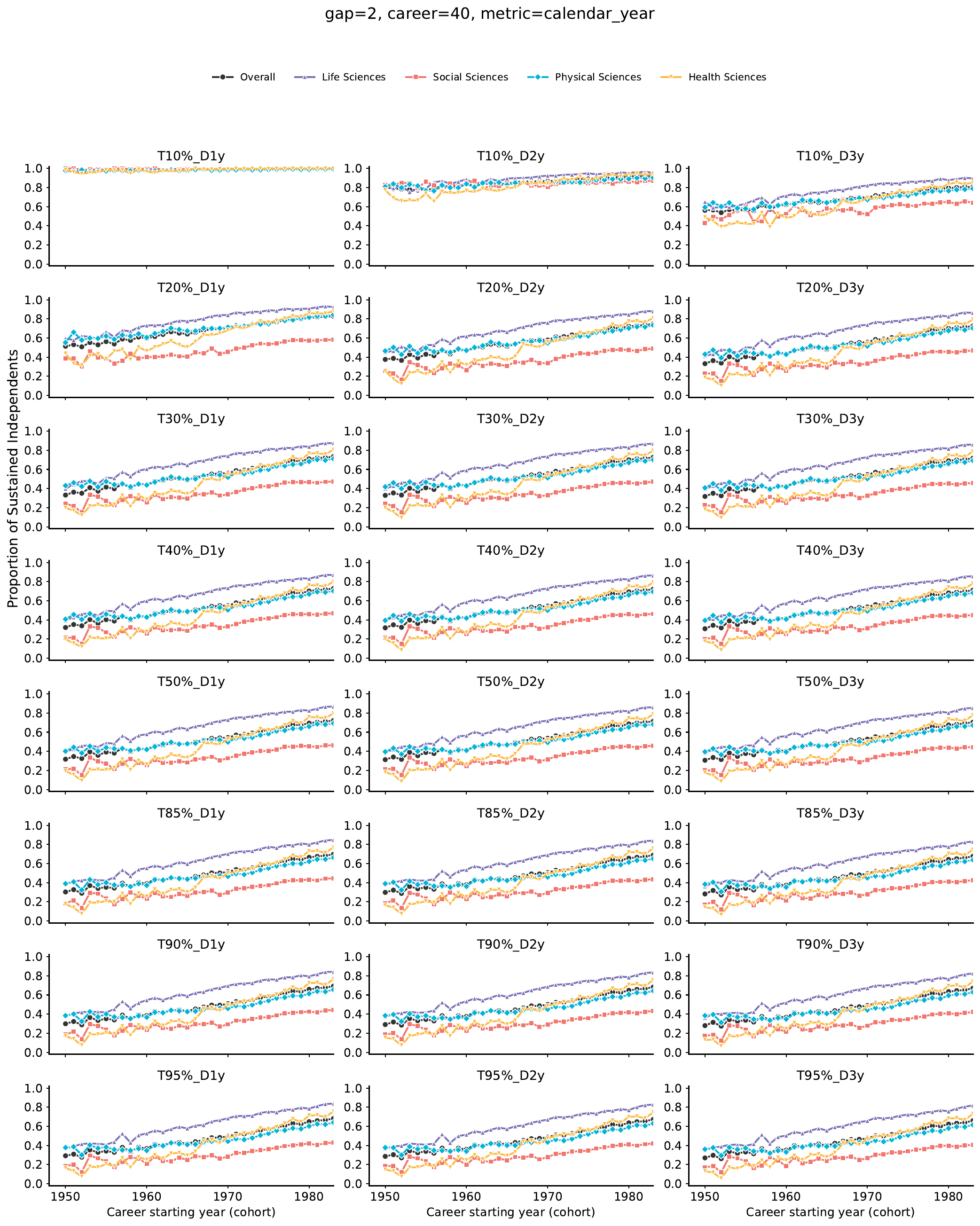}}
{S94}
{\textbf{Robustness of disciplinary differences in sustained independence in Fig.~\ref{fig:Figure5}d: two-year gap, 40-year career window, and calendar-year career time.}
Replication of the analysis in Fig.~\ref{fig:Figure5}d across scientific domains under the indicated parameter specification. All other definitions and analytical procedures are identical to those used in the main analysis.}

\suppfigure{\includegraphics[width=\linewidth,height=0.81\textheight,keepaspectratio]{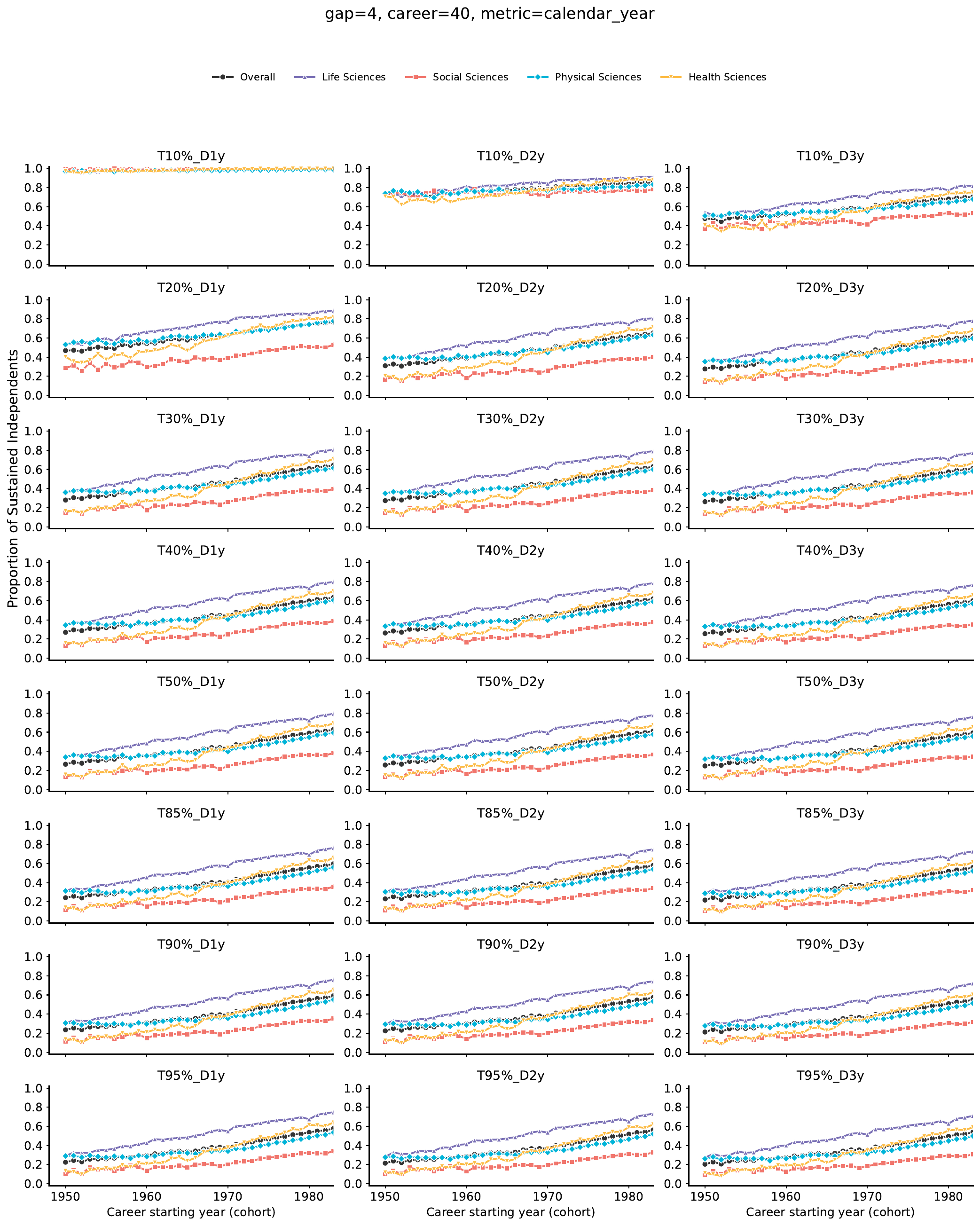}}
{S95}
{\textbf{Robustness of disciplinary differences in sustained independence in Fig.~\ref{fig:Figure5}d: four-year gap, 40-year career window, and calendar-year career time.}
Replication of the analysis in Fig.~\ref{fig:Figure5}d across scientific domains under the indicated parameter specification. All other definitions and analytical procedures are identical to those used in the main analysis.}

\suppfigure{\includegraphics[width=\linewidth,height=0.81\textheight,keepaspectratio]{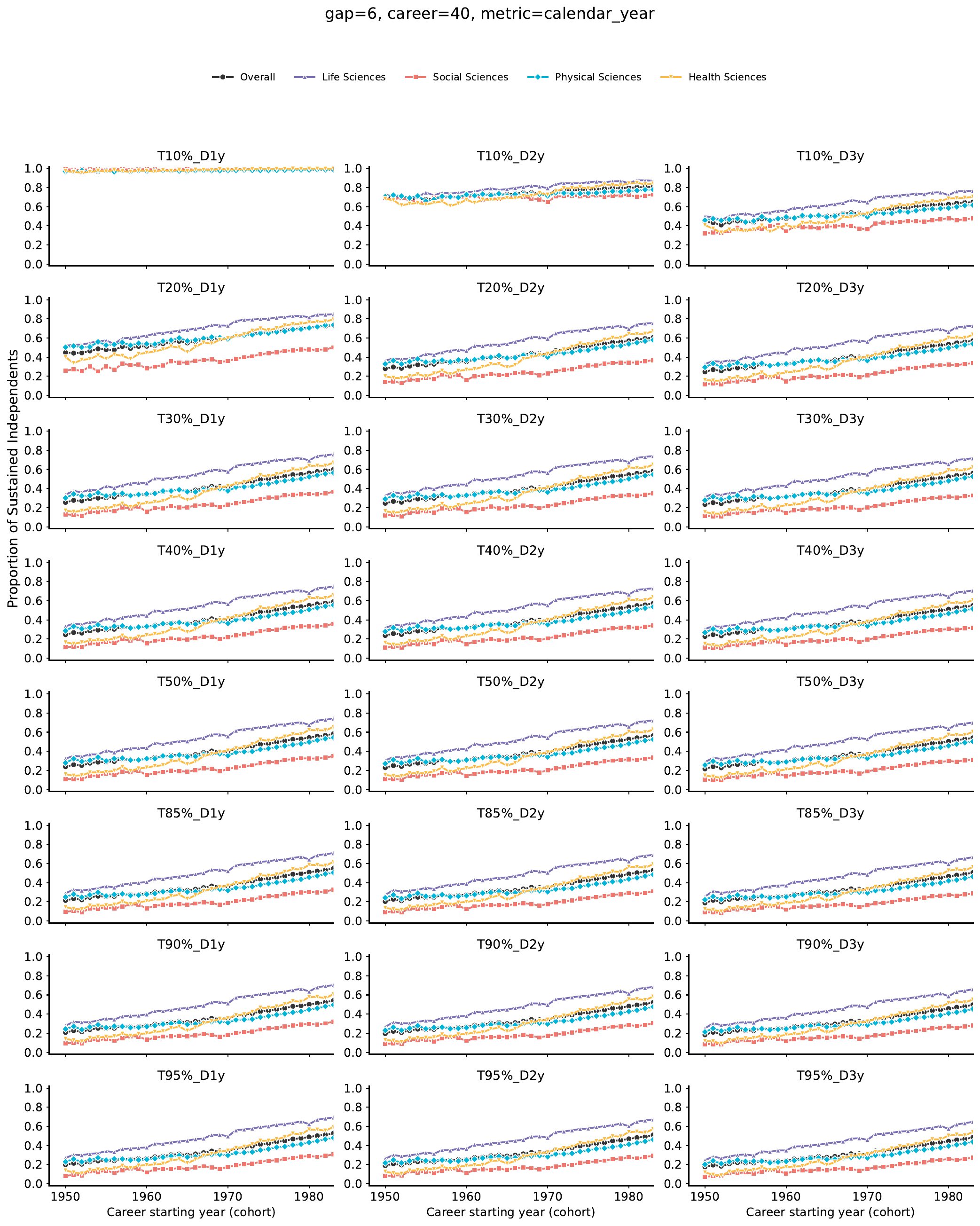}}
{S96}
{\textbf{Robustness of disciplinary differences in sustained independence in Fig.~\ref{fig:Figure5}d: six-year gap, 40-year career window, and calendar-year career time.}
Replication of the analysis in Fig.~\ref{fig:Figure5}d across scientific domains under the indicated parameter specification. All other definitions and analytical procedures are identical to those used in the main analysis.}

\suppfigure{\includegraphics[width=\linewidth,height=0.81\textheight,keepaspectratio]{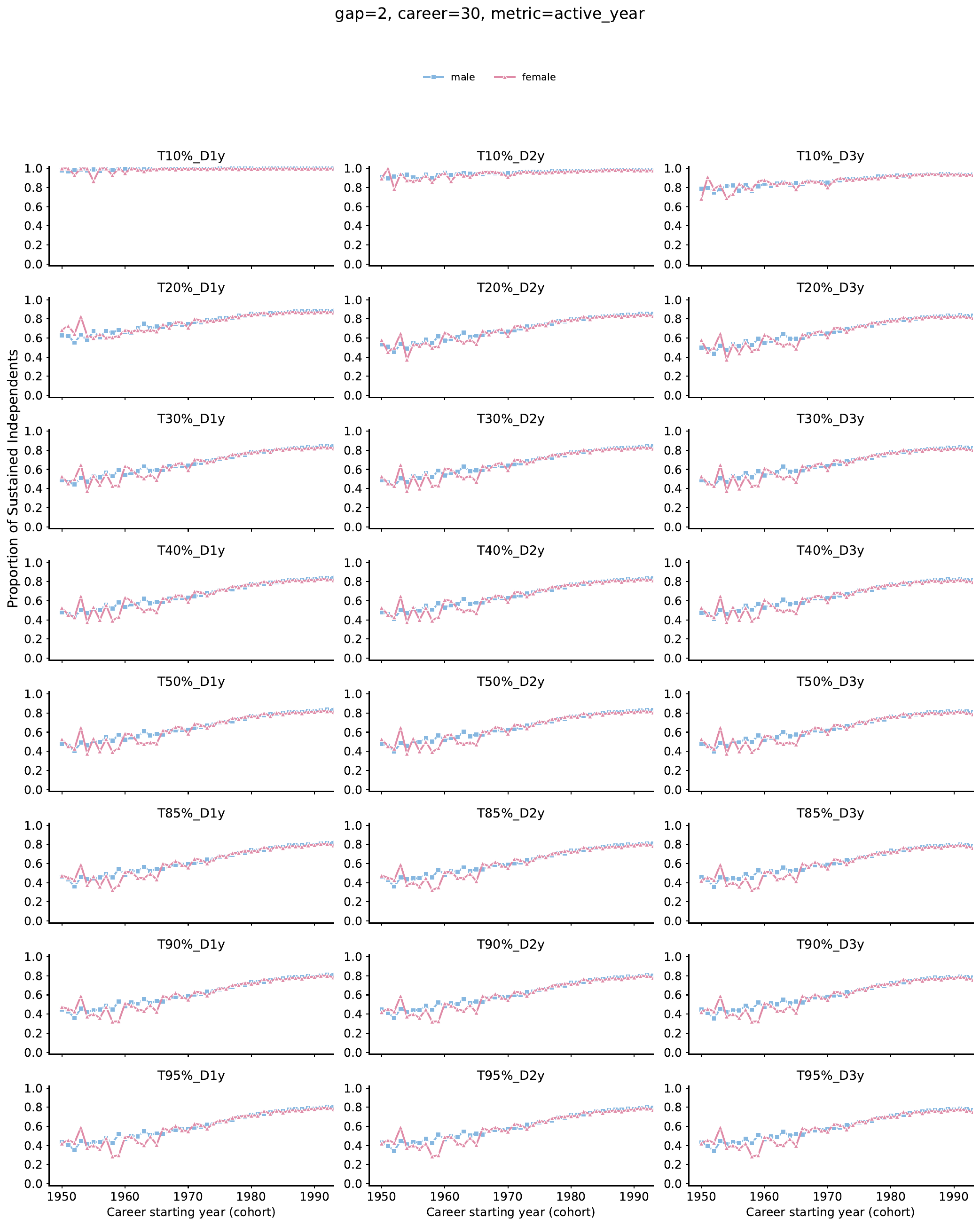}}
{S97}
{\textbf{Robustness of gender differences in sustained independence in Fig.~\ref{fig:Figure5}e: two-year gap, 30-year career window, and active-year career time.}
Replication of the analysis in Fig.~\ref{fig:Figure5}e under the indicated parameter specification. All other definitions and analytical procedures are identical to those used in the main analysis.}

\suppfigure{\includegraphics[width=\linewidth,height=0.81\textheight,keepaspectratio]{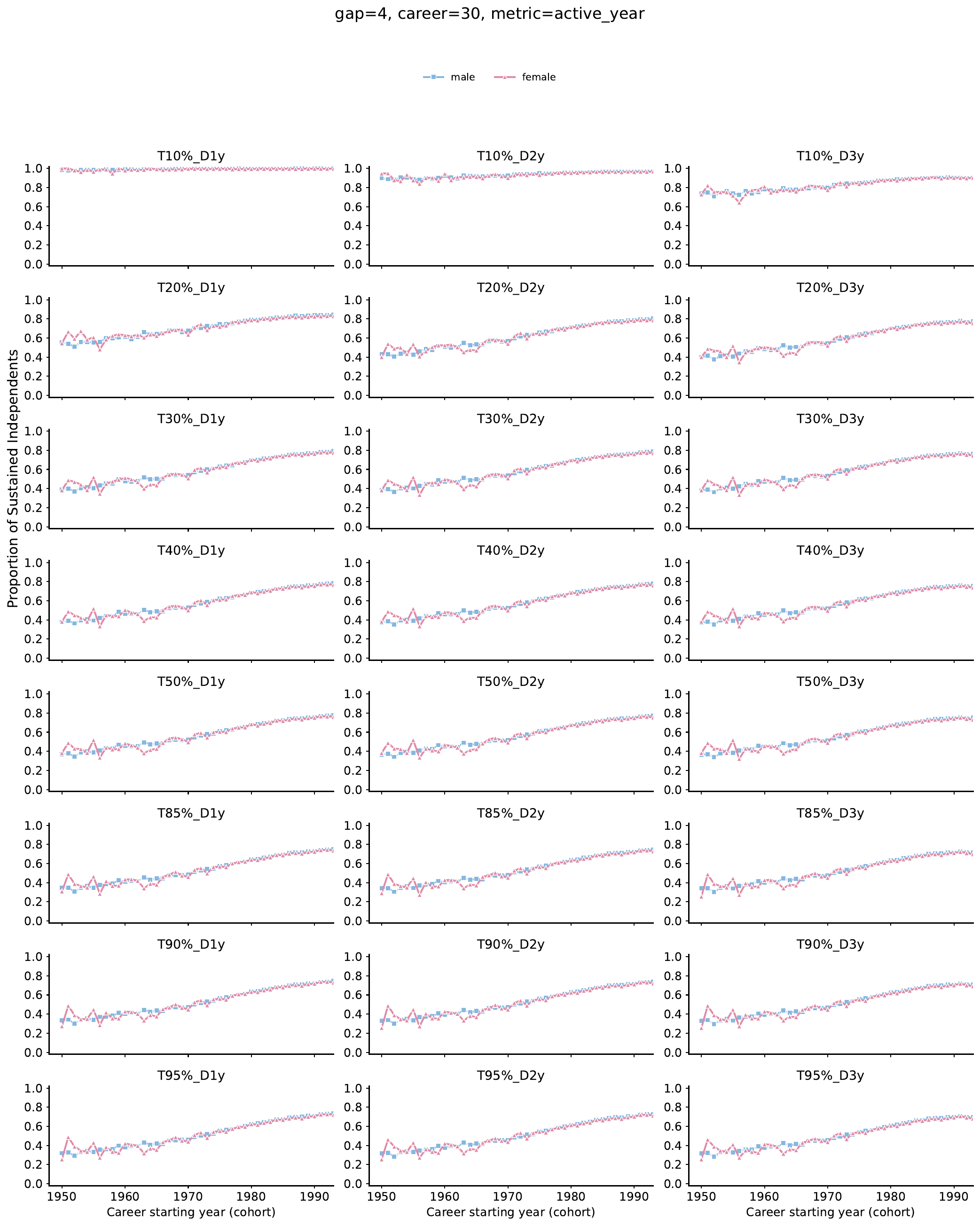}}
{S98}
{\textbf{Robustness of gender differences in sustained independence in Fig.~\ref{fig:Figure5}e: four-year gap, 30-year career window, and active-year career time.}
Replication of the analysis in Fig.~\ref{fig:Figure5}e under the indicated parameter specification. All other definitions and analytical procedures are identical to those used in the main analysis.}

\suppfigure{\includegraphics[width=\linewidth,height=0.81\textheight,keepaspectratio]{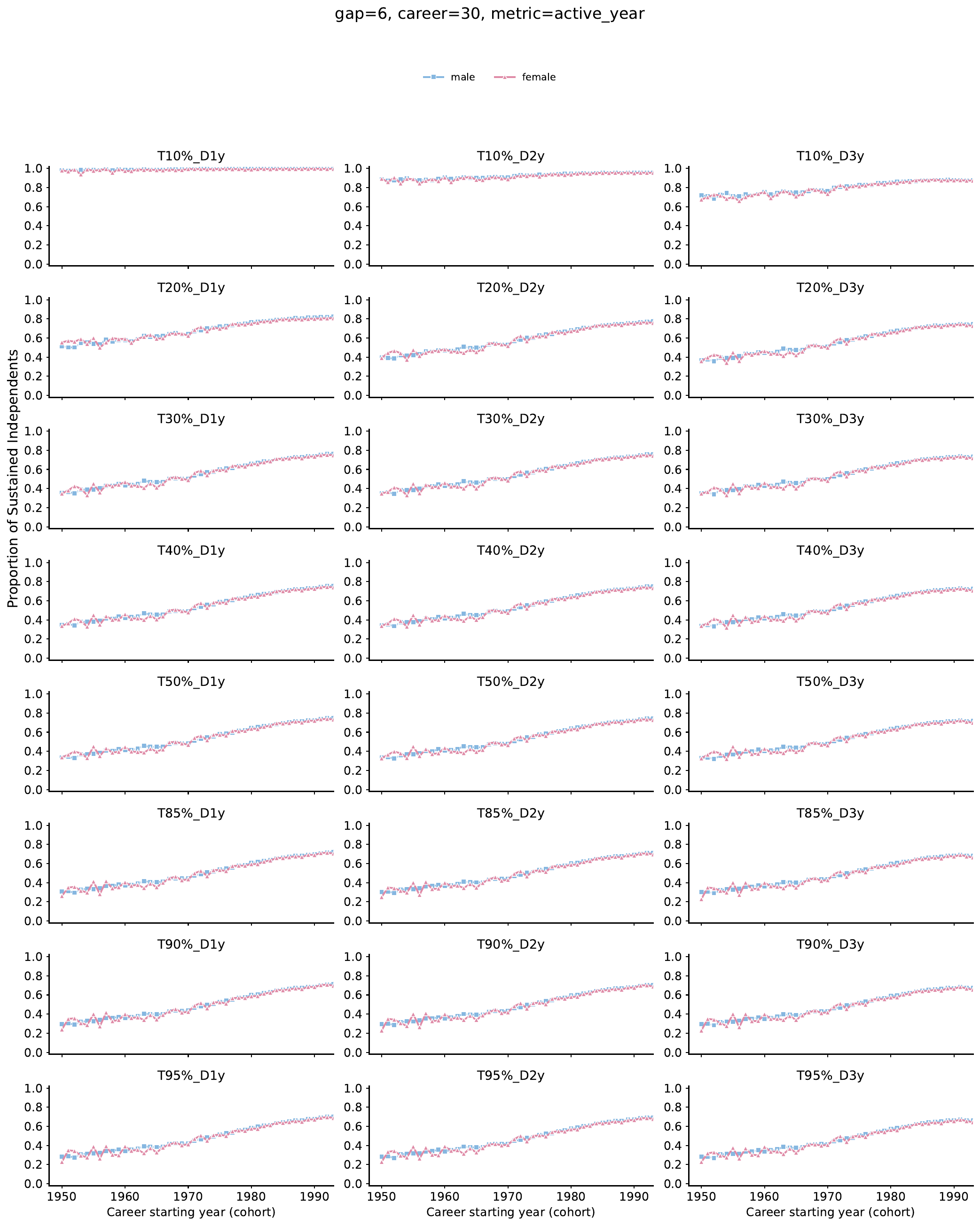}}
{S99}
{\textbf{Robustness of gender differences in sustained independence in Fig.~\ref{fig:Figure5}e: six-year gap, 30-year career window, and active-year career time.}
Replication of the analysis in Fig.~\ref{fig:Figure5}e under the indicated parameter specification. All other definitions and analytical procedures are identical to those used in the main analysis.}

\suppfigure{\includegraphics[width=\linewidth,height=0.81\textheight,keepaspectratio]{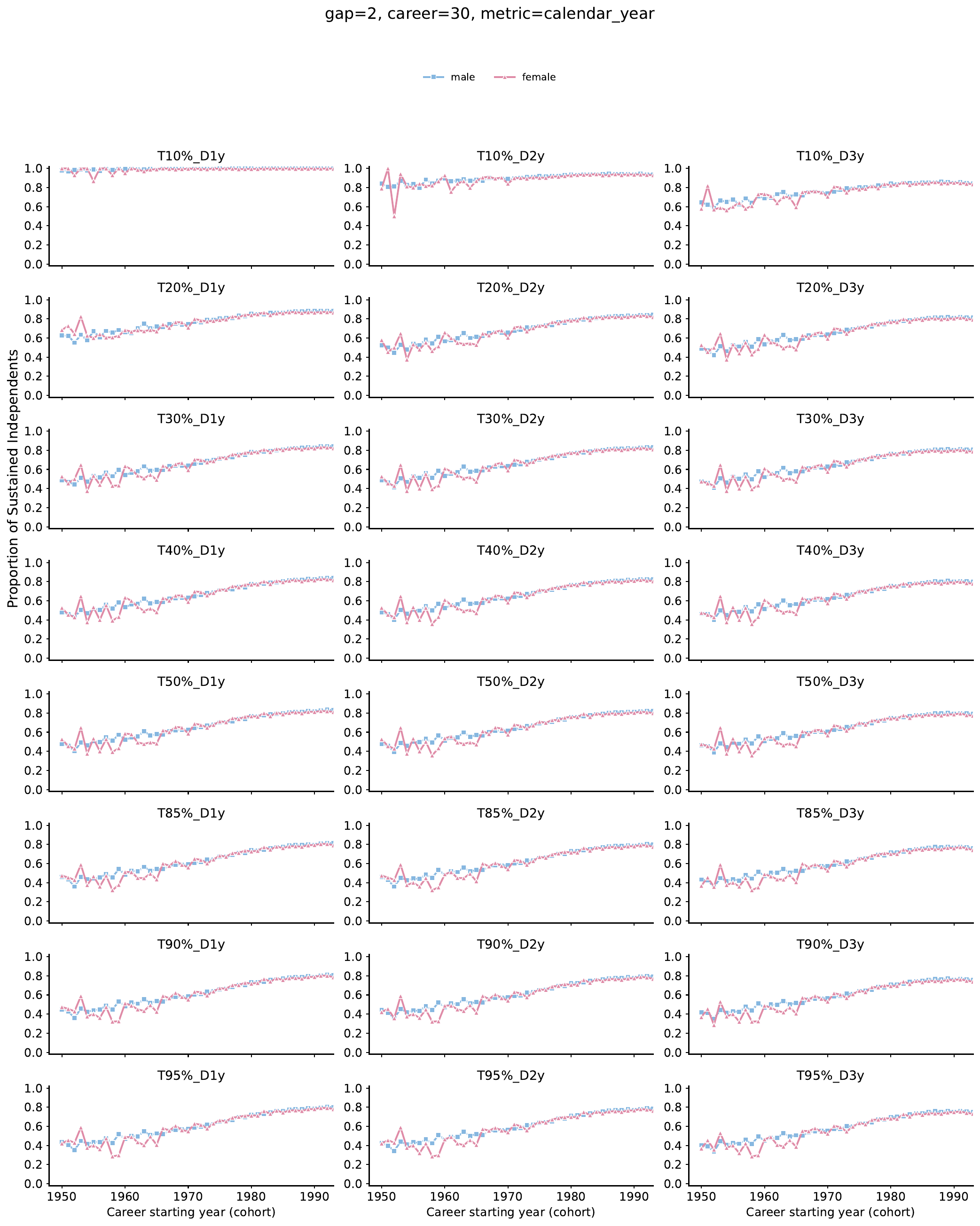}}
{S100}
{\textbf{Robustness of gender differences in sustained independence in Fig.~\ref{fig:Figure5}e: two-year gap, 30-year career window, and calendar-year career time.}
Replication of the analysis in Fig.~\ref{fig:Figure5}e under the indicated parameter specification. All other definitions and analytical procedures are identical to those used in the main analysis.}

\suppfigure{\includegraphics[width=\linewidth,height=0.81\textheight,keepaspectratio]{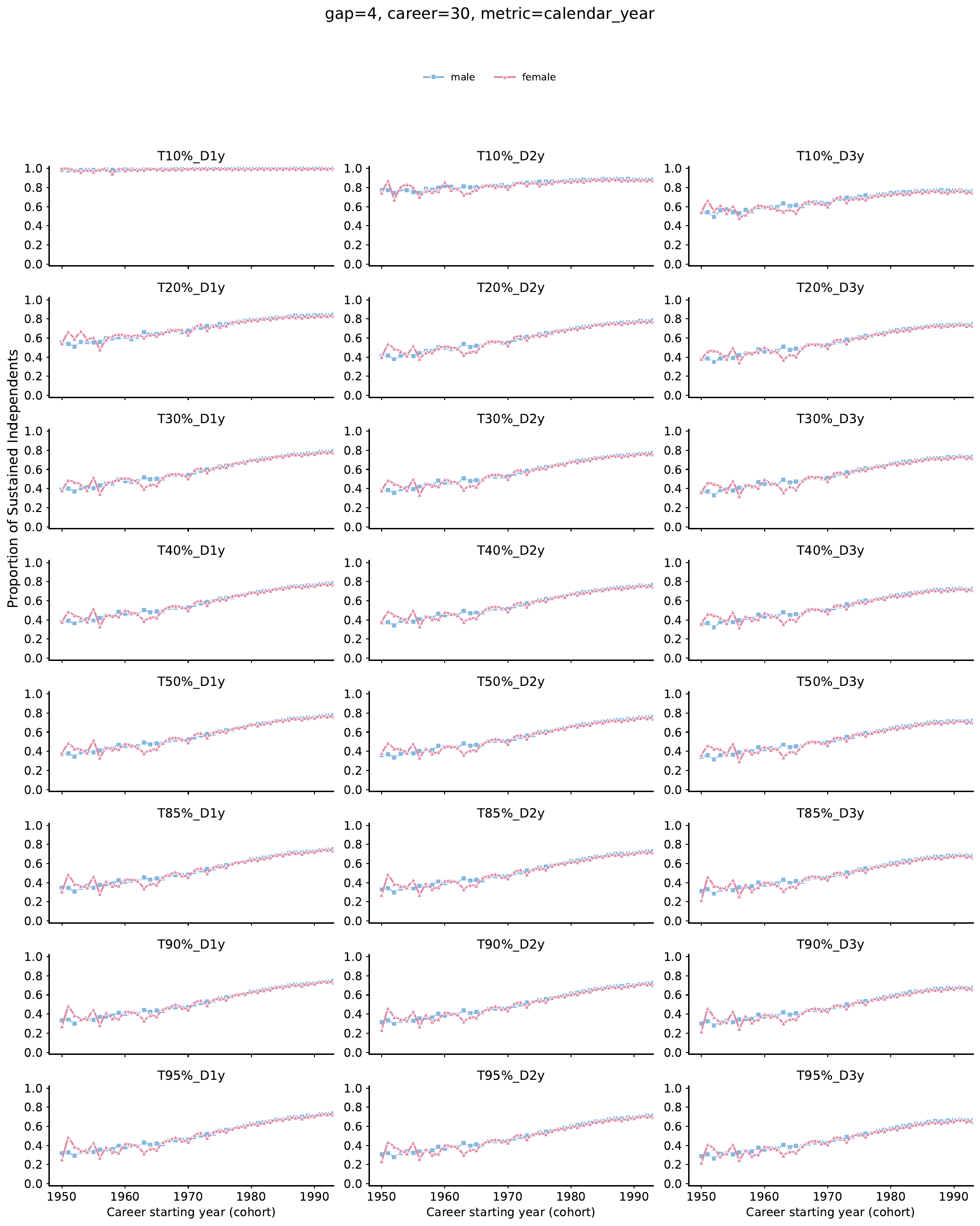}}
{S101}
{\textbf{Robustness of gender differences in sustained independence in Fig.~\ref{fig:Figure5}e: four-year gap, 30-year career window, and calendar-year career time.}
Replication of the analysis in Fig.~\ref{fig:Figure5}e under the indicated parameter specification. All other definitions and analytical procedures are identical to those used in the main analysis.}

\suppfigure{\includegraphics[width=\linewidth,height=0.81\textheight,keepaspectratio]{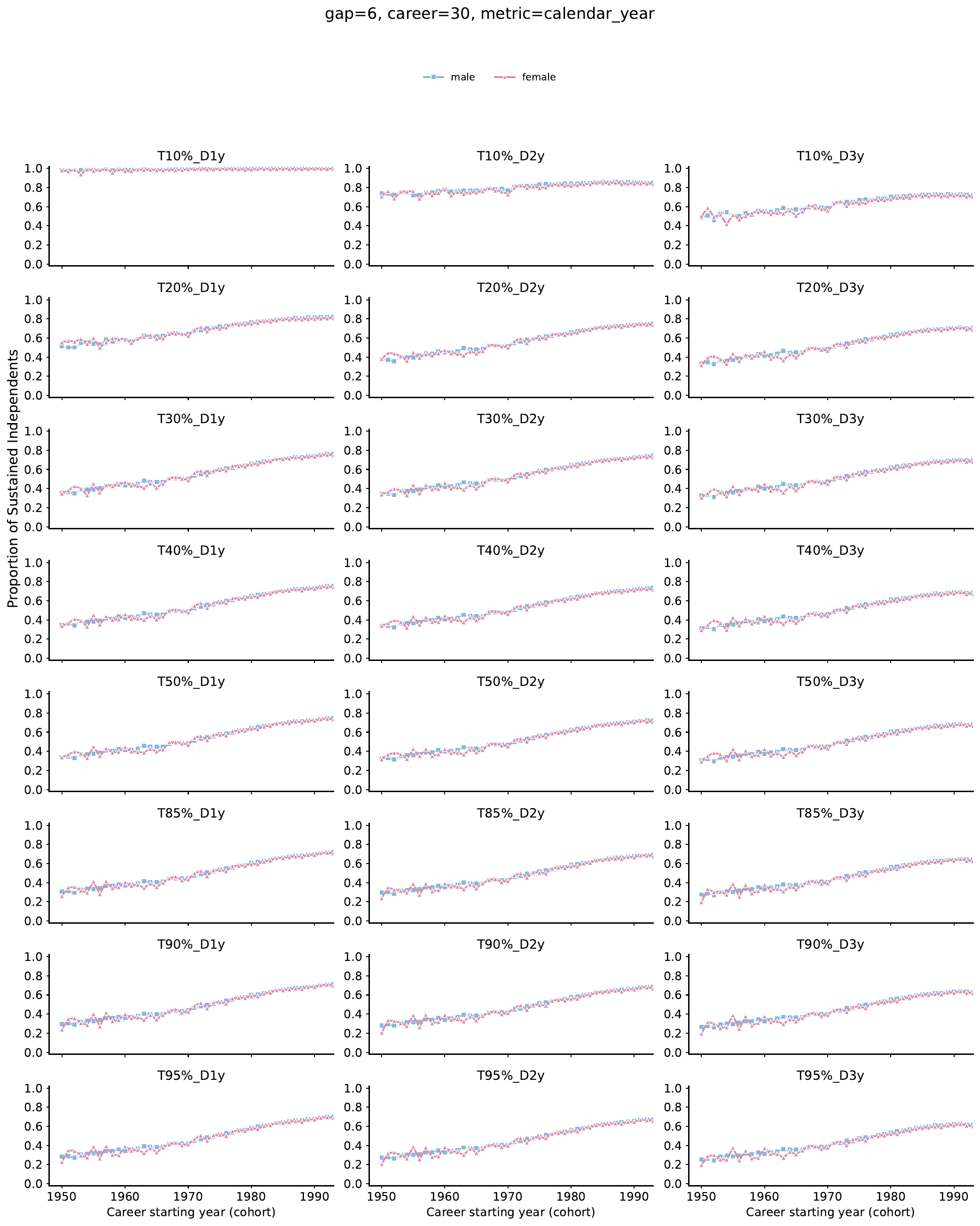}}
{S102}
{\textbf{Robustness of gender differences in sustained independence in Fig.~\ref{fig:Figure5}e: six-year gap, 30-year career window, and calendar-year career time.}
Replication of the analysis in Fig.~\ref{fig:Figure5}e under the indicated parameter specification. All other definitions and analytical procedures are identical to those used in the main analysis.}

\suppfigure{\includegraphics[width=\linewidth,height=0.81\textheight,keepaspectratio]{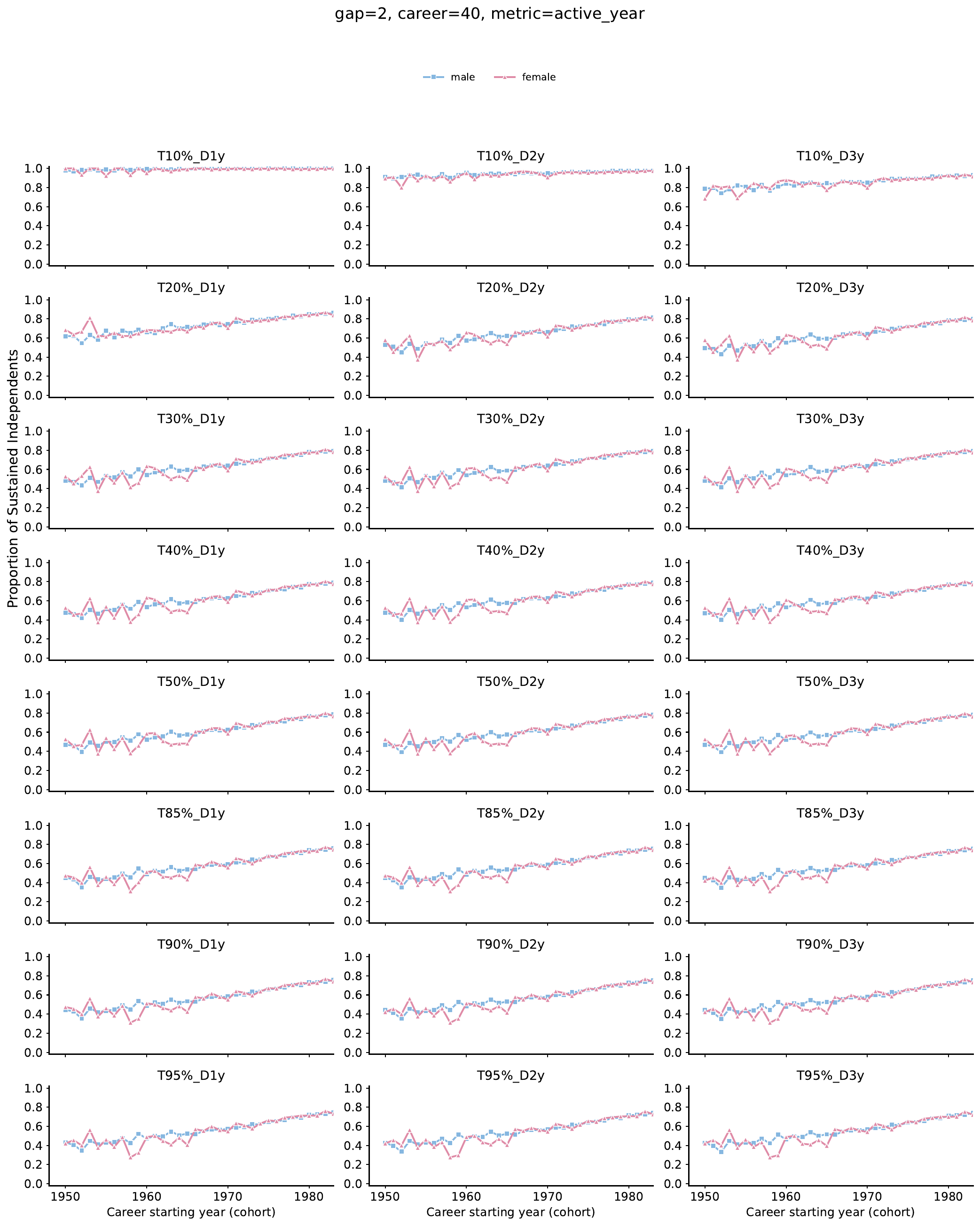}}
{S103}
{\textbf{Robustness of gender differences in sustained independence in Fig.~\ref{fig:Figure5}e: two-year gap, 40-year career window, and active-year career time.}
Replication of the analysis in Fig.~\ref{fig:Figure5}e under the indicated parameter specification. All other definitions and analytical procedures are identical to those used in the main analysis.}

\suppfigure{\includegraphics[width=\linewidth,height=0.81\textheight,keepaspectratio]{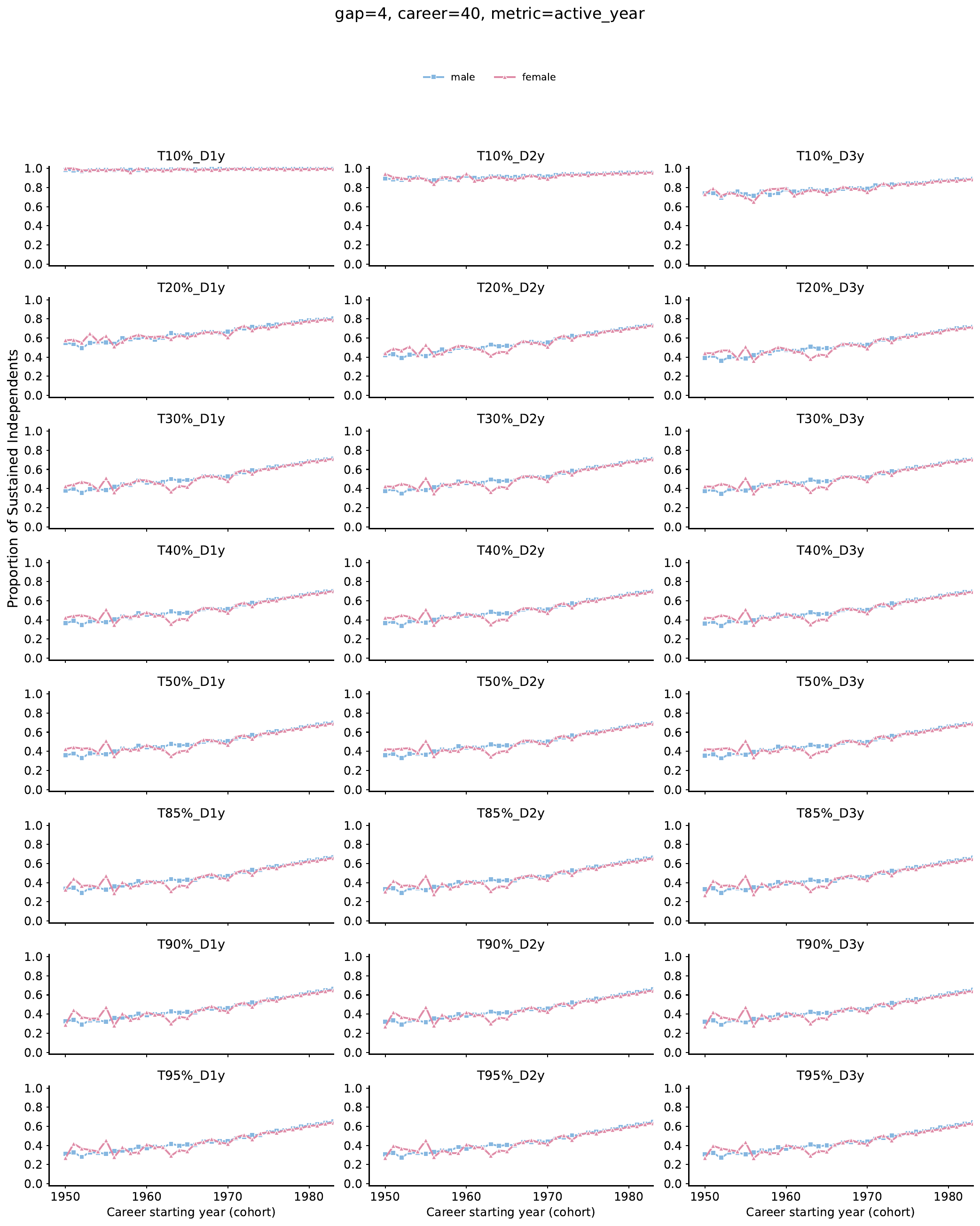}}
{S104}
{\textbf{Robustness of gender differences in sustained independence in Fig.~\ref{fig:Figure5}e: four-year gap, 40-year career window, and active-year career time.}
Replication of the analysis in Fig.~\ref{fig:Figure5}e under the indicated parameter specification. All other definitions and analytical procedures are identical to those used in the main analysis.}

\suppfigure{\includegraphics[width=\linewidth,height=0.81\textheight,keepaspectratio]{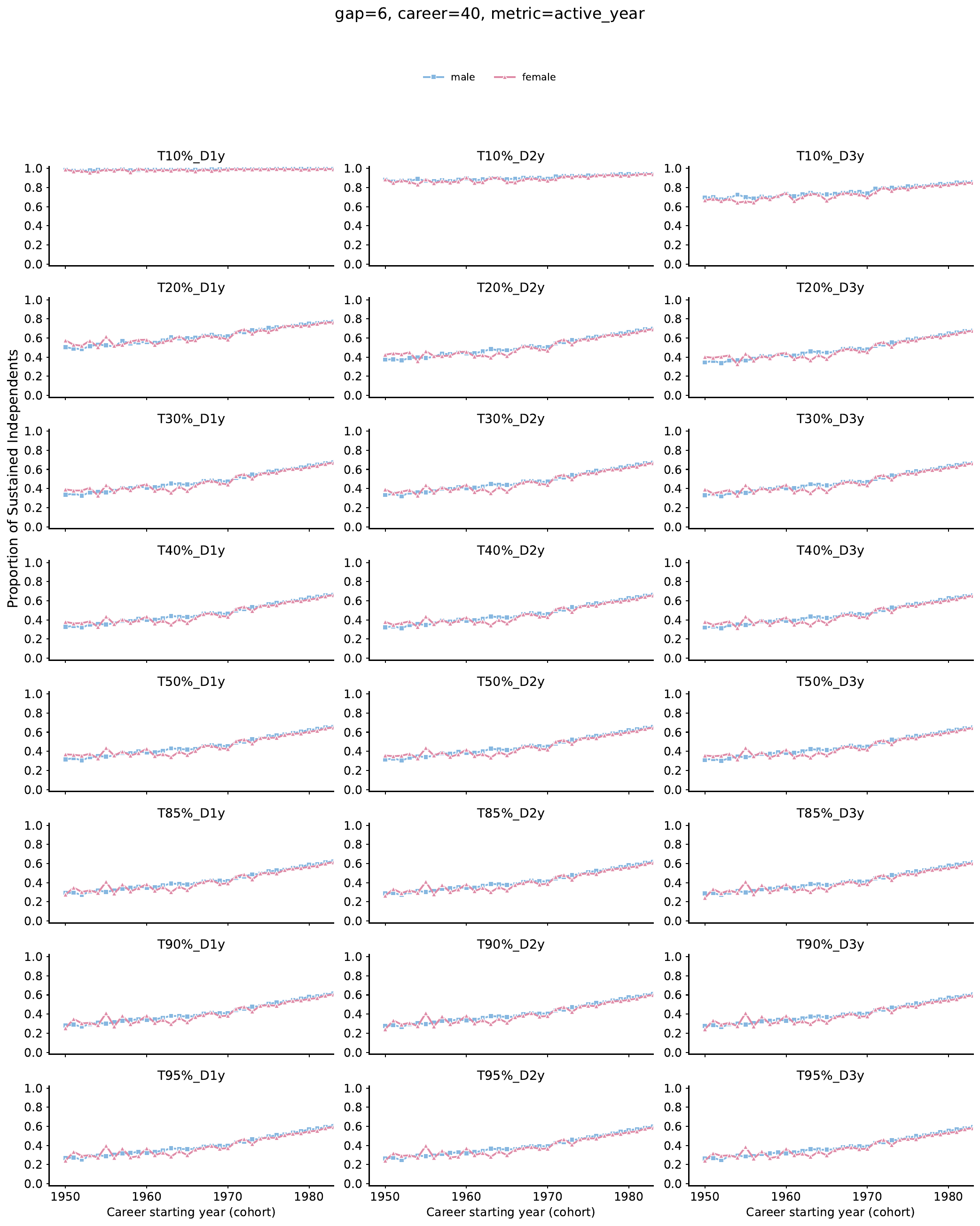}}
{S105}
{\textbf{Robustness of gender differences in sustained independence in Fig.~\ref{fig:Figure5}e: six-year gap, 40-year career window, and active-year career time.}
Replication of the analysis in Fig.~\ref{fig:Figure5}e under the indicated parameter specification. All other definitions and analytical procedures are identical to those used in the main analysis.}

\suppfigure{\includegraphics[width=\linewidth,height=0.81\textheight,keepaspectratio]{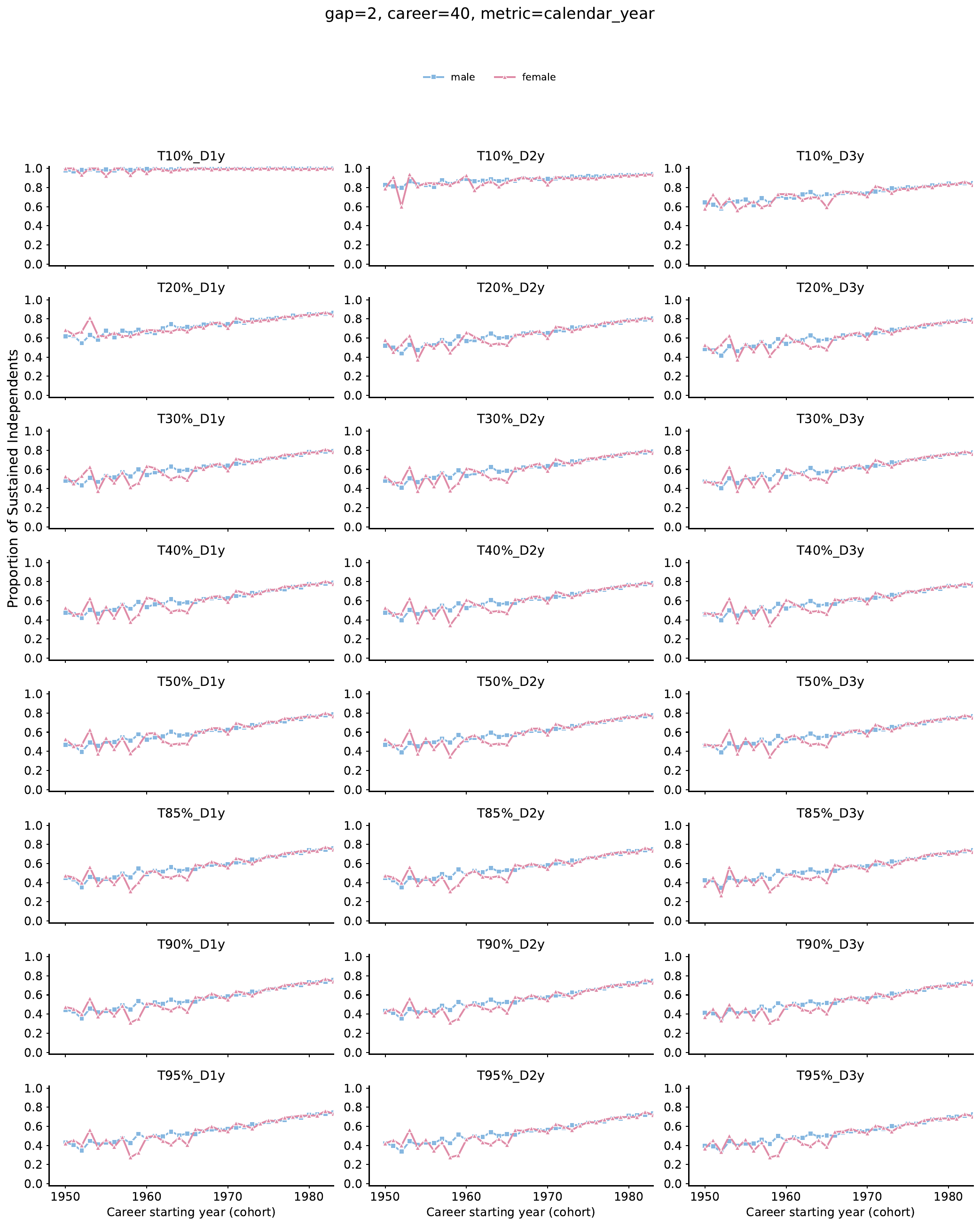}}
{S106}
{\textbf{Robustness of gender differences in sustained independence in Fig.~\ref{fig:Figure5}e: two-year gap, 40-year career window, and calendar-year career time.}
Replication of the analysis in Fig.~\ref{fig:Figure5}e under the indicated parameter specification. All other definitions and analytical procedures are identical to those used in the main analysis.}

\suppfigure{\includegraphics[width=\linewidth,height=0.81\textheight,keepaspectratio]{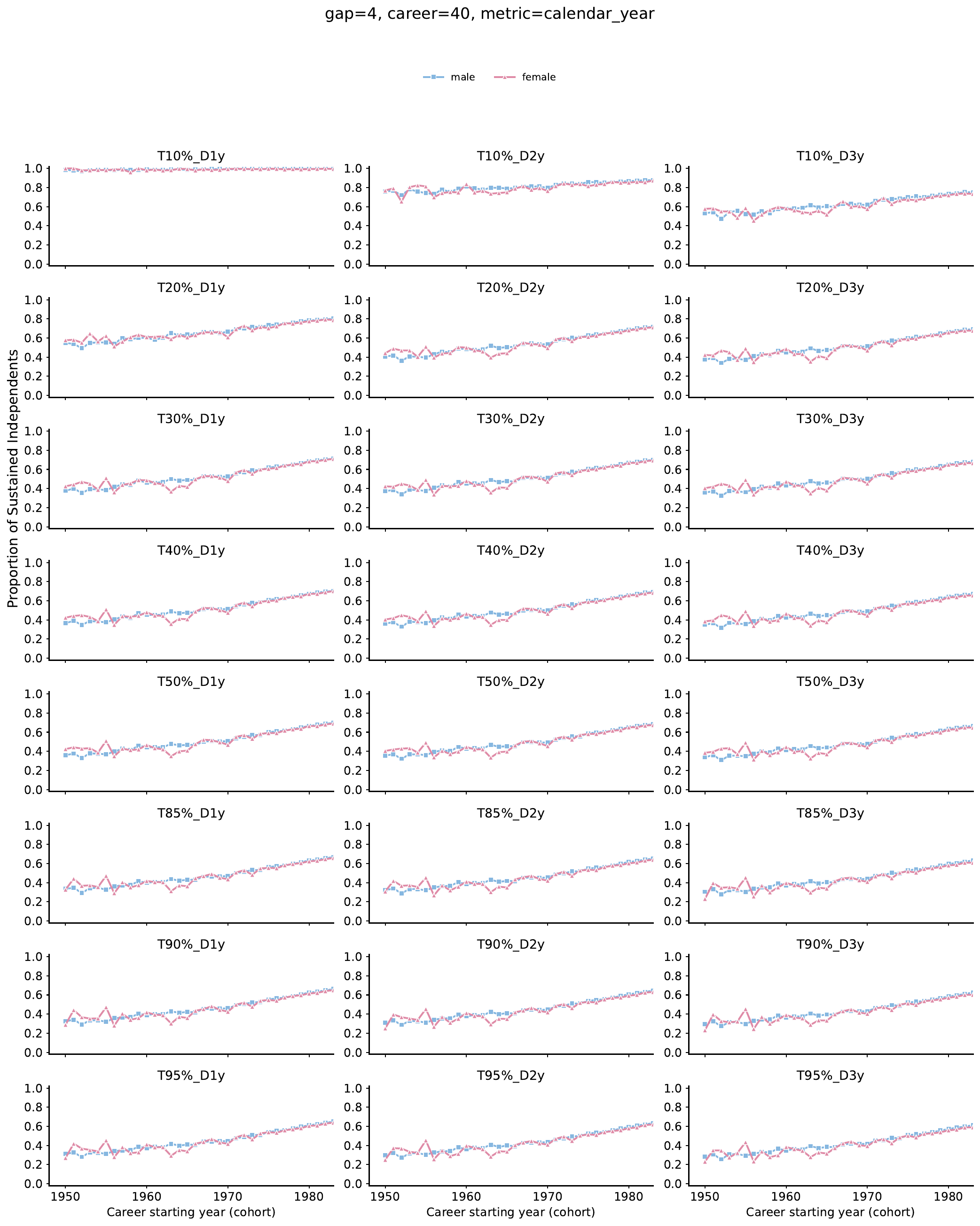}}
{S107}
{\textbf{Robustness of gender differences in sustained independence in Fig.~\ref{fig:Figure5}e: four-year gap, 40-year career window, and calendar-year career time.}
Replication of the analysis in Fig.~\ref{fig:Figure5}e under the indicated parameter specification. All other definitions and analytical procedures are identical to those used in the main analysis.}

\suppfigure{\includegraphics[width=\linewidth,height=0.81\textheight,keepaspectratio]{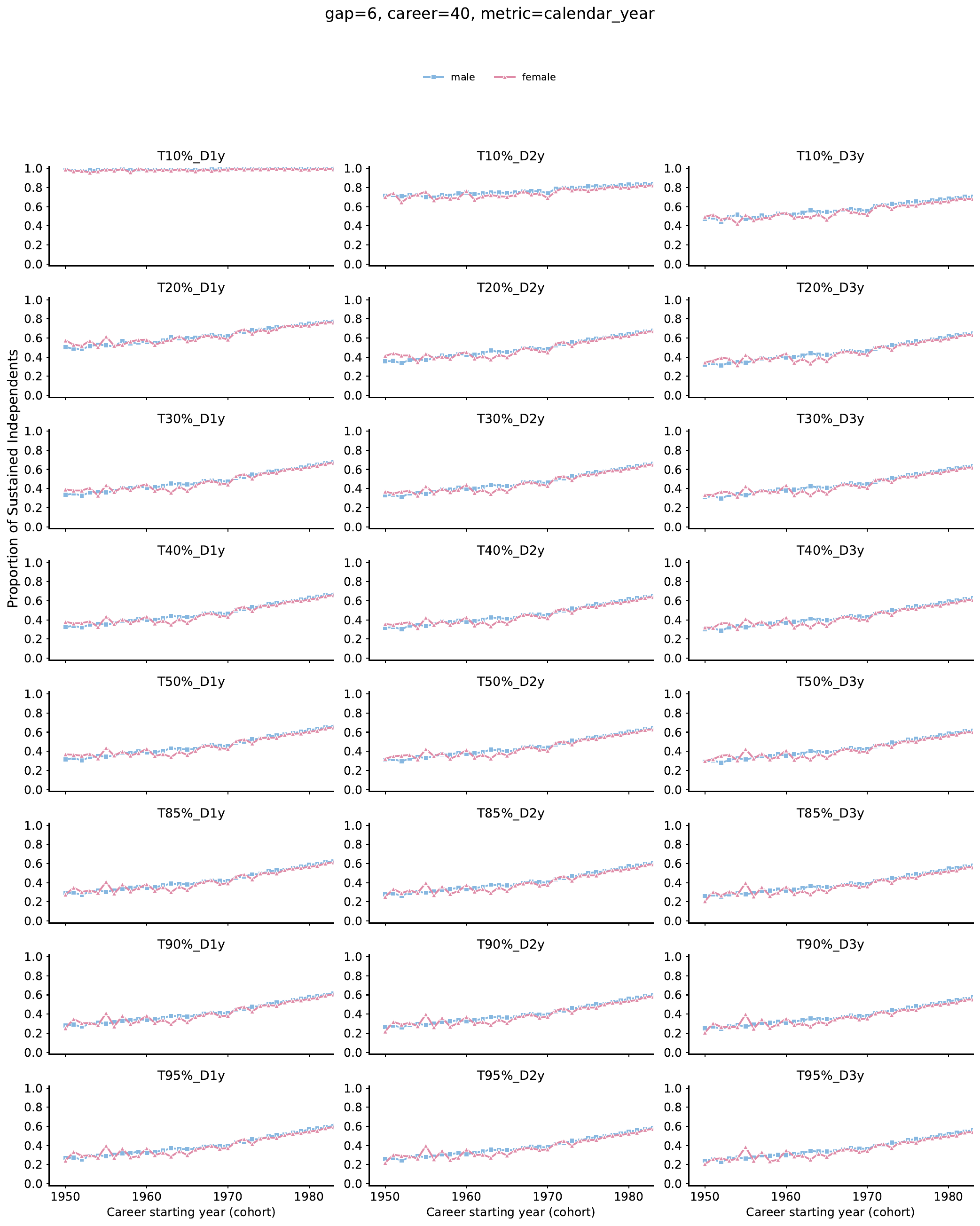}}
{S108}
{\textbf{Robustness of gender differences in sustained independence in Fig.~\ref{fig:Figure5}e: six-year gap, 40-year career window, and calendar-year career time.}
Replication of the analysis in Fig.~\ref{fig:Figure5}e under the indicated parameter specification. All other definitions and analytical procedures are identical to those used in the main analysis.}

\suppfigure{\includegraphics[width=\linewidth,height=0.81\textheight,keepaspectratio]{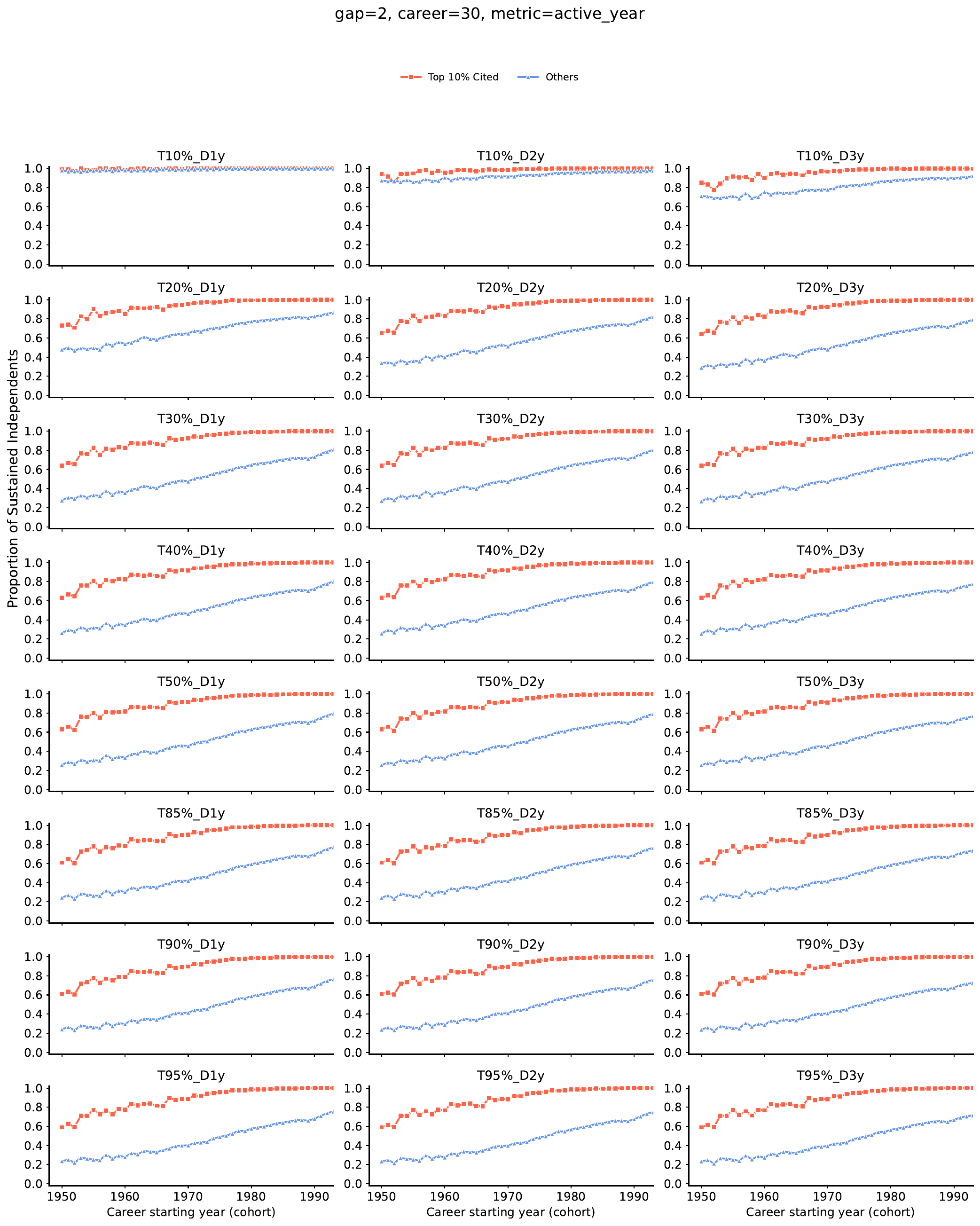}}
{S109}
{\textbf{Robustness of differences in sustained independence by citation impact in Fig.~\ref{fig:Figure5}f: two-year gap, 30-year career window, and active-year career time.}
Replication of the analysis in Fig.~\ref{fig:Figure5}f comparing the top 10\% most-cited scientists with other scientists under the indicated parameter specification. All other definitions and analytical procedures are identical to those used in the main analysis.}

\suppfigure{\includegraphics[width=\linewidth,height=0.81\textheight,keepaspectratio]{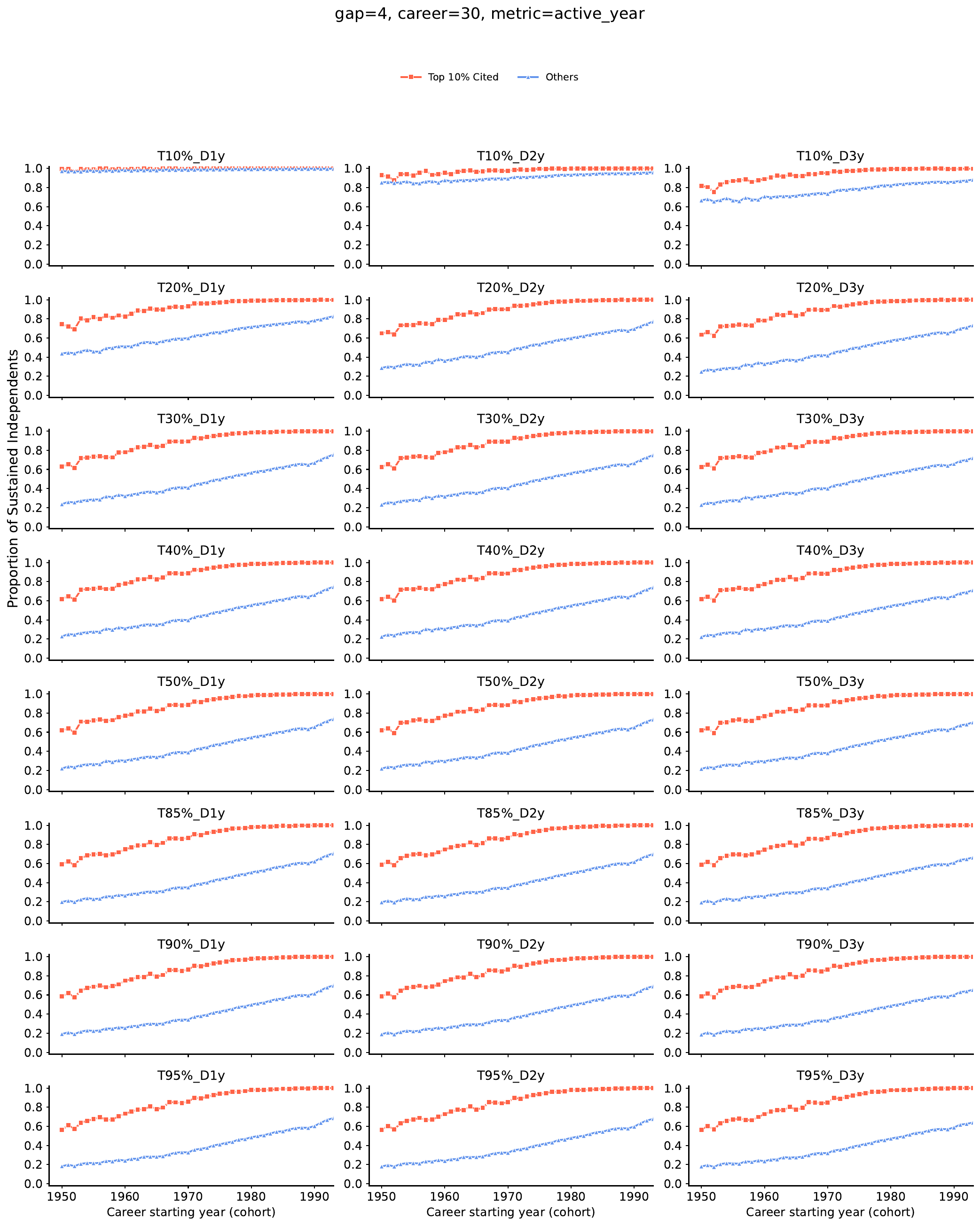}}
{S110}
{\textbf{Robustness of differences in sustained independence by citation impact in Fig.~\ref{fig:Figure5}f: four-year gap, 30-year career window, and active-year career time.}
Replication of the analysis in Fig.~\ref{fig:Figure5}f comparing the top 10\% most-cited scientists with other scientists under the indicated parameter specification. All other definitions and analytical procedures are identical to those used in the main analysis.}

\suppfigure{\includegraphics[width=\linewidth,height=0.81\textheight,keepaspectratio]{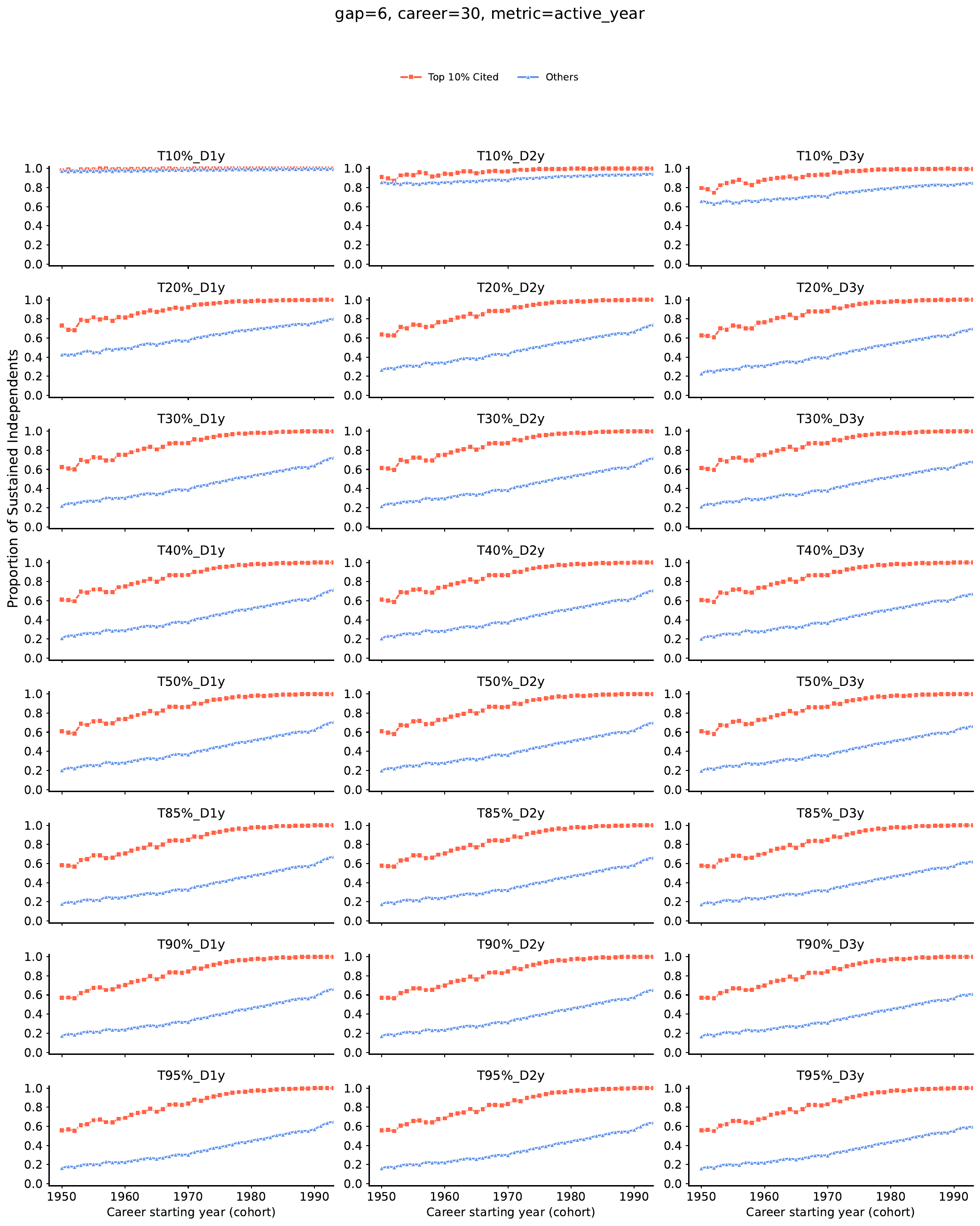}}
{S111}
{\textbf{Robustness of differences in sustained independence by citation impact in Fig.~\ref{fig:Figure5}f: six-year gap, 30-year career window, and active-year career time.}
Replication of the analysis in Fig.~\ref{fig:Figure5}f comparing the top 10\% most-cited scientists with other scientists under the indicated parameter specification. All other definitions and analytical procedures are identical to those used in the main analysis.}

\suppfigure{\includegraphics[width=\linewidth,height=0.81\textheight,keepaspectratio]{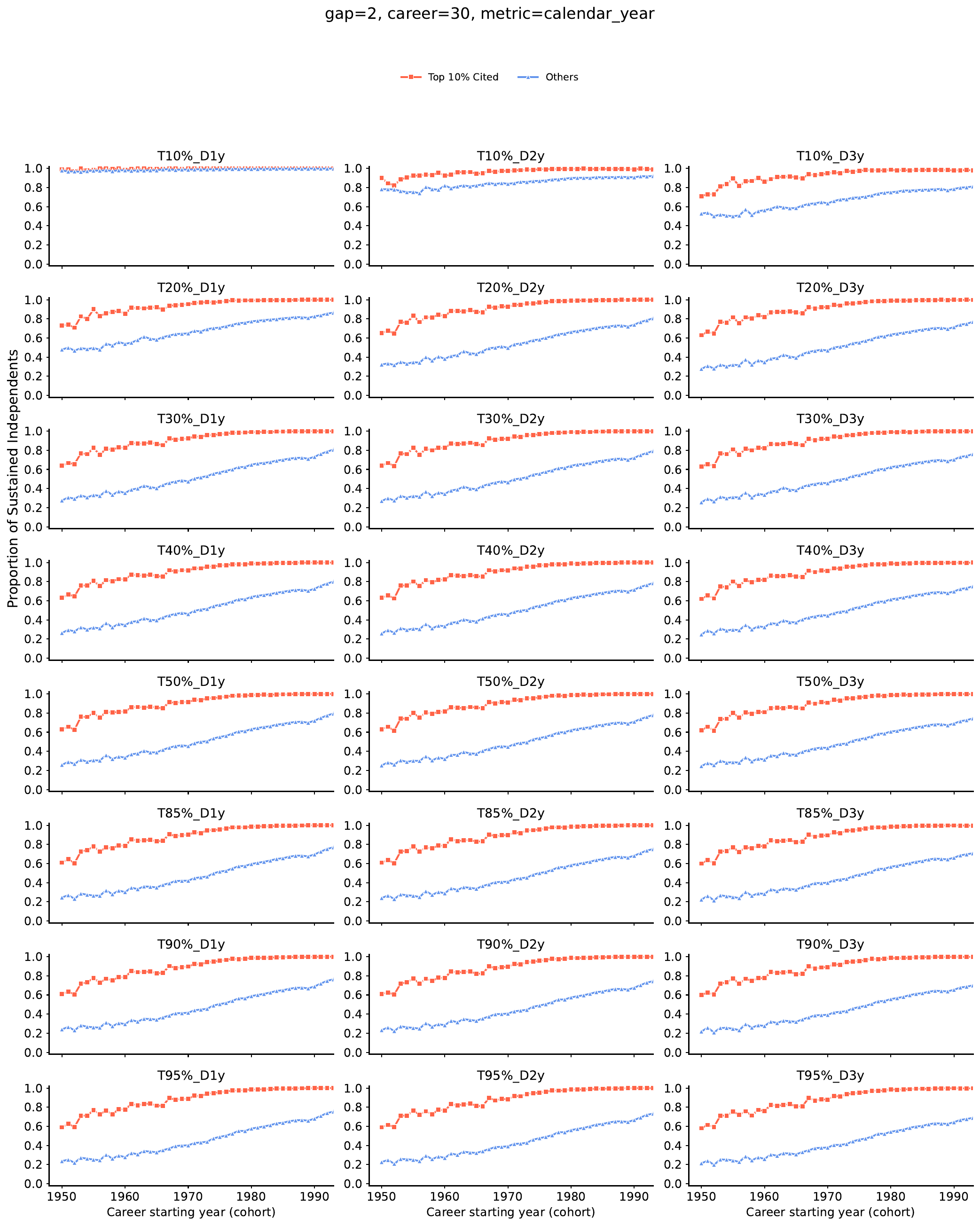}}
{S112}
{\textbf{Robustness of differences in sustained independence by citation impact in Fig.~\ref{fig:Figure5}f: two-year gap, 30-year career window, and calendar-year career time.}
Replication of the analysis in Fig.~\ref{fig:Figure5}f comparing the top 10\% most-cited scientists with other scientists under the indicated parameter specification. All other definitions and analytical procedures are identical to those used in the main analysis.}

\suppfigure{\includegraphics[width=\linewidth,height=0.81\textheight,keepaspectratio]{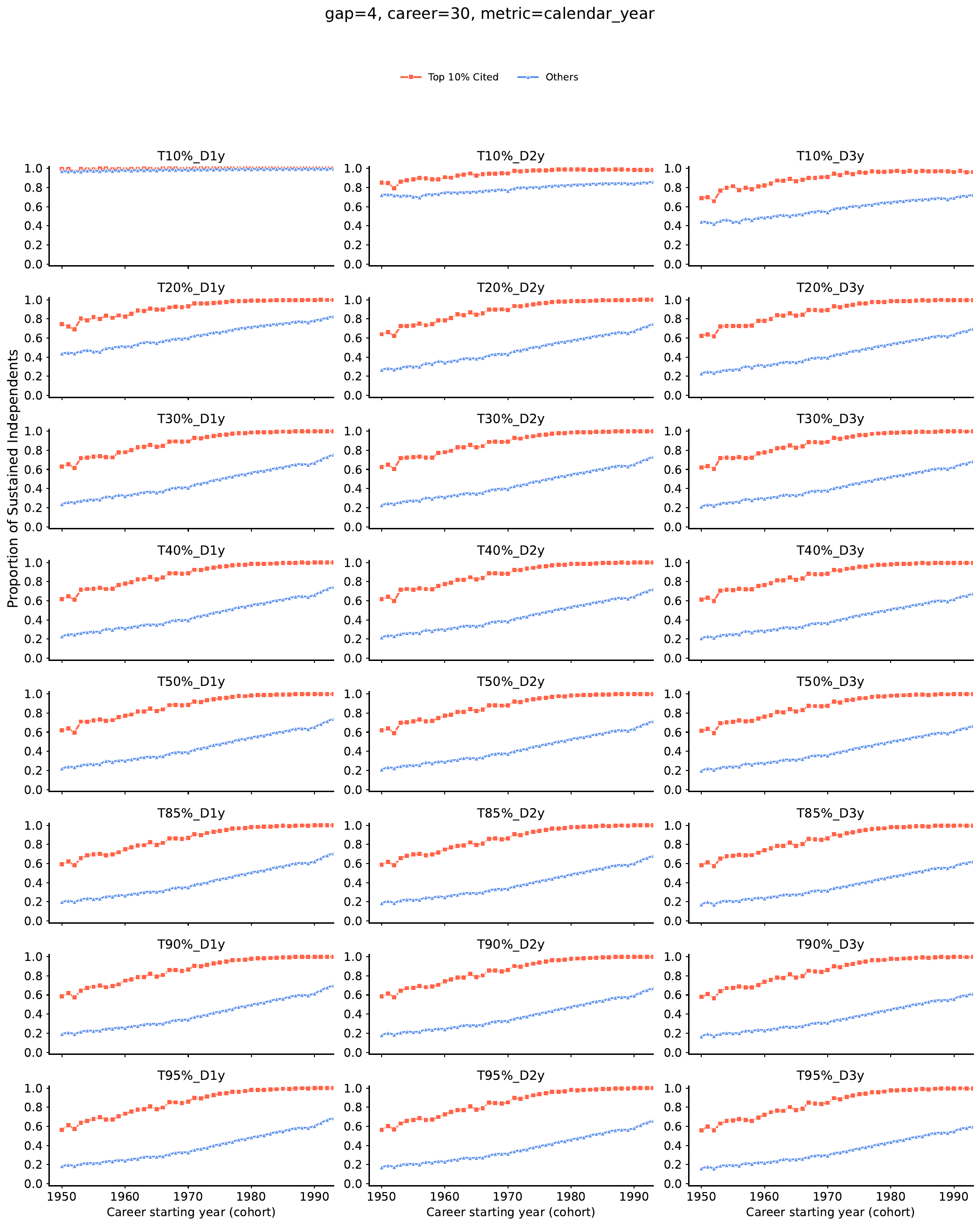}}
{S113}
{\textbf{Robustness of differences in sustained independence by citation impact in Fig.~\ref{fig:Figure5}f: four-year gap, 30-year career window, and calendar-year career time.}
Replication of the analysis in Fig.~\ref{fig:Figure5}f comparing the top 10\% most-cited scientists with other scientists under the indicated parameter specification. All other definitions and analytical procedures are identical to those used in the main analysis.}

\suppfigure{\includegraphics[width=\linewidth,height=0.81\textheight,keepaspectratio]{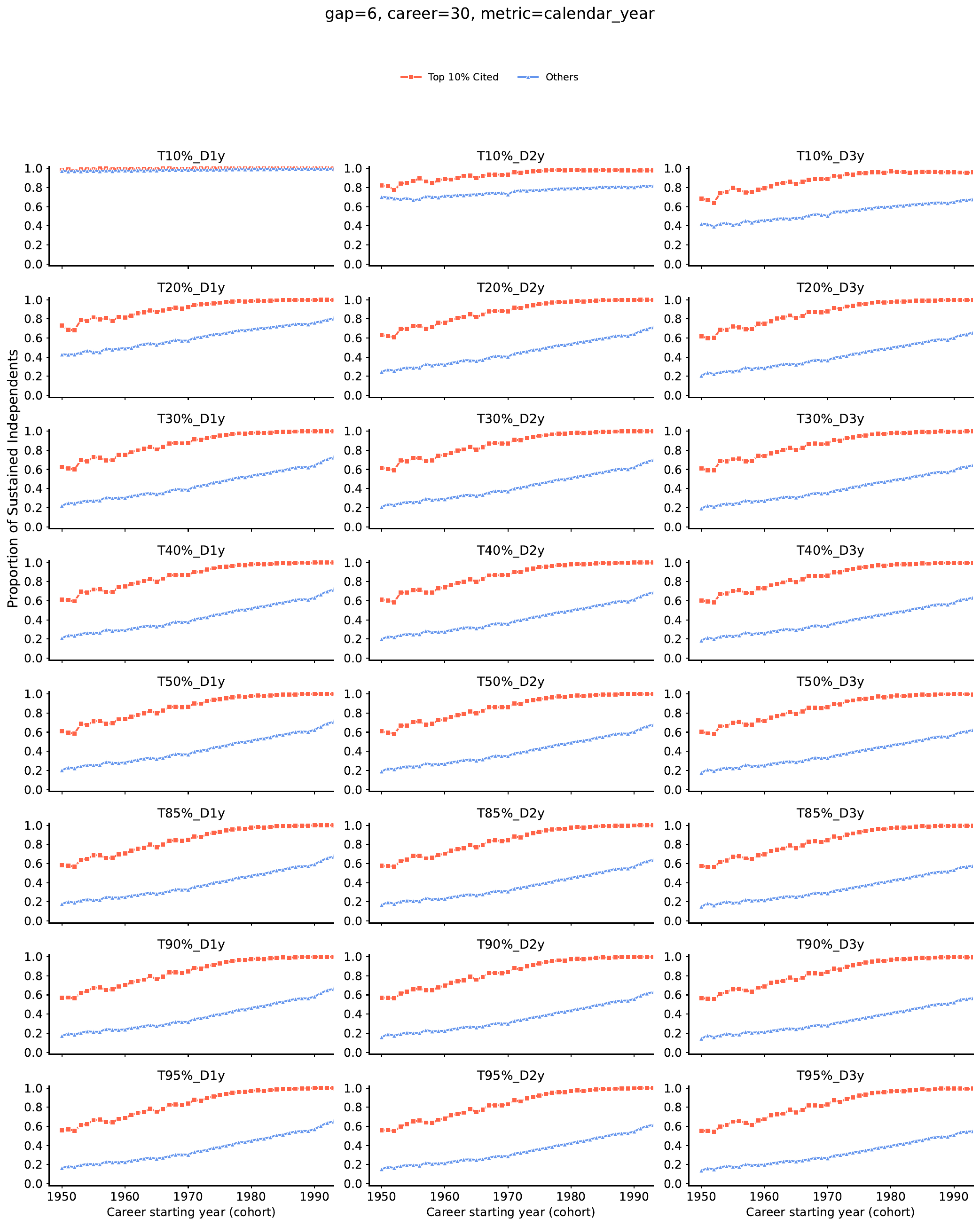}}
{S114}
{\textbf{Robustness of differences in sustained independence by citation impact in Fig.~\ref{fig:Figure5}f: six-year gap, 30-year career window, and calendar-year career time.}
Replication of the analysis in Fig.~\ref{fig:Figure5}f comparing the top 10\% most-cited scientists with other scientists under the indicated parameter specification. All other definitions and analytical procedures are identical to those used in the main analysis.}

\suppfigure{\includegraphics[width=\linewidth,height=0.81\textheight,keepaspectratio]{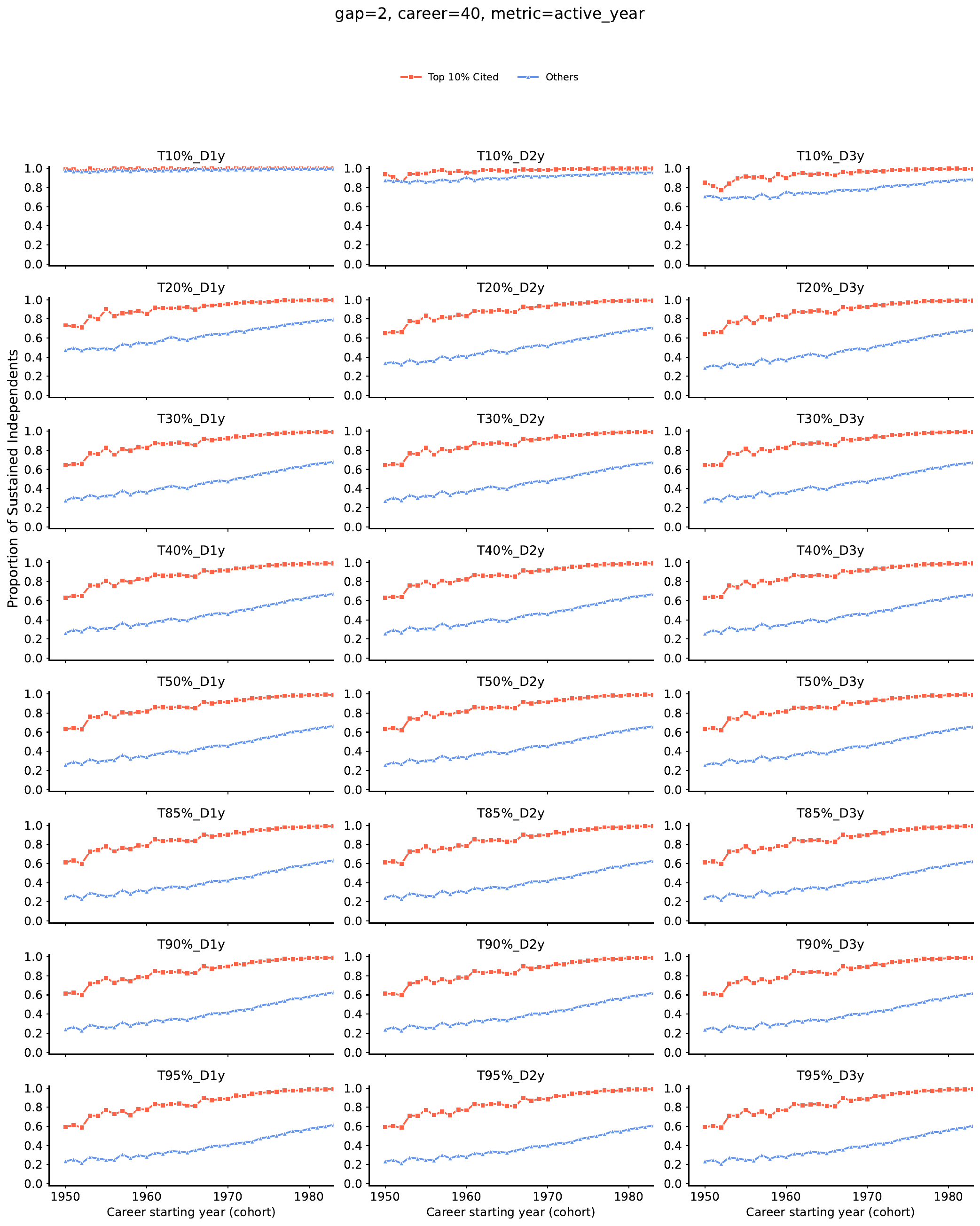}}
{S115}
{\textbf{Robustness of differences in sustained independence by citation impact in Fig.~\ref{fig:Figure5}f: two-year gap, 40-year career window, and active-year career time.}
Replication of the analysis in Fig.~\ref{fig:Figure5}f comparing the top 10\% most-cited scientists with other scientists under the indicated parameter specification. All other definitions and analytical procedures are identical to those used in the main analysis.}

\suppfigure{\includegraphics[width=\linewidth,height=0.81\textheight,keepaspectratio]{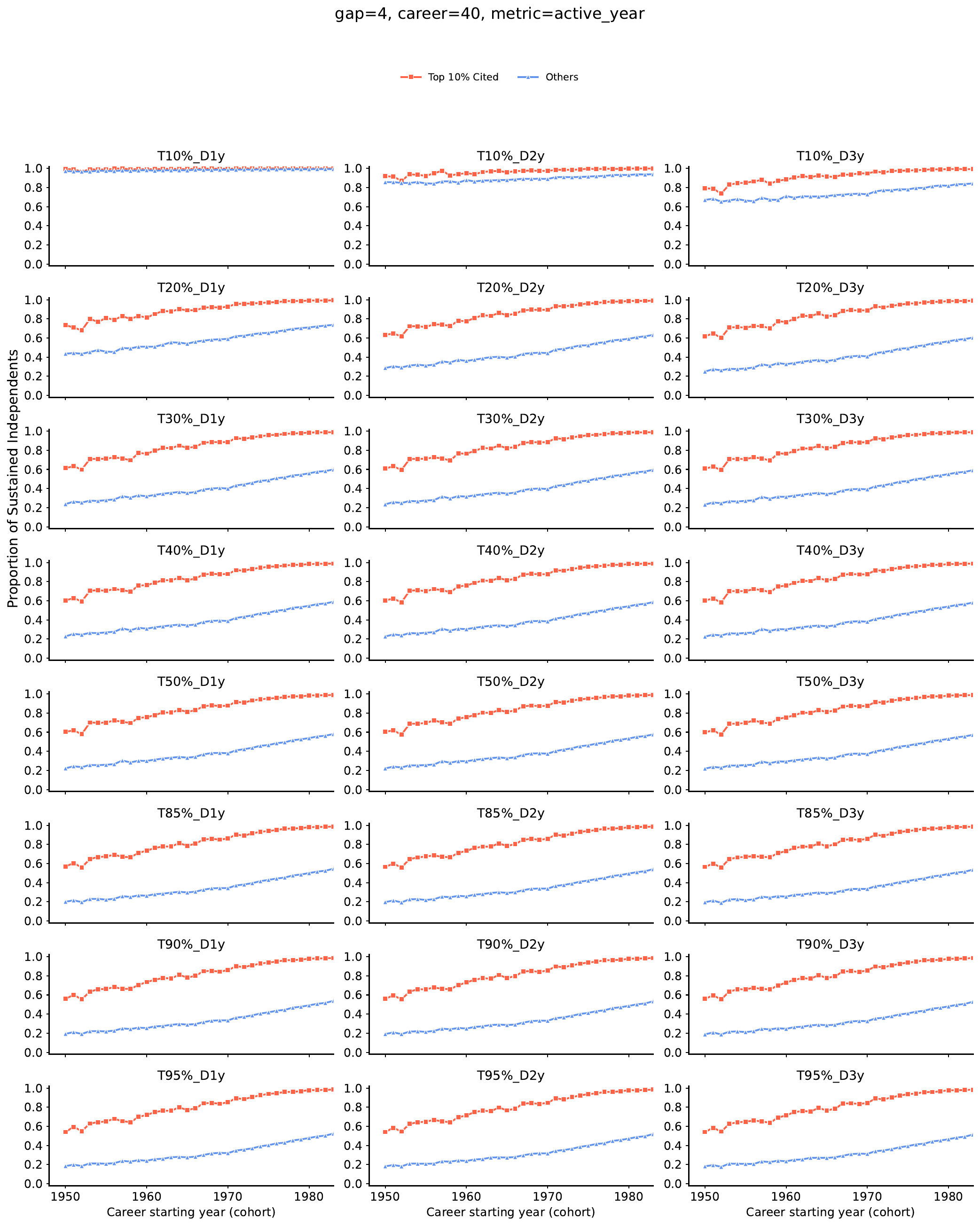}}
{S116}
{\textbf{Robustness of differences in sustained independence by citation impact in Fig.~\ref{fig:Figure5}f: four-year gap, 40-year career window, and active-year career time.}
Replication of the analysis in Fig.~\ref{fig:Figure5}f comparing the top 10\% most-cited scientists with other scientists under the indicated parameter specification. All other definitions and analytical procedures are identical to those used in the main analysis.}

\suppfigure{\includegraphics[width=\linewidth,height=0.81\textheight,keepaspectratio]{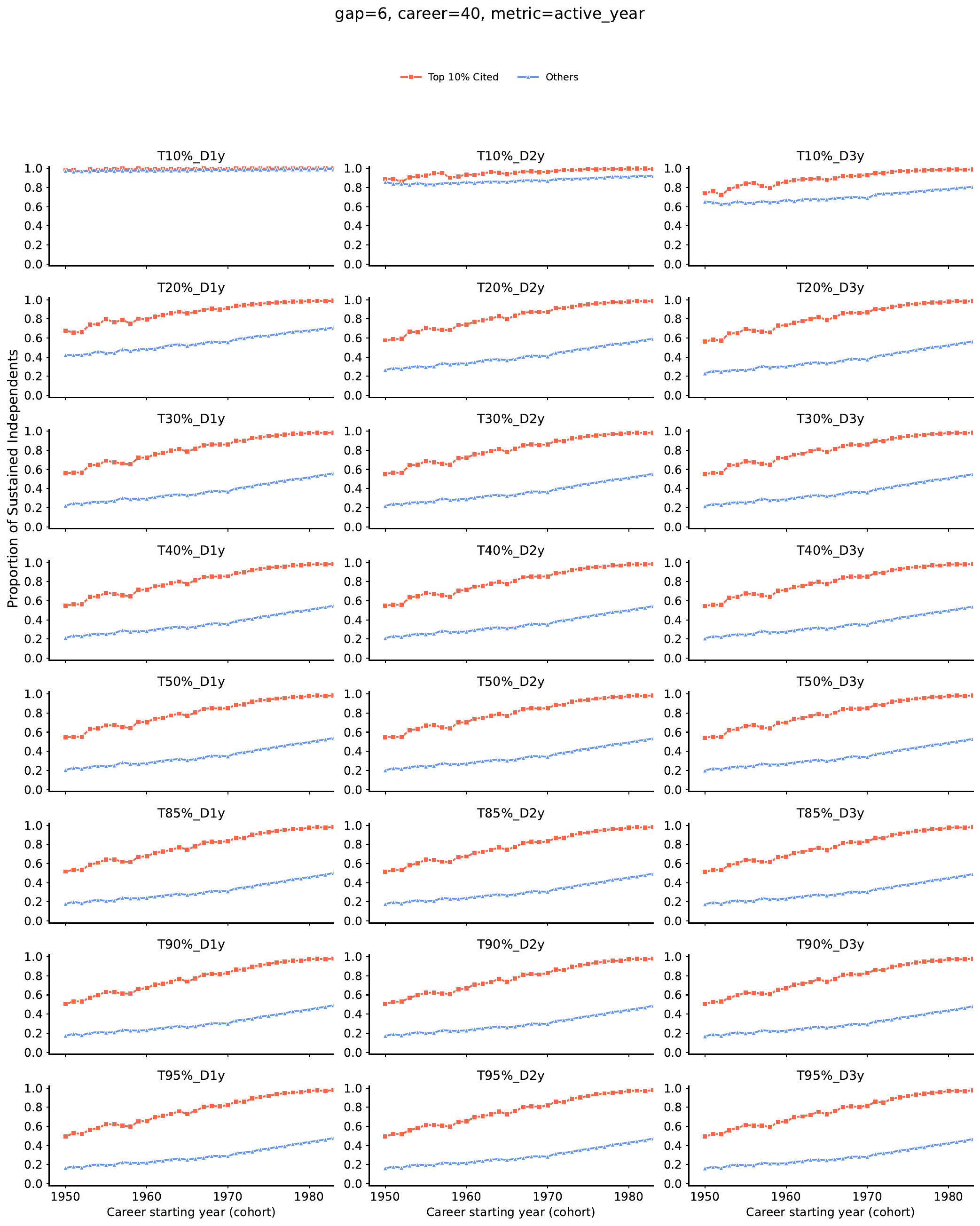}}
{S117}
{\textbf{Robustness of differences in sustained independence by citation impact in Fig.~\ref{fig:Figure5}f: six-year gap, 40-year career window, and active-year career time.}
Replication of the analysis in Fig.~\ref{fig:Figure5}f comparing the top 10\% most-cited scientists with other scientists under the indicated parameter specification. All other definitions and analytical procedures are identical to those used in the main analysis.}

\suppfigure{\includegraphics[width=\linewidth,height=0.81\textheight,keepaspectratio]{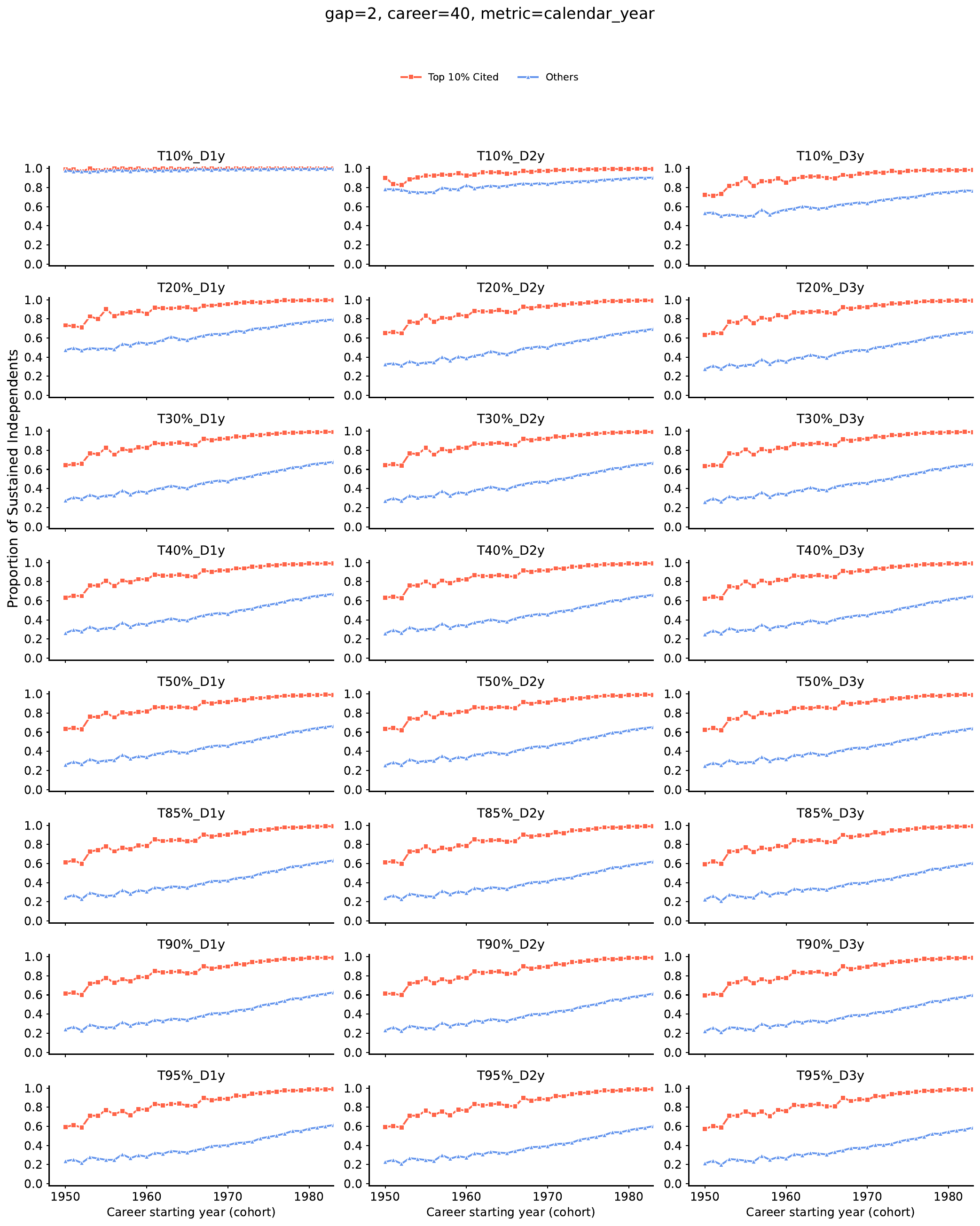}}
{S118}
{\textbf{Robustness of differences in sustained independence by citation impact in Fig.~\ref{fig:Figure5}f: two-year gap, 40-year career window, and calendar-year career time.}
Replication of the analysis in Fig.~\ref{fig:Figure5}f comparing the top 10\% most-cited scientists with other scientists under the indicated parameter specification. All other definitions and analytical procedures are identical to those used in the main analysis.}

\suppfigure{\includegraphics[width=\linewidth,height=0.81\textheight,keepaspectratio]{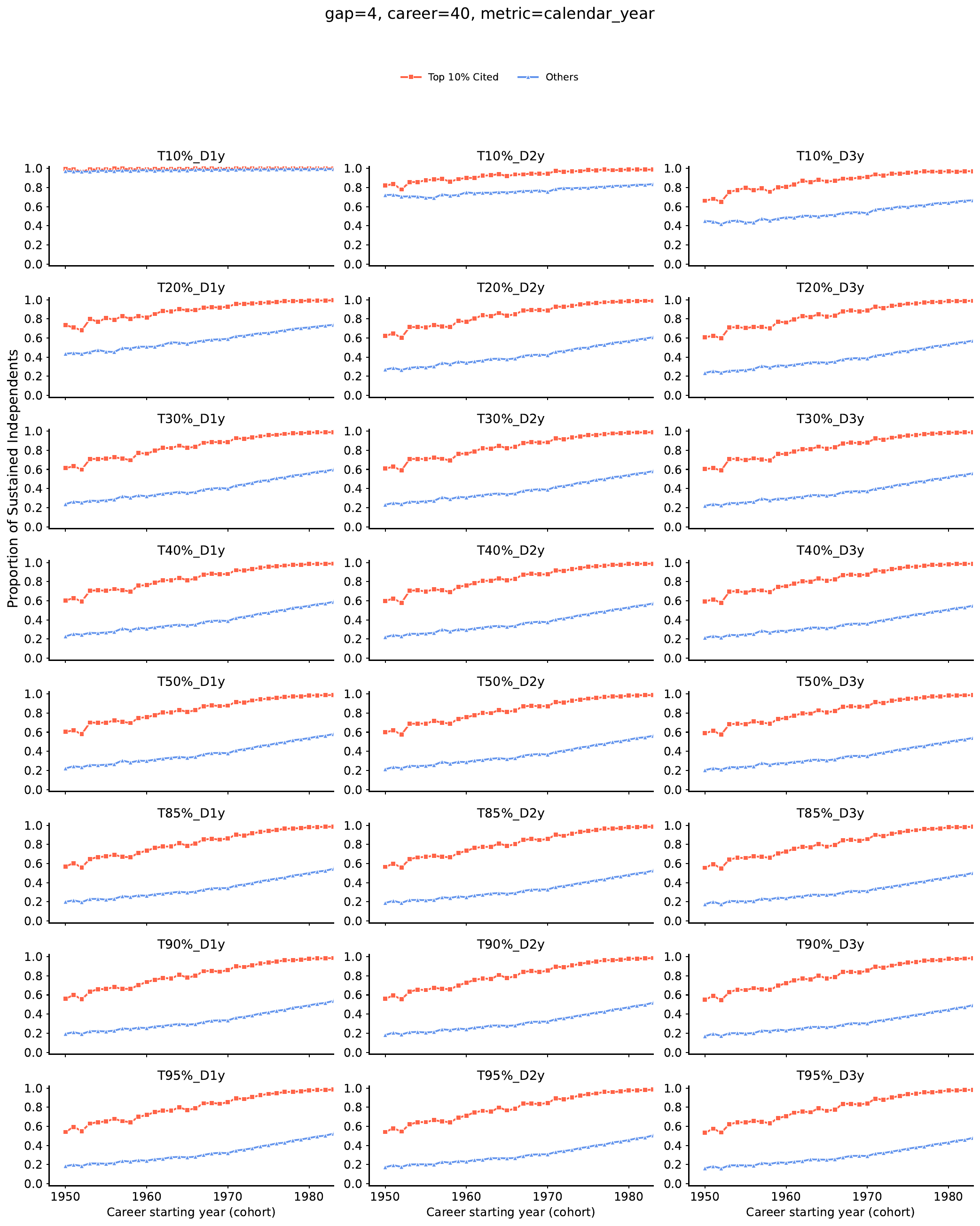}}
{S119}
{\textbf{Robustness of differences in sustained independence by citation impact in Fig.~\ref{fig:Figure5}f: four-year gap, 40-year career window, and calendar-year career time.}
Replication of the analysis in Fig.~\ref{fig:Figure5}f comparing the top 10\% most-cited scientists with other scientists under the indicated parameter specification. All other definitions and analytical procedures are identical to those used in the main analysis.}

\suppfigure{\includegraphics[width=\linewidth,height=0.81\textheight,keepaspectratio]{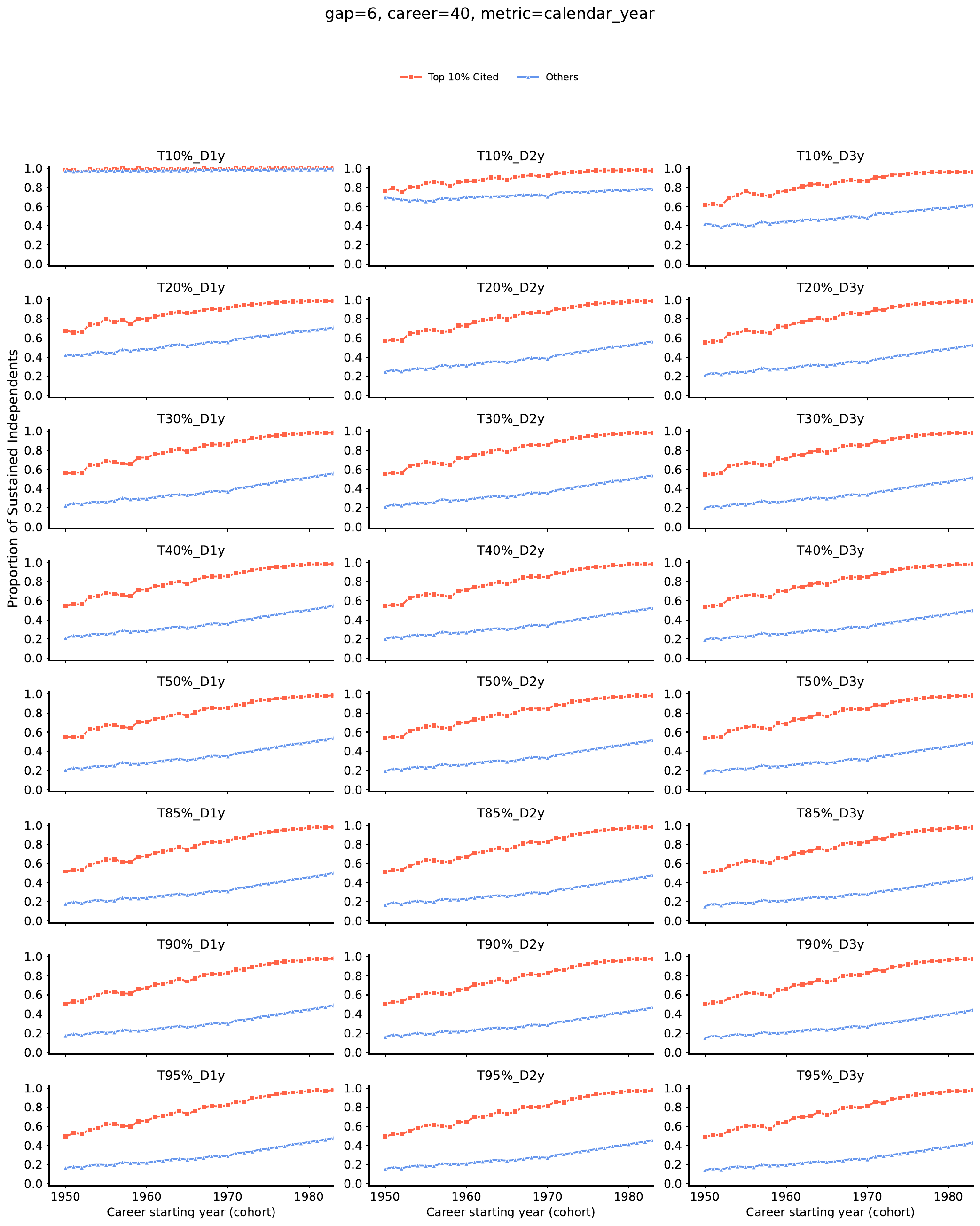}}
{S120}
{\textbf{Robustness of differences in sustained independence by citation impact in Fig.~\ref{fig:Figure5}f: six-year gap, 40-year career window, and calendar-year career time.}
Replication of the analysis in Fig.~\ref{fig:Figure5}f comparing the top 10\% most-cited scientists with other scientists under the indicated parameter specification. All other definitions and analytical procedures are identical to those used in the main analysis.}

\clearpage
\begin{landscape}
\pdfbookmark[1]{Table S1. Sample overlap}{tab-S1}
\small
\begin{longtable}{llrrrrrr}
\caption*{\textbf{Table S1.} Integrated Jaccard similarities between the corresponding scientist sets, by scientific domain and career-starting year.}\\
\toprule
\textbf{Domain} & \textbf{Year} & \textbf{Count, gap $\leq$2} & \textbf{Count, gap $\leq$4} & \textbf{Count, gap $\leq$6} & \textbf{Jaccard, 2 vs 4} & \textbf{Jaccard, 2 vs 6} & \textbf{Jaccard, 4 vs 6}\\
\midrule
\endfirsthead
\toprule
\textbf{Domain} & \textbf{Year} & \textbf{Count, gap $\leq$2} & \textbf{Count, gap $\leq$4} & \textbf{Count, gap $\leq$6} & \textbf{Jaccard, 2 vs 4} & \textbf{Jaccard, 2 vs 6} & \textbf{Jaccard, 4 vs 6}\\
\midrule
\endhead
\midrule
\multicolumn{8}{r}{\emph{Continued on next page}}\\
\endfoot
\bottomrule
\endlastfoot
Health Sciences & 1950 & 43 & 123 & 196 & 0.350 & 0.219 & 0.628\\
Life Sciences & 1950 & 93 & 250 & 374 & 0.372 & 0.249 & 0.668\\
Physical Sciences & 1950 & 69 & 182 & 318 & 0.379 & 0.217 & 0.572\\
Social Sciences & 1950 & 52 & 167 & 275 & 0.311 & 0.189 & 0.607\\
Overall & 1950 & 257 & 722 & 1,163 & 0.356 & 0.221 & 0.621\\
Health Sciences & 1951 & 30 & 106 & 171 & 0.283 & 0.175 & 0.620\\
Life Sciences & 1951 & 82 & 243 & 358 & 0.337 & 0.229 & 0.679\\
Physical Sciences & 1951 & 79 & 212 & 325 & 0.373 & 0.243 & 0.652\\
Social Sciences & 1951 & 49 & 157 & 245 & 0.312 & 0.200 & 0.641\\
Overall & 1951 & 240 & 718 & 1,099 & 0.334 & 0.218 & 0.653\\
Health Sciences & 1952 & 36 & 98 & 162 & 0.367 & 0.222 & 0.605\\
Life Sciences & 1952 & 102 & 243 & 378 & 0.420 & 0.270 & 0.643\\
Physical Sciences & 1952 & 83 & 201 & 318 & 0.413 & 0.261 & 0.632\\
Social Sciences & 1952 & 49 & 179 & 279 & 0.274 & 0.176 & 0.642\\
Overall & 1952 & 270 & 721 & 1,137 & 0.374 & 0.237 & 0.634\\
Health Sciences & 1953 & 44 & 112 & 181 & 0.393 & 0.243 & 0.619\\
Life Sciences & 1953 & 103 & 286 & 447 & 0.360 & 0.230 & 0.640\\
Physical Sciences & 1953 & 75 & 226 & 348 & 0.332 & 0.216 & 0.649\\
Social Sciences & 1953 & 63 & 192 & 299 & 0.328 & 0.211 & 0.642\\
Overall & 1953 & 285 & 816 & 1,275 & 0.349 & 0.224 & 0.640\\
Health Sciences & 1954 & 35 & 122 & 200 & 0.287 & 0.175 & 0.610\\
Life Sciences & 1954 & 102 & 309 & 468 & 0.330 & 0.218 & 0.660\\
Physical Sciences & 1954 & 82 & 270 & 410 & 0.304 & 0.200 & 0.659\\
Social Sciences & 1954 & 78 & 226 & 346 & 0.345 & 0.225 & 0.653\\
Overall & 1954 & 297 & 927 & 1,424 & 0.320 & 0.209 & 0.651\\
Health Sciences & 1955 & 32 & 117 & 181 & 0.274 & 0.177 & 0.646\\
Life Sciences & 1955 & 121 & 335 & 479 & 0.361 & 0.253 & 0.699\\
Physical Sciences & 1955 & 99 & 283 & 426 & 0.350 & 0.232 & 0.664\\
Social Sciences & 1955 & 65 & 212 & 346 & 0.307 & 0.188 & 0.613\\
Overall & 1955 & 317 & 947 & 1,432 & 0.335 & 0.221 & 0.661\\
Health Sciences & 1956 & 48 & 132 & 204 & 0.364 & 0.235 & 0.647\\
Life Sciences & 1956 & 131 & 358 & 530 & 0.366 & 0.247 & 0.675\\
Physical Sciences & 1956 & 111 & 323 & 480 & 0.344 & 0.231 & 0.673\\
Social Sciences & 1956 & 77 & 243 & 384 & 0.317 & 0.201 & 0.633\\
Overall & 1956 & 367 & 1,056 & 1,598 & 0.348 & 0.230 & 0.661\\
Health Sciences & 1957 & 61 & 168 & 254 & 0.363 & 0.240 & 0.661\\
Life Sciences & 1957 & 167 & 413 & 606 & 0.404 & 0.276 & 0.682\\
Physical Sciences & 1957 & 119 & 323 & 495 & 0.368 & 0.240 & 0.653\\
Social Sciences & 1957 & 93 & 257 & 401 & 0.362 & 0.232 & 0.641\\
Overall & 1957 & 440 & 1,161 & 1,756 & 0.379 & 0.251 & 0.661\\
Health Sciences & 1958 & 55 & 171 & 271 & 0.322 & 0.203 & 0.631\\
Life Sciences & 1958 & 176 & 466 & 675 & 0.378 & 0.261 & 0.690\\
Physical Sciences & 1958 & 157 & 377 & 567 & 0.416 & 0.277 & 0.665\\
Social Sciences & 1958 & 94 & 284 & 435 & 0.331 & 0.216 & 0.653\\
Overall & 1958 & 482 & 1,298 & 1,948 & 0.371 & 0.247 & 0.666\\
Health Sciences & 1959 & 71 & 203 & 319 & 0.350 & 0.223 & 0.636\\
Life Sciences & 1959 & 212 & 523 & 780 & 0.405 & 0.272 & 0.671\\
Physical Sciences & 1959 & 171 & 434 & 643 & 0.394 & 0.266 & 0.675\\
Social Sciences & 1959 & 124 & 376 & 555 & 0.330 & 0.223 & 0.677\\
Overall & 1959 & 578 & 1,536 & 2,297 & 0.376 & 0.252 & 0.669\\
Health Sciences & 1960 & 84 & 247 & 399 & 0.340 & 0.211 & 0.619\\
Life Sciences & 1960 & 271 & 650 & 959 & 0.417 & 0.283 & 0.678\\
Physical Sciences & 1960 & 205 & 524 & 770 & 0.391 & 0.266 & 0.681\\
Social Sciences & 1960 & 128 & 355 & 574 & 0.361 & 0.223 & 0.618\\
Overall & 1960 & 688 & 1,776 & 2,702 & 0.387 & 0.255 & 0.657\\
Health Sciences & 1961 & 91 & 281 & 446 & 0.324 & 0.204 & 0.630\\
Life Sciences & 1961 & 263 & 678 & 956 & 0.388 & 0.275 & 0.709\\
Physical Sciences & 1961 & 233 & 564 & 806 & 0.413 & 0.289 & 0.700\\
Social Sciences & 1961 & 170 & 389 & 581 & 0.437 & 0.293 & 0.670\\
Overall & 1961 & 757 & 1,912 & 2,789 & 0.396 & 0.271 & 0.686\\
Health Sciences & 1962 & 114 & 321 & 502 & 0.355 & 0.227 & 0.639\\
Life Sciences & 1962 & 334 & 771 & 1,108 & 0.433 & 0.301 & 0.696\\
Physical Sciences & 1962 & 275 & 661 & 928 & 0.416 & 0.296 & 0.712\\
Social Sciences & 1962 & 173 & 464 & 679 & 0.373 & 0.255 & 0.683\\
Overall & 1962 & 896 & 2,217 & 3,217 & 0.404 & 0.279 & 0.689\\
Health Sciences & 1963 & 148 & 369 & 577 & 0.401 & 0.256 & 0.640\\
Life Sciences & 1963 & 384 & 858 & 1,222 & 0.448 & 0.314 & 0.702\\
Physical Sciences & 1963 & 329 & 806 & 1,142 & 0.408 & 0.288 & 0.706\\
Social Sciences & 1963 & 212 & 553 & 791 & 0.383 & 0.268 & 0.699\\
Overall & 1963 & 1,073 & 2,586 & 3,732 & 0.415 & 0.288 & 0.693\\
Health Sciences & 1964 & 158 & 404 & 613 & 0.391 & 0.258 & 0.659\\
Life Sciences & 1964 & 444 & 965 & 1,363 & 0.460 & 0.326 & 0.708\\
Physical Sciences & 1964 & 369 & 884 & 1,257 & 0.417 & 0.294 & 0.703\\
Social Sciences & 1964 & 257 & 647 & 935 & 0.397 & 0.275 & 0.692\\
Overall & 1964 & 1,228 & 2,900 & 4,168 & 0.423 & 0.295 & 0.696\\
Health Sciences & 1965 & 166 & 402 & 619 & 0.413 & 0.268 & 0.649\\
Life Sciences & 1965 & 484 & 1,134 & 1,567 & 0.427 & 0.309 & 0.724\\
Physical Sciences & 1965 & 444 & 984 & 1,385 & 0.451 & 0.321 & 0.710\\
Social Sciences & 1965 & 271 & 730 & 1,043 & 0.371 & 0.260 & 0.700\\
Overall & 1965 & 1,365 & 3,250 & 4,614 & 0.420 & 0.296 & 0.704\\
Health Sciences & 1966 & 178 & 453 & 690 & 0.393 & 0.258 & 0.657\\
Life Sciences & 1966 & 588 & 1,253 & 1,695 & 0.469 & 0.347 & 0.739\\
Physical Sciences & 1966 & 537 & 1,133 & 1,533 & 0.474 & 0.350 & 0.739\\
Social Sciences & 1966 & 339 & 874 & 1,216 & 0.388 & 0.279 & 0.719\\
Overall & 1966 & 1,642 & 3,713 & 5,134 & 0.442 & 0.320 & 0.723\\
Health Sciences & 1967 & 215 & 562 & 834 & 0.383 & 0.258 & 0.674\\
Life Sciences & 1967 & 665 & 1,452 & 1,942 & 0.458 & 0.342 & 0.748\\
Physical Sciences & 1967 & 591 & 1,229 & 1,670 & 0.481 & 0.354 & 0.736\\
Social Sciences & 1967 & 462 & 1,015 & 1,382 & 0.455 & 0.334 & 0.734\\
Overall & 1967 & 1,933 & 4,258 & 5,828 & 0.454 & 0.332 & 0.731\\
Health Sciences & 1968 & 257 & 590 & 848 & 0.436 & 0.303 & 0.696\\
Life Sciences & 1968 & 745 & 1,494 & 2,049 & 0.499 & 0.364 & 0.729\\
Physical Sciences & 1968 & 628 & 1,306 & 1,761 & 0.481 & 0.357 & 0.742\\
Social Sciences & 1968 & 485 & 1,096 & 1,508 & 0.443 & 0.322 & 0.727\\
Overall & 1968 & 2,115 & 4,486 & 6,166 & 0.471 & 0.343 & 0.728\\
Health Sciences & 1969 & 257 & 633 & 926 & 0.406 & 0.278 & 0.684\\
Life Sciences & 1969 & 867 & 1,758 & 2,352 & 0.493 & 0.369 & 0.747\\
Physical Sciences & 1969 & 615 & 1,337 & 1,820 & 0.460 & 0.338 & 0.735\\
Social Sciences & 1969 & 501 & 1,291 & 1,850 & 0.388 & 0.271 & 0.698\\
Overall & 1969 & 2,240 & 5,019 & 6,948 & 0.446 & 0.322 & 0.722\\
Health Sciences & 1970 & 328 & 755 & 1,079 & 0.434 & 0.304 & 0.700\\
Life Sciences & 1970 & 951 & 1,997 & 2,658 & 0.476 & 0.358 & 0.751\\
Physical Sciences & 1970 & 783 & 1,671 & 2,257 & 0.469 & 0.347 & 0.740\\
Social Sciences & 1970 & 594 & 1,497 & 2,107 & 0.397 & 0.282 & 0.710\\
Overall & 1970 & 2,656 & 5,920 & 8,101 & 0.449 & 0.328 & 0.731\\
Health Sciences & 1971 & 334 & 772 & 1,079 & 0.433 & 0.310 & 0.715\\
Life Sciences & 1971 & 980 & 1,940 & 2,604 & 0.505 & 0.376 & 0.745\\
Physical Sciences & 1971 & 786 & 1,539 & 2,035 & 0.511 & 0.386 & 0.756\\
Social Sciences & 1971 & 616 & 1,479 & 2,039 & 0.416 & 0.302 & 0.725\\
Overall & 1971 & 2,716 & 5,730 & 7,757 & 0.474 & 0.350 & 0.739\\
Health Sciences & 1972 & 386 & 859 & 1,183 & 0.449 & 0.326 & 0.726\\
Life Sciences & 1972 & 1,155 & 2,210 & 2,829 & 0.523 & 0.408 & 0.781\\
Physical Sciences & 1972 & 831 & 1,649 & 2,192 & 0.504 & 0.379 & 0.752\\
Social Sciences & 1972 & 705 & 1,606 & 2,167 & 0.439 & 0.325 & 0.741\\
Overall & 1972 & 3,077 & 6,324 & 8,371 & 0.487 & 0.368 & 0.755\\
Health Sciences & 1973 & 454 & 994 & 1,360 & 0.457 & 0.334 & 0.731\\
Life Sciences & 1973 & 1,225 & 2,430 & 3,147 & 0.504 & 0.389 & 0.772\\
Physical Sciences & 1973 & 904 & 1,769 & 2,343 & 0.511 & 0.386 & 0.755\\
Social Sciences & 1973 & 780 & 1,737 & 2,329 & 0.449 & 0.335 & 0.746\\
Overall & 1973 & 3,363 & 6,930 & 9,179 & 0.485 & 0.366 & 0.755\\
Health Sciences & 1974 & 538 & 1,157 & 1,562 & 0.465 & 0.344 & 0.741\\
Life Sciences & 1974 & 1,300 & 2,517 & 3,197 & 0.516 & 0.407 & 0.787\\
Physical Sciences & 1974 & 955 & 1,900 & 2,461 & 0.503 & 0.388 & 0.772\\
Social Sciences & 1974 & 871 & 1,912 & 2,534 & 0.456 & 0.344 & 0.755\\
Overall & 1974 & 3,664 & 7,486 & 9,754 & 0.489 & 0.376 & 0.767\\
Health Sciences & 1975 & 572 & 1,208 & 1,628 & 0.474 & 0.351 & 0.742\\
Life Sciences & 1975 & 1,505 & 2,799 & 3,535 & 0.538 & 0.426 & 0.792\\
Physical Sciences & 1975 & 1,054 & 1,984 & 2,528 & 0.531 & 0.417 & 0.785\\
Social Sciences & 1975 & 963 & 2,051 & 2,694 & 0.470 & 0.357 & 0.761\\
Overall & 1975 & 4,094 & 8,042 & 10,385 & 0.509 & 0.394 & 0.774\\
Health Sciences & 1976 & 697 & 1,390 & 1,861 & 0.501 & 0.375 & 0.747\\
Life Sciences & 1976 & 1,595 & 2,925 & 3,688 & 0.545 & 0.432 & 0.793\\
Physical Sciences & 1976 & 1,087 & 2,025 & 2,613 & 0.537 & 0.416 & 0.775\\
Social Sciences & 1976 & 1,028 & 2,143 & 2,802 & 0.480 & 0.367 & 0.765\\
Overall & 1976 & 4,407 & 8,483 & 10,964 & 0.520 & 0.402 & 0.774\\
Health Sciences & 1977 & 776 & 1,526 & 2,037 & 0.509 & 0.381 & 0.749\\
Life Sciences & 1977 & 1,755 & 3,252 & 4,086 & 0.540 & 0.430 & 0.796\\
Physical Sciences & 1977 & 1,213 & 2,329 & 2,977 & 0.521 & 0.407 & 0.782\\
Social Sciences & 1977 & 1,102 & 2,372 & 3,088 & 0.465 & 0.357 & 0.768\\
Overall & 1977 & 4,846 & 9,479 & 12,188 & 0.511 & 0.398 & 0.778\\
Health Sciences & 1978 & 887 & 1,725 & 2,277 & 0.514 & 0.390 & 0.758\\
Life Sciences & 1978 & 1,921 & 3,532 & 4,446 & 0.544 & 0.432 & 0.794\\
Physical Sciences & 1978 & 1,215 & 2,364 & 3,002 & 0.514 & 0.405 & 0.787\\
Social Sciences & 1978 & 1,064 & 2,362 & 3,125 & 0.450 & 0.340 & 0.756\\
Overall & 1978 & 5,087 & 9,983 & 12,850 & 0.510 & 0.396 & 0.777\\
Health Sciences & 1979 & 902 & 1,798 & 2,386 & 0.502 & 0.378 & 0.754\\
Life Sciences & 1979 & 1,936 & 3,549 & 4,492 & 0.546 & 0.431 & 0.790\\
Physical Sciences & 1979 & 1,395 & 2,569 & 3,324 & 0.543 & 0.420 & 0.773\\
Social Sciences & 1979 & 1,186 & 2,574 & 3,350 & 0.461 & 0.354 & 0.768\\
Overall & 1979 & 5,419 & 10,490 & 13,552 & 0.517 & 0.400 & 0.774\\
Health Sciences & 1980 & 1,066 & 2,136 & 2,805 & 0.499 & 0.380 & 0.761\\
Life Sciences & 1980 & 2,203 & 4,166 & 5,210 & 0.529 & 0.423 & 0.800\\
Physical Sciences & 1980 & 1,513 & 2,845 & 3,608 & 0.532 & 0.419 & 0.789\\
Social Sciences & 1980 & 1,217 & 2,593 & 3,399 & 0.469 & 0.358 & 0.763\\
Overall & 1980 & 5,999 & 11,740 & 15,022 & 0.511 & 0.399 & 0.782\\
Health Sciences & 1981 & 1,172 & 2,223 & 2,928 & 0.527 & 0.400 & 0.759\\
Life Sciences & 1981 & 2,223 & 4,042 & 5,104 & 0.550 & 0.436 & 0.792\\
Physical Sciences & 1981 & 1,646 & 2,923 & 3,745 & 0.563 & 0.440 & 0.781\\
Social Sciences & 1981 & 1,304 & 2,777 & 3,620 & 0.470 & 0.360 & 0.767\\
Overall & 1981 & 6,345 & 11,965 & 15,397 & 0.530 & 0.412 & 0.777\\
Health Sciences & 1982 & 1,184 & 2,266 & 2,995 & 0.523 & 0.395 & 0.757\\
Life Sciences & 1982 & 2,429 & 4,211 & 5,258 & 0.577 & 0.462 & 0.801\\
Physical Sciences & 1982 & 1,649 & 2,951 & 3,797 & 0.559 & 0.434 & 0.777\\
Social Sciences & 1982 & 1,336 & 2,796 & 3,635 & 0.478 & 0.368 & 0.769\\
Overall & 1982 & 6,598 & 12,224 & 15,685 & 0.540 & 0.421 & 0.779\\
Health Sciences & 1983 & 1,223 & 2,392 & 3,144 & 0.511 & 0.389 & 0.761\\
Life Sciences & 1983 & 2,431 & 4,299 & 5,350 & 0.565 & 0.454 & 0.804\\
Physical Sciences & 1983 & 1,951 & 3,353 & 4,214 & 0.582 & 0.463 & 0.796\\
Social Sciences & 1983 & 1,456 & 3,088 & 3,951 & 0.472 & 0.369 & 0.782\\
Overall & 1983 & 7,061 & 13,132 & 16,659 & 0.538 & 0.424 & 0.788\\
Health Sciences & 1984 & 1,427 & 2,723 & 3,536 & 0.524 & 0.404 & 0.770\\
Life Sciences & 1984 & 2,828 & 4,848 & 5,976 & 0.583 & 0.473 & 0.811\\
Physical Sciences & 1984 & 1,970 & 3,448 & 4,355 & 0.571 & 0.452 & 0.792\\
Social Sciences & 1984 & 1,550 & 3,169 & 4,073 & 0.489 & 0.381 & 0.778\\
Overall & 1984 & 7,775 & 14,188 & 17,940 & 0.548 & 0.433 & 0.791\\
Health Sciences & 1985 & 1,507 & 2,844 & 3,642 & 0.530 & 0.414 & 0.781\\
Life Sciences & 1985 & 2,934 & 5,084 & 6,149 & 0.577 & 0.477 & 0.827\\
Physical Sciences & 1985 & 2,264 & 3,861 & 4,818 & 0.586 & 0.470 & 0.801\\
Social Sciences & 1985 & 1,640 & 3,338 & 4,205 & 0.491 & 0.390 & 0.794\\
Overall & 1985 & 8,345 & 15,127 & 18,814 & 0.552 & 0.444 & 0.804\\
Health Sciences & 1986 & 1,542 & 2,883 & 3,761 & 0.535 & 0.410 & 0.767\\
Life Sciences & 1986 & 3,189 & 5,406 & 6,525 & 0.590 & 0.489 & 0.829\\
Physical Sciences & 1986 & 2,460 & 4,137 & 5,156 & 0.595 & 0.477 & 0.802\\
Social Sciences & 1986 & 1,810 & 3,686 & 4,732 & 0.491 & 0.383 & 0.779\\
Overall & 1986 & 9,001 & 16,112 & 20,174 & 0.559 & 0.446 & 0.799\\
Health Sciences & 1987 & 1,753 & 3,252 & 4,212 & 0.539 & 0.416 & 0.772\\
Life Sciences & 1987 & 3,292 & 5,544 & 6,751 & 0.594 & 0.488 & 0.821\\
Physical Sciences & 1987 & 2,715 & 4,542 & 5,688 & 0.598 & 0.477 & 0.799\\
Social Sciences & 1987 & 1,836 & 3,810 & 4,872 & 0.482 & 0.377 & 0.782\\
Overall & 1987 & 9,596 & 17,148 & 21,523 & 0.560 & 0.446 & 0.797\\
Health Sciences & 1988 & 1,899 & 3,411 & 4,410 & 0.557 & 0.431 & 0.773\\
Life Sciences & 1988 & 3,561 & 5,990 & 7,257 & 0.594 & 0.491 & 0.825\\
Physical Sciences & 1988 & 2,848 & 4,800 & 5,866 & 0.593 & 0.486 & 0.818\\
Social Sciences & 1988 & 2,134 & 4,262 & 5,427 & 0.501 & 0.393 & 0.785\\
Overall & 1988 & 10,442 & 18,463 & 22,960 & 0.566 & 0.455 & 0.804\\
Health Sciences & 1989 & 2,002 & 3,656 & 4,635 & 0.548 & 0.432 & 0.789\\
Life Sciences & 1989 & 3,691 & 6,206 & 7,551 & 0.595 & 0.489 & 0.822\\
Physical Sciences & 1989 & 2,956 & 4,932 & 6,073 & 0.599 & 0.487 & 0.812\\
Social Sciences & 1989 & 2,299 & 4,462 & 5,618 & 0.515 & 0.409 & 0.794\\
Overall & 1989 & 10,948 & 19,256 & 23,877 & 0.569 & 0.459 & 0.806\\
Health Sciences & 1990 & 2,119 & 3,864 & 4,917 & 0.548 & 0.431 & 0.786\\
Life Sciences & 1990 & 4,315 & 7,251 & 8,714 & 0.595 & 0.495 & 0.832\\
Physical Sciences & 1990 & 3,421 & 5,569 & 6,757 & 0.614 & 0.506 & 0.824\\
Social Sciences & 1990 & 2,559 & 4,827 & 6,010 & 0.530 & 0.426 & 0.803\\
Overall & 1990 & 12,414 & 21,511 & 26,398 & 0.577 & 0.470 & 0.815\\
Health Sciences & 1991 & 2,152 & 3,811 & 4,850 & 0.565 & 0.444 & 0.786\\
Life Sciences & 1991 & 4,085 & 6,643 & 7,972 & 0.615 & 0.512 & 0.833\\
Physical Sciences & 1991 & 3,449 & 5,579 & 6,808 & 0.618 & 0.507 & 0.819\\
Social Sciences & 1991 & 2,575 & 4,876 & 6,069 & 0.528 & 0.424 & 0.803\\
Overall & 1991 & 12,261 & 20,909 & 25,699 & 0.586 & 0.477 & 0.814\\
Health Sciences & 1992 & 2,253 & 3,948 & 5,002 & 0.571 & 0.450 & 0.789\\
Life Sciences & 1992 & 4,255 & 6,972 & 8,366 & 0.610 & 0.509 & 0.833\\
Physical Sciences & 1992 & 3,801 & 6,072 & 7,340 & 0.626 & 0.518 & 0.827\\
Social Sciences & 1992 & 2,772 & 5,090 & 6,325 & 0.545 & 0.438 & 0.805\\
Overall & 1992 & 13,081 & 22,082 & 27,033 & 0.592 & 0.484 & 0.817\\
Health Sciences & 1993 & 2,173 & 3,840 & 4,920 & 0.566 & 0.442 & 0.780\\
Life Sciences & 1993 & 4,392 & 6,991 & 8,285 & 0.628 & 0.530 & 0.844\\
Physical Sciences & 1993 & 3,972 & 6,128 & 7,343 & 0.648 & 0.541 & 0.835\\
Social Sciences & 1993 & 2,861 & 4,992 & 6,212 & 0.573 & 0.461 & 0.804\\
Overall & 1993 & 13,398 & 21,951 & 26,760 & 0.610 & 0.501 & 0.820\\

\multicolumn{8}{p{0.96\linewidth}}{\footnotesize Counts give the number of scientists classified under each career-gap definition. Jaccard similarity values quantify the overlap between the corresponding scientist sets, with larger values indicating greater similarity. Career-starting years range from 1950 to 1993.}\\
\end{longtable}
\end{landscape}

\pdfbookmark[1]{Table S2. Independence by gender}{tab-S2}
\begin{longtable}{rcccc}
\caption*{\textbf{Table S2.} Percentage of scientists who never reach academic independence by career-starting cohort and gender. Values are percentages.}\\
\toprule
Career starting year & Female & Male & Unknown gender & Overall \\
\midrule
\endfirsthead

\toprule
Career starting year & Female & Male & Unknown gender & Overall \\
\midrule
\endhead

\midrule
\multicolumn{5}{r}{Continued on next page} \\
\endfoot

\bottomrule
\endlastfoot

1950 & 41.82 & 28.79 & 67.84 & 52.58 \\
1951 & 28.21 & 25.63 & 65.06 & 49.00 \\
1952 & 30.61 & 26.49 & 63.81 & 47.88 \\
1953 & 36.54 & 26.05 & 62.37 & 47.68 \\
1954 & 38.33 & 25.03 & 60.65 & 45.24 \\
1955 & 23.21 & 26.68 & 58.99 & 44.94 \\
1956 & 32.10 & 25.23 & 59.22 & 44.92 \\
1957 & 28.09 & 23.41 & 57.59 & 43.24 \\
1958 & 27.96 & 22.16 & 56.25 & 41.57 \\
1959 & 25.38 & 23.33 & 56.46 & 41.51 \\
1960 & 27.27 & 23.07 & 54.51 & 40.78 \\
1961 & 23.81 & 20.74 & 52.13 & 37.92 \\
1962 & 23.67 & 22.22 & 51.06 & 37.42 \\
1963 & 32.21 & 19.51 & 48.64 & 35.12 \\
1964 & 25.52 & 20.63 & 46.64 & 34.14 \\
1965 & 20.94 & 20.72 & 49.51 & 35.55 \\
1966 & 23.38 & 21.56 & 48.10 & 34.86 \\
1967 & 19.33 & 19.59 & 46.82 & 32.70 \\
1968 & 21.20 & 19.69 & 44.76 & 31.76 \\
1969 & 21.19 & 20.23 & 43.52 & 30.90 \\
1970 & 21.31 & 20.61 & 43.63 & 30.85 \\
1971 & 17.23 & 20.07 & 42.26 & 29.52 \\
1972 & 19.12 & 19.58 & 42.04 & 28.88 \\
1973 & 23.44 & 19.10 & 41.97 & 28.64 \\
1974 & 19.60 & 18.83 & 38.84 & 26.63 \\
1975 & 20.13 & 19.01 & 41.54 & 27.95 \\
1976 & 20.79 & 18.24 & 40.71 & 26.99 \\
1977 & 17.57 & 18.99 & 40.36 & 26.41 \\
1978 & 17.67 & 18.91 & 40.74 & 26.49 \\
1979 & 19.98 & 19.07 & 41.35 & 27.08 \\
1980 & 17.95 & 18.94 & 41.47 & 26.67 \\
1981 & 19.69 & 19.57 & 40.78 & 27.03 \\
1982 & 20.25 & 19.51 & 42.48 & 27.79 \\
1983 & 20.91 & 20.08 & 40.35 & 27.36 \\
1984 & 20.26 & 19.72 & 40.58 & 27.14 \\
1985 & 20.52 & 20.15 & 40.89 & 27.56 \\
1986 & 20.46 & 20.40 & 39.80 & 27.42 \\
1987 & 21.11 & 20.14 & 37.75 & 26.78 \\
1988 & 22.75 & 21.41 & 37.02 & 27.28 \\
1989 & 21.73 & 21.39 & 41.06 & 29.06 \\
1990 & 22.85 & 22.50 & 37.47 & 28.16 \\
1991 & 22.85 & 22.27 & 34.01 & 26.76 \\
1992 & 23.83 & 23.15 & 29.20 & 25.51 \\
1993 & 24.39 & 22.51 & 23.99 & 23.43 \\

\end{longtable}

\clearpage

\pdfbookmark[1]{Supplementary prediction analyses}{pred-analysis}
\section*{Supplementary prediction analyses}
\subsection*{Prediction cohorts and outcomes}
We used the same publication-count, career-span, and publication-gap criteria for the five exact entry cohorts: 1950, 1960, 1970, 1980, and 1990. Together, these cohorts comprise 52,940 authors. Table~\hyperlink{tab-S3.2}{S3} reports the cohort sizes and the authors evaluated using the first five active years. For both predictions, we assess persistence from the first confirmed rise, as in Figure~\ref{fig:Figure5}d--f. The rise must begin by active age 30.

We match publications by author and work identifier. For matches, we use the publication year in the career history to assign the publication to an active year. Most date corrections occur in the 1980 and 1990 cohorts. We retain the existing citation counts by year. We check predictor coverage against the career histories for both predictions. At each cutoff, a scientist is eligible only if the records used to build predictors contain at least one publication in every active year from career entry through the cutoff.

\begin{center}
\begin{minipage}{\linewidth}
\centering
\small
\pdfbookmark[2]{Table S3}{tab-S3}
\captionof*{table}{\textbf{Table S3.} Authors considered in each entry cohort. Rises by 30 counts first confirmed rises that meet the sustained-independence criterion before model-specific exclusions. The final three columns describe the $L=5$ evaluation sample: authors without a qualifying rise through age 5, with some observed career after age 5 and complete required OpenAlex coverage. Future rises are observed at ages 6--30 within the available follow-up; shorter active histories are retained. This sample is also used for the fixed-sample checks; models are fitted separately for each cohort.}
\begin{tabular}{rrrrrr}
\toprule
Entry year & Cohort authors & Rises by 30 & $N$ at $L=5$ & Future rises & Positive (\%) \\
\midrule
1950 & 1,234 & 403 & 1,084 & 387 & 35.7 \\
1960 & 2,758 & 1,183 & 2,518 & 1,122 & 44.6 \\
1970 & 7,759 & 4,447 & 7,326 & 4,189 & 57.2 \\
1980 & 13,817 & 9,830 & 13,215 & 9,410 & 71.2 \\
1990 & 27,372 & 20,273 & 25,637 & 19,052 & 74.3 \\
\textbf{Total} & 52,940 & 36,136 & 49,780 & 34,160 & 68.6 \\
\bottomrule
\end{tabular}
\end{minipage}
\end{center}

\subsection*{Early-history prediction and validation}
Table~\hyperlink{tab-S4.2}{S4} and Figure~\hyperlink{fig-S129.2}{S129} report predictions using the first two, three, or five active years. Each analysis includes authors with the required history and some observed career after the cutoff, excluding those with an earlier qualifying rise. Follow-up uses the available career; observation through active age 31 is not required.

An audit of 152,582 author--cutoff records found no prior qualifying events in the evaluated samples, invalid labels, duplicate authors within a cutoff, or missing prediction scores. Models additionally required at least five positives and five negatives in every training fold. The excluded candidate measures were coauthor HHI, dominant-collaborator share, topic entropy, fixed early institution count, and affiliation/corresponding-author metadata coverage.

These checks do not establish historically prospective validation: OpenAlex metadata reflect the available snapshot, and author-level folds do not separate entire collaboration networks. Coding unobserved affiliation comparisons as zero can also mix missing metadata with genuine absence of mobility.

\begin{center}
\begin{minipage}{\linewidth}
\centering
\small
\pdfbookmark[2]{Table S4}{tab-S4}
\captionof*{table}{\textbf{Table S4.} Out-of-fold AUROC using the first $L$ active years to predict a later sustained transition observed by age 30 or the end of available follow-up. Each cutoff uses its eligible authors. Structural signals exclude citations and productivity; all signal models include controls.}
\begin{tabular}{rrrrrrrr}
\toprule
Cohort & $L$ & $N$ & Events & Controls & Citations & Structural & All signals \\
\midrule
1950 & 2 & 1,133 & 396 & 0.532 & 0.732 & 0.760 & 0.811 \\
1950 & 3 & 1,120 & 393 & 0.544 & 0.829 & 0.780 & 0.856 \\
1950 & 5 & 1,084 & 387 & 0.550 & 0.882 & 0.794 & 0.884 \\
1960 & 2 & 2,631 & 1,161 & 0.543 & 0.691 & 0.719 & 0.758 \\
1960 & 3 & 2,598 & 1,149 & 0.550 & 0.773 & 0.746 & 0.810 \\
1960 & 5 & 2,518 & 1,122 & 0.573 & 0.847 & 0.773 & 0.857 \\
1970 & 2 & 7,557 & 4,343 & 0.609 & 0.723 & 0.724 & 0.772 \\
1970 & 3 & 7,503 & 4,316 & 0.619 & 0.786 & 0.753 & 0.816 \\
1970 & 5 & 7,326 & 4,189 & 0.623 & 0.849 & 0.787 & 0.863 \\
1980 & 2 & 13,587 & 9,697 & 0.652 & 0.755 & 0.777 & 0.812 \\
1980 & 3 & 13,498 & 9,634 & 0.657 & 0.815 & 0.796 & 0.848 \\
1980 & 5 & 13,215 & 9,410 & 0.663 & 0.874 & 0.823 & 0.888 \\
1990 & 2 & 26,731 & 19,875 & 0.694 & 0.779 & 0.813 & 0.835 \\
1990 & 3 & 26,444 & 19,690 & 0.704 & 0.831 & 0.833 & 0.866 \\
1990 & 5 & 25,637 & 19,052 & 0.712 & 0.884 & 0.859 & 0.901 \\
\bottomrule
\end{tabular}
\end{minipage}
\end{center}

\subsection*{Fixed-sample and reduced-overlap checks}
To separate the value of additional history from changes in the evaluated authors, we held the age-5 sample (49,780 authors), outcome (first confirmed rise at ages 6--30 that satisfies the persistence criterion), and validation folds fixed, and refitted models using ages 1--2, 1--3, or 1--5. Controls also ended at each feature cutoff. All-signal AUROC increased by 0.070--0.109 from two to five years (Table~\hyperlink{tab-S5.2}{S5}; Figure~\hyperlink{fig-S132.2}{S132}). This comparison remains conditional on age-5 eligibility.

Intervals in Tables~\hyperlink{tab-S5.2}{S5}--\hyperlink{tab-S7.2}{S7} use 300 paired author bootstraps stratified by outcome. They are 95\% percentile intervals of fixed out-of-fold scores, without refitting models, and therefore omit training-set uncertainty and coauthor dependence.

\begin{center}
\begin{minipage}{\linewidth}
\centering
\small
\pdfbookmark[2]{Table S5}{tab-S5}
\captionof*{table}{\textbf{Table S5.} Fixed-sample comparison of early-history lengths. Authors, observed outcomes (rise at ages 6--30 within available follow-up), and folds are held constant. The final column compares five versus two years; bootstrap intervals are defined in the text.}
\begin{tabular}{rrrrl}
\toprule
Cohort & All signals, $L=2$ & $L=3$ & $L=5$ & $\Delta$AUROC [95\% interval] \\
\midrule
1950 & 0.806 & 0.854 & 0.884 & 0.077 [0.054, 0.097] \\
1960 & 0.748 & 0.803 & 0.857 & 0.109 [0.093, 0.125] \\
1970 & 0.768 & 0.813 & 0.863 & 0.095 [0.087, 0.104] \\
1980 & 0.807 & 0.845 & 0.888 & 0.080 [0.074, 0.087] \\
1990 & 0.831 & 0.864 & 0.901 & 0.070 [0.066, 0.075] \\
\bottomrule
\end{tabular}
\end{minipage}
\end{center}

To reduce overlap with inputs to the brain-role classifier, we excluded citations, productivity, authorship roles, and team size, retaining controls, mobility, collaboration, and topics/outlets. At age 5, this restricted model achieved AUROC 0.773--0.857, exceeding controls by 0.144--0.245 (Table~\hyperlink{tab-S6.2}{S6}). Correlation with omitted classifier inputs may remain.

\begin{center}
\begin{minipage}{\linewidth}
\centering
\small
\pdfbookmark[2]{Table S6}{tab-S6}
\captionof*{table}{\textbf{Table S6.} Restricted model at $L=5$ in the fixed sample: controls, mobility, collaboration, and topics/outlets only. The final column reports the AUROC gain over controls with paired bootstrap intervals.}
\begin{tabular}{rrrl}
\toprule
Cohort & Controls & Restricted model & $\Delta$AUROC vs. controls [95\% interval] \\
\midrule
1950 & 0.550 & 0.795 & 0.245 [0.208, 0.283] \\
1960 & 0.573 & 0.773 & 0.200 [0.173, 0.226] \\
1970 & 0.623 & 0.788 & 0.164 [0.151, 0.177] \\
1980 & 0.663 & 0.821 & 0.158 [0.148, 0.167] \\
1990 & 0.712 & 0.857 & 0.144 [0.137, 0.151] \\
\bottomrule
\end{tabular}
\end{minipage}
\end{center}

\subsection*{History-window sensitivity and signal contributions}
Figure~\hyperlink{fig-S130.2}{S130} compares history windows on target ages evaluable for every window and signal set within each cohort. Figures~\hyperlink{fig-S121.2}{S121}--\hyperlink{fig-S126.2}{S126} provide the full across-age distributions and age-specific curves on 0--1 axes.

At target age 18, each signal family was removed and the model refitted on identical authors and folds, using feature ages 15--17. Citation removal reduced AUROC by 0.183--0.305. The largest absolute change for any other family was 0.020 (Table~\hyperlink{tab-S7.2}{S7}; Figure~\hyperlink{fig-S131.2}{S131}). Small changes can reflect redundant information, and negative changes indicate improved discrimination after removal. The 1950 estimate has only 20 events and is particularly uncertain.

\begin{center}
\begin{minipage}{\linewidth}
\centering
\small
\pdfbookmark[2]{Table S7}{tab-S7}
\captionof*{table}{\textbf{Table S7.} Citation ablation at target active age 18, using ages 15--17. The difference is AUROC(full model) minus AUROC(without citations), with paired bootstrap intervals. Figure S131 includes all signal-family removals.}
\begin{tabular}{rrrrl}
\toprule
Cohort & $N$ & Events & Full AUROC & Citation removal: $\Delta$AUROC [95\% interval] \\
\midrule
1950 & 797 & 20 & 0.871 & 0.305 [0.230, 0.390] \\
1960 & 1,796 & 50 & 0.929 & 0.196 [0.147, 0.245] \\
1970 & 4,903 & 157 & 0.917 & 0.241 [0.207, 0.278] \\
1980 & 7,945 & 455 & 0.921 & 0.228 [0.203, 0.253] \\
1990 & 12,221 & 983 & 0.926 & 0.183 [0.169, 0.197] \\
\bottomrule
\end{tabular}
\end{minipage}
\end{center}

\clearpage
\subsection*{Timing among scientists who reach sustained independence}
We refit the next-active-year models among the 36,136 scientists whose first confirmed rise meets the sustained-independence criterion by active age 30. At each target age, scientists who reach sustained independence in that year are positive cases, and those who reach it at a later age are negative cases. We use the same predictor windows, coverage checks, and author-level folds as in the main analysis. At active age 30 there are no later transitions within the study window, so AUROC is undefined.

Using the preceding three active years, the median AUROC with all signals is lower in every cohort after restricting the sample, with decreases of 0.045--0.161 across cohorts when we compare the same target ages (Table~\hyperlink{tab-S8.2}{S8} and Fig.~\hyperlink{fig-S133.2}{S133}). In the 1990 cohort, the median decreases from 0.928 to 0.871. Citations improve discrimination over the controls in every cohort. Median AUROC with all signals also decreases in every cohort when we use one, five, or all preceding active years.

\begin{center}
\begin{minipage}{\linewidth}
\centering
\small
\pdfbookmark[2]{Table S8}{tab-S8}
\captionof*{table}{\textbf{Table S8.} Median AUROC for predicting the timing of sustained independence using three preceding active years. The restricted models include only scientists who reach sustained independence by active age 30. The last column gives the median for the all-signal model in Figure 6a and the corresponding analyses for the other cohorts, using the same evaluable target ages. Each signal model includes controls.}
\begin{tabular}{rrrrrrr}
\toprule
Cohort & \shortstack{Target\\ages} & Controls & Citations & \shortstack{Structural\\signals} & \shortstack{All signals\\(restricted)} & \shortstack{All signals\\(all eligible)} \\
\midrule
1950 & 18 & 0.411 & 0.799 & 0.496 & 0.727 & 0.888 \\
1960 & 25 & 0.507 & 0.816 & 0.580 & 0.816 & 0.927 \\
1970 & 26 & 0.574 & 0.854 & 0.604 & 0.872 & 0.938 \\
1980 & 26 & 0.550 & 0.869 & 0.614 & 0.888 & 0.933 \\
1990 & 26 & 0.591 & 0.826 & 0.628 & 0.871 & 0.928 \\
\bottomrule
\end{tabular}
\end{minipage}
\end{center}

The \href{https://github.com/filipinascimento/author-independence-reproduction}{reproduction repository} describes how to run the prediction analyses and export the figures and metrics.

\clearpage
\pdfbookmark[1]{Prediction figures S121 to S133}{prediction-figures}
\suppfigure{\includegraphics[width=\linewidth,height=0.81\textheight,keepaspectratio]{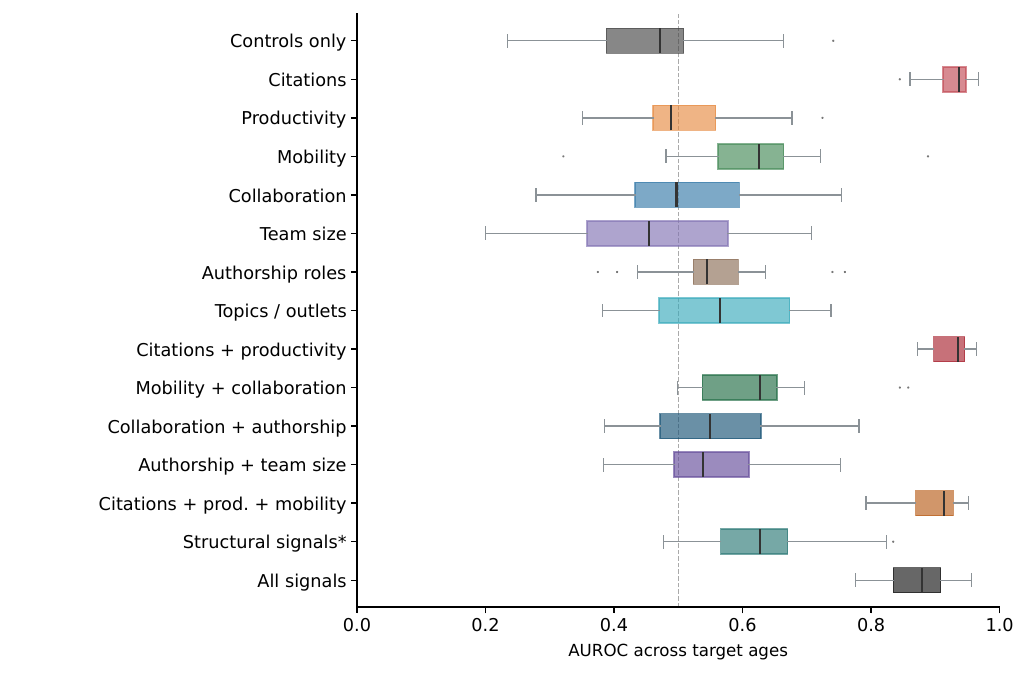}}{S121}{\textbf{Across-age discrimination in the 1950 cohort.} Prior-three-active-year models predict the first confirmed rise that meets the persistence criterion at target age $X$. The 19 evaluable target ages lie between 9 and 29; ages failing the event-count criteria are omitted. All specifications include controls. Boxes show the median and interquartile range across ages; whiskers extend to the most extreme values within 1.5 interquartile ranges, and points denote remaining values. Structural signals exclude citations and productivity. The full 0--1 axis includes below-chance estimates.}

\suppfigure{\includegraphics[width=\linewidth,height=0.81\textheight,keepaspectratio]{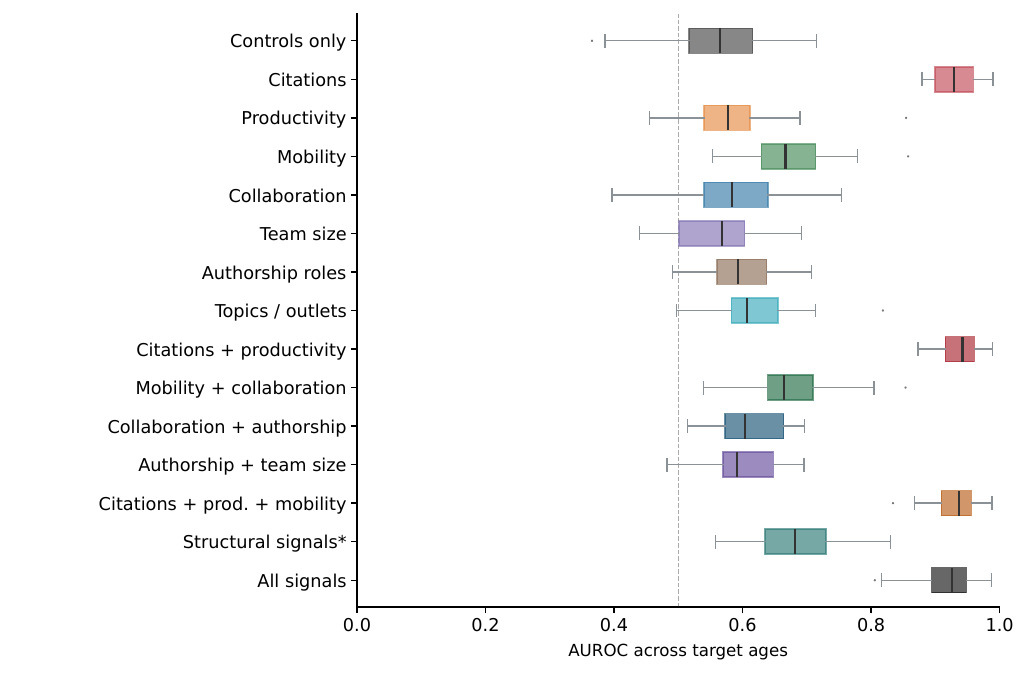}}{S122}{\textbf{Across-age discrimination in the 1960 cohort.} The 26 target ages are 5--30. Models, box summaries, and structural-signal definition are as in Figure S121. Every feature precedes its target age.}

\suppfigure{\includegraphics[width=\linewidth,height=0.81\textheight,keepaspectratio]{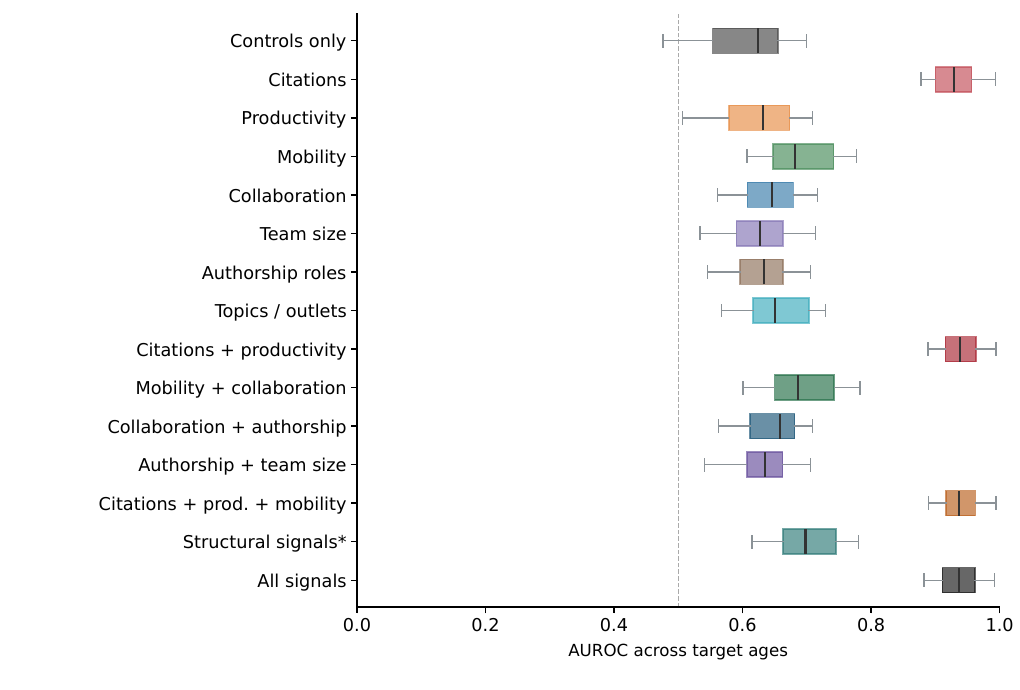}}{S123}{\textbf{Across-age discrimination in the 1970 cohort.} The 27 target ages are 4--30. Models and summaries are as in Figure S121.}

\suppfigure{\includegraphics[width=\linewidth,height=0.81\textheight,keepaspectratio]{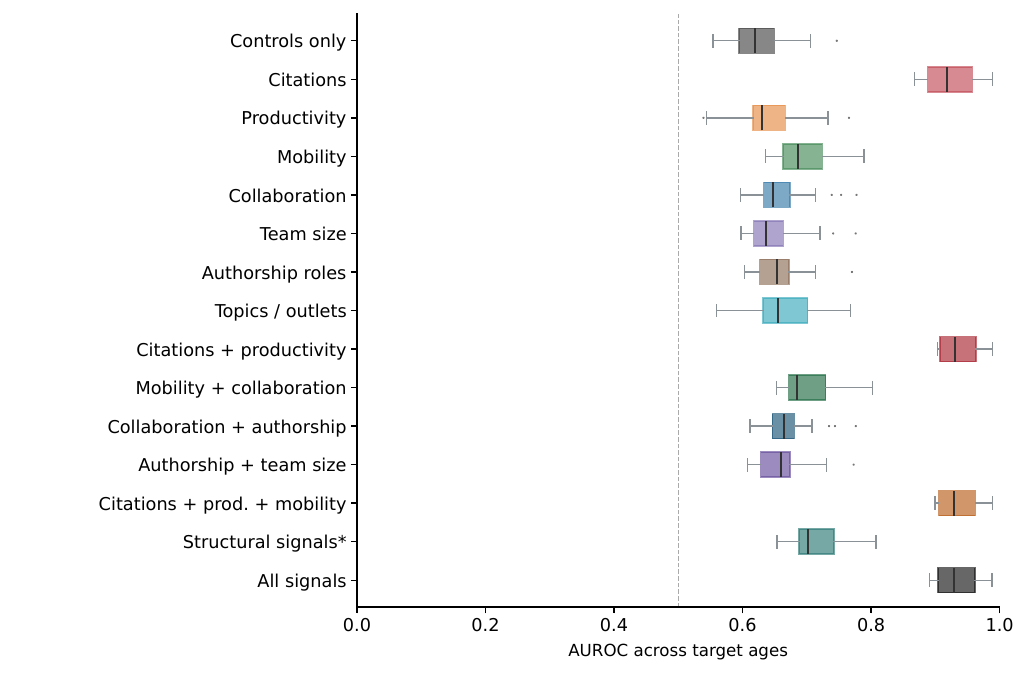}}{S124}{\textbf{Across-age discrimination in the 1980 cohort.} The 27 target ages are 4--30. Models and summaries are as in Figure S121.}

\suppfigure{\includegraphics[width=\linewidth,height=0.81\textheight,keepaspectratio]{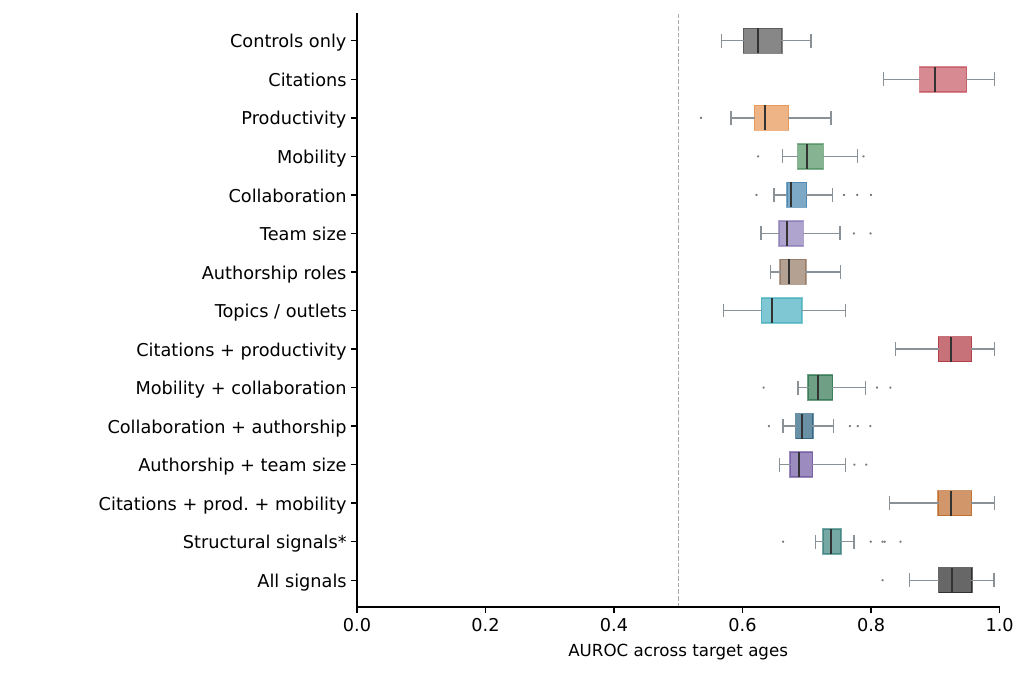}}{S125}{\textbf{Across-age discrimination in the 1990 cohort on the full AUC scale.} This is the 0--1 axis version of Figure 6a, covering target ages 4--30. Models and summaries are as in Figure S121.}

\suppfigure{\includegraphics[width=\linewidth,height=0.81\textheight,keepaspectratio]{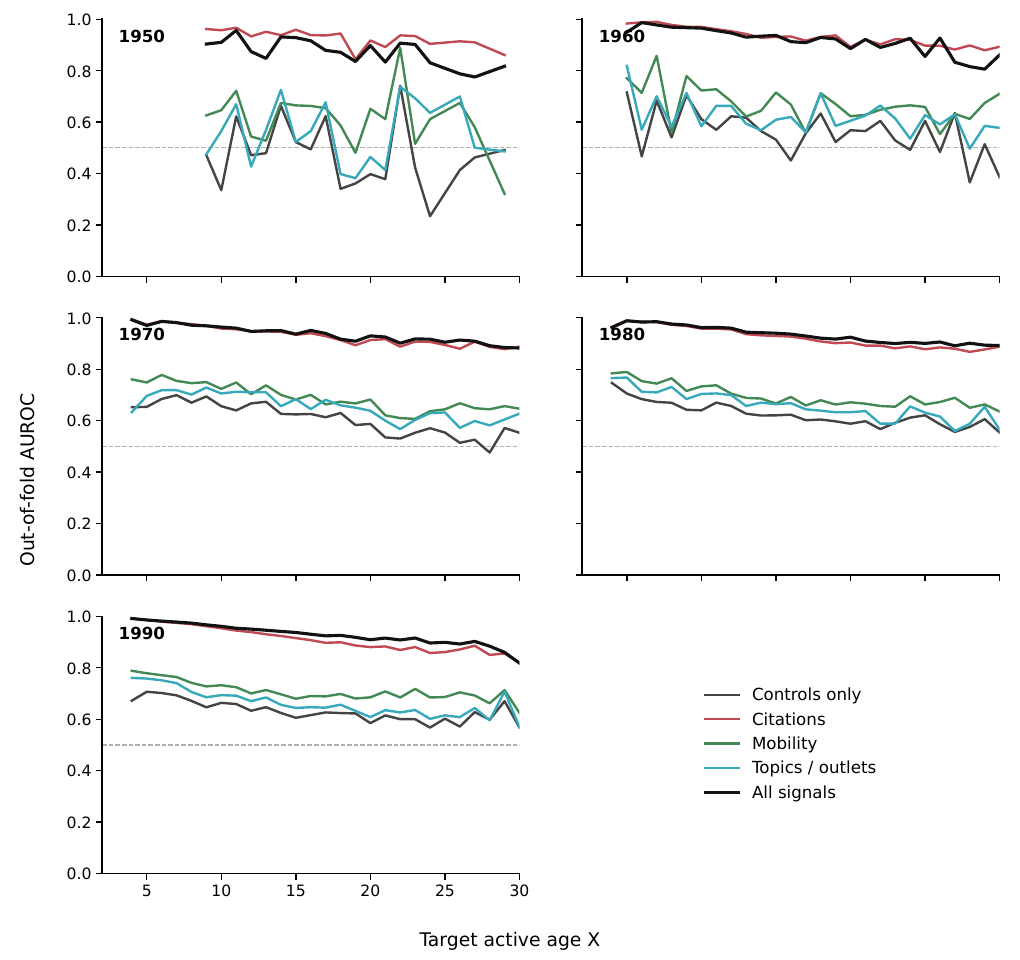}}{S126}{\textbf{Age-specific prediction in all five entry cohorts.} Models use the three preceding active years to predict a first confirmed rise that meets the persistence criterion at each target age. The five displayed specifications are controls, citations, mobility, topics/outlets, and all signals. Every signal model includes controls. The dashed line marks AUROC 0.5; cells with insufficient events are omitted. Curves connect available point estimates, not fitted age trends.}

\suppfigure{\includegraphics[width=\linewidth,height=0.81\textheight,keepaspectratio]{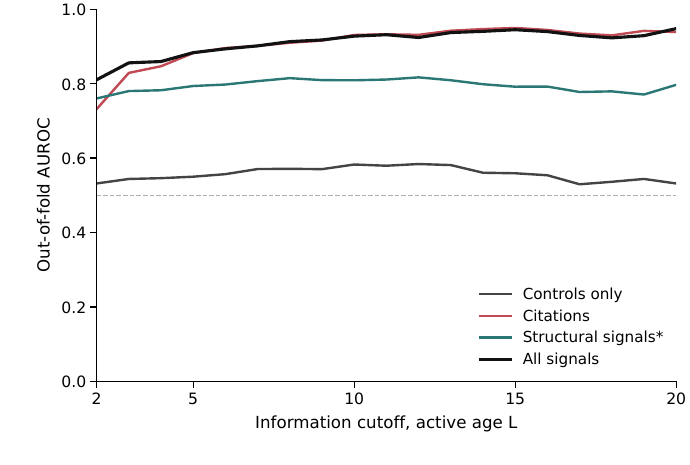}}{S127}{\textbf{Future-onset prediction in the 1950 cohort.} Using all history through each cutoff $L=2,\ldots,20$, models predict the first confirmed rise that meets the persistence criterion after $L$ and by active age 30. Authors with an earlier qualifying rise are excluded. Follow-up uses the available career, including histories ending before age 30. This complements the four cohorts in Figure 6b. Structural signals exclude citations and productivity, and every signal model includes controls.}

\suppfigure{\includegraphics[width=\linewidth,height=0.81\textheight,keepaspectratio]{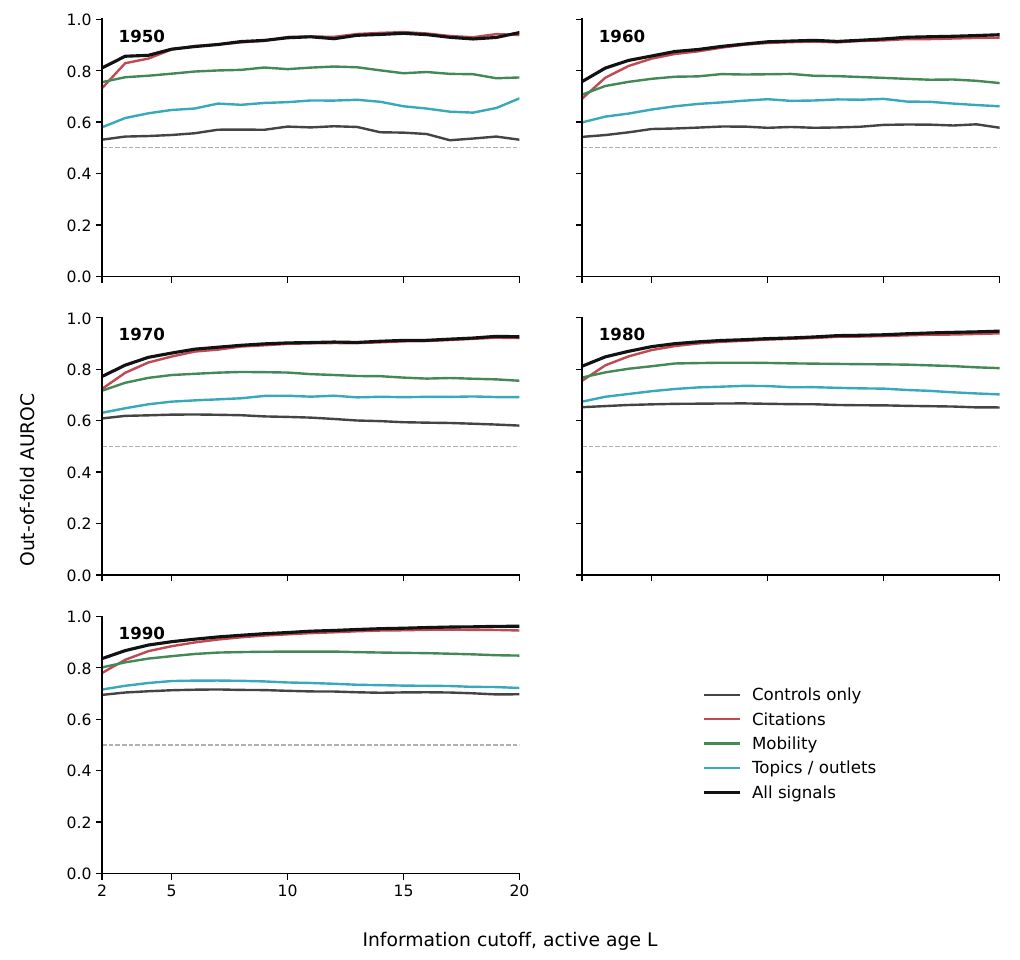}}{S128}{\textbf{Future-onset prediction across information cutoffs and cohorts.} The five specifications are controls, citations, mobility, topics/outlets, and all signals, with controls included in every signal model. Prediction and eligibility rules are as in Figure S127. Both the eligible sample and future prediction horizon change with $L$. Full 0--1 axes are used.}

\suppfigure{\includegraphics[width=\linewidth,height=0.81\textheight,keepaspectratio]{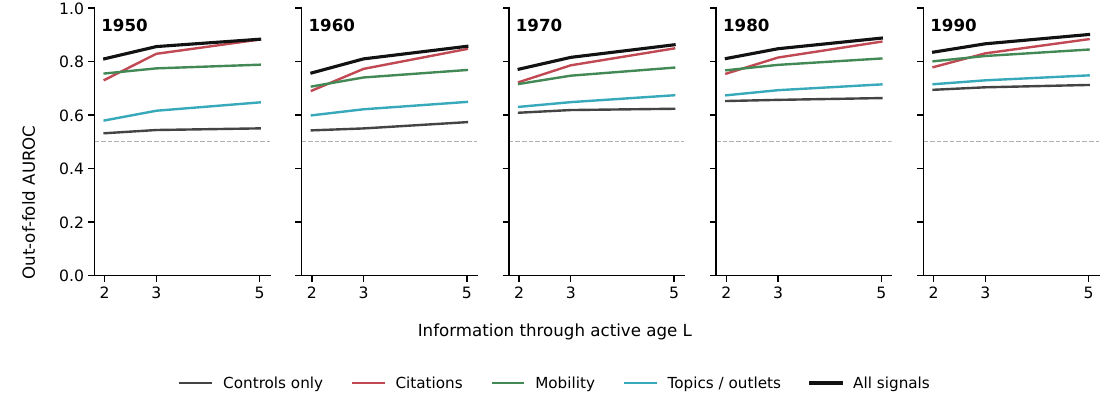}}{S129}{\textbf{Prediction using the first two, three, or five active years.} The outcome is a first confirmed rise that meets the persistence criterion after the feature cutoff and by age 30. Eligibility and model definitions are as in Figure S128. Each cutoff has its own eligible sample; numerical results for selected models appear in Table S4. Lines connect the three evaluated cutoffs only.}

\suppfigure{\includegraphics[width=\linewidth,height=0.81\textheight,keepaspectratio]{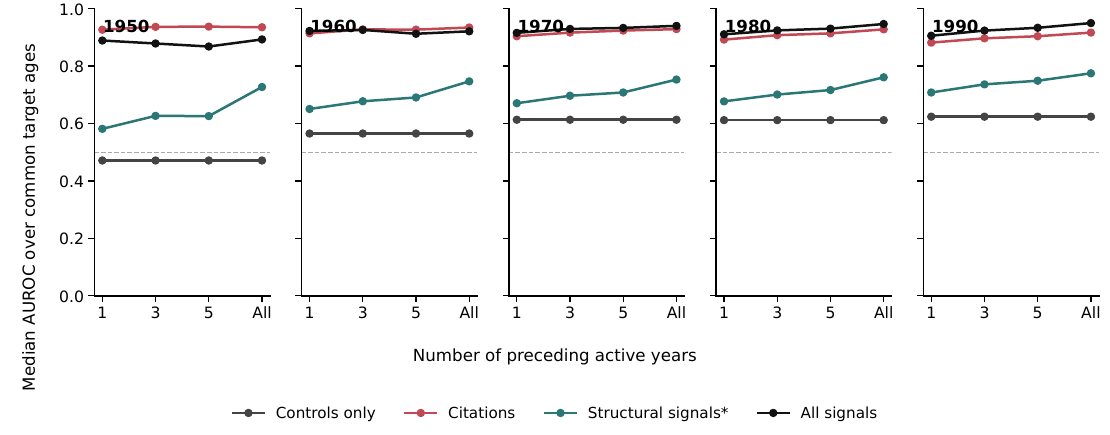}}{S130}{\textbf{Sensitivity to the length of the preceding history window.} For each cohort and signal set, points show the median annual-task AUC across target ages common to all four windows and all 15 primary models. Features end at $X-1$ for every window. The comparison uses identical target ages within each cohort, although their set can differ across cohorts. Structural signals exclude citations and productivity. All signal models include controls.}

\suppfigure{\includegraphics[width=\linewidth,height=0.81\textheight,keepaspectratio]{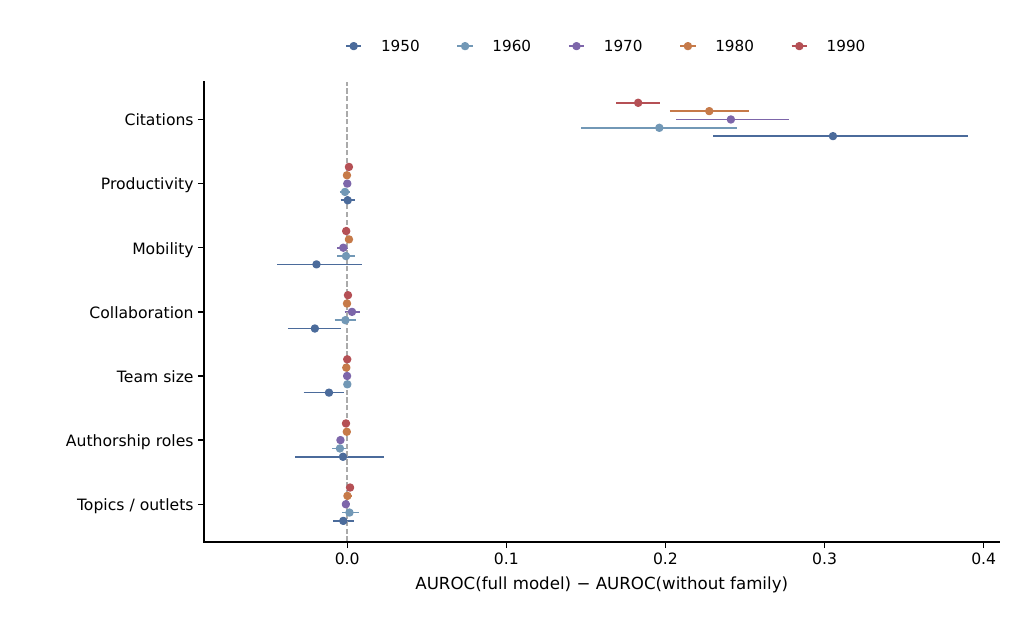}}{S131}{\textbf{Incremental signal-family contributions at active age 18.} Each point is AUROC(full model) minus AUROC(model refitted without that family), using the same authors, folds, and feature ages 15--17. Positive values indicate lower discrimination on removing the family. Bars are 95\% percentile intervals from 300 paired stratified author bootstraps of the fitted out-of-fold scores, without bootstrap model refitting. These differences measure incremental prediction, not causal effects.}

\suppfigure{\includegraphics[width=\linewidth,height=0.81\textheight,keepaspectratio]{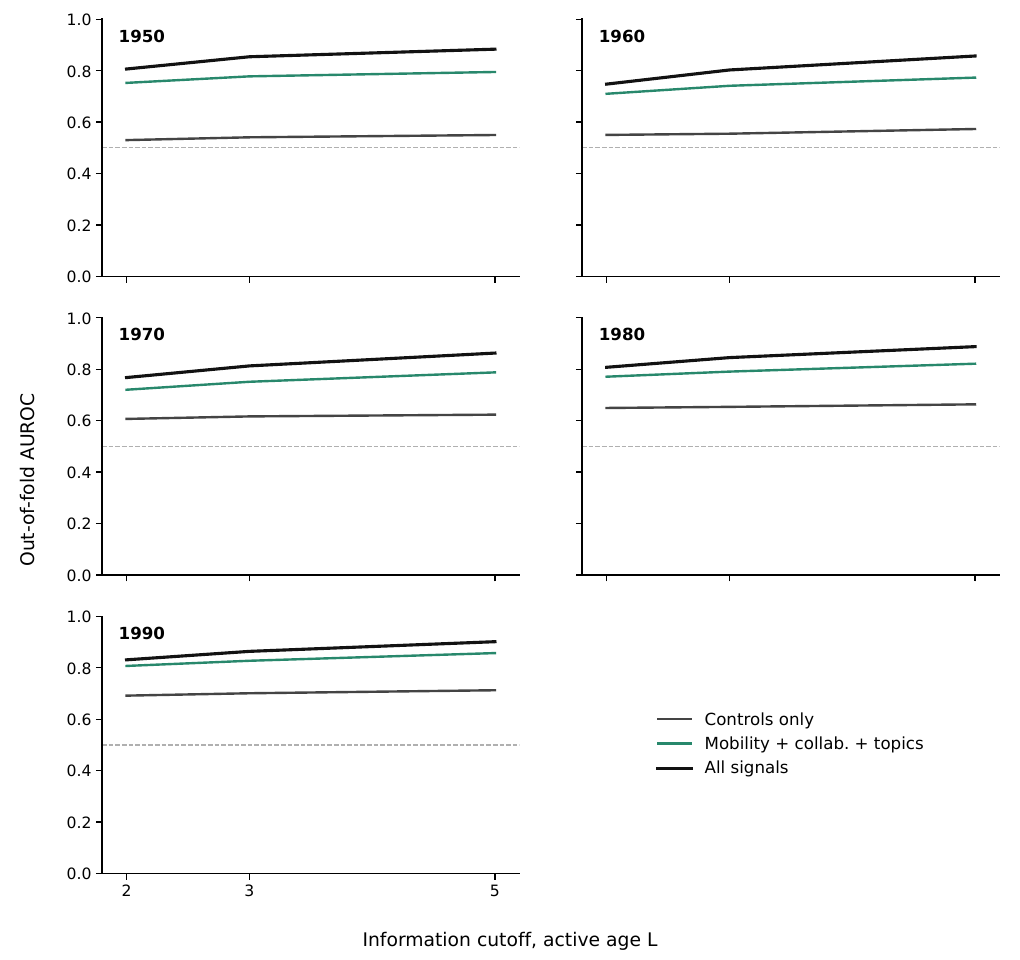}}{S132}{\textbf{Early-history prediction with a fixed sample and outcome.} All three feature cutoffs use the same age-5 sample (49,780 authors overall), the same event definition (first confirmed rise at ages 6--30 that satisfies the persistence criterion), and identical validation folds. The restricted structural model includes mobility, collaboration, and topics/outlets plus controls, excluding citations, productivity, authorship roles, and team size. Even the controls use no information after the feature cutoff. This removes changing-sample and changing-horizon explanations for differences across cutoffs, but does not remove selection for long careers or for remaining event-free through age 5.}
\suppfigure{\includegraphics[width=\linewidth,height=0.81\textheight,keepaspectratio]{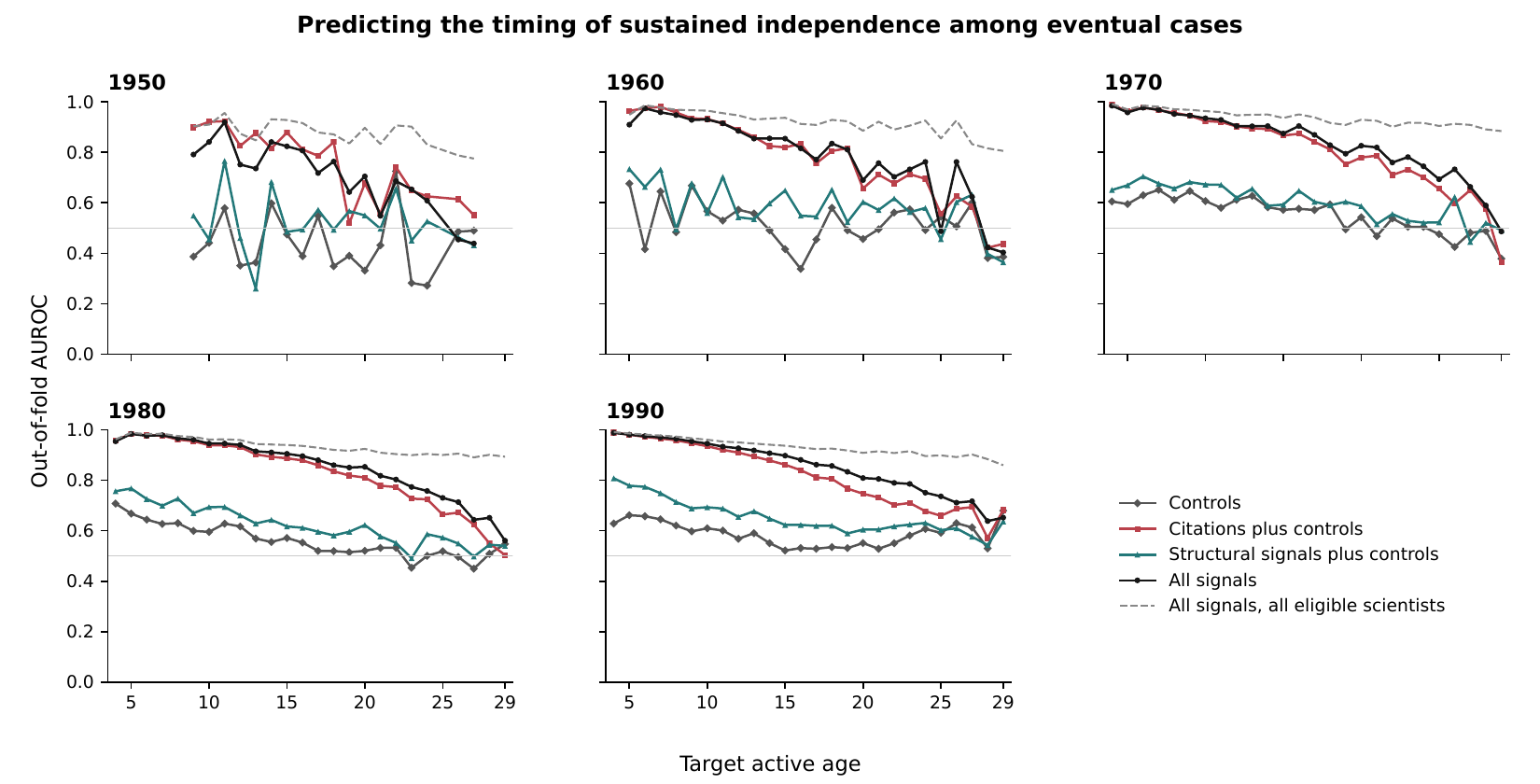}}{S133}{\textbf{Predicting the timing of sustained independence among scientists who reach it.} Models use the preceding three active years to predict whether the transition begins in the target year or in a later active year. Solid lines show the restricted sample. The dashed gray line shows the all-signal model for all eligible scientists at the same target ages. Ages with insufficient cases for evaluation are omitted. Each signal model includes controls.}

\end{document}